\pdfoutput=1
\documentclass[runningheads]{llncs}
\pdftrailerid{}

\usepackage[T1]{fontenc}
\usepackage{amsmath,amssymb}
\usepackage{graphicx}
\usepackage{booktabs}
\usepackage{multirow}
\usepackage{algorithm}
\usepackage[noend]{algpseudocode}
\usepackage{xcolor}
\usepackage{tikz}
\usetikzlibrary{positioning,arrows.meta,decorations.pathreplacing}
\usepackage[hidelinks]{hyperref}
\makeatletter\renewcommand{\theHALG@line}{\thealgorithm.\arabic{ALG@line}}\makeatother
\usepackage[capitalise,nameinlink]{cleveref}

\newcommand{\Kset}{\mathcal{K}}
\newcommand{\Cset}{\mathcal{C}}

\newcommand{\Fr}{\mathcal{F}}

\newcommand{\Tk}{T_k}

\newcommand{\fl}[1]{\textup{\textsf{#1}}}

\newcommand{\fREVAMP}{\fl{REVAMP}}
\newcommand{\fSEQREVAMP}{\fl{SEQ-REVAMP}}
\newcommand{\fHWOPT}{\fl{HWOPT}}
\newcommand{\fSEQP}{\fl{SEQ-portfolio}}
\newcommand{\fCD}{\fl{CD}}

\crefname{theorem}{Theorem}{Theorems}
\crefname{proposition}{Proposition}{Propositions}
\crefname{lemma}{Lemma}{Lemmas}
\crefname{corollary}{Corollary}{Corollaries}
\crefname{definition}{Definition}{Definitions}
\crefname{assumption}{Assumption}{Assumptions}
\crefname{problem}{Problem}{Problems}
\crefname{remark}{Remark}{Remarks}
\crefname{algorithm}{Algorithm}{Algorithms}
\crefname{figure}{Fig.}{Figs.}
\Crefname{figure}{Fig.}{Figs.}
\crefname{section}{Section}{Sections}
\crefname{subsection}{Section}{Sections}
\crefname{subsubsection}{Section}{Sections}

\newcommand{\defres}[2]{\expandafter\def\csname cdres@#1\endcsname{#2}}
\newcommand{\res}[1]{\ifcsname cdres@#1\endcsname\csname cdres@#1\endcsname\else
  \PackageWarning{cdres}{Undefined result key `\detokenize{#1}'}\textbf{??\detokenize{#1}??}\fi}

\defres{run:R}{10}
\defres{run:alpha}{0.05}
\defres{run:boot}{10000}
\defres{run:c}{100}
\defres{run:caphits}{0}
\defres{run:certs}{1650}
\defres{run:certs:failed}{0}
\defres{run:certs:ok}{1650}
\defres{run:cpus}{800}
\defres{run:delta}{1}
\defres{run:e2runs}{1500}
\defres{run:fallbacks:cd}{2}
\defres{run:fallbacks:homo}{2}
\defres{run:fallbacks:hwopt}{2}
\defres{run:fallbacks:revamp}{2}
\defres{run:fallbacks:seqp}{0}
\defres{run:fallbacks:seqrevamp}{0}
\defres{run:fallbacks:total}{8}
\defres{run:k}{8}
\defres{run:kernels:cand}{231}
\defres{run:kernels:cand:run}{227}
\defres{run:kernels:dropped}{8}
\defres{run:kernels:kept}{223}
\defres{run:kernels:kept:run}{219}
\defres{run:n}{10}
\defres{run:ncells}{25}
\defres{run:ncells:con}{8}
\defres{run:ncells:con:adres}{3}
\defres{run:ncells:con:hycube}{2}
\defres{run:ncells:con:softbrain}{3}
\defres{run:ncells:lit}{17}
\defres{run:ncells:lit:adres}{4}
\defres{run:ncells:lit:hycube}{9}
\defres{run:ncells:lit:softbrain}{4}
\defres{run:ncells:target}{26}
\defres{run:nflows}{6}
\defres{run:ninfeasible}{50}
\defres{run:nrows}{1750}
\defres{run:nseedsE3}{10}
\defres{run:nzerovar:lit}{27}
\defres{run:shards}{25}
\defres{run:tasks}{2300}
\defres{run:tests}{100}

\defres{base:adres:A}{0.430}
\defres{base:adres:P}{124.7}
\defres{base:adres:WNS}{\ensuremath{+4.98}}
\defres{base:hycube:A}{0.464}
\defres{base:hycube:P}{98.5}
\defres{base:hycube:WNS}{\ensuremath{-4.28}}
\defres{base:softbrain:A}{0.420}
\defres{base:softbrain:P}{119.5}
\defres{base:softbrain:WNS}{\ensuremath{+7.21}}
\defres{syn:clockns}{10}
\defres{syn:ndesigns}{169}
\defres{syn:ndesigns:adres}{18}
\defres{syn:ndesigns:hycube}{104}
\defres{syn:ndesigns:softbrain}{47}
\defres{syn:nok}{169}
\defres{syn:nreruns}{0}
\defres{syn:shared:bitident}{8}
\defres{syn:shared:n}{8}
\defres{syn:threads}{4}
\defres{syn:util}{50}

\defres{cal:adres:nholdout}{22}
\defres{cal:adres:ntrain}{42}
\defres{cal:adres:ratio:area:ADD}{1.0}
\defres{cal:adres:ratio:area:ADD:hi}{1.0}
\defres{cal:adres:ratio:area:ADD:lo}{1.0}
\defres{cal:adres:ratio:area:COMP}{1.5}
\defres{cal:adres:ratio:area:COMP:hi}{1.9}
\defres{cal:adres:ratio:area:COMP:lo}{1.1}
\defres{cal:adres:ratio:area:LOG}{2.7}
\defres{cal:adres:ratio:area:LOG:hi}{3.5}
\defres{cal:adres:ratio:area:LOG:lo}{2.1}
\defres{cal:adres:ratio:area:MUL}{6.7}
\defres{cal:adres:ratio:area:MUL:hi}{8.7}
\defres{cal:adres:ratio:area:MUL:lo}{5.0}
\defres{cal:adres:ratio:power:ADD}{1.0}
\defres{cal:adres:ratio:power:ADD:hi}{1.0}
\defres{cal:adres:ratio:power:ADD:lo}{1.0}
\defres{cal:adres:ratio:power:COMP}{0.7}
\defres{cal:adres:ratio:power:COMP:hi}{3.4}
\defres{cal:adres:ratio:power:COMP:lo}{0.3}
\defres{cal:adres:ratio:power:LOG}{1.2}
\defres{cal:adres:ratio:power:LOG:hi}{6.5}
\defres{cal:adres:ratio:power:LOG:lo}{0.6}
\defres{cal:adres:ratio:power:MUL}{1.3}
\defres{cal:adres:ratio:power:MUL:hi}{7.5}
\defres{cal:adres:ratio:power:MUL:lo}{0.8}
\defres{cal:holdout:J:max}{1.8}
\defres{cal:holdout:J:min}{1.8}
\defres{cal:holdout:adres:Arel}{0.5}
\defres{cal:holdout:adres:Arelpaper}{25.3}
\defres{cal:holdout:adres:J}{1.8}
\defres{cal:holdout:adres:Jpaper}{35.5}
\defres{cal:holdout:adres:Jraw}{8.8}
\defres{cal:holdout:adres:Prel}{19.9}
\defres{cal:holdout:adres:Prelpaper}{51.1}
\defres{cal:holdout:hycube:Arel}{0.5}
\defres{cal:holdout:hycube:Arelpaper}{10.2}
\defres{cal:holdout:hycube:J}{1.8}
\defres{cal:holdout:hycube:Jpaper}{13.4}
\defres{cal:holdout:hycube:Jraw}{3.0}
\defres{cal:holdout:hycube:Prel}{6.1}
\defres{cal:holdout:hycube:Prelpaper}{18.3}
\defres{cal:holdout:softbrain:Arel}{0.8}
\defres{cal:holdout:softbrain:Arelpaper}{10.4}
\defres{cal:holdout:softbrain:J}{1.8}
\defres{cal:holdout:softbrain:Jpaper}{29.9}
\defres{cal:holdout:softbrain:Jraw}{8.5}
\defres{cal:holdout:softbrain:Prel}{18.6}
\defres{cal:holdout:softbrain:Prelpaper}{56.6}
\defres{cal:hycube:nholdout}{29}
\defres{cal:hycube:ntrain}{56}
\defres{cal:hycube:ratio:area:ADD}{1.0}
\defres{cal:hycube:ratio:area:ADD:hi}{1.0}
\defres{cal:hycube:ratio:area:ADD:lo}{1.0}
\defres{cal:hycube:ratio:area:COMP}{0.7}
\defres{cal:hycube:ratio:area:COMP:hi}{0.8}
\defres{cal:hycube:ratio:area:COMP:lo}{0.5}
\defres{cal:hycube:ratio:area:LOG}{2.5}
\defres{cal:hycube:ratio:area:LOG:hi}{2.8}
\defres{cal:hycube:ratio:area:LOG:lo}{2.2}
\defres{cal:hycube:ratio:area:MEM}{2.1}
\defres{cal:hycube:ratio:area:MEM:hi}{4.4}
\defres{cal:hycube:ratio:area:MEM:lo}{1.3}
\defres{cal:hycube:ratio:area:MUL}{5.8}
\defres{cal:hycube:ratio:area:MUL:hi}{6.5}
\defres{cal:hycube:ratio:area:MUL:lo}{5.3}
\defres{cal:hycube:ratio:power:ADD}{1.0}
\defres{cal:hycube:ratio:power:ADD:hi}{1.0}
\defres{cal:hycube:ratio:power:ADD:lo}{1.0}
\defres{cal:hycube:ratio:power:COMP}{0.7}
\defres{cal:hycube:ratio:power:COMP:hi}{1.6}
\defres{cal:hycube:ratio:power:COMP:lo}{0.2}
\defres{cal:hycube:ratio:power:LOG}{2.7}
\defres{cal:hycube:ratio:power:LOG:hi}{5.6}
\defres{cal:hycube:ratio:power:LOG:lo}{1.6}
\defres{cal:hycube:ratio:power:MEM}{10.0}
\defres{cal:hycube:ratio:power:MEM:hi}{29.2}
\defres{cal:hycube:ratio:power:MEM:lo}{2.5}
\defres{cal:hycube:ratio:power:MUL}{2.0}
\defres{cal:hycube:ratio:power:MUL:hi}{4.0}
\defres{cal:hycube:ratio:power:MUL:lo}{1.3}
\defres{cal:n}{217}
\defres{cal:ratio:area:COMP:max}{1.5}
\defres{cal:ratio:area:COMP:min}{0.7}
\defres{cal:ratio:area:COMP:range}{0.7--1.5}
\defres{cal:ratio:area:LOG:max}{2.7}
\defres{cal:ratio:area:LOG:min}{2.5}
\defres{cal:ratio:area:LOG:range}{2.5--2.7}
\defres{cal:ratio:area:MUL:max}{6.7}
\defres{cal:ratio:area:MUL:min}{5.8}
\defres{cal:ratio:area:MUL:range}{5.8--6.7}
\defres{cal:ratio:power:COMP:max}{1.2}
\defres{cal:ratio:power:COMP:min}{0.7}
\defres{cal:ratio:power:COMP:range}{0.7--1.2}
\defres{cal:ratio:power:LOG:max}{2.7}
\defres{cal:ratio:power:LOG:min}{1.2}
\defres{cal:ratio:power:LOG:range}{1.2--2.7}
\defres{cal:ratio:power:MUL:max}{7.0}
\defres{cal:ratio:power:MUL:min}{1.3}
\defres{cal:ratio:power:MUL:range}{1.3--7.0}
\defres{cal:softbrain:nholdout}{21}
\defres{cal:softbrain:ntrain}{47}
\defres{cal:softbrain:ratio:area:ADD}{1.0}
\defres{cal:softbrain:ratio:area:ADD:hi}{1.0}
\defres{cal:softbrain:ratio:area:ADD:lo}{1.0}
\defres{cal:softbrain:ratio:area:COMP}{1.1}
\defres{cal:softbrain:ratio:area:COMP:hi}{1.3}
\defres{cal:softbrain:ratio:area:COMP:lo}{0.9}
\defres{cal:softbrain:ratio:area:LOG}{2.5}
\defres{cal:softbrain:ratio:area:LOG:hi}{2.9}
\defres{cal:softbrain:ratio:area:LOG:lo}{2.2}
\defres{cal:softbrain:ratio:area:MUL}{6.0}
\defres{cal:softbrain:ratio:area:MUL:hi}{6.8}
\defres{cal:softbrain:ratio:area:MUL:lo}{5.4}
\defres{cal:softbrain:ratio:power:ADD}{1.0}
\defres{cal:softbrain:ratio:power:ADD:hi}{1.0}
\defres{cal:softbrain:ratio:power:ADD:lo}{1.0}
\defres{cal:softbrain:ratio:power:COMP}{1.2}
\defres{cal:softbrain:ratio:power:COMP:hi}{8.6}
\defres{cal:softbrain:ratio:power:COMP:lo}{0.5}
\defres{cal:softbrain:ratio:power:LOG}{2.4}
\defres{cal:softbrain:ratio:power:LOG:hi}{13.6}
\defres{cal:softbrain:ratio:power:LOG:lo}{1.2}
\defres{cal:softbrain:ratio:power:MUL}{7.0}
\defres{cal:softbrain:ratio:power:MUL:hi}{38.8}
\defres{cal:softbrain:ratio:power:MUL:lo}{4.0}

\defres{fam:A-adres:A}{\ensuremath{0.0}}
\defres{fam:A-adres:F}{\fHWOPT}
\defres{fam:A-adres:G}{\fREVAMP}
\defres{fam:A-adres:P}{\ensuremath{0.0}}
\defres{fam:A-adres:hi}{\ensuremath{0.0}}
\defres{fam:A-adres:hi2}{\ensuremath{0.00}}
\defres{fam:A-adres:lo}{\ensuremath{0.0}}
\defres{fam:A-adres:lo2}{\ensuremath{0.00}}
\defres{fam:A-adres:mean}{\ensuremath{0.0}}
\defres{fam:A-adres:mean2}{\ensuremath{0.00}}
\defres{fam:A-adres:nbetter}{0}
\defres{fam:A-adres:ncells}{4}
\defres{fam:A-adres:nequiv}{4}
\defres{fam:A-adres:ninconcl}{0}
\defres{fam:A-adres:nwithinbetter}{0}
\defres{fam:A-adres:nwithinworse}{0}
\defres{fam:A-adres:nworse}{0}
\defres{fam:A-adres:nzerovar}{4}
\defres{fam:A-hycube:A}{\ensuremath{-7.9}}
\defres{fam:A-hycube:F}{\fHWOPT}
\defres{fam:A-hycube:G}{\fREVAMP}
\defres{fam:A-hycube:P}{\ensuremath{-7.2}}
\defres{fam:A-hycube:hi}{\ensuremath{-6.9}}
\defres{fam:A-hycube:hi2}{\ensuremath{-6.87}}
\defres{fam:A-hycube:lo}{\ensuremath{-8.2}}
\defres{fam:A-hycube:lo2}{\ensuremath{-8.22}}
\defres{fam:A-hycube:mean}{\ensuremath{-7.5}}
\defres{fam:A-hycube:mean2}{\ensuremath{-7.55}}
\defres{fam:A-hycube:nbetter}{9}
\defres{fam:A-hycube:ncells}{9}
\defres{fam:A-hycube:nequiv}{0}
\defres{fam:A-hycube:ninconcl}{0}
\defres{fam:A-hycube:nwithinbetter}{0}
\defres{fam:A-hycube:nwithinworse}{0}
\defres{fam:A-hycube:nworse}{0}
\defres{fam:A-hycube:nzerovar}{1}
\defres{fam:A-softbrain:A}{\ensuremath{-6.7}}
\defres{fam:A-softbrain:F}{\fHWOPT}
\defres{fam:A-softbrain:G}{\fREVAMP}
\defres{fam:A-softbrain:P}{\ensuremath{-6.2}}
\defres{fam:A-softbrain:hi}{\ensuremath{-6.4}}
\defres{fam:A-softbrain:hi2}{\ensuremath{-6.37}}
\defres{fam:A-softbrain:lo}{\ensuremath{-6.6}}
\defres{fam:A-softbrain:lo2}{\ensuremath{-6.57}}
\defres{fam:A-softbrain:mean}{\ensuremath{-6.5}}
\defres{fam:A-softbrain:mean2}{\ensuremath{-6.47}}
\defres{fam:A-softbrain:nbetter}{3}
\defres{fam:A-softbrain:ncells}{4}
\defres{fam:A-softbrain:nequiv}{1}
\defres{fam:A-softbrain:ninconcl}{0}
\defres{fam:A-softbrain:nwithinbetter}{0}
\defres{fam:A-softbrain:nwithinworse}{0}
\defres{fam:A-softbrain:nworse}{0}
\defres{fam:A-softbrain:nzerovar}{2}
\defres{fam:Ac-adres:A}{\ensuremath{-5.3}}
\defres{fam:Ac-adres:F}{\fHWOPT}
\defres{fam:Ac-adres:G}{\fREVAMP}
\defres{fam:Ac-adres:P}{\ensuremath{-5.0}}
\defres{fam:Ac-adres:hi}{\ensuremath{-3.6}}
\defres{fam:Ac-adres:hi2}{\ensuremath{-3.61}}
\defres{fam:Ac-adres:lo}{\ensuremath{-6.2}}
\defres{fam:Ac-adres:lo2}{\ensuremath{-6.18}}
\defres{fam:Ac-adres:mean}{\ensuremath{-5.1}}
\defres{fam:Ac-adres:mean2}{\ensuremath{-5.14}}
\defres{fam:Ac-adres:nbetter}{1}
\defres{fam:Ac-adres:ncells}{3}
\defres{fam:Ac-adres:nequiv}{2}
\defres{fam:Ac-adres:ninconcl}{0}
\defres{fam:Ac-adres:nwithinbetter}{0}
\defres{fam:Ac-adres:nwithinworse}{0}
\defres{fam:Ac-adres:nworse}{0}
\defres{fam:Ac-adres:nzerovar}{2}
\defres{fam:Ac-hycube:A}{\ensuremath{-3.9}}
\defres{fam:Ac-hycube:F}{\fHWOPT}
\defres{fam:Ac-hycube:G}{\fREVAMP}
\defres{fam:Ac-hycube:P}{\ensuremath{-3.2}}
\defres{fam:Ac-hycube:hi}{\ensuremath{-3.5}}
\defres{fam:Ac-hycube:hi2}{\ensuremath{-3.52}}
\defres{fam:Ac-hycube:lo}{\ensuremath{-3.6}}
\defres{fam:Ac-hycube:lo2}{\ensuremath{-3.55}}
\defres{fam:Ac-hycube:mean}{\ensuremath{-3.5}}
\defres{fam:Ac-hycube:mean2}{\ensuremath{-3.53}}
\defres{fam:Ac-hycube:nbetter}{2}
\defres{fam:Ac-hycube:ncells}{2}
\defres{fam:Ac-hycube:nequiv}{0}
\defres{fam:Ac-hycube:ninconcl}{0}
\defres{fam:Ac-hycube:nwithinbetter}{0}
\defres{fam:Ac-hycube:nwithinworse}{0}
\defres{fam:Ac-hycube:nworse}{0}
\defres{fam:Ac-hycube:nzerovar}{0}
\defres{fam:Ac-softbrain:A}{\ensuremath{-14.7}}
\defres{fam:Ac-softbrain:F}{\fHWOPT}
\defres{fam:Ac-softbrain:G}{\fREVAMP}
\defres{fam:Ac-softbrain:P}{\ensuremath{-14.6}}
\defres{fam:Ac-softbrain:hi}{\ensuremath{-14.6}}
\defres{fam:Ac-softbrain:hi2}{\ensuremath{-14.63}}
\defres{fam:Ac-softbrain:lo}{\ensuremath{-14.7}}
\defres{fam:Ac-softbrain:lo2}{\ensuremath{-14.65}}
\defres{fam:Ac-softbrain:mean}{\ensuremath{-14.6}}
\defres{fam:Ac-softbrain:mean2}{\ensuremath{-14.64}}
\defres{fam:Ac-softbrain:nbetter}{3}
\defres{fam:Ac-softbrain:ncells}{3}
\defres{fam:Ac-softbrain:nequiv}{0}
\defres{fam:Ac-softbrain:ninconcl}{0}
\defres{fam:Ac-softbrain:nwithinbetter}{0}
\defres{fam:Ac-softbrain:nwithinworse}{0}
\defres{fam:Ac-softbrain:nworse}{0}
\defres{fam:Ac-softbrain:nzerovar}{2}
\defres{fam:B1-adres:A}{\ensuremath{0.0}}
\defres{fam:B1-adres:F}{\fSEQP}
\defres{fam:B1-adres:G}{\fSEQREVAMP}
\defres{fam:B1-adres:P}{\ensuremath{0.0}}
\defres{fam:B1-adres:hi}{\ensuremath{0.0}}
\defres{fam:B1-adres:hi2}{\ensuremath{0.00}}
\defres{fam:B1-adres:lo}{\ensuremath{0.0}}
\defres{fam:B1-adres:lo2}{\ensuremath{0.00}}
\defres{fam:B1-adres:mean}{\ensuremath{0.0}}
\defres{fam:B1-adres:mean2}{\ensuremath{0.00}}
\defres{fam:B1-adres:nbetter}{0}
\defres{fam:B1-adres:ncells}{4}
\defres{fam:B1-adres:nequiv}{4}
\defres{fam:B1-adres:ninconcl}{0}
\defres{fam:B1-adres:nwithinbetter}{0}
\defres{fam:B1-adres:nwithinworse}{0}
\defres{fam:B1-adres:nworse}{0}
\defres{fam:B1-adres:nzerovar}{4}
\defres{fam:B1-hycube:A}{\ensuremath{-5.7}}
\defres{fam:B1-hycube:F}{\fSEQP}
\defres{fam:B1-hycube:G}{\fSEQREVAMP}
\defres{fam:B1-hycube:P}{\ensuremath{-5.6}}
\defres{fam:B1-hycube:hi}{\ensuremath{-5.2}}
\defres{fam:B1-hycube:hi2}{\ensuremath{-5.21}}
\defres{fam:B1-hycube:lo}{\ensuremath{-6.1}}
\defres{fam:B1-hycube:lo2}{\ensuremath{-6.09}}
\defres{fam:B1-hycube:mean}{\ensuremath{-5.6}}
\defres{fam:B1-hycube:mean2}{\ensuremath{-5.62}}
\defres{fam:B1-hycube:nbetter}{7}
\defres{fam:B1-hycube:ncells}{9}
\defres{fam:B1-hycube:nequiv}{1}
\defres{fam:B1-hycube:ninconcl}{0}
\defres{fam:B1-hycube:nwithinbetter}{1}
\defres{fam:B1-hycube:nwithinworse}{0}
\defres{fam:B1-hycube:nworse}{0}
\defres{fam:B1-hycube:nzerovar}{2}
\defres{fam:B1-softbrain:A}{\ensuremath{-6.8}}
\defres{fam:B1-softbrain:F}{\fSEQP}
\defres{fam:B1-softbrain:G}{\fSEQREVAMP}
\defres{fam:B1-softbrain:P}{\ensuremath{-6.4}}
\defres{fam:B1-softbrain:hi}{\ensuremath{-6.4}}
\defres{fam:B1-softbrain:hi2}{\ensuremath{-6.39}}
\defres{fam:B1-softbrain:lo}{\ensuremath{-6.8}}
\defres{fam:B1-softbrain:lo2}{\ensuremath{-6.83}}
\defres{fam:B1-softbrain:mean}{\ensuremath{-6.6}}
\defres{fam:B1-softbrain:mean2}{\ensuremath{-6.61}}
\defres{fam:B1-softbrain:nbetter}{3}
\defres{fam:B1-softbrain:ncells}{4}
\defres{fam:B1-softbrain:nequiv}{1}
\defres{fam:B1-softbrain:ninconcl}{0}
\defres{fam:B1-softbrain:nwithinbetter}{0}
\defres{fam:B1-softbrain:nwithinworse}{0}
\defres{fam:B1-softbrain:nworse}{0}
\defres{fam:B1-softbrain:nzerovar}{2}
\defres{fam:B1c-adres:A}{\ensuremath{-0.5}}
\defres{fam:B1c-adres:F}{\fSEQP}
\defres{fam:B1c-adres:G}{\fSEQREVAMP}
\defres{fam:B1c-adres:P}{\ensuremath{-0.7}}
\defres{fam:B1c-adres:hi}{\ensuremath{+1.9}}
\defres{fam:B1c-adres:hi2}{\ensuremath{+1.92}}
\defres{fam:B1c-adres:lo}{\ensuremath{-3.4}}
\defres{fam:B1c-adres:lo2}{\ensuremath{-3.37}}
\defres{fam:B1c-adres:mean}{\ensuremath{-0.6}}
\defres{fam:B1c-adres:mean2}{\ensuremath{-0.59}}
\defres{fam:B1c-adres:nbetter}{0}
\defres{fam:B1c-adres:ncells}{3}
\defres{fam:B1c-adres:nequiv}{0}
\defres{fam:B1c-adres:ninconcl}{3}
\defres{fam:B1c-adres:nwithinbetter}{0}
\defres{fam:B1c-adres:nwithinworse}{0}
\defres{fam:B1c-adres:nworse}{0}
\defres{fam:B1c-adres:nzerovar}{0}
\defres{fam:B1c-hycube:A}{\ensuremath{-2.5}}
\defres{fam:B1c-hycube:F}{\fSEQP}
\defres{fam:B1c-hycube:G}{\fSEQREVAMP}
\defres{fam:B1c-hycube:P}{\ensuremath{-2.4}}
\defres{fam:B1c-hycube:hi}{\ensuremath{-2.3}}
\defres{fam:B1c-hycube:hi2}{\ensuremath{-2.31}}
\defres{fam:B1c-hycube:lo}{\ensuremath{-2.6}}
\defres{fam:B1c-hycube:lo2}{\ensuremath{-2.60}}
\defres{fam:B1c-hycube:mean}{\ensuremath{-2.5}}
\defres{fam:B1c-hycube:mean2}{\ensuremath{-2.45}}
\defres{fam:B1c-hycube:nbetter}{2}
\defres{fam:B1c-hycube:ncells}{2}
\defres{fam:B1c-hycube:nequiv}{0}
\defres{fam:B1c-hycube:ninconcl}{0}
\defres{fam:B1c-hycube:nwithinbetter}{0}
\defres{fam:B1c-hycube:nwithinworse}{0}
\defres{fam:B1c-hycube:nworse}{0}
\defres{fam:B1c-hycube:nzerovar}{0}
\defres{fam:B1c-softbrain:A}{\ensuremath{-13.1}}
\defres{fam:B1c-softbrain:F}{\fSEQP}
\defres{fam:B1c-softbrain:G}{\fSEQREVAMP}
\defres{fam:B1c-softbrain:P}{\ensuremath{-13.0}}
\defres{fam:B1c-softbrain:hi}{\ensuremath{-13.1}}
\defres{fam:B1c-softbrain:hi2}{\ensuremath{-13.06}}
\defres{fam:B1c-softbrain:lo}{\ensuremath{-13.1}}
\defres{fam:B1c-softbrain:lo2}{\ensuremath{-13.08}}
\defres{fam:B1c-softbrain:mean}{\ensuremath{-13.1}}
\defres{fam:B1c-softbrain:mean2}{\ensuremath{-13.07}}
\defres{fam:B1c-softbrain:nbetter}{3}
\defres{fam:B1c-softbrain:ncells}{3}
\defres{fam:B1c-softbrain:nequiv}{0}
\defres{fam:B1c-softbrain:ninconcl}{0}
\defres{fam:B1c-softbrain:nwithinbetter}{0}
\defres{fam:B1c-softbrain:nwithinworse}{0}
\defres{fam:B1c-softbrain:nworse}{0}
\defres{fam:B1c-softbrain:nzerovar}{2}
\defres{fam:B2-adres:A}{\ensuremath{0.0}}
\defres{fam:B2-adres:F}{\fCD}
\defres{fam:B2-adres:G}{\fSEQREVAMP}
\defres{fam:B2-adres:P}{\ensuremath{0.0}}
\defres{fam:B2-adres:hi}{\ensuremath{0.0}}
\defres{fam:B2-adres:hi2}{\ensuremath{0.00}}
\defres{fam:B2-adres:lo}{\ensuremath{0.0}}
\defres{fam:B2-adres:lo2}{\ensuremath{0.00}}
\defres{fam:B2-adres:mean}{\ensuremath{0.0}}
\defres{fam:B2-adres:mean2}{\ensuremath{0.00}}
\defres{fam:B2-adres:nbetter}{0}
\defres{fam:B2-adres:ncells}{4}
\defres{fam:B2-adres:nequiv}{4}
\defres{fam:B2-adres:ninconcl}{0}
\defres{fam:B2-adres:nwithinbetter}{0}
\defres{fam:B2-adres:nwithinworse}{0}
\defres{fam:B2-adres:nworse}{0}
\defres{fam:B2-adres:nzerovar}{4}
\defres{fam:B2-hycube:A}{\ensuremath{-5.6}}
\defres{fam:B2-hycube:F}{\fCD}
\defres{fam:B2-hycube:G}{\fSEQREVAMP}
\defres{fam:B2-hycube:P}{\ensuremath{-5.5}}
\defres{fam:B2-hycube:hi}{\ensuremath{-5.2}}
\defres{fam:B2-hycube:hi2}{\ensuremath{-5.16}}
\defres{fam:B2-hycube:lo}{\ensuremath{-6.0}}
\defres{fam:B2-hycube:lo2}{\ensuremath{-6.03}}
\defres{fam:B2-hycube:mean}{\ensuremath{-5.6}}
\defres{fam:B2-hycube:mean2}{\ensuremath{-5.57}}
\defres{fam:B2-hycube:nbetter}{8}
\defres{fam:B2-hycube:ncells}{9}
\defres{fam:B2-hycube:nequiv}{1}
\defres{fam:B2-hycube:ninconcl}{0}
\defres{fam:B2-hycube:nwithinbetter}{0}
\defres{fam:B2-hycube:nwithinworse}{0}
\defres{fam:B2-hycube:nworse}{0}
\defres{fam:B2-hycube:nzerovar}{1}
\defres{fam:B2-softbrain:A}{\ensuremath{-7.2}}
\defres{fam:B2-softbrain:F}{\fCD}
\defres{fam:B2-softbrain:G}{\fSEQREVAMP}
\defres{fam:B2-softbrain:P}{\ensuremath{-6.2}}
\defres{fam:B2-softbrain:hi}{\ensuremath{-5.9}}
\defres{fam:B2-softbrain:hi2}{\ensuremath{-5.91}}
\defres{fam:B2-softbrain:lo}{\ensuremath{-7.1}}
\defres{fam:B2-softbrain:lo2}{\ensuremath{-7.10}}
\defres{fam:B2-softbrain:mean}{\ensuremath{-6.7}}
\defres{fam:B2-softbrain:mean2}{\ensuremath{-6.67}}
\defres{fam:B2-softbrain:nbetter}{3}
\defres{fam:B2-softbrain:ncells}{4}
\defres{fam:B2-softbrain:nequiv}{0}
\defres{fam:B2-softbrain:ninconcl}{1}
\defres{fam:B2-softbrain:nwithinbetter}{0}
\defres{fam:B2-softbrain:nwithinworse}{0}
\defres{fam:B2-softbrain:nworse}{0}
\defres{fam:B2-softbrain:nzerovar}{1}
\defres{fam:B2c-adres:A}{\ensuremath{+2.1}}
\defres{fam:B2c-adres:F}{\fCD}
\defres{fam:B2c-adres:G}{\fSEQREVAMP}
\defres{fam:B2c-adres:P}{\ensuremath{+2.5}}
\defres{fam:B2c-adres:hi}{\ensuremath{+4.8}}
\defres{fam:B2c-adres:hi2}{\ensuremath{+4.85}}
\defres{fam:B2c-adres:lo}{\ensuremath{-0.1}}
\defres{fam:B2c-adres:lo2}{\ensuremath{-0.10}}
\defres{fam:B2c-adres:mean}{\ensuremath{+2.3}}
\defres{fam:B2c-adres:mean2}{\ensuremath{+2.29}}
\defres{fam:B2c-adres:nbetter}{0}
\defres{fam:B2c-adres:ncells}{3}
\defres{fam:B2c-adres:nequiv}{0}
\defres{fam:B2c-adres:ninconcl}{3}
\defres{fam:B2c-adres:nwithinbetter}{0}
\defres{fam:B2c-adres:nwithinworse}{0}
\defres{fam:B2c-adres:nworse}{0}
\defres{fam:B2c-adres:nzerovar}{0}
\defres{fam:B2c-hycube:A}{\ensuremath{-2.5}}
\defres{fam:B2c-hycube:F}{\fCD}
\defres{fam:B2c-hycube:G}{\fSEQREVAMP}
\defres{fam:B2c-hycube:P}{\ensuremath{-2.2}}
\defres{fam:B2c-hycube:hi}{\ensuremath{-2.2}}
\defres{fam:B2c-hycube:hi2}{\ensuremath{-2.21}}
\defres{fam:B2c-hycube:lo}{\ensuremath{-2.5}}
\defres{fam:B2c-hycube:lo2}{\ensuremath{-2.50}}
\defres{fam:B2c-hycube:mean}{\ensuremath{-2.4}}
\defres{fam:B2c-hycube:mean2}{\ensuremath{-2.35}}
\defres{fam:B2c-hycube:nbetter}{2}
\defres{fam:B2c-hycube:ncells}{2}
\defres{fam:B2c-hycube:nequiv}{0}
\defres{fam:B2c-hycube:ninconcl}{0}
\defres{fam:B2c-hycube:nwithinbetter}{0}
\defres{fam:B2c-hycube:nwithinworse}{0}
\defres{fam:B2c-hycube:nworse}{0}
\defres{fam:B2c-hycube:nzerovar}{0}
\defres{fam:B2c-softbrain:A}{\ensuremath{-13.5}}
\defres{fam:B2c-softbrain:F}{\fCD}
\defres{fam:B2c-softbrain:G}{\fSEQREVAMP}
\defres{fam:B2c-softbrain:P}{\ensuremath{-13.0}}
\defres{fam:B2c-softbrain:hi}{\ensuremath{-13.2}}
\defres{fam:B2c-softbrain:hi2}{\ensuremath{-13.22}}
\defres{fam:B2c-softbrain:lo}{\ensuremath{-13.2}}
\defres{fam:B2c-softbrain:lo2}{\ensuremath{-13.25}}
\defres{fam:B2c-softbrain:mean}{\ensuremath{-13.2}}
\defres{fam:B2c-softbrain:mean2}{\ensuremath{-13.24}}
\defres{fam:B2c-softbrain:nbetter}{3}
\defres{fam:B2c-softbrain:ncells}{3}
\defres{fam:B2c-softbrain:nequiv}{0}
\defres{fam:B2c-softbrain:ninconcl}{0}
\defres{fam:B2c-softbrain:nwithinbetter}{0}
\defres{fam:B2c-softbrain:nwithinworse}{0}
\defres{fam:B2c-softbrain:nworse}{0}
\defres{fam:B2c-softbrain:nzerovar}{2}
\defres{fam:C-adres:A}{\ensuremath{0.0}}
\defres{fam:C-adres:F}{\fCD}
\defres{fam:C-adres:G}{\fSEQP}
\defres{fam:C-adres:P}{\ensuremath{0.0}}
\defres{fam:C-adres:hi}{\ensuremath{0.0}}
\defres{fam:C-adres:hi2}{\ensuremath{0.00}}
\defres{fam:C-adres:lo}{\ensuremath{0.0}}
\defres{fam:C-adres:lo2}{\ensuremath{0.00}}
\defres{fam:C-adres:mean}{\ensuremath{0.0}}
\defres{fam:C-adres:mean2}{\ensuremath{0.00}}
\defres{fam:C-adres:nbetter}{0}
\defres{fam:C-adres:ncells}{4}
\defres{fam:C-adres:nequiv}{4}
\defres{fam:C-adres:ninconcl}{0}
\defres{fam:C-adres:nwithinbetter}{0}
\defres{fam:C-adres:nwithinworse}{0}
\defres{fam:C-adres:nworse}{0}
\defres{fam:C-adres:nzerovar}{4}
\defres{fam:C-hycube:A}{\ensuremath{+0.1}}
\defres{fam:C-hycube:F}{\fCD}
\defres{fam:C-hycube:G}{\fSEQP}
\defres{fam:C-hycube:P}{\ensuremath{+0.1}}
\defres{fam:C-hycube:hi}{\ensuremath{+0.1}}
\defres{fam:C-hycube:hi2}{\ensuremath{+0.12}}
\defres{fam:C-hycube:lo}{\ensuremath{0.0}}
\defres{fam:C-hycube:lo2}{\ensuremath{0.00}}
\defres{fam:C-hycube:mean}{\ensuremath{+0.1}}
\defres{fam:C-hycube:mean2}{\ensuremath{+0.06}}
\defres{fam:C-hycube:nbetter}{0}
\defres{fam:C-hycube:ncells}{9}
\defres{fam:C-hycube:nequiv}{5}
\defres{fam:C-hycube:ninconcl}{0}
\defres{fam:C-hycube:nwithinbetter}{2}
\defres{fam:C-hycube:nwithinworse}{1}
\defres{fam:C-hycube:nworse}{1}
\defres{fam:C-hycube:nzerovar}{1}
\defres{fam:C-softbrain:A}{\ensuremath{-0.3}}
\defres{fam:C-softbrain:F}{\fCD}
\defres{fam:C-softbrain:G}{\fSEQP}
\defres{fam:C-softbrain:P}{\ensuremath{+0.2}}
\defres{fam:C-softbrain:hi}{\ensuremath{+0.8}}
\defres{fam:C-softbrain:hi2}{\ensuremath{+0.76}}
\defres{fam:C-softbrain:lo}{\ensuremath{-0.6}}
\defres{fam:C-softbrain:lo2}{\ensuremath{-0.62}}
\defres{fam:C-softbrain:mean}{\ensuremath{-0.1}}
\defres{fam:C-softbrain:mean2}{\ensuremath{-0.07}}
\defres{fam:C-softbrain:nbetter}{1}
\defres{fam:C-softbrain:ncells}{4}
\defres{fam:C-softbrain:nequiv}{2}
\defres{fam:C-softbrain:ninconcl}{1}
\defres{fam:C-softbrain:nwithinbetter}{0}
\defres{fam:C-softbrain:nwithinworse}{0}
\defres{fam:C-softbrain:nworse}{0}
\defres{fam:C-softbrain:nzerovar}{1}
\defres{fam:Cc-adres:A}{\ensuremath{+2.6}}
\defres{fam:Cc-adres:F}{\fCD}
\defres{fam:Cc-adres:G}{\fSEQP}
\defres{fam:Cc-adres:P}{\ensuremath{+3.1}}
\defres{fam:Cc-adres:hi}{\ensuremath{+5.4}}
\defres{fam:Cc-adres:hi2}{\ensuremath{+5.43}}
\defres{fam:Cc-adres:lo}{\ensuremath{+0.8}}
\defres{fam:Cc-adres:lo2}{\ensuremath{+0.78}}
\defres{fam:Cc-adres:mean}{\ensuremath{+2.9}}
\defres{fam:Cc-adres:mean2}{\ensuremath{+2.88}}
\defres{fam:Cc-adres:nbetter}{0}
\defres{fam:Cc-adres:ncells}{3}
\defres{fam:Cc-adres:nequiv}{1}
\defres{fam:Cc-adres:ninconcl}{2}
\defres{fam:Cc-adres:nwithinbetter}{0}
\defres{fam:Cc-adres:nwithinworse}{0}
\defres{fam:Cc-adres:nworse}{0}
\defres{fam:Cc-adres:nzerovar}{1}
\defres{fam:Cc-hycube:A}{\ensuremath{0.0}}
\defres{fam:Cc-hycube:F}{\fCD}
\defres{fam:Cc-hycube:G}{\fSEQP}
\defres{fam:Cc-hycube:P}{\ensuremath{+0.2}}
\defres{fam:Cc-hycube:hi}{\ensuremath{+0.1}}
\defres{fam:Cc-hycube:hi2}{\ensuremath{+0.14}}
\defres{fam:Cc-hycube:lo}{\ensuremath{+0.1}}
\defres{fam:Cc-hycube:lo2}{\ensuremath{+0.06}}
\defres{fam:Cc-hycube:mean}{\ensuremath{+0.1}}
\defres{fam:Cc-hycube:mean2}{\ensuremath{+0.10}}
\defres{fam:Cc-hycube:nbetter}{0}
\defres{fam:Cc-hycube:ncells}{2}
\defres{fam:Cc-hycube:nequiv}{1}
\defres{fam:Cc-hycube:ninconcl}{0}
\defres{fam:Cc-hycube:nwithinbetter}{0}
\defres{fam:Cc-hycube:nwithinworse}{1}
\defres{fam:Cc-hycube:nworse}{0}
\defres{fam:Cc-hycube:nzerovar}{0}
\defres{fam:Cc-softbrain:A}{\ensuremath{-0.4}}
\defres{fam:Cc-softbrain:F}{\fCD}
\defres{fam:Cc-softbrain:G}{\fSEQP}
\defres{fam:Cc-softbrain:P}{\ensuremath{0.0}}
\defres{fam:Cc-softbrain:hi}{\ensuremath{-0.1}}
\defres{fam:Cc-softbrain:hi2}{\ensuremath{-0.14}}
\defres{fam:Cc-softbrain:lo}{\ensuremath{-0.2}}
\defres{fam:Cc-softbrain:lo2}{\ensuremath{-0.18}}
\defres{fam:Cc-softbrain:mean}{\ensuremath{-0.2}}
\defres{fam:Cc-softbrain:mean2}{\ensuremath{-0.17}}
\defres{fam:Cc-softbrain:nbetter}{0}
\defres{fam:Cc-softbrain:ncells}{3}
\defres{fam:Cc-softbrain:nequiv}{1}
\defres{fam:Cc-softbrain:ninconcl}{0}
\defres{fam:Cc-softbrain:nwithinbetter}{2}
\defres{fam:Cc-softbrain:nwithinworse}{0}
\defres{fam:Cc-softbrain:nworse}{0}
\defres{fam:Cc-softbrain:nzerovar}{1}

\defres{cell:A-adres-s2_crypto:fbF}{0}
\defres{cell:A-adres-s2_crypto:fbG}{0}
\defres{cell:A-adres-s2_crypto:hi}{\ensuremath{0.0}}
\defres{cell:A-adres-s2_crypto:lo}{\ensuremath{0.0}}
\defres{cell:A-adres-s2_crypto:losses}{0}
\defres{cell:A-adres-s2_crypto:mean}{\ensuremath{0.0}}
\defres{cell:A-adres-s2_crypto:mean2}{\ensuremath{0.00}}
\defres{cell:A-adres-s2_crypto:padj}{1}
\defres{cell:A-adres-s2_crypto:ptost}{0}
\defres{cell:A-adres-s2_crypto:ties}{10}
\defres{cell:A-adres-s2_crypto:vcode}{equiv}
\defres{cell:A-adres-s2_crypto:verdict}{equivalent}
\defres{cell:A-adres-s2_crypto:wins}{0}
\defres{cell:A-adres-s2_crypto:zv}{1}
\defres{cell:A-adres-s2_dsp_const:fbF}{0}
\defres{cell:A-adres-s2_dsp_const:fbG}{0}
\defres{cell:A-adres-s2_dsp_const:hi}{\ensuremath{0.0}}
\defres{cell:A-adres-s2_dsp_const:lo}{\ensuremath{0.0}}
\defres{cell:A-adres-s2_dsp_const:losses}{0}
\defres{cell:A-adres-s2_dsp_const:mean}{\ensuremath{0.0}}
\defres{cell:A-adres-s2_dsp_const:mean2}{\ensuremath{0.00}}
\defres{cell:A-adres-s2_dsp_const:padj}{1}
\defres{cell:A-adres-s2_dsp_const:ptost}{0}
\defres{cell:A-adres-s2_dsp_const:ties}{10}
\defres{cell:A-adres-s2_dsp_const:vcode}{equiv}
\defres{cell:A-adres-s2_dsp_const:verdict}{equivalent}
\defres{cell:A-adres-s2_dsp_const:wins}{0}
\defres{cell:A-adres-s2_dsp_const:zv}{1}
\defres{cell:A-adres-s2_recur:fbF}{0}
\defres{cell:A-adres-s2_recur:fbG}{0}
\defres{cell:A-adres-s2_recur:hi}{\ensuremath{0.0}}
\defres{cell:A-adres-s2_recur:lo}{\ensuremath{0.0}}
\defres{cell:A-adres-s2_recur:losses}{0}
\defres{cell:A-adres-s2_recur:mean}{\ensuremath{0.0}}
\defres{cell:A-adres-s2_recur:mean2}{\ensuremath{0.00}}
\defres{cell:A-adres-s2_recur:padj}{1}
\defres{cell:A-adres-s2_recur:ptost}{0}
\defres{cell:A-adres-s2_recur:ties}{10}
\defres{cell:A-adres-s2_recur:vcode}{equiv}
\defres{cell:A-adres-s2_recur:verdict}{equivalent}
\defres{cell:A-adres-s2_recur:wins}{0}
\defres{cell:A-adres-s2_recur:zv}{1}
\defres{cell:A-adres-s2_revamp_apps:fbF}{0}
\defres{cell:A-adres-s2_revamp_apps:fbG}{0}
\defres{cell:A-adres-s2_revamp_apps:hi}{\ensuremath{0.0}}
\defres{cell:A-adres-s2_revamp_apps:lo}{\ensuremath{0.0}}
\defres{cell:A-adres-s2_revamp_apps:losses}{0}
\defres{cell:A-adres-s2_revamp_apps:mean}{\ensuremath{0.0}}
\defres{cell:A-adres-s2_revamp_apps:mean2}{\ensuremath{0.00}}
\defres{cell:A-adres-s2_revamp_apps:padj}{1}
\defres{cell:A-adres-s2_revamp_apps:ptost}{0}
\defres{cell:A-adres-s2_revamp_apps:ties}{10}
\defres{cell:A-adres-s2_revamp_apps:vcode}{equiv}
\defres{cell:A-adres-s2_revamp_apps:verdict}{equivalent}
\defres{cell:A-adres-s2_revamp_apps:wins}{0}
\defres{cell:A-adres-s2_revamp_apps:zv}{1}
\defres{cell:A-hycube-bzip2:fbF}{0}
\defres{cell:A-hycube-bzip2:fbG}{0}
\defres{cell:A-hycube-bzip2:hi}{\ensuremath{-2.3}}
\defres{cell:A-hycube-bzip2:lo}{\ensuremath{-2.5}}
\defres{cell:A-hycube-bzip2:losses}{0}
\defres{cell:A-hycube-bzip2:mean}{\ensuremath{-2.4}}
\defres{cell:A-hycube-bzip2:mean2}{\ensuremath{-2.40}}
\defres{cell:A-hycube-bzip2:padj}{$1.0{\cdot}10^{-10}$}
\defres{cell:A-hycube-bzip2:ptost}{1}
\defres{cell:A-hycube-bzip2:ties}{0}
\defres{cell:A-hycube-bzip2:vcode}{better}
\defres{cell:A-hycube-bzip2:verdict}{better}
\defres{cell:A-hycube-bzip2:wins}{10}
\defres{cell:A-hycube-bzip2:zv}{0}
\defres{cell:A-hycube-darknet_int:fbF}{0}
\defres{cell:A-hycube-darknet_int:fbG}{0}
\defres{cell:A-hycube-darknet_int:hi}{\ensuremath{-10.2}}
\defres{cell:A-hycube-darknet_int:lo}{\ensuremath{-11.4}}
\defres{cell:A-hycube-darknet_int:losses}{0}
\defres{cell:A-hycube-darknet_int:mean}{\ensuremath{-10.8}}
\defres{cell:A-hycube-darknet_int:mean2}{\ensuremath{-10.78}}
\defres{cell:A-hycube-darknet_int:padj}{$8.3{\cdot}10^{-10}$}
\defres{cell:A-hycube-darknet_int:ptost}{1}
\defres{cell:A-hycube-darknet_int:ties}{0}
\defres{cell:A-hycube-darknet_int:vcode}{better}
\defres{cell:A-hycube-darknet_int:verdict}{better}
\defres{cell:A-hycube-darknet_int:wins}{10}
\defres{cell:A-hycube-darknet_int:zv}{0}
\defres{cell:A-hycube-ffmpeg:fbF}{0}
\defres{cell:A-hycube-ffmpeg:fbG}{0}
\defres{cell:A-hycube-ffmpeg:hi}{\ensuremath{-4.2}}
\defres{cell:A-hycube-ffmpeg:lo}{\ensuremath{-8.6}}
\defres{cell:A-hycube-ffmpeg:losses}{0}
\defres{cell:A-hycube-ffmpeg:mean}{\ensuremath{-6.7}}
\defres{cell:A-hycube-ffmpeg:mean2}{\ensuremath{-6.65}}
\defres{cell:A-hycube-ffmpeg:padj}{0.002}
\defres{cell:A-hycube-ffmpeg:ptost}{1}
\defres{cell:A-hycube-ffmpeg:ties}{1}
\defres{cell:A-hycube-ffmpeg:vcode}{better}
\defres{cell:A-hycube-ffmpeg:verdict}{better}
\defres{cell:A-hycube-ffmpeg:wins}{9}
\defres{cell:A-hycube-ffmpeg:zv}{0}
\defres{cell:A-hycube-freeimage:fbF}{0}
\defres{cell:A-hycube-freeimage:fbG}{0}
\defres{cell:A-hycube-freeimage:hi}{\ensuremath{-12.1}}
\defres{cell:A-hycube-freeimage:lo}{\ensuremath{-12.6}}
\defres{cell:A-hycube-freeimage:losses}{0}
\defres{cell:A-hycube-freeimage:mean}{\ensuremath{-12.4}}
\defres{cell:A-hycube-freeimage:mean2}{\ensuremath{-12.37}}
\defres{cell:A-hycube-freeimage:padj}{$2.3{\cdot}10^{-14}$}
\defres{cell:A-hycube-freeimage:ptost}{1}
\defres{cell:A-hycube-freeimage:ties}{0}
\defres{cell:A-hycube-freeimage:vcode}{better}
\defres{cell:A-hycube-freeimage:verdict}{better}
\defres{cell:A-hycube-freeimage:wins}{10}
\defres{cell:A-hycube-freeimage:zv}{0}
\defres{cell:A-hycube-revamp5c:fbF}{0}
\defres{cell:A-hycube-revamp5c:fbG}{0}
\defres{cell:A-hycube-revamp5c:hi}{\ensuremath{-1.7}}
\defres{cell:A-hycube-revamp5c:lo}{\ensuremath{-7.7}}
\defres{cell:A-hycube-revamp5c:losses}{0}
\defres{cell:A-hycube-revamp5c:mean}{\ensuremath{-4.1}}
\defres{cell:A-hycube-revamp5c:mean2}{\ensuremath{-4.10}}
\defres{cell:A-hycube-revamp5c:padj}{0.039}
\defres{cell:A-hycube-revamp5c:ptost}{1}
\defres{cell:A-hycube-revamp5c:ties}{0}
\defres{cell:A-hycube-revamp5c:vcode}{better}
\defres{cell:A-hycube-revamp5c:verdict}{better}
\defres{cell:A-hycube-revamp5c:wins}{10}
\defres{cell:A-hycube-revamp5c:zv}{0}
\defres{cell:A-hycube-s2_crypto:fbF}{0}
\defres{cell:A-hycube-s2_crypto:fbG}{0}
\defres{cell:A-hycube-s2_crypto:hi}{\ensuremath{-0.4}}
\defres{cell:A-hycube-s2_crypto:lo}{\ensuremath{-1.8}}
\defres{cell:A-hycube-s2_crypto:losses}{0}
\defres{cell:A-hycube-s2_crypto:mean}{\ensuremath{-1.1}}
\defres{cell:A-hycube-s2_crypto:mean2}{\ensuremath{-1.08}}
\defres{cell:A-hycube-s2_crypto:padj}{0.039}
\defres{cell:A-hycube-s2_crypto:ptost}{1}
\defres{cell:A-hycube-s2_crypto:ties}{5}
\defres{cell:A-hycube-s2_crypto:vcode}{better}
\defres{cell:A-hycube-s2_crypto:verdict}{better}
\defres{cell:A-hycube-s2_crypto:wins}{5}
\defres{cell:A-hycube-s2_crypto:zv}{0}
\defres{cell:A-hycube-s2_dsp_const:fbF}{0}
\defres{cell:A-hycube-s2_dsp_const:fbG}{0}
\defres{cell:A-hycube-s2_dsp_const:hi}{\ensuremath{-7.4}}
\defres{cell:A-hycube-s2_dsp_const:lo}{\ensuremath{-12.7}}
\defres{cell:A-hycube-s2_dsp_const:losses}{0}
\defres{cell:A-hycube-s2_dsp_const:mean}{\ensuremath{-10.5}}
\defres{cell:A-hycube-s2_dsp_const:mean2}{\ensuremath{-10.54}}
\defres{cell:A-hycube-s2_dsp_const:padj}{$2.0{\cdot}10^{-4}$}
\defres{cell:A-hycube-s2_dsp_const:ptost}{1}
\defres{cell:A-hycube-s2_dsp_const:ties}{0}
\defres{cell:A-hycube-s2_dsp_const:vcode}{better}
\defres{cell:A-hycube-s2_dsp_const:verdict}{better}
\defres{cell:A-hycube-s2_dsp_const:wins}{10}
\defres{cell:A-hycube-s2_dsp_const:zv}{0}
\defres{cell:A-hycube-s2_recur:fbF}{0}
\defres{cell:A-hycube-s2_recur:fbG}{0}
\defres{cell:A-hycube-s2_recur:hi}{\ensuremath{-2.4}}
\defres{cell:A-hycube-s2_recur:lo}{\ensuremath{-10.3}}
\defres{cell:A-hycube-s2_recur:losses}{0}
\defres{cell:A-hycube-s2_recur:mean}{\ensuremath{-6.3}}
\defres{cell:A-hycube-s2_recur:mean2}{\ensuremath{-6.30}}
\defres{cell:A-hycube-s2_recur:padj}{0.039}
\defres{cell:A-hycube-s2_recur:ptost}{1}
\defres{cell:A-hycube-s2_recur:ties}{0}
\defres{cell:A-hycube-s2_recur:vcode}{better}
\defres{cell:A-hycube-s2_recur:verdict}{better}
\defres{cell:A-hycube-s2_recur:wins}{10}
\defres{cell:A-hycube-s2_recur:zv}{0}
\defres{cell:A-hycube-s2_revamp_apps:fbF}{0}
\defres{cell:A-hycube-s2_revamp_apps:fbG}{0}
\defres{cell:A-hycube-s2_revamp_apps:hi}{\ensuremath{-13.7}}
\defres{cell:A-hycube-s2_revamp_apps:lo}{\ensuremath{-13.7}}
\defres{cell:A-hycube-s2_revamp_apps:losses}{0}
\defres{cell:A-hycube-s2_revamp_apps:mean}{\ensuremath{-13.7}}
\defres{cell:A-hycube-s2_revamp_apps:mean2}{\ensuremath{-13.71}}
\defres{cell:A-hycube-s2_revamp_apps:padj}{0}
\defres{cell:A-hycube-s2_revamp_apps:ptost}{1}
\defres{cell:A-hycube-s2_revamp_apps:ties}{0}
\defres{cell:A-hycube-s2_revamp_apps:vcode}{better}
\defres{cell:A-hycube-s2_revamp_apps:verdict}{better}
\defres{cell:A-hycube-s2_revamp_apps:wins}{10}
\defres{cell:A-hycube-s2_revamp_apps:zv}{1}
\defres{cell:A-softbrain-s2_crypto:fbF}{0}
\defres{cell:A-softbrain-s2_crypto:fbG}{0}
\defres{cell:A-softbrain-s2_crypto:hi}{\ensuremath{-12.2}}
\defres{cell:A-softbrain-s2_crypto:lo}{\ensuremath{-12.2}}
\defres{cell:A-softbrain-s2_crypto:losses}{0}
\defres{cell:A-softbrain-s2_crypto:mean}{\ensuremath{-12.2}}
\defres{cell:A-softbrain-s2_crypto:mean2}{\ensuremath{-12.22}}
\defres{cell:A-softbrain-s2_crypto:padj}{0}
\defres{cell:A-softbrain-s2_crypto:ptost}{1}
\defres{cell:A-softbrain-s2_crypto:ties}{0}
\defres{cell:A-softbrain-s2_crypto:vcode}{better}
\defres{cell:A-softbrain-s2_crypto:verdict}{better}
\defres{cell:A-softbrain-s2_crypto:wins}{10}
\defres{cell:A-softbrain-s2_crypto:zv}{1}
\defres{cell:A-softbrain-s2_dsp_const:fbF}{0}
\defres{cell:A-softbrain-s2_dsp_const:fbG}{0}
\defres{cell:A-softbrain-s2_dsp_const:hi}{\ensuremath{-8.7}}
\defres{cell:A-softbrain-s2_dsp_const:lo}{\ensuremath{-8.8}}
\defres{cell:A-softbrain-s2_dsp_const:losses}{0}
\defres{cell:A-softbrain-s2_dsp_const:mean}{\ensuremath{-8.8}}
\defres{cell:A-softbrain-s2_dsp_const:mean2}{\ensuremath{-8.76}}
\defres{cell:A-softbrain-s2_dsp_const:padj}{$4.1{\cdot}10^{-22}$}
\defres{cell:A-softbrain-s2_dsp_const:ptost}{1}
\defres{cell:A-softbrain-s2_dsp_const:ties}{0}
\defres{cell:A-softbrain-s2_dsp_const:vcode}{better}
\defres{cell:A-softbrain-s2_dsp_const:verdict}{better}
\defres{cell:A-softbrain-s2_dsp_const:wins}{10}
\defres{cell:A-softbrain-s2_dsp_const:zv}{0}
\defres{cell:A-softbrain-s2_recur:fbF}{1}
\defres{cell:A-softbrain-s2_recur:fbG}{1}
\defres{cell:A-softbrain-s2_recur:hi}{\ensuremath{0.0}}
\defres{cell:A-softbrain-s2_recur:lo}{\ensuremath{0.0}}
\defres{cell:A-softbrain-s2_recur:losses}{0}
\defres{cell:A-softbrain-s2_recur:mean}{\ensuremath{0.0}}
\defres{cell:A-softbrain-s2_recur:mean2}{\ensuremath{0.00}}
\defres{cell:A-softbrain-s2_recur:padj}{1}
\defres{cell:A-softbrain-s2_recur:ptost}{0}
\defres{cell:A-softbrain-s2_recur:ties}{10}
\defres{cell:A-softbrain-s2_recur:vcode}{equiv}
\defres{cell:A-softbrain-s2_recur:verdict}{equivalent}
\defres{cell:A-softbrain-s2_recur:wins}{0}
\defres{cell:A-softbrain-s2_recur:zv}{1}
\defres{cell:A-softbrain-s2_revamp_apps:fbF}{0}
\defres{cell:A-softbrain-s2_revamp_apps:fbG}{0}
\defres{cell:A-softbrain-s2_revamp_apps:hi}{\ensuremath{-4.5}}
\defres{cell:A-softbrain-s2_revamp_apps:lo}{\ensuremath{-5.3}}
\defres{cell:A-softbrain-s2_revamp_apps:losses}{0}
\defres{cell:A-softbrain-s2_revamp_apps:mean}{\ensuremath{-4.9}}
\defres{cell:A-softbrain-s2_revamp_apps:mean2}{\ensuremath{-4.88}}
\defres{cell:A-softbrain-s2_revamp_apps:padj}{$6.2{\cdot}10^{-9}$}
\defres{cell:A-softbrain-s2_revamp_apps:ptost}{1}
\defres{cell:A-softbrain-s2_revamp_apps:ties}{0}
\defres{cell:A-softbrain-s2_revamp_apps:vcode}{better}
\defres{cell:A-softbrain-s2_revamp_apps:verdict}{better}
\defres{cell:A-softbrain-s2_revamp_apps:wins}{10}
\defres{cell:A-softbrain-s2_revamp_apps:zv}{0}
\defres{cell:Ac-adres-constructed_dsp_literal:fbF}{1}
\defres{cell:Ac-adres-constructed_dsp_literal:fbG}{1}
\defres{cell:Ac-adres-constructed_dsp_literal:hi}{\ensuremath{0.0}}
\defres{cell:Ac-adres-constructed_dsp_literal:lo}{\ensuremath{0.0}}
\defres{cell:Ac-adres-constructed_dsp_literal:losses}{0}
\defres{cell:Ac-adres-constructed_dsp_literal:mean}{\ensuremath{0.0}}
\defres{cell:Ac-adres-constructed_dsp_literal:mean2}{\ensuremath{0.00}}
\defres{cell:Ac-adres-constructed_dsp_literal:padj}{1}
\defres{cell:Ac-adres-constructed_dsp_literal:ptost}{0}
\defres{cell:Ac-adres-constructed_dsp_literal:ties}{10}
\defres{cell:Ac-adres-constructed_dsp_literal:vcode}{equiv}
\defres{cell:Ac-adres-constructed_dsp_literal:verdict}{equivalent}
\defres{cell:Ac-adres-constructed_dsp_literal:wins}{0}
\defres{cell:Ac-adres-constructed_dsp_literal:zv}{1}
\defres{cell:Ac-adres-constructed_int_apps:fbF}{0}
\defres{cell:Ac-adres-constructed_int_apps:fbG}{0}
\defres{cell:Ac-adres-constructed_int_apps:hi}{\ensuremath{0.0}}
\defres{cell:Ac-adres-constructed_int_apps:lo}{\ensuremath{0.0}}
\defres{cell:Ac-adres-constructed_int_apps:losses}{0}
\defres{cell:Ac-adres-constructed_int_apps:mean}{\ensuremath{0.0}}
\defres{cell:Ac-adres-constructed_int_apps:mean2}{\ensuremath{0.00}}
\defres{cell:Ac-adres-constructed_int_apps:padj}{1}
\defres{cell:Ac-adres-constructed_int_apps:ptost}{0}
\defres{cell:Ac-adres-constructed_int_apps:ties}{10}
\defres{cell:Ac-adres-constructed_int_apps:vcode}{equiv}
\defres{cell:Ac-adres-constructed_int_apps:verdict}{equivalent}
\defres{cell:Ac-adres-constructed_int_apps:wins}{0}
\defres{cell:Ac-adres-constructed_int_apps:zv}{1}
\defres{cell:Ac-adres-constructed_suiteb:fbF}{0}
\defres{cell:Ac-adres-constructed_suiteb:fbG}{0}
\defres{cell:Ac-adres-constructed_suiteb:hi}{\ensuremath{-10.8}}
\defres{cell:Ac-adres-constructed_suiteb:lo}{\ensuremath{-18.5}}
\defres{cell:Ac-adres-constructed_suiteb:losses}{0}
\defres{cell:Ac-adres-constructed_suiteb:mean}{\ensuremath{-15.4}}
\defres{cell:Ac-adres-constructed_suiteb:mean2}{\ensuremath{-15.43}}
\defres{cell:Ac-adres-constructed_suiteb:padj}{$1.1{\cdot}10^{-4}$}
\defres{cell:Ac-adres-constructed_suiteb:ptost}{1.000}
\defres{cell:Ac-adres-constructed_suiteb:ties}{0}
\defres{cell:Ac-adres-constructed_suiteb:vcode}{better}
\defres{cell:Ac-adres-constructed_suiteb:verdict}{better}
\defres{cell:Ac-adres-constructed_suiteb:wins}{10}
\defres{cell:Ac-adres-constructed_suiteb:zv}{0}
\defres{cell:Ac-hycube-constructed_int_apps:fbF}{0}
\defres{cell:Ac-hycube-constructed_int_apps:fbG}{0}
\defres{cell:Ac-hycube-constructed_int_apps:hi}{\ensuremath{-2.4}}
\defres{cell:Ac-hycube-constructed_int_apps:lo}{\ensuremath{-2.5}}
\defres{cell:Ac-hycube-constructed_int_apps:losses}{0}
\defres{cell:Ac-hycube-constructed_int_apps:mean}{\ensuremath{-2.4}}
\defres{cell:Ac-hycube-constructed_int_apps:mean2}{\ensuremath{-2.44}}
\defres{cell:Ac-hycube-constructed_int_apps:padj}{$6.1{\cdot}10^{-15}$}
\defres{cell:Ac-hycube-constructed_int_apps:ptost}{1}
\defres{cell:Ac-hycube-constructed_int_apps:ties}{0}
\defres{cell:Ac-hycube-constructed_int_apps:vcode}{better}
\defres{cell:Ac-hycube-constructed_int_apps:verdict}{better}
\defres{cell:Ac-hycube-constructed_int_apps:wins}{10}
\defres{cell:Ac-hycube-constructed_int_apps:zv}{0}
\defres{cell:Ac-hycube-constructed_suiteb:fbF}{0}
\defres{cell:Ac-hycube-constructed_suiteb:fbG}{0}
\defres{cell:Ac-hycube-constructed_suiteb:hi}{\ensuremath{-4.6}}
\defres{cell:Ac-hycube-constructed_suiteb:lo}{\ensuremath{-4.6}}
\defres{cell:Ac-hycube-constructed_suiteb:losses}{0}
\defres{cell:Ac-hycube-constructed_suiteb:mean}{\ensuremath{-4.6}}
\defres{cell:Ac-hycube-constructed_suiteb:mean2}{\ensuremath{-4.61}}
\defres{cell:Ac-hycube-constructed_suiteb:padj}{$3.0{\cdot}10^{-28}$}
\defres{cell:Ac-hycube-constructed_suiteb:ptost}{1}
\defres{cell:Ac-hycube-constructed_suiteb:ties}{0}
\defres{cell:Ac-hycube-constructed_suiteb:vcode}{better}
\defres{cell:Ac-hycube-constructed_suiteb:verdict}{better}
\defres{cell:Ac-hycube-constructed_suiteb:wins}{10}
\defres{cell:Ac-hycube-constructed_suiteb:zv}{0}
\defres{cell:Ac-softbrain-constructed_dsp_literal:fbF}{0}
\defres{cell:Ac-softbrain-constructed_dsp_literal:fbG}{0}
\defres{cell:Ac-softbrain-constructed_dsp_literal:hi}{\ensuremath{-10.9}}
\defres{cell:Ac-softbrain-constructed_dsp_literal:lo}{\ensuremath{-10.9}}
\defres{cell:Ac-softbrain-constructed_dsp_literal:losses}{0}
\defres{cell:Ac-softbrain-constructed_dsp_literal:mean}{\ensuremath{-10.9}}
\defres{cell:Ac-softbrain-constructed_dsp_literal:mean2}{\ensuremath{-10.89}}
\defres{cell:Ac-softbrain-constructed_dsp_literal:padj}{0}
\defres{cell:Ac-softbrain-constructed_dsp_literal:ptost}{1}
\defres{cell:Ac-softbrain-constructed_dsp_literal:ties}{0}
\defres{cell:Ac-softbrain-constructed_dsp_literal:vcode}{better}
\defres{cell:Ac-softbrain-constructed_dsp_literal:verdict}{better}
\defres{cell:Ac-softbrain-constructed_dsp_literal:wins}{10}
\defres{cell:Ac-softbrain-constructed_dsp_literal:zv}{1}
\defres{cell:Ac-softbrain-constructed_int_apps:fbF}{0}
\defres{cell:Ac-softbrain-constructed_int_apps:fbG}{0}
\defres{cell:Ac-softbrain-constructed_int_apps:hi}{\ensuremath{-14.3}}
\defres{cell:Ac-softbrain-constructed_int_apps:lo}{\ensuremath{-14.3}}
\defres{cell:Ac-softbrain-constructed_int_apps:losses}{0}
\defres{cell:Ac-softbrain-constructed_int_apps:mean}{\ensuremath{-14.3}}
\defres{cell:Ac-softbrain-constructed_int_apps:mean2}{\ensuremath{-14.33}}
\defres{cell:Ac-softbrain-constructed_int_apps:padj}{0}
\defres{cell:Ac-softbrain-constructed_int_apps:ptost}{1}
\defres{cell:Ac-softbrain-constructed_int_apps:ties}{0}
\defres{cell:Ac-softbrain-constructed_int_apps:vcode}{better}
\defres{cell:Ac-softbrain-constructed_int_apps:verdict}{better}
\defres{cell:Ac-softbrain-constructed_int_apps:wins}{10}
\defres{cell:Ac-softbrain-constructed_int_apps:zv}{1}
\defres{cell:Ac-softbrain-constructed_suiteb:fbF}{0}
\defres{cell:Ac-softbrain-constructed_suiteb:fbG}{0}
\defres{cell:Ac-softbrain-constructed_suiteb:hi}{\ensuremath{-18.7}}
\defres{cell:Ac-softbrain-constructed_suiteb:lo}{\ensuremath{-18.7}}
\defres{cell:Ac-softbrain-constructed_suiteb:losses}{0}
\defres{cell:Ac-softbrain-constructed_suiteb:mean}{\ensuremath{-18.7}}
\defres{cell:Ac-softbrain-constructed_suiteb:mean2}{\ensuremath{-18.69}}
\defres{cell:Ac-softbrain-constructed_suiteb:padj}{$2.3{\cdot}10^{-23}$}
\defres{cell:Ac-softbrain-constructed_suiteb:ptost}{1}
\defres{cell:Ac-softbrain-constructed_suiteb:ties}{0}
\defres{cell:Ac-softbrain-constructed_suiteb:vcode}{better}
\defres{cell:Ac-softbrain-constructed_suiteb:verdict}{better}
\defres{cell:Ac-softbrain-constructed_suiteb:wins}{10}
\defres{cell:Ac-softbrain-constructed_suiteb:zv}{0}
\defres{cell:B1-adres-s2_crypto:fbF}{0}
\defres{cell:B1-adres-s2_crypto:fbG}{0}
\defres{cell:B1-adres-s2_crypto:hi}{\ensuremath{0.0}}
\defres{cell:B1-adres-s2_crypto:lo}{\ensuremath{0.0}}
\defres{cell:B1-adres-s2_crypto:losses}{0}
\defres{cell:B1-adres-s2_crypto:mean}{\ensuremath{0.0}}
\defres{cell:B1-adres-s2_crypto:mean2}{\ensuremath{0.00}}
\defres{cell:B1-adres-s2_crypto:padj}{1}
\defres{cell:B1-adres-s2_crypto:ptost}{0}
\defres{cell:B1-adres-s2_crypto:ties}{10}
\defres{cell:B1-adres-s2_crypto:vcode}{equiv}
\defres{cell:B1-adres-s2_crypto:verdict}{equivalent}
\defres{cell:B1-adres-s2_crypto:wins}{0}
\defres{cell:B1-adres-s2_crypto:zv}{1}
\defres{cell:B1-adres-s2_dsp_const:fbF}{0}
\defres{cell:B1-adres-s2_dsp_const:fbG}{0}
\defres{cell:B1-adres-s2_dsp_const:hi}{\ensuremath{0.0}}
\defres{cell:B1-adres-s2_dsp_const:lo}{\ensuremath{0.0}}
\defres{cell:B1-adres-s2_dsp_const:losses}{0}
\defres{cell:B1-adres-s2_dsp_const:mean}{\ensuremath{0.0}}
\defres{cell:B1-adres-s2_dsp_const:mean2}{\ensuremath{0.00}}
\defres{cell:B1-adres-s2_dsp_const:padj}{1}
\defres{cell:B1-adres-s2_dsp_const:ptost}{0}
\defres{cell:B1-adres-s2_dsp_const:ties}{10}
\defres{cell:B1-adres-s2_dsp_const:vcode}{equiv}
\defres{cell:B1-adres-s2_dsp_const:verdict}{equivalent}
\defres{cell:B1-adres-s2_dsp_const:wins}{0}
\defres{cell:B1-adres-s2_dsp_const:zv}{1}
\defres{cell:B1-adres-s2_recur:fbF}{0}
\defres{cell:B1-adres-s2_recur:fbG}{0}
\defres{cell:B1-adres-s2_recur:hi}{\ensuremath{0.0}}
\defres{cell:B1-adres-s2_recur:lo}{\ensuremath{0.0}}
\defres{cell:B1-adres-s2_recur:losses}{0}
\defres{cell:B1-adres-s2_recur:mean}{\ensuremath{0.0}}
\defres{cell:B1-adres-s2_recur:mean2}{\ensuremath{0.00}}
\defres{cell:B1-adres-s2_recur:padj}{1}
\defres{cell:B1-adres-s2_recur:ptost}{0}
\defres{cell:B1-adres-s2_recur:ties}{10}
\defres{cell:B1-adres-s2_recur:vcode}{equiv}
\defres{cell:B1-adres-s2_recur:verdict}{equivalent}
\defres{cell:B1-adres-s2_recur:wins}{0}
\defres{cell:B1-adres-s2_recur:zv}{1}
\defres{cell:B1-adres-s2_revamp_apps:fbF}{0}
\defres{cell:B1-adres-s2_revamp_apps:fbG}{0}
\defres{cell:B1-adres-s2_revamp_apps:hi}{\ensuremath{0.0}}
\defres{cell:B1-adres-s2_revamp_apps:lo}{\ensuremath{0.0}}
\defres{cell:B1-adres-s2_revamp_apps:losses}{0}
\defres{cell:B1-adres-s2_revamp_apps:mean}{\ensuremath{0.0}}
\defres{cell:B1-adres-s2_revamp_apps:mean2}{\ensuremath{0.00}}
\defres{cell:B1-adres-s2_revamp_apps:padj}{1}
\defres{cell:B1-adres-s2_revamp_apps:ptost}{0}
\defres{cell:B1-adres-s2_revamp_apps:ties}{10}
\defres{cell:B1-adres-s2_revamp_apps:vcode}{equiv}
\defres{cell:B1-adres-s2_revamp_apps:verdict}{equivalent}
\defres{cell:B1-adres-s2_revamp_apps:wins}{0}
\defres{cell:B1-adres-s2_revamp_apps:zv}{1}
\defres{cell:B1-hycube-bzip2:fbF}{0}
\defres{cell:B1-hycube-bzip2:fbG}{0}
\defres{cell:B1-hycube-bzip2:hi}{\ensuremath{-2.6}}
\defres{cell:B1-hycube-bzip2:lo}{\ensuremath{-2.8}}
\defres{cell:B1-hycube-bzip2:losses}{0}
\defres{cell:B1-hycube-bzip2:mean}{\ensuremath{-2.7}}
\defres{cell:B1-hycube-bzip2:mean2}{\ensuremath{-2.70}}
\defres{cell:B1-hycube-bzip2:padj}{$1.2{\cdot}10^{-10}$}
\defres{cell:B1-hycube-bzip2:ptost}{1}
\defres{cell:B1-hycube-bzip2:ties}{0}
\defres{cell:B1-hycube-bzip2:vcode}{better}
\defres{cell:B1-hycube-bzip2:verdict}{better}
\defres{cell:B1-hycube-bzip2:wins}{10}
\defres{cell:B1-hycube-bzip2:zv}{0}
\defres{cell:B1-hycube-darknet_int:fbF}{0}
\defres{cell:B1-hycube-darknet_int:fbG}{0}
\defres{cell:B1-hycube-darknet_int:hi}{\ensuremath{-10.7}}
\defres{cell:B1-hycube-darknet_int:lo}{\ensuremath{-11.6}}
\defres{cell:B1-hycube-darknet_int:losses}{0}
\defres{cell:B1-hycube-darknet_int:mean}{\ensuremath{-11.1}}
\defres{cell:B1-hycube-darknet_int:mean2}{\ensuremath{-11.11}}
\defres{cell:B1-hycube-darknet_int:padj}{$5.3{\cdot}10^{-11}$}
\defres{cell:B1-hycube-darknet_int:ptost}{1}
\defres{cell:B1-hycube-darknet_int:ties}{0}
\defres{cell:B1-hycube-darknet_int:vcode}{better}
\defres{cell:B1-hycube-darknet_int:verdict}{better}
\defres{cell:B1-hycube-darknet_int:wins}{10}
\defres{cell:B1-hycube-darknet_int:zv}{0}
\defres{cell:B1-hycube-ffmpeg:fbF}{0}
\defres{cell:B1-hycube-ffmpeg:fbG}{0}
\defres{cell:B1-hycube-ffmpeg:hi}{\ensuremath{0.0}}
\defres{cell:B1-hycube-ffmpeg:lo}{\ensuremath{0.0}}
\defres{cell:B1-hycube-ffmpeg:losses}{0}
\defres{cell:B1-hycube-ffmpeg:mean}{\ensuremath{0.0}}
\defres{cell:B1-hycube-ffmpeg:mean2}{\ensuremath{0.00}}
\defres{cell:B1-hycube-ffmpeg:padj}{1}
\defres{cell:B1-hycube-ffmpeg:ptost}{0}
\defres{cell:B1-hycube-ffmpeg:ties}{10}
\defres{cell:B1-hycube-ffmpeg:vcode}{equiv}
\defres{cell:B1-hycube-ffmpeg:verdict}{equivalent}
\defres{cell:B1-hycube-ffmpeg:wins}{0}
\defres{cell:B1-hycube-ffmpeg:zv}{1}
\defres{cell:B1-hycube-freeimage:fbF}{0}
\defres{cell:B1-hycube-freeimage:fbG}{0}
\defres{cell:B1-hycube-freeimage:hi}{\ensuremath{-12.6}}
\defres{cell:B1-hycube-freeimage:lo}{\ensuremath{-13.3}}
\defres{cell:B1-hycube-freeimage:losses}{0}
\defres{cell:B1-hycube-freeimage:mean}{\ensuremath{-12.9}}
\defres{cell:B1-hycube-freeimage:mean2}{\ensuremath{-12.94}}
\defres{cell:B1-hycube-freeimage:padj}{$4.5{\cdot}10^{-13}$}
\defres{cell:B1-hycube-freeimage:ptost}{1}
\defres{cell:B1-hycube-freeimage:ties}{0}
\defres{cell:B1-hycube-freeimage:vcode}{better}
\defres{cell:B1-hycube-freeimage:verdict}{better}
\defres{cell:B1-hycube-freeimage:wins}{10}
\defres{cell:B1-hycube-freeimage:zv}{0}
\defres{cell:B1-hycube-revamp5c:fbF}{0}
\defres{cell:B1-hycube-revamp5c:fbG}{0}
\defres{cell:B1-hycube-revamp5c:hi}{\ensuremath{-0.7}}
\defres{cell:B1-hycube-revamp5c:lo}{\ensuremath{-0.8}}
\defres{cell:B1-hycube-revamp5c:losses}{0}
\defres{cell:B1-hycube-revamp5c:mean}{\ensuremath{-0.8}}
\defres{cell:B1-hycube-revamp5c:mean2}{\ensuremath{-0.76}}
\defres{cell:B1-hycube-revamp5c:padj}{$8.0{\cdot}10^{-8}$}
\defres{cell:B1-hycube-revamp5c:ptost}{$8.0{\cdot}10^{-4}$}
\defres{cell:B1-hycube-revamp5c:ties}{0}
\defres{cell:B1-hycube-revamp5c:vcode}{wbetter}
\defres{cell:B1-hycube-revamp5c:verdict}{$\pm\delta$, better}
\defres{cell:B1-hycube-revamp5c:wins}{10}
\defres{cell:B1-hycube-revamp5c:zv}{0}
\defres{cell:B1-hycube-s2_crypto:fbF}{0}
\defres{cell:B1-hycube-s2_crypto:fbG}{0}
\defres{cell:B1-hycube-s2_crypto:hi}{\ensuremath{-0.6}}
\defres{cell:B1-hycube-s2_crypto:lo}{\ensuremath{-2.3}}
\defres{cell:B1-hycube-s2_crypto:losses}{0}
\defres{cell:B1-hycube-s2_crypto:mean}{\ensuremath{-1.4}}
\defres{cell:B1-hycube-s2_crypto:mean2}{\ensuremath{-1.44}}
\defres{cell:B1-hycube-s2_crypto:padj}{0.033}
\defres{cell:B1-hycube-s2_crypto:ptost}{1}
\defres{cell:B1-hycube-s2_crypto:ties}{5}
\defres{cell:B1-hycube-s2_crypto:vcode}{better}
\defres{cell:B1-hycube-s2_crypto:verdict}{better}
\defres{cell:B1-hycube-s2_crypto:wins}{5}
\defres{cell:B1-hycube-s2_crypto:zv}{0}
\defres{cell:B1-hycube-s2_dsp_const:fbF}{0}
\defres{cell:B1-hycube-s2_dsp_const:fbG}{0}
\defres{cell:B1-hycube-s2_dsp_const:hi}{\ensuremath{-1.5}}
\defres{cell:B1-hycube-s2_dsp_const:lo}{\ensuremath{-1.9}}
\defres{cell:B1-hycube-s2_dsp_const:losses}{0}
\defres{cell:B1-hycube-s2_dsp_const:mean}{\ensuremath{-1.7}}
\defres{cell:B1-hycube-s2_dsp_const:mean2}{\ensuremath{-1.68}}
\defres{cell:B1-hycube-s2_dsp_const:padj}{$5.8{\cdot}10^{-7}$}
\defres{cell:B1-hycube-s2_dsp_const:ptost}{1}
\defres{cell:B1-hycube-s2_dsp_const:ties}{0}
\defres{cell:B1-hycube-s2_dsp_const:vcode}{better}
\defres{cell:B1-hycube-s2_dsp_const:verdict}{better}
\defres{cell:B1-hycube-s2_dsp_const:wins}{10}
\defres{cell:B1-hycube-s2_dsp_const:zv}{0}
\defres{cell:B1-hycube-s2_recur:fbF}{0}
\defres{cell:B1-hycube-s2_recur:fbG}{0}
\defres{cell:B1-hycube-s2_recur:hi}{\ensuremath{-2.6}}
\defres{cell:B1-hycube-s2_recur:lo}{\ensuremath{-10.5}}
\defres{cell:B1-hycube-s2_recur:losses}{0}
\defres{cell:B1-hycube-s2_recur:mean}{\ensuremath{-6.5}}
\defres{cell:B1-hycube-s2_recur:mean2}{\ensuremath{-6.47}}
\defres{cell:B1-hycube-s2_recur:padj}{0.033}
\defres{cell:B1-hycube-s2_recur:ptost}{1}
\defres{cell:B1-hycube-s2_recur:ties}{0}
\defres{cell:B1-hycube-s2_recur:vcode}{better}
\defres{cell:B1-hycube-s2_recur:verdict}{better}
\defres{cell:B1-hycube-s2_recur:wins}{10}
\defres{cell:B1-hycube-s2_recur:zv}{0}
\defres{cell:B1-hycube-s2_revamp_apps:fbF}{0}
\defres{cell:B1-hycube-s2_revamp_apps:fbG}{0}
\defres{cell:B1-hycube-s2_revamp_apps:hi}{\ensuremath{-13.5}}
\defres{cell:B1-hycube-s2_revamp_apps:lo}{\ensuremath{-13.5}}
\defres{cell:B1-hycube-s2_revamp_apps:losses}{0}
\defres{cell:B1-hycube-s2_revamp_apps:mean}{\ensuremath{-13.5}}
\defres{cell:B1-hycube-s2_revamp_apps:mean2}{\ensuremath{-13.52}}
\defres{cell:B1-hycube-s2_revamp_apps:padj}{0}
\defres{cell:B1-hycube-s2_revamp_apps:ptost}{1}
\defres{cell:B1-hycube-s2_revamp_apps:ties}{0}
\defres{cell:B1-hycube-s2_revamp_apps:vcode}{better}
\defres{cell:B1-hycube-s2_revamp_apps:verdict}{better}
\defres{cell:B1-hycube-s2_revamp_apps:wins}{10}
\defres{cell:B1-hycube-s2_revamp_apps:zv}{1}
\defres{cell:B1-softbrain-s2_crypto:fbF}{0}
\defres{cell:B1-softbrain-s2_crypto:fbG}{0}
\defres{cell:B1-softbrain-s2_crypto:hi}{\ensuremath{-12.2}}
\defres{cell:B1-softbrain-s2_crypto:lo}{\ensuremath{-12.2}}
\defres{cell:B1-softbrain-s2_crypto:losses}{0}
\defres{cell:B1-softbrain-s2_crypto:mean}{\ensuremath{-12.2}}
\defres{cell:B1-softbrain-s2_crypto:mean2}{\ensuremath{-12.22}}
\defres{cell:B1-softbrain-s2_crypto:padj}{0}
\defres{cell:B1-softbrain-s2_crypto:ptost}{1}
\defres{cell:B1-softbrain-s2_crypto:ties}{0}
\defres{cell:B1-softbrain-s2_crypto:vcode}{better}
\defres{cell:B1-softbrain-s2_crypto:verdict}{better}
\defres{cell:B1-softbrain-s2_crypto:wins}{10}
\defres{cell:B1-softbrain-s2_crypto:zv}{1}
\defres{cell:B1-softbrain-s2_dsp_const:fbF}{0}
\defres{cell:B1-softbrain-s2_dsp_const:fbG}{0}
\defres{cell:B1-softbrain-s2_dsp_const:hi}{\ensuremath{-8.4}}
\defres{cell:B1-softbrain-s2_dsp_const:lo}{\ensuremath{-8.5}}
\defres{cell:B1-softbrain-s2_dsp_const:losses}{0}
\defres{cell:B1-softbrain-s2_dsp_const:mean}{\ensuremath{-8.5}}
\defres{cell:B1-softbrain-s2_dsp_const:mean2}{\ensuremath{-8.46}}
\defres{cell:B1-softbrain-s2_dsp_const:padj}{$1.1{\cdot}10^{-17}$}
\defres{cell:B1-softbrain-s2_dsp_const:ptost}{1}
\defres{cell:B1-softbrain-s2_dsp_const:ties}{0}
\defres{cell:B1-softbrain-s2_dsp_const:vcode}{better}
\defres{cell:B1-softbrain-s2_dsp_const:verdict}{better}
\defres{cell:B1-softbrain-s2_dsp_const:wins}{10}
\defres{cell:B1-softbrain-s2_dsp_const:zv}{0}
\defres{cell:B1-softbrain-s2_recur:fbF}{0}
\defres{cell:B1-softbrain-s2_recur:fbG}{0}
\defres{cell:B1-softbrain-s2_recur:hi}{\ensuremath{0.0}}
\defres{cell:B1-softbrain-s2_recur:lo}{\ensuremath{0.0}}
\defres{cell:B1-softbrain-s2_recur:losses}{0}
\defres{cell:B1-softbrain-s2_recur:mean}{\ensuremath{0.0}}
\defres{cell:B1-softbrain-s2_recur:mean2}{\ensuremath{0.00}}
\defres{cell:B1-softbrain-s2_recur:padj}{1}
\defres{cell:B1-softbrain-s2_recur:ptost}{0}
\defres{cell:B1-softbrain-s2_recur:ties}{10}
\defres{cell:B1-softbrain-s2_recur:vcode}{equiv}
\defres{cell:B1-softbrain-s2_recur:verdict}{equivalent}
\defres{cell:B1-softbrain-s2_recur:wins}{0}
\defres{cell:B1-softbrain-s2_recur:zv}{1}
\defres{cell:B1-softbrain-s2_revamp_apps:fbF}{0}
\defres{cell:B1-softbrain-s2_revamp_apps:fbG}{0}
\defres{cell:B1-softbrain-s2_revamp_apps:hi}{\ensuremath{-4.9}}
\defres{cell:B1-softbrain-s2_revamp_apps:lo}{\ensuremath{-6.6}}
\defres{cell:B1-softbrain-s2_revamp_apps:losses}{0}
\defres{cell:B1-softbrain-s2_revamp_apps:mean}{\ensuremath{-5.7}}
\defres{cell:B1-softbrain-s2_revamp_apps:mean2}{\ensuremath{-5.74}}
\defres{cell:B1-softbrain-s2_revamp_apps:padj}{$1.4{\cdot}10^{-6}$}
\defres{cell:B1-softbrain-s2_revamp_apps:ptost}{1}
\defres{cell:B1-softbrain-s2_revamp_apps:ties}{0}
\defres{cell:B1-softbrain-s2_revamp_apps:vcode}{better}
\defres{cell:B1-softbrain-s2_revamp_apps:verdict}{better}
\defres{cell:B1-softbrain-s2_revamp_apps:wins}{10}
\defres{cell:B1-softbrain-s2_revamp_apps:zv}{0}
\defres{cell:B1c-adres-constructed_dsp_literal:fbF}{0}
\defres{cell:B1c-adres-constructed_dsp_literal:fbG}{0}
\defres{cell:B1c-adres-constructed_dsp_literal:hi}{\ensuremath{0.0}}
\defres{cell:B1c-adres-constructed_dsp_literal:lo}{\ensuremath{-7.9}}
\defres{cell:B1c-adres-constructed_dsp_literal:losses}{0}
\defres{cell:B1c-adres-constructed_dsp_literal:mean}{\ensuremath{-2.6}}
\defres{cell:B1c-adres-constructed_dsp_literal:mean2}{\ensuremath{-2.64}}
\defres{cell:B1c-adres-constructed_dsp_literal:padj}{0.343}
\defres{cell:B1c-adres-constructed_dsp_literal:ptost}{1}
\defres{cell:B1c-adres-constructed_dsp_literal:ties}{9}
\defres{cell:B1c-adres-constructed_dsp_literal:vcode}{inconcl}
\defres{cell:B1c-adres-constructed_dsp_literal:verdict}{inconclusive}
\defres{cell:B1c-adres-constructed_dsp_literal:wins}{1}
\defres{cell:B1c-adres-constructed_dsp_literal:zv}{0}
\defres{cell:B1c-adres-constructed_int_apps:fbF}{0}
\defres{cell:B1c-adres-constructed_int_apps:fbG}{0}
\defres{cell:B1c-adres-constructed_int_apps:hi}{\ensuremath{+11.3}}
\defres{cell:B1c-adres-constructed_int_apps:lo}{\ensuremath{+1.6}}
\defres{cell:B1c-adres-constructed_int_apps:losses}{4}
\defres{cell:B1c-adres-constructed_int_apps:mean}{\ensuremath{+6.5}}
\defres{cell:B1c-adres-constructed_int_apps:mean2}{\ensuremath{+6.48}}
\defres{cell:B1c-adres-constructed_int_apps:padj}{0.074}
\defres{cell:B1c-adres-constructed_int_apps:ptost}{1}
\defres{cell:B1c-adres-constructed_int_apps:ties}{6}
\defres{cell:B1c-adres-constructed_int_apps:vcode}{inconcl}
\defres{cell:B1c-adres-constructed_int_apps:verdict}{inconclusive}
\defres{cell:B1c-adres-constructed_int_apps:wins}{0}
\defres{cell:B1c-adres-constructed_int_apps:zv}{0}
\defres{cell:B1c-adres-constructed_suiteb:fbF}{0}
\defres{cell:B1c-adres-constructed_suiteb:fbG}{0}
\defres{cell:B1c-adres-constructed_suiteb:hi}{\ensuremath{-2.4}}
\defres{cell:B1c-adres-constructed_suiteb:lo}{\ensuremath{-10.1}}
\defres{cell:B1c-adres-constructed_suiteb:losses}{0}
\defres{cell:B1c-adres-constructed_suiteb:mean}{\ensuremath{-5.6}}
\defres{cell:B1c-adres-constructed_suiteb:mean2}{\ensuremath{-5.62}}
\defres{cell:B1c-adres-constructed_suiteb:padj}{0.069}
\defres{cell:B1c-adres-constructed_suiteb:ptost}{1}
\defres{cell:B1c-adres-constructed_suiteb:ties}{0}
\defres{cell:B1c-adres-constructed_suiteb:vcode}{inconcl}
\defres{cell:B1c-adres-constructed_suiteb:verdict}{inconclusive}
\defres{cell:B1c-adres-constructed_suiteb:wins}{10}
\defres{cell:B1c-adres-constructed_suiteb:zv}{0}
\defres{cell:B1c-hycube-constructed_int_apps:fbF}{0}
\defres{cell:B1c-hycube-constructed_int_apps:fbG}{0}
\defres{cell:B1c-hycube-constructed_int_apps:hi}{\ensuremath{-2.2}}
\defres{cell:B1c-hycube-constructed_int_apps:lo}{\ensuremath{-2.8}}
\defres{cell:B1c-hycube-constructed_int_apps:losses}{0}
\defres{cell:B1c-hycube-constructed_int_apps:mean}{\ensuremath{-2.5}}
\defres{cell:B1c-hycube-constructed_int_apps:mean2}{\ensuremath{-2.52}}
\defres{cell:B1c-hycube-constructed_int_apps:padj}{$7.1{\cdot}10^{-8}$}
\defres{cell:B1c-hycube-constructed_int_apps:ptost}{1}
\defres{cell:B1c-hycube-constructed_int_apps:ties}{0}
\defres{cell:B1c-hycube-constructed_int_apps:vcode}{better}
\defres{cell:B1c-hycube-constructed_int_apps:verdict}{better}
\defres{cell:B1c-hycube-constructed_int_apps:wins}{10}
\defres{cell:B1c-hycube-constructed_int_apps:zv}{0}
\defres{cell:B1c-hycube-constructed_suiteb:fbF}{0}
\defres{cell:B1c-hycube-constructed_suiteb:fbG}{0}
\defres{cell:B1c-hycube-constructed_suiteb:hi}{\ensuremath{-2.4}}
\defres{cell:B1c-hycube-constructed_suiteb:lo}{\ensuremath{-2.4}}
\defres{cell:B1c-hycube-constructed_suiteb:losses}{0}
\defres{cell:B1c-hycube-constructed_suiteb:mean}{\ensuremath{-2.4}}
\defres{cell:B1c-hycube-constructed_suiteb:mean2}{\ensuremath{-2.38}}
\defres{cell:B1c-hycube-constructed_suiteb:padj}{$3.2{\cdot}10^{-16}$}
\defres{cell:B1c-hycube-constructed_suiteb:ptost}{1}
\defres{cell:B1c-hycube-constructed_suiteb:ties}{0}
\defres{cell:B1c-hycube-constructed_suiteb:vcode}{better}
\defres{cell:B1c-hycube-constructed_suiteb:verdict}{better}
\defres{cell:B1c-hycube-constructed_suiteb:wins}{10}
\defres{cell:B1c-hycube-constructed_suiteb:zv}{0}
\defres{cell:B1c-softbrain-constructed_dsp_literal:fbF}{0}
\defres{cell:B1c-softbrain-constructed_dsp_literal:fbG}{0}
\defres{cell:B1c-softbrain-constructed_dsp_literal:hi}{\ensuremath{-10.9}}
\defres{cell:B1c-softbrain-constructed_dsp_literal:lo}{\ensuremath{-10.9}}
\defres{cell:B1c-softbrain-constructed_dsp_literal:losses}{0}
\defres{cell:B1c-softbrain-constructed_dsp_literal:mean}{\ensuremath{-10.9}}
\defres{cell:B1c-softbrain-constructed_dsp_literal:mean2}{\ensuremath{-10.89}}
\defres{cell:B1c-softbrain-constructed_dsp_literal:padj}{0}
\defres{cell:B1c-softbrain-constructed_dsp_literal:ptost}{1}
\defres{cell:B1c-softbrain-constructed_dsp_literal:ties}{0}
\defres{cell:B1c-softbrain-constructed_dsp_literal:vcode}{better}
\defres{cell:B1c-softbrain-constructed_dsp_literal:verdict}{better}
\defres{cell:B1c-softbrain-constructed_dsp_literal:wins}{10}
\defres{cell:B1c-softbrain-constructed_dsp_literal:zv}{1}
\defres{cell:B1c-softbrain-constructed_int_apps:fbF}{0}
\defres{cell:B1c-softbrain-constructed_int_apps:fbG}{0}
\defres{cell:B1c-softbrain-constructed_int_apps:hi}{\ensuremath{-9.6}}
\defres{cell:B1c-softbrain-constructed_int_apps:lo}{\ensuremath{-9.6}}
\defres{cell:B1c-softbrain-constructed_int_apps:losses}{0}
\defres{cell:B1c-softbrain-constructed_int_apps:mean}{\ensuremath{-9.6}}
\defres{cell:B1c-softbrain-constructed_int_apps:mean2}{\ensuremath{-9.63}}
\defres{cell:B1c-softbrain-constructed_int_apps:padj}{0}
\defres{cell:B1c-softbrain-constructed_int_apps:ptost}{1}
\defres{cell:B1c-softbrain-constructed_int_apps:ties}{0}
\defres{cell:B1c-softbrain-constructed_int_apps:vcode}{better}
\defres{cell:B1c-softbrain-constructed_int_apps:verdict}{better}
\defres{cell:B1c-softbrain-constructed_int_apps:wins}{10}
\defres{cell:B1c-softbrain-constructed_int_apps:zv}{1}
\defres{cell:B1c-softbrain-constructed_suiteb:fbF}{0}
\defres{cell:B1c-softbrain-constructed_suiteb:fbG}{0}
\defres{cell:B1c-softbrain-constructed_suiteb:hi}{\ensuremath{-18.7}}
\defres{cell:B1c-softbrain-constructed_suiteb:lo}{\ensuremath{-18.7}}
\defres{cell:B1c-softbrain-constructed_suiteb:losses}{0}
\defres{cell:B1c-softbrain-constructed_suiteb:mean}{\ensuremath{-18.7}}
\defres{cell:B1c-softbrain-constructed_suiteb:mean2}{\ensuremath{-18.69}}
\defres{cell:B1c-softbrain-constructed_suiteb:padj}{$2.3{\cdot}10^{-23}$}
\defres{cell:B1c-softbrain-constructed_suiteb:ptost}{1}
\defres{cell:B1c-softbrain-constructed_suiteb:ties}{0}
\defres{cell:B1c-softbrain-constructed_suiteb:vcode}{better}
\defres{cell:B1c-softbrain-constructed_suiteb:verdict}{better}
\defres{cell:B1c-softbrain-constructed_suiteb:wins}{10}
\defres{cell:B1c-softbrain-constructed_suiteb:zv}{0}
\defres{cell:B2-adres-s2_crypto:fbF}{0}
\defres{cell:B2-adres-s2_crypto:fbG}{0}
\defres{cell:B2-adres-s2_crypto:hi}{\ensuremath{0.0}}
\defres{cell:B2-adres-s2_crypto:lo}{\ensuremath{0.0}}
\defres{cell:B2-adres-s2_crypto:losses}{0}
\defres{cell:B2-adres-s2_crypto:mean}{\ensuremath{0.0}}
\defres{cell:B2-adres-s2_crypto:mean2}{\ensuremath{0.00}}
\defres{cell:B2-adres-s2_crypto:padj}{1}
\defres{cell:B2-adres-s2_crypto:ptost}{0}
\defres{cell:B2-adres-s2_crypto:ties}{10}
\defres{cell:B2-adres-s2_crypto:vcode}{equiv}
\defres{cell:B2-adres-s2_crypto:verdict}{equivalent}
\defres{cell:B2-adres-s2_crypto:wins}{0}
\defres{cell:B2-adres-s2_crypto:zv}{1}
\defres{cell:B2-adres-s2_dsp_const:fbF}{0}
\defres{cell:B2-adres-s2_dsp_const:fbG}{0}
\defres{cell:B2-adres-s2_dsp_const:hi}{\ensuremath{0.0}}
\defres{cell:B2-adres-s2_dsp_const:lo}{\ensuremath{0.0}}
\defres{cell:B2-adres-s2_dsp_const:losses}{0}
\defres{cell:B2-adres-s2_dsp_const:mean}{\ensuremath{0.0}}
\defres{cell:B2-adres-s2_dsp_const:mean2}{\ensuremath{0.00}}
\defres{cell:B2-adres-s2_dsp_const:padj}{1}
\defres{cell:B2-adres-s2_dsp_const:ptost}{0}
\defres{cell:B2-adres-s2_dsp_const:ties}{10}
\defres{cell:B2-adres-s2_dsp_const:vcode}{equiv}
\defres{cell:B2-adres-s2_dsp_const:verdict}{equivalent}
\defres{cell:B2-adres-s2_dsp_const:wins}{0}
\defres{cell:B2-adres-s2_dsp_const:zv}{1}
\defres{cell:B2-adres-s2_recur:fbF}{0}
\defres{cell:B2-adres-s2_recur:fbG}{0}
\defres{cell:B2-adres-s2_recur:hi}{\ensuremath{0.0}}
\defres{cell:B2-adres-s2_recur:lo}{\ensuremath{0.0}}
\defres{cell:B2-adres-s2_recur:losses}{0}
\defres{cell:B2-adres-s2_recur:mean}{\ensuremath{0.0}}
\defres{cell:B2-adres-s2_recur:mean2}{\ensuremath{0.00}}
\defres{cell:B2-adres-s2_recur:padj}{1}
\defres{cell:B2-adres-s2_recur:ptost}{0}
\defres{cell:B2-adres-s2_recur:ties}{10}
\defres{cell:B2-adres-s2_recur:vcode}{equiv}
\defres{cell:B2-adres-s2_recur:verdict}{equivalent}
\defres{cell:B2-adres-s2_recur:wins}{0}
\defres{cell:B2-adres-s2_recur:zv}{1}
\defres{cell:B2-adres-s2_revamp_apps:fbF}{0}
\defres{cell:B2-adres-s2_revamp_apps:fbG}{0}
\defres{cell:B2-adres-s2_revamp_apps:hi}{\ensuremath{0.0}}
\defres{cell:B2-adres-s2_revamp_apps:lo}{\ensuremath{0.0}}
\defres{cell:B2-adres-s2_revamp_apps:losses}{0}
\defres{cell:B2-adres-s2_revamp_apps:mean}{\ensuremath{0.0}}
\defres{cell:B2-adres-s2_revamp_apps:mean2}{\ensuremath{0.00}}
\defres{cell:B2-adres-s2_revamp_apps:padj}{1}
\defres{cell:B2-adres-s2_revamp_apps:ptost}{0}
\defres{cell:B2-adres-s2_revamp_apps:ties}{10}
\defres{cell:B2-adres-s2_revamp_apps:vcode}{equiv}
\defres{cell:B2-adres-s2_revamp_apps:verdict}{equivalent}
\defres{cell:B2-adres-s2_revamp_apps:wins}{0}
\defres{cell:B2-adres-s2_revamp_apps:zv}{1}
\defres{cell:B2-hycube-bzip2:fbF}{0}
\defres{cell:B2-hycube-bzip2:fbG}{0}
\defres{cell:B2-hycube-bzip2:hi}{\ensuremath{-2.8}}
\defres{cell:B2-hycube-bzip2:lo}{\ensuremath{-2.8}}
\defres{cell:B2-hycube-bzip2:losses}{0}
\defres{cell:B2-hycube-bzip2:mean}{\ensuremath{-2.8}}
\defres{cell:B2-hycube-bzip2:mean2}{\ensuremath{-2.81}}
\defres{cell:B2-hycube-bzip2:padj}{$1.9{\cdot}10^{-17}$}
\defres{cell:B2-hycube-bzip2:ptost}{1}
\defres{cell:B2-hycube-bzip2:ties}{0}
\defres{cell:B2-hycube-bzip2:vcode}{better}
\defres{cell:B2-hycube-bzip2:verdict}{better}
\defres{cell:B2-hycube-bzip2:wins}{10}
\defres{cell:B2-hycube-bzip2:zv}{0}
\defres{cell:B2-hycube-darknet_int:fbF}{0}
\defres{cell:B2-hycube-darknet_int:fbG}{0}
\defres{cell:B2-hycube-darknet_int:hi}{\ensuremath{-10.2}}
\defres{cell:B2-hycube-darknet_int:lo}{\ensuremath{-11.4}}
\defres{cell:B2-hycube-darknet_int:losses}{0}
\defres{cell:B2-hycube-darknet_int:mean}{\ensuremath{-10.8}}
\defres{cell:B2-hycube-darknet_int:mean2}{\ensuremath{-10.82}}
\defres{cell:B2-hycube-darknet_int:padj}{$6.0{\cdot}10^{-10}$}
\defres{cell:B2-hycube-darknet_int:ptost}{1}
\defres{cell:B2-hycube-darknet_int:ties}{0}
\defres{cell:B2-hycube-darknet_int:vcode}{better}
\defres{cell:B2-hycube-darknet_int:verdict}{better}
\defres{cell:B2-hycube-darknet_int:wins}{10}
\defres{cell:B2-hycube-darknet_int:zv}{0}
\defres{cell:B2-hycube-ffmpeg:fbF}{0}
\defres{cell:B2-hycube-ffmpeg:fbG}{0}
\defres{cell:B2-hycube-ffmpeg:hi}{\ensuremath{0.0}}
\defres{cell:B2-hycube-ffmpeg:lo}{\ensuremath{0.0}}
\defres{cell:B2-hycube-ffmpeg:losses}{0}
\defres{cell:B2-hycube-ffmpeg:mean}{\ensuremath{0.0}}
\defres{cell:B2-hycube-ffmpeg:mean2}{\ensuremath{0.00}}
\defres{cell:B2-hycube-ffmpeg:padj}{1}
\defres{cell:B2-hycube-ffmpeg:ptost}{0}
\defres{cell:B2-hycube-ffmpeg:ties}{10}
\defres{cell:B2-hycube-ffmpeg:vcode}{equiv}
\defres{cell:B2-hycube-ffmpeg:verdict}{equivalent}
\defres{cell:B2-hycube-ffmpeg:wins}{0}
\defres{cell:B2-hycube-ffmpeg:zv}{1}
\defres{cell:B2-hycube-freeimage:fbF}{0}
\defres{cell:B2-hycube-freeimage:fbG}{0}
\defres{cell:B2-hycube-freeimage:hi}{\ensuremath{-11.8}}
\defres{cell:B2-hycube-freeimage:lo}{\ensuremath{-12.4}}
\defres{cell:B2-hycube-freeimage:losses}{0}
\defres{cell:B2-hycube-freeimage:mean}{\ensuremath{-12.1}}
\defres{cell:B2-hycube-freeimage:mean2}{\ensuremath{-12.12}}
\defres{cell:B2-hycube-freeimage:padj}{$5.8{\cdot}10^{-13}$}
\defres{cell:B2-hycube-freeimage:ptost}{1}
\defres{cell:B2-hycube-freeimage:ties}{0}
\defres{cell:B2-hycube-freeimage:vcode}{better}
\defres{cell:B2-hycube-freeimage:verdict}{better}
\defres{cell:B2-hycube-freeimage:wins}{10}
\defres{cell:B2-hycube-freeimage:zv}{0}
\defres{cell:B2-hycube-revamp5c:fbF}{0}
\defres{cell:B2-hycube-revamp5c:fbG}{0}
\defres{cell:B2-hycube-revamp5c:hi}{\ensuremath{-1.1}}
\defres{cell:B2-hycube-revamp5c:lo}{\ensuremath{-1.2}}
\defres{cell:B2-hycube-revamp5c:losses}{0}
\defres{cell:B2-hycube-revamp5c:mean}{\ensuremath{-1.2}}
\defres{cell:B2-hycube-revamp5c:mean2}{\ensuremath{-1.17}}
\defres{cell:B2-hycube-revamp5c:padj}{$1.1{\cdot}10^{-9}$}
\defres{cell:B2-hycube-revamp5c:ptost}{1}
\defres{cell:B2-hycube-revamp5c:ties}{0}
\defres{cell:B2-hycube-revamp5c:vcode}{better}
\defres{cell:B2-hycube-revamp5c:verdict}{better}
\defres{cell:B2-hycube-revamp5c:wins}{10}
\defres{cell:B2-hycube-revamp5c:zv}{0}
\defres{cell:B2-hycube-s2_crypto:fbF}{0}
\defres{cell:B2-hycube-s2_crypto:fbG}{0}
\defres{cell:B2-hycube-s2_crypto:hi}{\ensuremath{-0.4}}
\defres{cell:B2-hycube-s2_crypto:lo}{\ensuremath{-1.8}}
\defres{cell:B2-hycube-s2_crypto:losses}{0}
\defres{cell:B2-hycube-s2_crypto:mean}{\ensuremath{-1.1}}
\defres{cell:B2-hycube-s2_crypto:mean2}{\ensuremath{-1.08}}
\defres{cell:B2-hycube-s2_crypto:padj}{0.035}
\defres{cell:B2-hycube-s2_crypto:ptost}{1}
\defres{cell:B2-hycube-s2_crypto:ties}{5}
\defres{cell:B2-hycube-s2_crypto:vcode}{better}
\defres{cell:B2-hycube-s2_crypto:verdict}{better}
\defres{cell:B2-hycube-s2_crypto:wins}{5}
\defres{cell:B2-hycube-s2_crypto:zv}{0}
\defres{cell:B2-hycube-s2_dsp_const:fbF}{0}
\defres{cell:B2-hycube-s2_dsp_const:fbG}{0}
\defres{cell:B2-hycube-s2_dsp_const:hi}{\ensuremath{-1.6}}
\defres{cell:B2-hycube-s2_dsp_const:lo}{\ensuremath{-2.0}}
\defres{cell:B2-hycube-s2_dsp_const:losses}{0}
\defres{cell:B2-hycube-s2_dsp_const:mean}{\ensuremath{-1.8}}
\defres{cell:B2-hycube-s2_dsp_const:mean2}{\ensuremath{-1.80}}
\defres{cell:B2-hycube-s2_dsp_const:padj}{$9.8{\cdot}10^{-8}$}
\defres{cell:B2-hycube-s2_dsp_const:ptost}{1}
\defres{cell:B2-hycube-s2_dsp_const:ties}{0}
\defres{cell:B2-hycube-s2_dsp_const:vcode}{better}
\defres{cell:B2-hycube-s2_dsp_const:verdict}{better}
\defres{cell:B2-hycube-s2_dsp_const:wins}{10}
\defres{cell:B2-hycube-s2_dsp_const:zv}{0}
\defres{cell:B2-hycube-s2_recur:fbF}{0}
\defres{cell:B2-hycube-s2_recur:fbG}{0}
\defres{cell:B2-hycube-s2_recur:hi}{\ensuremath{-2.5}}
\defres{cell:B2-hycube-s2_recur:lo}{\ensuremath{-10.5}}
\defres{cell:B2-hycube-s2_recur:losses}{0}
\defres{cell:B2-hycube-s2_recur:mean}{\ensuremath{-6.4}}
\defres{cell:B2-hycube-s2_recur:mean2}{\ensuremath{-6.45}}
\defres{cell:B2-hycube-s2_recur:padj}{0.035}
\defres{cell:B2-hycube-s2_recur:ptost}{1}
\defres{cell:B2-hycube-s2_recur:ties}{0}
\defres{cell:B2-hycube-s2_recur:vcode}{better}
\defres{cell:B2-hycube-s2_recur:verdict}{better}
\defres{cell:B2-hycube-s2_recur:wins}{10}
\defres{cell:B2-hycube-s2_recur:zv}{0}
\defres{cell:B2-hycube-s2_revamp_apps:fbF}{0}
\defres{cell:B2-hycube-s2_revamp_apps:fbG}{0}
\defres{cell:B2-hycube-s2_revamp_apps:hi}{\ensuremath{-13.8}}
\defres{cell:B2-hycube-s2_revamp_apps:lo}{\ensuremath{-13.9}}
\defres{cell:B2-hycube-s2_revamp_apps:losses}{0}
\defres{cell:B2-hycube-s2_revamp_apps:mean}{\ensuremath{-13.8}}
\defres{cell:B2-hycube-s2_revamp_apps:mean2}{\ensuremath{-13.85}}
\defres{cell:B2-hycube-s2_revamp_apps:padj}{$1.2{\cdot}10^{-25}$}
\defres{cell:B2-hycube-s2_revamp_apps:ptost}{1}
\defres{cell:B2-hycube-s2_revamp_apps:ties}{0}
\defres{cell:B2-hycube-s2_revamp_apps:vcode}{better}
\defres{cell:B2-hycube-s2_revamp_apps:verdict}{better}
\defres{cell:B2-hycube-s2_revamp_apps:wins}{10}
\defres{cell:B2-hycube-s2_revamp_apps:zv}{0}
\defres{cell:B2-softbrain-s2_crypto:fbF}{0}
\defres{cell:B2-softbrain-s2_crypto:fbG}{0}
\defres{cell:B2-softbrain-s2_crypto:hi}{\ensuremath{-12.2}}
\defres{cell:B2-softbrain-s2_crypto:lo}{\ensuremath{-12.2}}
\defres{cell:B2-softbrain-s2_crypto:losses}{0}
\defres{cell:B2-softbrain-s2_crypto:mean}{\ensuremath{-12.2}}
\defres{cell:B2-softbrain-s2_crypto:mean2}{\ensuremath{-12.22}}
\defres{cell:B2-softbrain-s2_crypto:padj}{0}
\defres{cell:B2-softbrain-s2_crypto:ptost}{1}
\defres{cell:B2-softbrain-s2_crypto:ties}{0}
\defres{cell:B2-softbrain-s2_crypto:vcode}{better}
\defres{cell:B2-softbrain-s2_crypto:verdict}{better}
\defres{cell:B2-softbrain-s2_crypto:wins}{10}
\defres{cell:B2-softbrain-s2_crypto:zv}{1}
\defres{cell:B2-softbrain-s2_dsp_const:fbF}{0}
\defres{cell:B2-softbrain-s2_dsp_const:fbG}{0}
\defres{cell:B2-softbrain-s2_dsp_const:hi}{\ensuremath{-8.0}}
\defres{cell:B2-softbrain-s2_dsp_const:lo}{\ensuremath{-8.6}}
\defres{cell:B2-softbrain-s2_dsp_const:losses}{0}
\defres{cell:B2-softbrain-s2_dsp_const:mean}{\ensuremath{-8.3}}
\defres{cell:B2-softbrain-s2_dsp_const:mean2}{\ensuremath{-8.26}}
\defres{cell:B2-softbrain-s2_dsp_const:padj}{$1.2{\cdot}10^{-12}$}
\defres{cell:B2-softbrain-s2_dsp_const:ptost}{1}
\defres{cell:B2-softbrain-s2_dsp_const:ties}{0}
\defres{cell:B2-softbrain-s2_dsp_const:vcode}{better}
\defres{cell:B2-softbrain-s2_dsp_const:verdict}{better}
\defres{cell:B2-softbrain-s2_dsp_const:wins}{10}
\defres{cell:B2-softbrain-s2_dsp_const:zv}{0}
\defres{cell:B2-softbrain-s2_recur:fbF}{1}
\defres{cell:B2-softbrain-s2_recur:fbG}{0}
\defres{cell:B2-softbrain-s2_recur:hi}{\ensuremath{+4.4}}
\defres{cell:B2-softbrain-s2_recur:lo}{\ensuremath{0.0}}
\defres{cell:B2-softbrain-s2_recur:losses}{1}
\defres{cell:B2-softbrain-s2_recur:mean}{\ensuremath{+1.5}}
\defres{cell:B2-softbrain-s2_recur:mean2}{\ensuremath{+1.47}}
\defres{cell:B2-softbrain-s2_recur:padj}{0.343}
\defres{cell:B2-softbrain-s2_recur:ptost}{1}
\defres{cell:B2-softbrain-s2_recur:ties}{9}
\defres{cell:B2-softbrain-s2_recur:vcode}{inconcl}
\defres{cell:B2-softbrain-s2_recur:verdict}{inconclusive}
\defres{cell:B2-softbrain-s2_recur:wins}{0}
\defres{cell:B2-softbrain-s2_recur:zv}{0}
\defres{cell:B2-softbrain-s2_revamp_apps:fbF}{0}
\defres{cell:B2-softbrain-s2_revamp_apps:fbG}{0}
\defres{cell:B2-softbrain-s2_revamp_apps:hi}{\ensuremath{-7.5}}
\defres{cell:B2-softbrain-s2_revamp_apps:lo}{\ensuremath{-7.8}}
\defres{cell:B2-softbrain-s2_revamp_apps:losses}{0}
\defres{cell:B2-softbrain-s2_revamp_apps:mean}{\ensuremath{-7.7}}
\defres{cell:B2-softbrain-s2_revamp_apps:mean2}{\ensuremath{-7.67}}
\defres{cell:B2-softbrain-s2_revamp_apps:padj}{$2.6{\cdot}10^{-14}$}
\defres{cell:B2-softbrain-s2_revamp_apps:ptost}{1}
\defres{cell:B2-softbrain-s2_revamp_apps:ties}{0}
\defres{cell:B2-softbrain-s2_revamp_apps:vcode}{better}
\defres{cell:B2-softbrain-s2_revamp_apps:verdict}{better}
\defres{cell:B2-softbrain-s2_revamp_apps:wins}{10}
\defres{cell:B2-softbrain-s2_revamp_apps:zv}{0}
\defres{cell:B2c-adres-constructed_dsp_literal:fbF}{1}
\defres{cell:B2c-adres-constructed_dsp_literal:fbG}{0}
\defres{cell:B2c-adres-constructed_dsp_literal:hi}{\ensuremath{+0.9}}
\defres{cell:B2c-adres-constructed_dsp_literal:lo}{\ensuremath{0.0}}
\defres{cell:B2c-adres-constructed_dsp_literal:losses}{1}
\defres{cell:B2c-adres-constructed_dsp_literal:mean}{\ensuremath{+0.3}}
\defres{cell:B2c-adres-constructed_dsp_literal:mean2}{\ensuremath{+0.30}}
\defres{cell:B2c-adres-constructed_dsp_literal:padj}{0.687}
\defres{cell:B2c-adres-constructed_dsp_literal:ptost}{0.072}
\defres{cell:B2c-adres-constructed_dsp_literal:ties}{9}
\defres{cell:B2c-adres-constructed_dsp_literal:vcode}{inconcl}
\defres{cell:B2c-adres-constructed_dsp_literal:verdict}{inconclusive}
\defres{cell:B2c-adres-constructed_dsp_literal:wins}{0}
\defres{cell:B2c-adres-constructed_dsp_literal:zv}{0}
\defres{cell:B2c-adres-constructed_int_apps:fbF}{0}
\defres{cell:B2c-adres-constructed_int_apps:fbG}{0}
\defres{cell:B2c-adres-constructed_int_apps:hi}{\ensuremath{+11.3}}
\defres{cell:B2c-adres-constructed_int_apps:lo}{\ensuremath{+1.6}}
\defres{cell:B2c-adres-constructed_int_apps:losses}{4}
\defres{cell:B2c-adres-constructed_int_apps:mean}{\ensuremath{+6.5}}
\defres{cell:B2c-adres-constructed_int_apps:mean2}{\ensuremath{+6.48}}
\defres{cell:B2c-adres-constructed_int_apps:padj}{0.110}
\defres{cell:B2c-adres-constructed_int_apps:ptost}{0.966}
\defres{cell:B2c-adres-constructed_int_apps:ties}{6}
\defres{cell:B2c-adres-constructed_int_apps:vcode}{inconcl}
\defres{cell:B2c-adres-constructed_int_apps:verdict}{inconclusive}
\defres{cell:B2c-adres-constructed_int_apps:wins}{0}
\defres{cell:B2c-adres-constructed_int_apps:zv}{0}
\defres{cell:B2c-adres-constructed_suiteb:fbF}{0}
\defres{cell:B2c-adres-constructed_suiteb:fbG}{0}
\defres{cell:B2c-adres-constructed_suiteb:hi}{\ensuremath{+5.4}}
\defres{cell:B2c-adres-constructed_suiteb:lo}{\ensuremath{-5.2}}
\defres{cell:B2c-adres-constructed_suiteb:losses}{3}
\defres{cell:B2c-adres-constructed_suiteb:mean}{\ensuremath{+0.1}}
\defres{cell:B2c-adres-constructed_suiteb:mean2}{\ensuremath{+0.07}}
\defres{cell:B2c-adres-constructed_suiteb:padj}{0.981}
\defres{cell:B2c-adres-constructed_suiteb:ptost}{0.763}
\defres{cell:B2c-adres-constructed_suiteb:ties}{1}
\defres{cell:B2c-adres-constructed_suiteb:vcode}{inconcl}
\defres{cell:B2c-adres-constructed_suiteb:verdict}{inconclusive}
\defres{cell:B2c-adres-constructed_suiteb:wins}{6}
\defres{cell:B2c-adres-constructed_suiteb:zv}{0}
\defres{cell:B2c-hycube-constructed_int_apps:fbF}{0}
\defres{cell:B2c-hycube-constructed_int_apps:fbG}{0}
\defres{cell:B2c-hycube-constructed_int_apps:hi}{\ensuremath{-2.3}}
\defres{cell:B2c-hycube-constructed_int_apps:lo}{\ensuremath{-2.8}}
\defres{cell:B2c-hycube-constructed_int_apps:losses}{0}
\defres{cell:B2c-hycube-constructed_int_apps:mean}{\ensuremath{-2.5}}
\defres{cell:B2c-hycube-constructed_int_apps:mean2}{\ensuremath{-2.55}}
\defres{cell:B2c-hycube-constructed_int_apps:padj}{$3.6{\cdot}10^{-8}$}
\defres{cell:B2c-hycube-constructed_int_apps:ptost}{1}
\defres{cell:B2c-hycube-constructed_int_apps:ties}{0}
\defres{cell:B2c-hycube-constructed_int_apps:vcode}{better}
\defres{cell:B2c-hycube-constructed_int_apps:verdict}{better}
\defres{cell:B2c-hycube-constructed_int_apps:wins}{10}
\defres{cell:B2c-hycube-constructed_int_apps:zv}{0}
\defres{cell:B2c-hycube-constructed_suiteb:fbF}{0}
\defres{cell:B2c-hycube-constructed_suiteb:fbG}{0}
\defres{cell:B2c-hycube-constructed_suiteb:hi}{\ensuremath{-2.1}}
\defres{cell:B2c-hycube-constructed_suiteb:lo}{\ensuremath{-2.2}}
\defres{cell:B2c-hycube-constructed_suiteb:losses}{0}
\defres{cell:B2c-hycube-constructed_suiteb:mean}{\ensuremath{-2.2}}
\defres{cell:B2c-hycube-constructed_suiteb:mean2}{\ensuremath{-2.16}}
\defres{cell:B2c-hycube-constructed_suiteb:padj}{$1.7{\cdot}10^{-12}$}
\defres{cell:B2c-hycube-constructed_suiteb:ptost}{1}
\defres{cell:B2c-hycube-constructed_suiteb:ties}{0}
\defres{cell:B2c-hycube-constructed_suiteb:vcode}{better}
\defres{cell:B2c-hycube-constructed_suiteb:verdict}{better}
\defres{cell:B2c-hycube-constructed_suiteb:wins}{10}
\defres{cell:B2c-hycube-constructed_suiteb:zv}{0}
\defres{cell:B2c-softbrain-constructed_dsp_literal:fbF}{0}
\defres{cell:B2c-softbrain-constructed_dsp_literal:fbG}{0}
\defres{cell:B2c-softbrain-constructed_dsp_literal:hi}{\ensuremath{-11.1}}
\defres{cell:B2c-softbrain-constructed_dsp_literal:lo}{\ensuremath{-11.1}}
\defres{cell:B2c-softbrain-constructed_dsp_literal:losses}{0}
\defres{cell:B2c-softbrain-constructed_dsp_literal:mean}{\ensuremath{-11.1}}
\defres{cell:B2c-softbrain-constructed_dsp_literal:mean2}{\ensuremath{-11.10}}
\defres{cell:B2c-softbrain-constructed_dsp_literal:padj}{$4.4{\cdot}10^{-21}$}
\defres{cell:B2c-softbrain-constructed_dsp_literal:ptost}{1}
\defres{cell:B2c-softbrain-constructed_dsp_literal:ties}{0}
\defres{cell:B2c-softbrain-constructed_dsp_literal:vcode}{better}
\defres{cell:B2c-softbrain-constructed_dsp_literal:verdict}{better}
\defres{cell:B2c-softbrain-constructed_dsp_literal:wins}{10}
\defres{cell:B2c-softbrain-constructed_dsp_literal:zv}{0}
\defres{cell:B2c-softbrain-constructed_int_apps:fbF}{0}
\defres{cell:B2c-softbrain-constructed_int_apps:fbG}{0}
\defres{cell:B2c-softbrain-constructed_int_apps:hi}{\ensuremath{-9.6}}
\defres{cell:B2c-softbrain-constructed_int_apps:lo}{\ensuremath{-9.6}}
\defres{cell:B2c-softbrain-constructed_int_apps:losses}{0}
\defres{cell:B2c-softbrain-constructed_int_apps:mean}{\ensuremath{-9.6}}
\defres{cell:B2c-softbrain-constructed_int_apps:mean2}{\ensuremath{-9.63}}
\defres{cell:B2c-softbrain-constructed_int_apps:padj}{0}
\defres{cell:B2c-softbrain-constructed_int_apps:ptost}{1}
\defres{cell:B2c-softbrain-constructed_int_apps:ties}{0}
\defres{cell:B2c-softbrain-constructed_int_apps:vcode}{better}
\defres{cell:B2c-softbrain-constructed_int_apps:verdict}{better}
\defres{cell:B2c-softbrain-constructed_int_apps:wins}{10}
\defres{cell:B2c-softbrain-constructed_int_apps:zv}{1}
\defres{cell:B2c-softbrain-constructed_suiteb:fbF}{0}
\defres{cell:B2c-softbrain-constructed_suiteb:fbG}{0}
\defres{cell:B2c-softbrain-constructed_suiteb:hi}{\ensuremath{-19.0}}
\defres{cell:B2c-softbrain-constructed_suiteb:lo}{\ensuremath{-19.0}}
\defres{cell:B2c-softbrain-constructed_suiteb:losses}{0}
\defres{cell:B2c-softbrain-constructed_suiteb:mean}{\ensuremath{-19.0}}
\defres{cell:B2c-softbrain-constructed_suiteb:mean2}{\ensuremath{-18.98}}
\defres{cell:B2c-softbrain-constructed_suiteb:padj}{0}
\defres{cell:B2c-softbrain-constructed_suiteb:ptost}{1}
\defres{cell:B2c-softbrain-constructed_suiteb:ties}{0}
\defres{cell:B2c-softbrain-constructed_suiteb:vcode}{better}
\defres{cell:B2c-softbrain-constructed_suiteb:verdict}{better}
\defres{cell:B2c-softbrain-constructed_suiteb:wins}{10}
\defres{cell:B2c-softbrain-constructed_suiteb:zv}{1}
\defres{cell:C-adres-s2_crypto:fbF}{0}
\defres{cell:C-adres-s2_crypto:fbG}{0}
\defres{cell:C-adres-s2_crypto:hi}{\ensuremath{0.0}}
\defres{cell:C-adres-s2_crypto:lo}{\ensuremath{0.0}}
\defres{cell:C-adres-s2_crypto:losses}{0}
\defres{cell:C-adres-s2_crypto:mean}{\ensuremath{0.0}}
\defres{cell:C-adres-s2_crypto:mean2}{\ensuremath{0.00}}
\defres{cell:C-adres-s2_crypto:padj}{1}
\defres{cell:C-adres-s2_crypto:ptost}{0}
\defres{cell:C-adres-s2_crypto:ties}{10}
\defres{cell:C-adres-s2_crypto:vcode}{equiv}
\defres{cell:C-adres-s2_crypto:verdict}{equivalent}
\defres{cell:C-adres-s2_crypto:wins}{0}
\defres{cell:C-adres-s2_crypto:zv}{1}
\defres{cell:C-adres-s2_dsp_const:fbF}{0}
\defres{cell:C-adres-s2_dsp_const:fbG}{0}
\defres{cell:C-adres-s2_dsp_const:hi}{\ensuremath{0.0}}
\defres{cell:C-adres-s2_dsp_const:lo}{\ensuremath{0.0}}
\defres{cell:C-adres-s2_dsp_const:losses}{0}
\defres{cell:C-adres-s2_dsp_const:mean}{\ensuremath{0.0}}
\defres{cell:C-adres-s2_dsp_const:mean2}{\ensuremath{0.00}}
\defres{cell:C-adres-s2_dsp_const:padj}{1}
\defres{cell:C-adres-s2_dsp_const:ptost}{0}
\defres{cell:C-adres-s2_dsp_const:ties}{10}
\defres{cell:C-adres-s2_dsp_const:vcode}{equiv}
\defres{cell:C-adres-s2_dsp_const:verdict}{equivalent}
\defres{cell:C-adres-s2_dsp_const:wins}{0}
\defres{cell:C-adres-s2_dsp_const:zv}{1}
\defres{cell:C-adres-s2_recur:fbF}{0}
\defres{cell:C-adres-s2_recur:fbG}{0}
\defres{cell:C-adres-s2_recur:hi}{\ensuremath{0.0}}
\defres{cell:C-adres-s2_recur:lo}{\ensuremath{0.0}}
\defres{cell:C-adres-s2_recur:losses}{0}
\defres{cell:C-adres-s2_recur:mean}{\ensuremath{0.0}}
\defres{cell:C-adres-s2_recur:mean2}{\ensuremath{0.00}}
\defres{cell:C-adres-s2_recur:padj}{1}
\defres{cell:C-adres-s2_recur:ptost}{0}
\defres{cell:C-adres-s2_recur:ties}{10}
\defres{cell:C-adres-s2_recur:vcode}{equiv}
\defres{cell:C-adres-s2_recur:verdict}{equivalent}
\defres{cell:C-adres-s2_recur:wins}{0}
\defres{cell:C-adres-s2_recur:zv}{1}
\defres{cell:C-adres-s2_revamp_apps:fbF}{0}
\defres{cell:C-adres-s2_revamp_apps:fbG}{0}
\defres{cell:C-adres-s2_revamp_apps:hi}{\ensuremath{0.0}}
\defres{cell:C-adres-s2_revamp_apps:lo}{\ensuremath{0.0}}
\defres{cell:C-adres-s2_revamp_apps:losses}{0}
\defres{cell:C-adres-s2_revamp_apps:mean}{\ensuremath{0.0}}
\defres{cell:C-adres-s2_revamp_apps:mean2}{\ensuremath{0.00}}
\defres{cell:C-adres-s2_revamp_apps:padj}{1}
\defres{cell:C-adres-s2_revamp_apps:ptost}{0}
\defres{cell:C-adres-s2_revamp_apps:ties}{10}
\defres{cell:C-adres-s2_revamp_apps:vcode}{equiv}
\defres{cell:C-adres-s2_revamp_apps:verdict}{equivalent}
\defres{cell:C-adres-s2_revamp_apps:wins}{0}
\defres{cell:C-adres-s2_revamp_apps:zv}{1}
\defres{cell:C-hycube-bzip2:fbF}{0}
\defres{cell:C-hycube-bzip2:fbG}{0}
\defres{cell:C-hycube-bzip2:hi}{\ensuremath{0.0}}
\defres{cell:C-hycube-bzip2:lo}{\ensuremath{-0.2}}
\defres{cell:C-hycube-bzip2:losses}{3}
\defres{cell:C-hycube-bzip2:mean}{\ensuremath{-0.1}}
\defres{cell:C-hycube-bzip2:mean2}{\ensuremath{-0.11}}
\defres{cell:C-hycube-bzip2:padj}{0.424}
\defres{cell:C-hycube-bzip2:ptost}{$8.1{\cdot}10^{-7}$}
\defres{cell:C-hycube-bzip2:ties}{1}
\defres{cell:C-hycube-bzip2:vcode}{equiv}
\defres{cell:C-hycube-bzip2:verdict}{equivalent}
\defres{cell:C-hycube-bzip2:wins}{6}
\defres{cell:C-hycube-bzip2:zv}{0}
\defres{cell:C-hycube-darknet_int:fbF}{0}
\defres{cell:C-hycube-darknet_int:fbG}{0}
\defres{cell:C-hycube-darknet_int:hi}{\ensuremath{+0.4}}
\defres{cell:C-hycube-darknet_int:lo}{\ensuremath{+0.1}}
\defres{cell:C-hycube-darknet_int:losses}{6}
\defres{cell:C-hycube-darknet_int:mean}{\ensuremath{+0.3}}
\defres{cell:C-hycube-darknet_int:mean2}{\ensuremath{+0.29}}
\defres{cell:C-hycube-darknet_int:padj}{0.045}
\defres{cell:C-hycube-darknet_int:ptost}{$2.2{\cdot}10^{-5}$}
\defres{cell:C-hycube-darknet_int:ties}{4}
\defres{cell:C-hycube-darknet_int:vcode}{wworse}
\defres{cell:C-hycube-darknet_int:verdict}{$\pm\delta$, worse}
\defres{cell:C-hycube-darknet_int:wins}{0}
\defres{cell:C-hycube-darknet_int:zv}{0}
\defres{cell:C-hycube-ffmpeg:fbF}{0}
\defres{cell:C-hycube-ffmpeg:fbG}{0}
\defres{cell:C-hycube-ffmpeg:hi}{\ensuremath{0.0}}
\defres{cell:C-hycube-ffmpeg:lo}{\ensuremath{0.0}}
\defres{cell:C-hycube-ffmpeg:losses}{0}
\defres{cell:C-hycube-ffmpeg:mean}{\ensuremath{0.0}}
\defres{cell:C-hycube-ffmpeg:mean2}{\ensuremath{0.00}}
\defres{cell:C-hycube-ffmpeg:padj}{1}
\defres{cell:C-hycube-ffmpeg:ptost}{0}
\defres{cell:C-hycube-ffmpeg:ties}{10}
\defres{cell:C-hycube-ffmpeg:vcode}{equiv}
\defres{cell:C-hycube-ffmpeg:verdict}{equivalent}
\defres{cell:C-hycube-ffmpeg:wins}{0}
\defres{cell:C-hycube-ffmpeg:zv}{1}
\defres{cell:C-hycube-freeimage:fbF}{0}
\defres{cell:C-hycube-freeimage:fbG}{0}
\defres{cell:C-hycube-freeimage:hi}{\ensuremath{+1.3}}
\defres{cell:C-hycube-freeimage:lo}{\ensuremath{+0.5}}
\defres{cell:C-hycube-freeimage:losses}{9}
\defres{cell:C-hycube-freeimage:mean}{\ensuremath{+0.8}}
\defres{cell:C-hycube-freeimage:mean2}{\ensuremath{+0.82}}
\defres{cell:C-hycube-freeimage:padj}{0.032}
\defres{cell:C-hycube-freeimage:ptost}{0.222}
\defres{cell:C-hycube-freeimage:ties}{1}
\defres{cell:C-hycube-freeimage:vcode}{worse}
\defres{cell:C-hycube-freeimage:verdict}{worse}
\defres{cell:C-hycube-freeimage:wins}{0}
\defres{cell:C-hycube-freeimage:zv}{0}
\defres{cell:C-hycube-revamp5c:fbF}{0}
\defres{cell:C-hycube-revamp5c:fbG}{0}
\defres{cell:C-hycube-revamp5c:hi}{\ensuremath{-0.3}}
\defres{cell:C-hycube-revamp5c:lo}{\ensuremath{-0.5}}
\defres{cell:C-hycube-revamp5c:losses}{1}
\defres{cell:C-hycube-revamp5c:mean}{\ensuremath{-0.4}}
\defres{cell:C-hycube-revamp5c:mean2}{\ensuremath{-0.41}}
\defres{cell:C-hycube-revamp5c:padj}{$9.4{\cdot}10^{-4}$}
\defres{cell:C-hycube-revamp5c:ptost}{$1.3{\cdot}10^{-5}$}
\defres{cell:C-hycube-revamp5c:ties}{0}
\defres{cell:C-hycube-revamp5c:vcode}{wbetter}
\defres{cell:C-hycube-revamp5c:verdict}{$\pm\delta$, better}
\defres{cell:C-hycube-revamp5c:wins}{9}
\defres{cell:C-hycube-revamp5c:zv}{0}
\defres{cell:C-hycube-s2_crypto:fbF}{0}
\defres{cell:C-hycube-s2_crypto:fbG}{0}
\defres{cell:C-hycube-s2_crypto:hi}{\ensuremath{+0.6}}
\defres{cell:C-hycube-s2_crypto:lo}{\ensuremath{+0.1}}
\defres{cell:C-hycube-s2_crypto:losses}{5}
\defres{cell:C-hycube-s2_crypto:mean}{\ensuremath{+0.4}}
\defres{cell:C-hycube-s2_crypto:mean2}{\ensuremath{+0.35}}
\defres{cell:C-hycube-s2_crypto:padj}{0.095}
\defres{cell:C-hycube-s2_crypto:ptost}{$5.5{\cdot}10^{-4}$}
\defres{cell:C-hycube-s2_crypto:ties}{5}
\defres{cell:C-hycube-s2_crypto:vcode}{equiv}
\defres{cell:C-hycube-s2_crypto:verdict}{equivalent}
\defres{cell:C-hycube-s2_crypto:wins}{0}
\defres{cell:C-hycube-s2_crypto:zv}{0}
\defres{cell:C-hycube-s2_dsp_const:fbF}{0}
\defres{cell:C-hycube-s2_dsp_const:fbG}{0}
\defres{cell:C-hycube-s2_dsp_const:hi}{\ensuremath{0.0}}
\defres{cell:C-hycube-s2_dsp_const:lo}{\ensuremath{-0.2}}
\defres{cell:C-hycube-s2_dsp_const:losses}{1}
\defres{cell:C-hycube-s2_dsp_const:mean}{\ensuremath{-0.1}}
\defres{cell:C-hycube-s2_dsp_const:mean2}{\ensuremath{-0.12}}
\defres{cell:C-hycube-s2_dsp_const:padj}{0.154}
\defres{cell:C-hycube-s2_dsp_const:ptost}{$6.3{\cdot}10^{-8}$}
\defres{cell:C-hycube-s2_dsp_const:ties}{4}
\defres{cell:C-hycube-s2_dsp_const:vcode}{equiv}
\defres{cell:C-hycube-s2_dsp_const:verdict}{equivalent}
\defres{cell:C-hycube-s2_dsp_const:wins}{5}
\defres{cell:C-hycube-s2_dsp_const:zv}{0}
\defres{cell:C-hycube-s2_recur:fbF}{0}
\defres{cell:C-hycube-s2_recur:fbG}{0}
\defres{cell:C-hycube-s2_recur:hi}{\ensuremath{+0.2}}
\defres{cell:C-hycube-s2_recur:lo}{\ensuremath{-0.1}}
\defres{cell:C-hycube-s2_recur:losses}{4}
\defres{cell:C-hycube-s2_recur:mean}{\ensuremath{0.0}}
\defres{cell:C-hycube-s2_recur:mean2}{\ensuremath{+0.03}}
\defres{cell:C-hycube-s2_recur:padj}{1}
\defres{cell:C-hycube-s2_recur:ptost}{$7.8{\cdot}10^{-7}$}
\defres{cell:C-hycube-s2_recur:ties}{1}
\defres{cell:C-hycube-s2_recur:vcode}{equiv}
\defres{cell:C-hycube-s2_recur:verdict}{equivalent}
\defres{cell:C-hycube-s2_recur:wins}{5}
\defres{cell:C-hycube-s2_recur:zv}{0}
\defres{cell:C-hycube-s2_revamp_apps:fbF}{0}
\defres{cell:C-hycube-s2_revamp_apps:fbG}{0}
\defres{cell:C-hycube-s2_revamp_apps:hi}{\ensuremath{-0.3}}
\defres{cell:C-hycube-s2_revamp_apps:lo}{\ensuremath{-0.3}}
\defres{cell:C-hycube-s2_revamp_apps:losses}{0}
\defres{cell:C-hycube-s2_revamp_apps:mean}{\ensuremath{-0.3}}
\defres{cell:C-hycube-s2_revamp_apps:mean2}{\ensuremath{-0.33}}
\defres{cell:C-hycube-s2_revamp_apps:padj}{$4.6{\cdot}10^{-11}$}
\defres{cell:C-hycube-s2_revamp_apps:ptost}{$3.6{\cdot}10^{-14}$}
\defres{cell:C-hycube-s2_revamp_apps:ties}{0}
\defres{cell:C-hycube-s2_revamp_apps:vcode}{wbetter}
\defres{cell:C-hycube-s2_revamp_apps:verdict}{$\pm\delta$, better}
\defres{cell:C-hycube-s2_revamp_apps:wins}{10}
\defres{cell:C-hycube-s2_revamp_apps:zv}{0}
\defres{cell:C-softbrain-s2_crypto:fbF}{0}
\defres{cell:C-softbrain-s2_crypto:fbG}{0}
\defres{cell:C-softbrain-s2_crypto:hi}{\ensuremath{0.0}}
\defres{cell:C-softbrain-s2_crypto:lo}{\ensuremath{0.0}}
\defres{cell:C-softbrain-s2_crypto:losses}{0}
\defres{cell:C-softbrain-s2_crypto:mean}{\ensuremath{0.0}}
\defres{cell:C-softbrain-s2_crypto:mean2}{\ensuremath{0.00}}
\defres{cell:C-softbrain-s2_crypto:padj}{1}
\defres{cell:C-softbrain-s2_crypto:ptost}{0}
\defres{cell:C-softbrain-s2_crypto:ties}{10}
\defres{cell:C-softbrain-s2_crypto:vcode}{equiv}
\defres{cell:C-softbrain-s2_crypto:verdict}{equivalent}
\defres{cell:C-softbrain-s2_crypto:wins}{0}
\defres{cell:C-softbrain-s2_crypto:zv}{1}
\defres{cell:C-softbrain-s2_dsp_const:fbF}{0}
\defres{cell:C-softbrain-s2_dsp_const:fbG}{0}
\defres{cell:C-softbrain-s2_dsp_const:hi}{\ensuremath{+0.4}}
\defres{cell:C-softbrain-s2_dsp_const:lo}{\ensuremath{-0.1}}
\defres{cell:C-softbrain-s2_dsp_const:losses}{8}
\defres{cell:C-softbrain-s2_dsp_const:mean}{\ensuremath{+0.2}}
\defres{cell:C-softbrain-s2_dsp_const:mean2}{\ensuremath{+0.20}}
\defres{cell:C-softbrain-s2_dsp_const:padj}{0.599}
\defres{cell:C-softbrain-s2_dsp_const:ptost}{$5.0{\cdot}10^{-4}$}
\defres{cell:C-softbrain-s2_dsp_const:ties}{0}
\defres{cell:C-softbrain-s2_dsp_const:vcode}{equiv}
\defres{cell:C-softbrain-s2_dsp_const:verdict}{equivalent}
\defres{cell:C-softbrain-s2_dsp_const:wins}{2}
\defres{cell:C-softbrain-s2_dsp_const:zv}{0}
\defres{cell:C-softbrain-s2_recur:fbF}{1}
\defres{cell:C-softbrain-s2_recur:fbG}{0}
\defres{cell:C-softbrain-s2_recur:hi}{\ensuremath{+4.4}}
\defres{cell:C-softbrain-s2_recur:lo}{\ensuremath{0.0}}
\defres{cell:C-softbrain-s2_recur:losses}{1}
\defres{cell:C-softbrain-s2_recur:mean}{\ensuremath{+1.5}}
\defres{cell:C-softbrain-s2_recur:mean2}{\ensuremath{+1.47}}
\defres{cell:C-softbrain-s2_recur:padj}{0.687}
\defres{cell:C-softbrain-s2_recur:ptost}{1}
\defres{cell:C-softbrain-s2_recur:ties}{9}
\defres{cell:C-softbrain-s2_recur:vcode}{inconcl}
\defres{cell:C-softbrain-s2_recur:verdict}{inconclusive}
\defres{cell:C-softbrain-s2_recur:wins}{0}
\defres{cell:C-softbrain-s2_recur:zv}{0}
\defres{cell:C-softbrain-s2_revamp_apps:fbF}{0}
\defres{cell:C-softbrain-s2_revamp_apps:fbG}{0}
\defres{cell:C-softbrain-s2_revamp_apps:hi}{\ensuremath{-1.0}}
\defres{cell:C-softbrain-s2_revamp_apps:lo}{\ensuremath{-2.8}}
\defres{cell:C-softbrain-s2_revamp_apps:losses}{2}
\defres{cell:C-softbrain-s2_revamp_apps:mean}{\ensuremath{-1.9}}
\defres{cell:C-softbrain-s2_revamp_apps:mean2}{\ensuremath{-1.94}}
\defres{cell:C-softbrain-s2_revamp_apps:padj}{0.017}
\defres{cell:C-softbrain-s2_revamp_apps:ptost}{1}
\defres{cell:C-softbrain-s2_revamp_apps:ties}{0}
\defres{cell:C-softbrain-s2_revamp_apps:vcode}{better}
\defres{cell:C-softbrain-s2_revamp_apps:verdict}{better}
\defres{cell:C-softbrain-s2_revamp_apps:wins}{8}
\defres{cell:C-softbrain-s2_revamp_apps:zv}{0}
\defres{cell:Cc-adres-constructed_dsp_literal:fbF}{1}
\defres{cell:Cc-adres-constructed_dsp_literal:fbG}{0}
\defres{cell:Cc-adres-constructed_dsp_literal:hi}{\ensuremath{+8.2}}
\defres{cell:Cc-adres-constructed_dsp_literal:lo}{\ensuremath{0.0}}
\defres{cell:Cc-adres-constructed_dsp_literal:losses}{2}
\defres{cell:Cc-adres-constructed_dsp_literal:mean}{\ensuremath{+2.9}}
\defres{cell:Cc-adres-constructed_dsp_literal:mean2}{\ensuremath{+2.95}}
\defres{cell:Cc-adres-constructed_dsp_literal:padj}{0.582}
\defres{cell:Cc-adres-constructed_dsp_literal:ptost}{1}
\defres{cell:Cc-adres-constructed_dsp_literal:ties}{8}
\defres{cell:Cc-adres-constructed_dsp_literal:vcode}{inconcl}
\defres{cell:Cc-adres-constructed_dsp_literal:verdict}{inconclusive}
\defres{cell:Cc-adres-constructed_dsp_literal:wins}{0}
\defres{cell:Cc-adres-constructed_dsp_literal:zv}{0}
\defres{cell:Cc-adres-constructed_int_apps:fbF}{0}
\defres{cell:Cc-adres-constructed_int_apps:fbG}{0}
\defres{cell:Cc-adres-constructed_int_apps:hi}{\ensuremath{0.0}}
\defres{cell:Cc-adres-constructed_int_apps:lo}{\ensuremath{0.0}}
\defres{cell:Cc-adres-constructed_int_apps:losses}{0}
\defres{cell:Cc-adres-constructed_int_apps:mean}{\ensuremath{0.0}}
\defres{cell:Cc-adres-constructed_int_apps:mean2}{\ensuremath{0.00}}
\defres{cell:Cc-adres-constructed_int_apps:padj}{1}
\defres{cell:Cc-adres-constructed_int_apps:ptost}{0}
\defres{cell:Cc-adres-constructed_int_apps:ties}{10}
\defres{cell:Cc-adres-constructed_int_apps:vcode}{equiv}
\defres{cell:Cc-adres-constructed_int_apps:verdict}{equivalent}
\defres{cell:Cc-adres-constructed_int_apps:wins}{0}
\defres{cell:Cc-adres-constructed_int_apps:zv}{1}
\defres{cell:Cc-adres-constructed_suiteb:fbF}{0}
\defres{cell:Cc-adres-constructed_suiteb:fbG}{0}
\defres{cell:Cc-adres-constructed_suiteb:hi}{\ensuremath{+11.0}}
\defres{cell:Cc-adres-constructed_suiteb:lo}{\ensuremath{+0.6}}
\defres{cell:Cc-adres-constructed_suiteb:losses}{6}
\defres{cell:Cc-adres-constructed_suiteb:mean}{\ensuremath{+5.7}}
\defres{cell:Cc-adres-constructed_suiteb:mean2}{\ensuremath{+5.69}}
\defres{cell:Cc-adres-constructed_suiteb:padj}{0.196}
\defres{cell:Cc-adres-constructed_suiteb:ptost}{1}
\defres{cell:Cc-adres-constructed_suiteb:ties}{2}
\defres{cell:Cc-adres-constructed_suiteb:vcode}{inconcl}
\defres{cell:Cc-adres-constructed_suiteb:verdict}{inconclusive}
\defres{cell:Cc-adres-constructed_suiteb:wins}{2}
\defres{cell:Cc-adres-constructed_suiteb:zv}{0}
\defres{cell:Cc-hycube-constructed_int_apps:fbF}{0}
\defres{cell:Cc-hycube-constructed_int_apps:fbG}{0}
\defres{cell:Cc-hycube-constructed_int_apps:hi}{\ensuremath{0.0}}
\defres{cell:Cc-hycube-constructed_int_apps:lo}{\ensuremath{-0.1}}
\defres{cell:Cc-hycube-constructed_int_apps:losses}{0}
\defres{cell:Cc-hycube-constructed_int_apps:mean}{\ensuremath{0.0}}
\defres{cell:Cc-hycube-constructed_int_apps:mean2}{\ensuremath{-0.03}}
\defres{cell:Cc-hycube-constructed_int_apps:padj}{0.343}
\defres{cell:Cc-hycube-constructed_int_apps:ptost}{$2.7{\cdot}10^{-11}$}
\defres{cell:Cc-hycube-constructed_int_apps:ties}{9}
\defres{cell:Cc-hycube-constructed_int_apps:vcode}{equiv}
\defres{cell:Cc-hycube-constructed_int_apps:verdict}{equivalent}
\defres{cell:Cc-hycube-constructed_int_apps:wins}{1}
\defres{cell:Cc-hycube-constructed_int_apps:zv}{0}
\defres{cell:Cc-hycube-constructed_suiteb:fbF}{0}
\defres{cell:Cc-hycube-constructed_suiteb:fbG}{0}
\defres{cell:Cc-hycube-constructed_suiteb:hi}{\ensuremath{+0.3}}
\defres{cell:Cc-hycube-constructed_suiteb:lo}{\ensuremath{+0.2}}
\defres{cell:Cc-hycube-constructed_suiteb:losses}{9}
\defres{cell:Cc-hycube-constructed_suiteb:mean}{\ensuremath{+0.2}}
\defres{cell:Cc-hycube-constructed_suiteb:mean2}{\ensuremath{+0.23}}
\defres{cell:Cc-hycube-constructed_suiteb:padj}{$4.7{\cdot}10^{-4}$}
\defres{cell:Cc-hycube-constructed_suiteb:ptost}{$4.6{\cdot}10^{-9}$}
\defres{cell:Cc-hycube-constructed_suiteb:ties}{1}
\defres{cell:Cc-hycube-constructed_suiteb:vcode}{wworse}
\defres{cell:Cc-hycube-constructed_suiteb:verdict}{$\pm\delta$, worse}
\defres{cell:Cc-hycube-constructed_suiteb:wins}{0}
\defres{cell:Cc-hycube-constructed_suiteb:zv}{0}
\defres{cell:Cc-softbrain-constructed_dsp_literal:fbF}{0}
\defres{cell:Cc-softbrain-constructed_dsp_literal:fbG}{0}
\defres{cell:Cc-softbrain-constructed_dsp_literal:hi}{\ensuremath{-0.2}}
\defres{cell:Cc-softbrain-constructed_dsp_literal:lo}{\ensuremath{-0.2}}
\defres{cell:Cc-softbrain-constructed_dsp_literal:losses}{0}
\defres{cell:Cc-softbrain-constructed_dsp_literal:mean}{\ensuremath{-0.2}}
\defres{cell:Cc-softbrain-constructed_dsp_literal:mean2}{\ensuremath{-0.21}}
\defres{cell:Cc-softbrain-constructed_dsp_literal:padj}{$1.7{\cdot}10^{-5}$}
\defres{cell:Cc-softbrain-constructed_dsp_literal:ptost}{$9.4{\cdot}10^{-11}$}
\defres{cell:Cc-softbrain-constructed_dsp_literal:ties}{1}
\defres{cell:Cc-softbrain-constructed_dsp_literal:vcode}{wbetter}
\defres{cell:Cc-softbrain-constructed_dsp_literal:verdict}{$\pm\delta$, better}
\defres{cell:Cc-softbrain-constructed_dsp_literal:wins}{9}
\defres{cell:Cc-softbrain-constructed_dsp_literal:zv}{0}
\defres{cell:Cc-softbrain-constructed_int_apps:fbF}{0}
\defres{cell:Cc-softbrain-constructed_int_apps:fbG}{0}
\defres{cell:Cc-softbrain-constructed_int_apps:hi}{\ensuremath{0.0}}
\defres{cell:Cc-softbrain-constructed_int_apps:lo}{\ensuremath{0.0}}
\defres{cell:Cc-softbrain-constructed_int_apps:losses}{0}
\defres{cell:Cc-softbrain-constructed_int_apps:mean}{\ensuremath{0.0}}
\defres{cell:Cc-softbrain-constructed_int_apps:mean2}{\ensuremath{0.00}}
\defres{cell:Cc-softbrain-constructed_int_apps:padj}{1}
\defres{cell:Cc-softbrain-constructed_int_apps:ptost}{0}
\defres{cell:Cc-softbrain-constructed_int_apps:ties}{10}
\defres{cell:Cc-softbrain-constructed_int_apps:vcode}{equiv}
\defres{cell:Cc-softbrain-constructed_int_apps:verdict}{equivalent}
\defres{cell:Cc-softbrain-constructed_int_apps:wins}{0}
\defres{cell:Cc-softbrain-constructed_int_apps:zv}{1}
\defres{cell:Cc-softbrain-constructed_suiteb:fbF}{0}
\defres{cell:Cc-softbrain-constructed_suiteb:fbG}{0}
\defres{cell:Cc-softbrain-constructed_suiteb:hi}{\ensuremath{-0.2}}
\defres{cell:Cc-softbrain-constructed_suiteb:lo}{\ensuremath{-0.3}}
\defres{cell:Cc-softbrain-constructed_suiteb:losses}{0}
\defres{cell:Cc-softbrain-constructed_suiteb:mean}{\ensuremath{-0.3}}
\defres{cell:Cc-softbrain-constructed_suiteb:mean2}{\ensuremath{-0.29}}
\defres{cell:Cc-softbrain-constructed_suiteb:padj}{$1.1{\cdot}10^{-6}$}
\defres{cell:Cc-softbrain-constructed_suiteb:ptost}{$9.4{\cdot}10^{-11}$}
\defres{cell:Cc-softbrain-constructed_suiteb:ties}{0}
\defres{cell:Cc-softbrain-constructed_suiteb:vcode}{wbetter}
\defres{cell:Cc-softbrain-constructed_suiteb:verdict}{$\pm\delta$, better}
\defres{cell:Cc-softbrain-constructed_suiteb:wins}{10}
\defres{cell:Cc-softbrain-constructed_suiteb:zv}{0}

\defres{sec:adres-constructed_dsp_literal:interaction}{\ensuremath{-2.6}}
\defres{sec:adres-constructed_dsp_literal:rw_alpha}{\ensuremath{-0.3}}
\defres{sec:adres-constructed_dsp_literal:rw_cd}{\ensuremath{0.0}}
\defres{sec:adres-constructed_dsp_literal:rw_ilp}{\ensuremath{-2.9}}
\defres{sec:adres-constructed_int_apps:interaction}{\ensuremath{+6.5}}
\defres{sec:adres-constructed_int_apps:rw_alpha}{\ensuremath{-6.5}}
\defres{sec:adres-constructed_int_apps:rw_cd}{\ensuremath{0.0}}
\defres{sec:adres-constructed_int_apps:rw_ilp}{\ensuremath{0.0}}
\defres{sec:adres-constructed_suiteb:interaction}{\ensuremath{+9.8}}
\defres{sec:adres-constructed_suiteb:rw_alpha}{\ensuremath{-9.6}}
\defres{sec:adres-constructed_suiteb:rw_cd}{\ensuremath{+5.9}}
\defres{sec:adres-constructed_suiteb:rw_ilp}{\ensuremath{+0.2}}
\defres{sec:adres-s2_crypto:interaction}{\ensuremath{0.0}}
\defres{sec:adres-s2_crypto:rw_alpha}{\ensuremath{0.0}}
\defres{sec:adres-s2_crypto:rw_cd}{\ensuremath{0.0}}
\defres{sec:adres-s2_crypto:rw_ilp}{\ensuremath{0.0}}
\defres{sec:adres-s2_dsp_const:interaction}{\ensuremath{0.0}}
\defres{sec:adres-s2_dsp_const:rw_alpha}{\ensuremath{0.0}}
\defres{sec:adres-s2_dsp_const:rw_cd}{\ensuremath{0.0}}
\defres{sec:adres-s2_dsp_const:rw_ilp}{\ensuremath{0.0}}
\defres{sec:adres-s2_recur:interaction}{\ensuremath{0.0}}
\defres{sec:adres-s2_recur:rw_alpha}{\ensuremath{0.0}}
\defres{sec:adres-s2_recur:rw_cd}{\ensuremath{0.0}}
\defres{sec:adres-s2_recur:rw_ilp}{\ensuremath{0.0}}
\defres{sec:adres-s2_revamp_apps:interaction}{\ensuremath{0.0}}
\defres{sec:adres-s2_revamp_apps:rw_alpha}{\ensuremath{0.0}}
\defres{sec:adres-s2_revamp_apps:rw_cd}{\ensuremath{0.0}}
\defres{sec:adres-s2_revamp_apps:rw_ilp}{\ensuremath{0.0}}
\defres{sec:hycube-bzip2:interaction}{\ensuremath{-0.3}}
\defres{sec:hycube-bzip2:rw_alpha}{\ensuremath{0.0}}
\defres{sec:hycube-bzip2:rw_cd}{\ensuremath{-0.4}}
\defres{sec:hycube-bzip2:rw_ilp}{\ensuremath{-0.3}}
\defres{sec:hycube-constructed_int_apps:interaction}{\ensuremath{-0.1}}
\defres{sec:hycube-constructed_int_apps:rw_alpha}{\ensuremath{-0.6}}
\defres{sec:hycube-constructed_int_apps:rw_cd}{\ensuremath{-0.8}}
\defres{sec:hycube-constructed_int_apps:rw_ilp}{\ensuremath{-0.7}}
\defres{sec:hycube-constructed_suiteb:interaction}{\ensuremath{+2.2}}
\defres{sec:hycube-constructed_suiteb:rw_alpha}{\ensuremath{-2.2}}
\defres{sec:hycube-constructed_suiteb:rw_cd}{\ensuremath{+0.2}}
\defres{sec:hycube-constructed_suiteb:rw_ilp}{\ensuremath{0.0}}
\defres{sec:hycube-darknet_int:interaction}{\ensuremath{-0.3}}
\defres{sec:hycube-darknet_int:rw_alpha}{\ensuremath{0.0}}
\defres{sec:hycube-darknet_int:rw_cd}{\ensuremath{0.0}}
\defres{sec:hycube-darknet_int:rw_ilp}{\ensuremath{-0.3}}
\defres{sec:hycube-ffmpeg:interaction}{\ensuremath{+6.7}}
\defres{sec:hycube-ffmpeg:rw_alpha}{\ensuremath{0.0}}
\defres{sec:hycube-ffmpeg:rw_cd}{\ensuremath{+6.7}}
\defres{sec:hycube-ffmpeg:rw_ilp}{\ensuremath{+6.7}}
\defres{sec:hycube-freeimage:interaction}{\ensuremath{-0.6}}
\defres{sec:hycube-freeimage:rw_alpha}{\ensuremath{0.0}}
\defres{sec:hycube-freeimage:rw_cd}{\ensuremath{+0.3}}
\defres{sec:hycube-freeimage:rw_ilp}{\ensuremath{-0.6}}
\defres{sec:hycube-revamp5c:interaction}{\ensuremath{+3.3}}
\defres{sec:hycube-revamp5c:rw_alpha}{\ensuremath{-3.4}}
\defres{sec:hycube-revamp5c:rw_cd}{\ensuremath{-0.5}}
\defres{sec:hycube-revamp5c:rw_ilp}{\ensuremath{-0.1}}
\defres{sec:hycube-s2_crypto:interaction}{\ensuremath{-0.4}}
\defres{sec:hycube-s2_crypto:rw_alpha}{\ensuremath{0.0}}
\defres{sec:hycube-s2_crypto:rw_cd}{\ensuremath{0.0}}
\defres{sec:hycube-s2_crypto:rw_ilp}{\ensuremath{-0.4}}
\defres{sec:hycube-s2_dsp_const:interaction}{\ensuremath{+8.9}}
\defres{sec:hycube-s2_dsp_const:rw_alpha}{\ensuremath{-13.4}}
\defres{sec:hycube-s2_dsp_const:rw_cd}{\ensuremath{-4.7}}
\defres{sec:hycube-s2_dsp_const:rw_ilp}{\ensuremath{-4.6}}
\defres{sec:hycube-s2_recur:interaction}{\ensuremath{-0.2}}
\defres{sec:hycube-s2_recur:rw_alpha}{\ensuremath{0.0}}
\defres{sec:hycube-s2_recur:rw_cd}{\ensuremath{-0.1}}
\defres{sec:hycube-s2_recur:rw_ilp}{\ensuremath{-0.1}}
\defres{sec:hycube-s2_revamp_apps:interaction}{\ensuremath{+0.2}}
\defres{sec:hycube-s2_revamp_apps:rw_alpha}{\ensuremath{0.0}}
\defres{sec:hycube-s2_revamp_apps:rw_cd}{\ensuremath{-0.1}}
\defres{sec:hycube-s2_revamp_apps:rw_ilp}{\ensuremath{+0.2}}
\defres{sec:softbrain-constructed_dsp_literal:interaction}{\ensuremath{0.0}}
\defres{sec:softbrain-constructed_dsp_literal:rw_alpha}{\ensuremath{0.0}}
\defres{sec:softbrain-constructed_dsp_literal:rw_cd}{\ensuremath{-0.2}}
\defres{sec:softbrain-constructed_dsp_literal:rw_ilp}{\ensuremath{0.0}}
\defres{sec:softbrain-constructed_int_apps:interaction}{\ensuremath{+4.7}}
\defres{sec:softbrain-constructed_int_apps:rw_alpha}{\ensuremath{-4.7}}
\defres{sec:softbrain-constructed_int_apps:rw_cd}{\ensuremath{0.0}}
\defres{sec:softbrain-constructed_int_apps:rw_ilp}{\ensuremath{0.0}}
\defres{sec:softbrain-constructed_suiteb:interaction}{\ensuremath{0.0}}
\defres{sec:softbrain-constructed_suiteb:rw_alpha}{\ensuremath{0.0}}
\defres{sec:softbrain-constructed_suiteb:rw_cd}{\ensuremath{-0.3}}
\defres{sec:softbrain-constructed_suiteb:rw_ilp}{\ensuremath{0.0}}
\defres{sec:softbrain-s2_crypto:interaction}{\ensuremath{0.0}}
\defres{sec:softbrain-s2_crypto:rw_alpha}{\ensuremath{0.0}}
\defres{sec:softbrain-s2_crypto:rw_cd}{\ensuremath{0.0}}
\defres{sec:softbrain-s2_crypto:rw_ilp}{\ensuremath{0.0}}
\defres{sec:softbrain-s2_dsp_const:interaction}{\ensuremath{+0.3}}
\defres{sec:softbrain-s2_dsp_const:rw_alpha}{\ensuremath{-0.4}}
\defres{sec:softbrain-s2_dsp_const:rw_cd}{\ensuremath{+0.1}}
\defres{sec:softbrain-s2_dsp_const:rw_ilp}{\ensuremath{-0.1}}
\defres{sec:softbrain-s2_recur:interaction}{\ensuremath{0.0}}
\defres{sec:softbrain-s2_recur:rw_alpha}{\ensuremath{-1.5}}
\defres{sec:softbrain-s2_recur:rw_cd}{\ensuremath{0.0}}
\defres{sec:softbrain-s2_recur:rw_ilp}{\ensuremath{-1.5}}
\defres{sec:softbrain-s2_revamp_apps:interaction}{\ensuremath{-0.9}}
\defres{sec:softbrain-s2_revamp_apps:rw_alpha}{\ensuremath{+0.1}}
\defres{sec:softbrain-s2_revamp_apps:rw_cd}{\ensuremath{-2.7}}
\defres{sec:softbrain-s2_revamp_apps:rw_ilp}{\ensuremath{-0.7}}

\defres{rob:nchange}{16}
\defres{rob:nchange:adres}{3}
\defres{rob:nchange:con}{4}
\defres{rob:nchange:hycube}{13}
\defres{rob:nchange:lit}{12}
\defres{rob:nchange:model}{6}
\defres{rob:nchange:paper}{13}
\defres{rob:nchange:softbrain}{0}
\defres{rob:nsignrev}{1}
\defres{rob:nsignrev:AB}{0}
\defres{rob:ntotal}{100}

\defres{val:adres:model:A}{0.2}
\defres{val:adres:model:A:d2}{0.17}
\defres{val:adres:model:A:max}{0.9}
\defres{val:adres:model:J}{4.2}
\defres{val:adres:model:J:d2}{4.15}
\defres{val:adres:model:J:max}{9.0}
\defres{val:adres:model:P}{9.5}
\defres{val:adres:model:P:d2}{9.55}
\defres{val:adres:model:P:max}{19.6}
\defres{val:adres:n}{25}
\defres{val:adres:paper:A}{27.6}
\defres{val:adres:paper:A:d2}{27.59}
\defres{val:adres:paper:A:max}{62.5}
\defres{val:adres:paper:J}{35.8}
\defres{val:adres:paper:J:d2}{35.79}
\defres{val:adres:paper:J:max}{83.0}
\defres{val:adres:paper:P}{47.8}
\defres{val:adres:paper:P:d2}{47.80}
\defres{val:adres:paper:P:max}{112.0}
\defres{val:all:model:A}{0.5}
\defres{val:all:model:A:d2}{0.49}
\defres{val:all:model:A:max}{1.5}
\defres{val:all:model:J}{3.7}
\defres{val:all:model:J:d2}{3.72}
\defres{val:all:model:J:max}{11.2}
\defres{val:all:model:P}{8.0}
\defres{val:all:model:P:d2}{8.01}
\defres{val:all:model:P:max}{26.0}
\defres{val:all:n}{183}
\defres{val:all:paper:A}{16.8}
\defres{val:all:paper:A:d2}{16.83}
\defres{val:all:paper:A:max}{62.5}
\defres{val:all:paper:J}{29.0}
\defres{val:all:paper:J:d2}{29.00}
\defres{val:all:paper:J:max}{83.0}
\defres{val:all:paper:P}{47.3}
\defres{val:all:paper:P:d2}{47.30}
\defres{val:all:paper:P:max}{138.5}
\defres{val:hycube:model:A}{0.5}
\defres{val:hycube:model:A:d2}{0.50}
\defres{val:hycube:model:A:max}{1.4}
\defres{val:hycube:model:J}{1.2}
\defres{val:hycube:model:J:d2}{1.19}
\defres{val:hycube:model:J:max}{6.8}
\defres{val:hycube:model:P}{1.9}
\defres{val:hycube:model:P:d2}{1.95}
\defres{val:hycube:model:P:max}{13.1}
\defres{val:hycube:n}{108}
\defres{val:hycube:paper:A}{14.6}
\defres{val:hycube:paper:A:d2}{14.64}
\defres{val:hycube:paper:A:max}{26.8}
\defres{val:hycube:paper:J}{17.7}
\defres{val:hycube:paper:J:d2}{17.73}
\defres{val:hycube:paper:J:max}{35.4}
\defres{val:hycube:paper:P}{23.4}
\defres{val:hycube:paper:P:d2}{23.40}
\defres{val:hycube:paper:P:max}{45.5}
\defres{val:ndesigns}{183}
\defres{val:sign:agree}{976}
\defres{val:sign:n}{1000}
\defres{val:sign:pct}{97.6}
\defres{val:softbrain:model:A}{0.6}
\defres{val:softbrain:model:A:d2}{0.63}
\defres{val:softbrain:model:A:max}{1.5}
\defres{val:softbrain:model:J}{9.0}
\defres{val:softbrain:model:J:d2}{8.96}
\defres{val:softbrain:model:J:max}{11.2}
\defres{val:softbrain:model:P}{20.3}
\defres{val:softbrain:model:P:d2}{20.34}
\defres{val:softbrain:model:P:max}{26.0}
\defres{val:softbrain:n}{50}
\defres{val:softbrain:paper:A}{16.2}
\defres{val:softbrain:paper:A:d2}{16.19}
\defres{val:softbrain:paper:A:max}{24.6}
\defres{val:softbrain:paper:J}{49.9}
\defres{val:softbrain:paper:J:d2}{49.92}
\defres{val:softbrain:paper:J:max}{70.5}
\defres{val:softbrain:paper:P}{98.7}
\defres{val:softbrain:paper:P:d2}{98.69}
\defres{val:softbrain:paper:P:max}{138.5}
\defres{val:tau}{0.865}
\defres{val:tau:adres}{0.970}
\defres{val:tau:hycube}{0.816}
\defres{val:tau:ncells}{21}
\defres{val:tau:softbrain}{0.897}

\defres{e3:adres:cd:kernel}{89}
\defres{e3:adres:cd:suite}{53}
\defres{e3:adres:homo-revamp-seqrevamp:kernel:max}{93}
\defres{e3:adres:homo-revamp-seqrevamp:kernel:min}{84}
\defres{e3:adres:homo-revamp-seqrevamp:kernel:range}{84--93}
\defres{e3:adres:homo-revamp-seqrevamp:suite:max}{67}
\defres{e3:adres:homo-revamp-seqrevamp:suite:min}{43}
\defres{e3:adres:homo-revamp-seqrevamp:suite:range}{43--67}
\defres{e3:adres:homo-revamp:kernel:max}{93}
\defres{e3:adres:homo-revamp:kernel:min}{90}
\defres{e3:adres:homo-revamp:kernel:range}{90--93}
\defres{e3:adres:homo-revamp:suite:max}{67}
\defres{e3:adres:homo-revamp:suite:min}{54}
\defres{e3:adres:homo-revamp:suite:range}{54--67}
\defres{e3:adres:homo:kernel}{93}
\defres{e3:adres:homo:suite}{67}
\defres{e3:adres:hwopt:kernel}{90}
\defres{e3:adres:hwopt:suite}{54}
\defres{e3:adres:ilp:kernel:max}{90}
\defres{e3:adres:ilp:kernel:min}{86}
\defres{e3:adres:ilp:kernel:range}{86--90}
\defres{e3:adres:ilp:suite:max}{54}
\defres{e3:adres:ilp:suite:min}{47}
\defres{e3:adres:ilp:suite:range}{47--54}
\defres{e3:adres:ncells}{7}
\defres{e3:adres:revamp:kernel}{90}
\defres{e3:adres:revamp:suite}{54}
\defres{e3:adres:seqp:kernel}{86}
\defres{e3:adres:seqp:suite}{47}
\defres{e3:adres:seqrevamp:kernel}{84}
\defres{e3:adres:seqrevamp:suite}{43}
\defres{e3:hycube:cd:kernel}{85}
\defres{e3:hycube:cd:suite}{15}
\defres{e3:hycube:homo-revamp-seqrevamp:kernel:max}{97}
\defres{e3:hycube:homo-revamp-seqrevamp:kernel:min}{93}
\defres{e3:hycube:homo-revamp-seqrevamp:kernel:range}{93--97}
\defres{e3:hycube:homo-revamp-seqrevamp:suite:max}{75}
\defres{e3:hycube:homo-revamp-seqrevamp:suite:min}{54}
\defres{e3:hycube:homo-revamp-seqrevamp:suite:range}{54--75}
\defres{e3:hycube:homo-revamp:kernel:max}{97}
\defres{e3:hycube:homo-revamp:kernel:min}{95}
\defres{e3:hycube:homo-revamp:kernel:range}{95--97}
\defres{e3:hycube:homo-revamp:suite:max}{75}
\defres{e3:hycube:homo-revamp:suite:min}{63}
\defres{e3:hycube:homo-revamp:suite:range}{63--75}
\defres{e3:hycube:homo:kernel}{97}
\defres{e3:hycube:homo:suite}{75}
\defres{e3:hycube:hwopt:kernel}{85}
\defres{e3:hycube:hwopt:suite}{21}
\defres{e3:hycube:ilp:kernel:max}{85}
\defres{e3:hycube:ilp:kernel:min}{85}
\defres{e3:hycube:ilp:kernel:range}{85}
\defres{e3:hycube:ilp:suite:max}{26}
\defres{e3:hycube:ilp:suite:min}{15}
\defres{e3:hycube:ilp:suite:range}{15--26}
\defres{e3:hycube:ncells}{11}
\defres{e3:hycube:revamp:kernel}{95}
\defres{e3:hycube:revamp:suite}{63}
\defres{e3:hycube:seqp:kernel}{85}
\defres{e3:hycube:seqp:suite}{26}
\defres{e3:hycube:seqrevamp:kernel}{93}
\defres{e3:hycube:seqrevamp:suite}{54}
\defres{e3:softbrain:cd:kernel}{90}
\defres{e3:softbrain:cd:suite}{49}
\defres{e3:softbrain:homo-revamp-seqrevamp:kernel:max}{98}
\defres{e3:softbrain:homo-revamp-seqrevamp:kernel:min}{98}
\defres{e3:softbrain:homo-revamp-seqrevamp:kernel:range}{98}
\defres{e3:softbrain:homo-revamp-seqrevamp:suite:max}{89}
\defres{e3:softbrain:homo-revamp-seqrevamp:suite:min}{83}
\defres{e3:softbrain:homo-revamp-seqrevamp:suite:range}{83--89}
\defres{e3:softbrain:homo-revamp:kernel:max}{98}
\defres{e3:softbrain:homo-revamp:kernel:min}{98}
\defres{e3:softbrain:homo-revamp:kernel:range}{98}
\defres{e3:softbrain:homo-revamp:suite:max}{89}
\defres{e3:softbrain:homo-revamp:suite:min}{84}
\defres{e3:softbrain:homo-revamp:suite:range}{84--89}
\defres{e3:softbrain:homo:kernel}{98}
\defres{e3:softbrain:homo:suite}{89}
\defres{e3:softbrain:hwopt:kernel}{92}
\defres{e3:softbrain:hwopt:suite}{56}
\defres{e3:softbrain:ilp:kernel:max}{92}
\defres{e3:softbrain:ilp:kernel:min}{90}
\defres{e3:softbrain:ilp:kernel:range}{90--92}
\defres{e3:softbrain:ilp:suite:max}{56}
\defres{e3:softbrain:ilp:suite:min}{49}
\defres{e3:softbrain:ilp:suite:range}{49--56}
\defres{e3:softbrain:ncells}{7}
\defres{e3:softbrain:revamp:kernel}{98}
\defres{e3:softbrain:revamp:suite}{84}
\defres{e3:softbrain:seqp:kernel}{91}
\defres{e3:softbrain:seqp:suite}{54}
\defres{e3:softbrain:seqrevamp:kernel}{98}
\defres{e3:softbrain:seqrevamp:suite}{83}
\defres{e3r0:adres:cd:kernel}{89}
\defres{e3r0:adres:cd:suite}{53}
\defres{e3r0:adres:homo-revamp-seqrevamp:kernel:max}{93}
\defres{e3r0:adres:homo-revamp-seqrevamp:kernel:min}{86}
\defres{e3r0:adres:homo-revamp-seqrevamp:kernel:range}{86--93}
\defres{e3r0:adres:homo-revamp-seqrevamp:suite:max}{67}
\defres{e3r0:adres:homo-revamp-seqrevamp:suite:min}{44}
\defres{e3r0:adres:homo-revamp-seqrevamp:suite:range}{44--67}
\defres{e3r0:adres:homo-revamp:kernel:max}{93}
\defres{e3r0:adres:homo-revamp:kernel:min}{90}
\defres{e3r0:adres:homo-revamp:kernel:range}{90--93}
\defres{e3r0:adres:homo-revamp:suite:max}{67}
\defres{e3r0:adres:homo-revamp:suite:min}{54}
\defres{e3r0:adres:homo-revamp:suite:range}{54--67}
\defres{e3r0:adres:homo:kernel}{93}
\defres{e3r0:adres:homo:suite}{67}
\defres{e3r0:adres:hwopt:kernel}{91}
\defres{e3r0:adres:hwopt:suite}{54}
\defres{e3r0:adres:ilp:kernel:max}{91}
\defres{e3r0:adres:ilp:kernel:min}{89}
\defres{e3r0:adres:ilp:kernel:range}{89--91}
\defres{e3r0:adres:ilp:suite:max}{54}
\defres{e3r0:adres:ilp:suite:min}{53}
\defres{e3r0:adres:ilp:suite:range}{53--54}
\defres{e3r0:adres:revamp:kernel}{90}
\defres{e3r0:adres:revamp:suite}{54}
\defres{e3r0:adres:seqp:kernel}{89}
\defres{e3r0:adres:seqp:suite}{53}
\defres{e3r0:adres:seqrevamp:kernel}{86}
\defres{e3r0:adres:seqrevamp:suite}{44}
\defres{e3r0:hycube:cd:kernel}{86}
\defres{e3r0:hycube:cd:suite}{25}
\defres{e3r0:hycube:homo-revamp-seqrevamp:kernel:max}{97}
\defres{e3r0:hycube:homo-revamp-seqrevamp:kernel:min}{94}
\defres{e3r0:hycube:homo-revamp-seqrevamp:kernel:range}{94--97}
\defres{e3r0:hycube:homo-revamp-seqrevamp:suite:max}{75}
\defres{e3r0:hycube:homo-revamp-seqrevamp:suite:min}{64}
\defres{e3r0:hycube:homo-revamp-seqrevamp:suite:range}{64--75}
\defres{e3r0:hycube:homo-revamp:kernel:max}{97}
\defres{e3r0:hycube:homo-revamp:kernel:min}{97}
\defres{e3r0:hycube:homo-revamp:kernel:range}{97}
\defres{e3r0:hycube:homo-revamp:suite:max}{75}
\defres{e3r0:hycube:homo-revamp:suite:min}{74}
\defres{e3r0:hycube:homo-revamp:suite:range}{74--75}
\defres{e3r0:hycube:homo:kernel}{97}
\defres{e3r0:hycube:homo:suite}{75}
\defres{e3r0:hycube:hwopt:kernel}{85}
\defres{e3r0:hycube:hwopt:suite}{23}
\defres{e3r0:hycube:ilp:kernel:max}{86}
\defres{e3r0:hycube:ilp:kernel:min}{85}
\defres{e3r0:hycube:ilp:kernel:range}{85--86}
\defres{e3r0:hycube:ilp:suite:max}{26}
\defres{e3r0:hycube:ilp:suite:min}{23}
\defres{e3r0:hycube:ilp:suite:range}{23--26}
\defres{e3r0:hycube:revamp:kernel}{97}
\defres{e3r0:hycube:revamp:suite}{74}
\defres{e3r0:hycube:seqp:kernel}{86}
\defres{e3r0:hycube:seqp:suite}{26}
\defres{e3r0:hycube:seqrevamp:kernel}{94}
\defres{e3r0:hycube:seqrevamp:suite}{64}
\defres{e3r0:softbrain:cd:kernel}{89}
\defres{e3r0:softbrain:cd:suite}{51}
\defres{e3r0:softbrain:homo-revamp-seqrevamp:kernel:max}{98}
\defres{e3r0:softbrain:homo-revamp-seqrevamp:kernel:min}{98}
\defres{e3r0:softbrain:homo-revamp-seqrevamp:kernel:range}{98}
\defres{e3r0:softbrain:homo-revamp-seqrevamp:suite:max}{89}
\defres{e3r0:softbrain:homo-revamp-seqrevamp:suite:min}{83}
\defres{e3r0:softbrain:homo-revamp-seqrevamp:suite:range}{83--89}
\defres{e3r0:softbrain:homo-revamp:kernel:max}{98}
\defres{e3r0:softbrain:homo-revamp:kernel:min}{98}
\defres{e3r0:softbrain:homo-revamp:kernel:range}{98}
\defres{e3r0:softbrain:homo-revamp:suite:max}{89}
\defres{e3r0:softbrain:homo-revamp:suite:min}{84}
\defres{e3r0:softbrain:homo-revamp:suite:range}{84--89}
\defres{e3r0:softbrain:homo:kernel}{98}
\defres{e3r0:softbrain:homo:suite}{89}
\defres{e3r0:softbrain:hwopt:kernel}{91}
\defres{e3r0:softbrain:hwopt:suite}{54}
\defres{e3r0:softbrain:ilp:kernel:max}{91}
\defres{e3r0:softbrain:ilp:kernel:min}{89}
\defres{e3r0:softbrain:ilp:kernel:range}{89--91}
\defres{e3r0:softbrain:ilp:suite:max}{54}
\defres{e3r0:softbrain:ilp:suite:min}{51}
\defres{e3r0:softbrain:ilp:suite:range}{51--54}
\defres{e3r0:softbrain:revamp:kernel}{98}
\defres{e3r0:softbrain:revamp:suite}{84}
\defres{e3r0:softbrain:seqp:kernel}{91}
\defres{e3r0:softbrain:seqp:suite}{54}
\defres{e3r0:softbrain:seqrevamp:kernel}{98}
\defres{e3r0:softbrain:seqrevamp:suite}{83}

\defres{tim:A-adres:dwns}{n/a}
\defres{tim:A-adres:dwns:all}{\ensuremath{+0.28}}
\defres{tim:A-adres:n}{0}
\defres{tim:A-hycube:dwns}{\ensuremath{+0.23}}
\defres{tim:A-hycube:dwns:all}{\ensuremath{+0.18}}
\defres{tim:A-hycube:n}{84}
\defres{tim:A-hycube:nlosemeet}{0}
\defres{tim:A-hycube:nwinmeet}{0}
\defres{tim:A-softbrain:dwns}{\ensuremath{-0.06}}
\defres{tim:A-softbrain:dwns:all}{\ensuremath{-0.09}}
\defres{tim:A-softbrain:n}{30}
\defres{tim:A-softbrain:nlosemeet}{30}
\defres{tim:A-softbrain:nwinmeet}{30}
\defres{tim:Ac-adres:dwns}{\ensuremath{+0.28}}
\defres{tim:Ac-adres:n}{10}
\defres{tim:Ac-adres:nlosemeet}{10}
\defres{tim:Ac-adres:nwinmeet}{10}
\defres{tim:Ac-hycube:dwns}{\ensuremath{-0.01}}
\defres{tim:Ac-hycube:n}{20}
\defres{tim:Ac-hycube:nlosemeet}{0}
\defres{tim:Ac-hycube:nwinmeet}{0}
\defres{tim:Ac-softbrain:dwns}{\ensuremath{-0.12}}
\defres{tim:Ac-softbrain:n}{30}
\defres{tim:Ac-softbrain:nlosemeet}{30}
\defres{tim:Ac-softbrain:nwinmeet}{30}
\defres{tim:B1-adres:dwns}{n/a}
\defres{tim:B1-adres:dwns:all}{\ensuremath{+0.16}}
\defres{tim:B1-adres:n}{0}
\defres{tim:B1-hycube:dwns}{\ensuremath{+0.22}}
\defres{tim:B1-hycube:dwns:all}{\ensuremath{+0.18}}
\defres{tim:B1-hycube:n}{75}
\defres{tim:B1-hycube:nlosemeet}{0}
\defres{tim:B1-hycube:nwinmeet}{0}
\defres{tim:B1-softbrain:dwns}{\ensuremath{-0.07}}
\defres{tim:B1-softbrain:dwns:all}{\ensuremath{-0.12}}
\defres{tim:B1-softbrain:n}{30}
\defres{tim:B1-softbrain:nlosemeet}{30}
\defres{tim:B1-softbrain:nwinmeet}{30}
\defres{tim:B1c-adres:dwns}{\ensuremath{+0.16}}
\defres{tim:B1c-adres:n}{15}
\defres{tim:B1c-adres:nlosemeet}{15}
\defres{tim:B1c-adres:nwinmeet}{15}
\defres{tim:B1c-hycube:dwns}{\ensuremath{0.00}}
\defres{tim:B1c-hycube:n}{20}
\defres{tim:B1c-hycube:nlosemeet}{0}
\defres{tim:B1c-hycube:nwinmeet}{0}
\defres{tim:B1c-softbrain:dwns}{\ensuremath{-0.17}}
\defres{tim:B1c-softbrain:n}{30}
\defres{tim:B1c-softbrain:nlosemeet}{30}
\defres{tim:B1c-softbrain:nwinmeet}{30}
\defres{tim:B2-adres:dwns}{n/a}
\defres{tim:B2-adres:dwns:all}{\ensuremath{+0.24}}
\defres{tim:B2-adres:n}{0}
\defres{tim:B2-hycube:dwns}{\ensuremath{+0.14}}
\defres{tim:B2-hycube:dwns:all}{\ensuremath{+0.11}}
\defres{tim:B2-hycube:n}{75}
\defres{tim:B2-hycube:nlosemeet}{0}
\defres{tim:B2-hycube:nwinmeet}{0}
\defres{tim:B2-softbrain:dwns}{\ensuremath{-0.13}}
\defres{tim:B2-softbrain:dwns:all}{\ensuremath{-0.18}}
\defres{tim:B2-softbrain:n}{31}
\defres{tim:B2-softbrain:nlosemeet}{31}
\defres{tim:B2-softbrain:nwinmeet}{31}
\defres{tim:B2c-adres:dwns}{\ensuremath{+0.24}}
\defres{tim:B2c-adres:n}{14}
\defres{tim:B2c-adres:nlosemeet}{14}
\defres{tim:B2c-adres:nwinmeet}{14}
\defres{tim:B2c-hycube:dwns}{\ensuremath{0.00}}
\defres{tim:B2c-hycube:n}{20}
\defres{tim:B2c-hycube:nlosemeet}{0}
\defres{tim:B2c-hycube:nwinmeet}{0}
\defres{tim:B2c-softbrain:dwns}{\ensuremath{-0.23}}
\defres{tim:B2c-softbrain:n}{30}
\defres{tim:B2c-softbrain:nlosemeet}{30}
\defres{tim:B2c-softbrain:nwinmeet}{30}
\defres{tim:C-adres:dwns}{n/a}
\defres{tim:C-adres:dwns:all}{\ensuremath{+0.11}}
\defres{tim:C-adres:n}{0}
\defres{tim:C-hycube:dwns}{\ensuremath{+0.07}}
\defres{tim:C-hycube:dwns:all}{\ensuremath{+0.06}}
\defres{tim:C-hycube:n}{64}
\defres{tim:C-hycube:nlosemeet}{0}
\defres{tim:C-hycube:nwinmeet}{0}
\defres{tim:C-softbrain:dwns}{\ensuremath{-0.02}}
\defres{tim:C-softbrain:dwns:all}{\ensuremath{-0.05}}
\defres{tim:C-softbrain:n}{21}
\defres{tim:C-softbrain:nlosemeet}{21}
\defres{tim:C-softbrain:nwinmeet}{21}
\defres{tim:Cc-adres:dwns}{\ensuremath{+0.11}}
\defres{tim:Cc-adres:n}{10}
\defres{tim:Cc-adres:nlosemeet}{10}
\defres{tim:Cc-adres:nwinmeet}{10}
\defres{tim:Cc-hycube:dwns}{\ensuremath{-0.02}}
\defres{tim:Cc-hycube:n}{10}
\defres{tim:Cc-hycube:nlosemeet}{0}
\defres{tim:Cc-hycube:nwinmeet}{0}
\defres{tim:Cc-softbrain:dwns}{\ensuremath{-0.09}}
\defres{tim:Cc-softbrain:n}{19}
\defres{tim:Cc-softbrain:nlosemeet}{19}
\defres{tim:Cc-softbrain:nwinmeet}{19}
\defres{tim:adres:n}{420}
\defres{tim:adres:nmeet}{420}
\defres{tim:adres:wns:max}{\ensuremath{+5.20}}
\defres{tim:adres:wns:median}{\ensuremath{+4.90}}
\defres{tim:adres:wns:min}{\ensuremath{+4.69}}
\defres{tim:hycube:n}{660}
\defres{tim:hycube:nmeet}{0}
\defres{tim:hycube:wns:max}{\ensuremath{-2.44}}
\defres{tim:hycube:wns:median}{\ensuremath{-3.90}}
\defres{tim:hycube:wns:min}{\ensuremath{-4.88}}
\defres{tim:softbrain:n}{420}
\defres{tim:softbrain:nmeet}{420}
\defres{tim:softbrain:wns:max}{\ensuremath{+7.33}}
\defres{tim:softbrain:wns:median}{\ensuremath{+7.21}}
\defres{tim:softbrain:wns:min}{\ensuremath{+6.88}}

\defres{des1:adres-constructed_dsp_literal:cd:A}{0.424}
\defres{des1:adres-constructed_dsp_literal:cd:Arel}{0.985}
\defres{des1:adres-constructed_dsp_literal:cd:J}{0.970}
\defres{des1:adres-constructed_dsp_literal:cd:P}{119.0}
\defres{des1:adres-constructed_dsp_literal:cd:Prel}{0.954}
\defres{des1:adres-constructed_dsp_literal:cd:WNS}{\ensuremath{+4.90}}
\defres{des1:adres-constructed_dsp_literal:cd:knob}{rf}
\defres{des1:adres-constructed_dsp_literal:cd:mem}{8}
\defres{des1:adres-constructed_dsp_literal:cd:units}{16/16/16/16}
\defres{des1:adres-constructed_dsp_literal:homo:A}{0.424}
\defres{des1:adres-constructed_dsp_literal:homo:Arel}{0.985}
\defres{des1:adres-constructed_dsp_literal:homo:J}{0.970}
\defres{des1:adres-constructed_dsp_literal:homo:P}{119.0}
\defres{des1:adres-constructed_dsp_literal:homo:Prel}{0.954}
\defres{des1:adres-constructed_dsp_literal:homo:WNS}{\ensuremath{+4.90}}
\defres{des1:adres-constructed_dsp_literal:homo:knob}{rf}
\defres{des1:adres-constructed_dsp_literal:homo:mem}{8}
\defres{des1:adres-constructed_dsp_literal:homo:units}{16/16/16/16}
\defres{des1:adres-constructed_dsp_literal:hwopt:A}{0.424}
\defres{des1:adres-constructed_dsp_literal:hwopt:Arel}{0.985}
\defres{des1:adres-constructed_dsp_literal:hwopt:J}{0.970}
\defres{des1:adres-constructed_dsp_literal:hwopt:P}{119.0}
\defres{des1:adres-constructed_dsp_literal:hwopt:Prel}{0.954}
\defres{des1:adres-constructed_dsp_literal:hwopt:WNS}{\ensuremath{+4.90}}
\defres{des1:adres-constructed_dsp_literal:hwopt:knob}{rf}
\defres{des1:adres-constructed_dsp_literal:hwopt:mem}{8}
\defres{des1:adres-constructed_dsp_literal:hwopt:units}{16/16/16/16}
\defres{des1:adres-constructed_dsp_literal:revamp:A}{0.424}
\defres{des1:adres-constructed_dsp_literal:revamp:Arel}{0.985}
\defres{des1:adres-constructed_dsp_literal:revamp:J}{0.970}
\defres{des1:adres-constructed_dsp_literal:revamp:P}{119.0}
\defres{des1:adres-constructed_dsp_literal:revamp:Prel}{0.954}
\defres{des1:adres-constructed_dsp_literal:revamp:WNS}{\ensuremath{+4.90}}
\defres{des1:adres-constructed_dsp_literal:revamp:knob}{rf}
\defres{des1:adres-constructed_dsp_literal:revamp:mem}{8}
\defres{des1:adres-constructed_dsp_literal:revamp:units}{16/16/16/16}
\defres{des1:adres-constructed_dsp_literal:seqp:A}{0.339}
\defres{des1:adres-constructed_dsp_literal:seqp:Arel}{0.788}
\defres{des1:adres-constructed_dsp_literal:seqp:J}{0.705}
\defres{des1:adres-constructed_dsp_literal:seqp:P}{77.6}
\defres{des1:adres-constructed_dsp_literal:seqp:Prel}{0.622}
\defres{des1:adres-constructed_dsp_literal:seqp:WNS}{\ensuremath{+4.97}}
\defres{des1:adres-constructed_dsp_literal:seqp:knob}{rf}
\defres{des1:adres-constructed_dsp_literal:seqp:mem}{8}
\defres{des1:adres-constructed_dsp_literal:seqp:units}{12/1/2/2}
\defres{des1:adres-constructed_dsp_literal:seqrevamp:A}{0.424}
\defres{des1:adres-constructed_dsp_literal:seqrevamp:Arel}{0.985}
\defres{des1:adres-constructed_dsp_literal:seqrevamp:J}{0.970}
\defres{des1:adres-constructed_dsp_literal:seqrevamp:P}{119.0}
\defres{des1:adres-constructed_dsp_literal:seqrevamp:Prel}{0.954}
\defres{des1:adres-constructed_dsp_literal:seqrevamp:WNS}{\ensuremath{+4.90}}
\defres{des1:adres-constructed_dsp_literal:seqrevamp:knob}{rf}
\defres{des1:adres-constructed_dsp_literal:seqrevamp:mem}{8}
\defres{des1:adres-constructed_dsp_literal:seqrevamp:units}{16/16/16/16}
\defres{des1:adres-constructed_int_apps:cd:A}{0.225}
\defres{des1:adres-constructed_int_apps:cd:Arel}{0.523}
\defres{des1:adres-constructed_int_apps:cd:J}{0.469}
\defres{des1:adres-constructed_int_apps:cd:P}{51.9}
\defres{des1:adres-constructed_int_apps:cd:Prel}{0.416}
\defres{des1:adres-constructed_int_apps:cd:WNS}{\ensuremath{+4.69}}
\defres{des1:adres-constructed_int_apps:cd:knob}{config_rf}
\defres{des1:adres-constructed_int_apps:cd:mem}{8}
\defres{des1:adres-constructed_int_apps:cd:units}{16/16/16/16}
\defres{des1:adres-constructed_int_apps:homo:A}{0.225}
\defres{des1:adres-constructed_int_apps:homo:Arel}{0.523}
\defres{des1:adres-constructed_int_apps:homo:J}{0.469}
\defres{des1:adres-constructed_int_apps:homo:P}{51.9}
\defres{des1:adres-constructed_int_apps:homo:Prel}{0.416}
\defres{des1:adres-constructed_int_apps:homo:WNS}{\ensuremath{+4.69}}
\defres{des1:adres-constructed_int_apps:homo:knob}{config_rf}
\defres{des1:adres-constructed_int_apps:homo:mem}{8}
\defres{des1:adres-constructed_int_apps:homo:units}{16/16/16/16}
\defres{des1:adres-constructed_int_apps:hwopt:A}{0.225}
\defres{des1:adres-constructed_int_apps:hwopt:Arel}{0.523}
\defres{des1:adres-constructed_int_apps:hwopt:J}{0.469}
\defres{des1:adres-constructed_int_apps:hwopt:P}{51.9}
\defres{des1:adres-constructed_int_apps:hwopt:Prel}{0.416}
\defres{des1:adres-constructed_int_apps:hwopt:WNS}{\ensuremath{+4.69}}
\defres{des1:adres-constructed_int_apps:hwopt:knob}{config_rf}
\defres{des1:adres-constructed_int_apps:hwopt:mem}{8}
\defres{des1:adres-constructed_int_apps:hwopt:units}{16/16/16/16}
\defres{des1:adres-constructed_int_apps:revamp:A}{0.225}
\defres{des1:adres-constructed_int_apps:revamp:Arel}{0.523}
\defres{des1:adres-constructed_int_apps:revamp:J}{0.469}
\defres{des1:adres-constructed_int_apps:revamp:P}{51.9}
\defres{des1:adres-constructed_int_apps:revamp:Prel}{0.416}
\defres{des1:adres-constructed_int_apps:revamp:WNS}{\ensuremath{+4.69}}
\defres{des1:adres-constructed_int_apps:revamp:knob}{config_rf}
\defres{des1:adres-constructed_int_apps:revamp:mem}{8}
\defres{des1:adres-constructed_int_apps:revamp:units}{16/16/16/16}
\defres{des1:adres-constructed_int_apps:seqp:A}{0.225}
\defres{des1:adres-constructed_int_apps:seqp:Arel}{0.523}
\defres{des1:adres-constructed_int_apps:seqp:J}{0.469}
\defres{des1:adres-constructed_int_apps:seqp:P}{51.9}
\defres{des1:adres-constructed_int_apps:seqp:Prel}{0.416}
\defres{des1:adres-constructed_int_apps:seqp:WNS}{\ensuremath{+4.69}}
\defres{des1:adres-constructed_int_apps:seqp:knob}{config_rf}
\defres{des1:adres-constructed_int_apps:seqp:mem}{8}
\defres{des1:adres-constructed_int_apps:seqp:units}{16/16/16/16}
\defres{des1:adres-constructed_int_apps:seqrevamp:A}{0.155}
\defres{des1:adres-constructed_int_apps:seqrevamp:Arel}{0.361}
\defres{des1:adres-constructed_int_apps:seqrevamp:J}{0.308}
\defres{des1:adres-constructed_int_apps:seqrevamp:P}{31.7}
\defres{des1:adres-constructed_int_apps:seqrevamp:Prel}{0.254}
\defres{des1:adres-constructed_int_apps:seqrevamp:WNS}{\ensuremath{+5.20}}
\defres{des1:adres-constructed_int_apps:seqrevamp:knob}{config_rf}
\defres{des1:adres-constructed_int_apps:seqrevamp:mem}{8}
\defres{des1:adres-constructed_int_apps:seqrevamp:units}{16/2/1/5}
\defres{des1:adres-constructed_suiteb:cd:A}{0.143}
\defres{des1:adres-constructed_suiteb:cd:Arel}{0.331}
\defres{des1:adres-constructed_suiteb:cd:J}{0.282}
\defres{des1:adres-constructed_suiteb:cd:P}{29.1}
\defres{des1:adres-constructed_suiteb:cd:Prel}{0.233}
\defres{des1:adres-constructed_suiteb:cd:WNS}{\ensuremath{+5.13}}
\defres{des1:adres-constructed_suiteb:cd:knob}{config_rf}
\defres{des1:adres-constructed_suiteb:cd:mem}{8}
\defres{des1:adres-constructed_suiteb:cd:units}{11/2/1/2}
\defres{des1:adres-constructed_suiteb:homo:A}{0.225}
\defres{des1:adres-constructed_suiteb:homo:Arel}{0.523}
\defres{des1:adres-constructed_suiteb:homo:J}{0.469}
\defres{des1:adres-constructed_suiteb:homo:P}{51.9}
\defres{des1:adres-constructed_suiteb:homo:Prel}{0.416}
\defres{des1:adres-constructed_suiteb:homo:WNS}{\ensuremath{+4.69}}
\defres{des1:adres-constructed_suiteb:homo:knob}{config_rf}
\defres{des1:adres-constructed_suiteb:homo:mem}{8}
\defres{des1:adres-constructed_suiteb:homo:units}{16/16/16/16}
\defres{des1:adres-constructed_suiteb:hwopt:A}{0.143}
\defres{des1:adres-constructed_suiteb:hwopt:Arel}{0.333}
\defres{des1:adres-constructed_suiteb:hwopt:J}{0.283}
\defres{des1:adres-constructed_suiteb:hwopt:P}{29.1}
\defres{des1:adres-constructed_suiteb:hwopt:Prel}{0.233}
\defres{des1:adres-constructed_suiteb:hwopt:WNS}{\ensuremath{+4.99}}
\defres{des1:adres-constructed_suiteb:hwopt:knob}{config_rf}
\defres{des1:adres-constructed_suiteb:hwopt:mem}{8}
\defres{des1:adres-constructed_suiteb:hwopt:units}{11/1/2/2}
\defres{des1:adres-constructed_suiteb:revamp:A}{0.158}
\defres{des1:adres-constructed_suiteb:revamp:Arel}{0.368}
\defres{des1:adres-constructed_suiteb:revamp:J}{0.315}
\defres{des1:adres-constructed_suiteb:revamp:P}{32.8}
\defres{des1:adres-constructed_suiteb:revamp:Prel}{0.263}
\defres{des1:adres-constructed_suiteb:revamp:WNS}{\ensuremath{+4.88}}
\defres{des1:adres-constructed_suiteb:revamp:knob}{config_rf}
\defres{des1:adres-constructed_suiteb:revamp:mem}{8}
\defres{des1:adres-constructed_suiteb:revamp:units}{16/2/3/5}
\defres{des1:adres-constructed_suiteb:seqp:A}{0.143}
\defres{des1:adres-constructed_suiteb:seqp:Arel}{0.333}
\defres{des1:adres-constructed_suiteb:seqp:J}{0.283}
\defres{des1:adres-constructed_suiteb:seqp:P}{29.1}
\defres{des1:adres-constructed_suiteb:seqp:Prel}{0.233}
\defres{des1:adres-constructed_suiteb:seqp:WNS}{\ensuremath{+4.99}}
\defres{des1:adres-constructed_suiteb:seqp:knob}{config_rf}
\defres{des1:adres-constructed_suiteb:seqp:mem}{8}
\defres{des1:adres-constructed_suiteb:seqp:units}{11/1/2/2}
\defres{des1:adres-constructed_suiteb:seqrevamp:A}{0.148}
\defres{des1:adres-constructed_suiteb:seqrevamp:Arel}{0.344}
\defres{des1:adres-constructed_suiteb:seqrevamp:J}{0.295}
\defres{des1:adres-constructed_suiteb:seqrevamp:P}{30.6}
\defres{des1:adres-constructed_suiteb:seqrevamp:Prel}{0.245}
\defres{des1:adres-constructed_suiteb:seqrevamp:WNS}{\ensuremath{+5.13}}
\defres{des1:adres-constructed_suiteb:seqrevamp:knob}{config_rf}
\defres{des1:adres-constructed_suiteb:seqrevamp:mem}{8}
\defres{des1:adres-constructed_suiteb:seqrevamp:units}{16/1/2/3}
\defres{des1:adres-s2_crypto:cd:A}{0.424}
\defres{des1:adres-s2_crypto:cd:Arel}{0.985}
\defres{des1:adres-s2_crypto:cd:J}{0.970}
\defres{des1:adres-s2_crypto:cd:P}{119.0}
\defres{des1:adres-s2_crypto:cd:Prel}{0.954}
\defres{des1:adres-s2_crypto:cd:WNS}{\ensuremath{+4.90}}
\defres{des1:adres-s2_crypto:cd:knob}{rf}
\defres{des1:adres-s2_crypto:cd:mem}{8}
\defres{des1:adres-s2_crypto:cd:units}{16/16/16/16}
\defres{des1:adres-s2_crypto:homo:A}{0.424}
\defres{des1:adres-s2_crypto:homo:Arel}{0.985}
\defres{des1:adres-s2_crypto:homo:J}{0.970}
\defres{des1:adres-s2_crypto:homo:P}{119.0}
\defres{des1:adres-s2_crypto:homo:Prel}{0.954}
\defres{des1:adres-s2_crypto:homo:WNS}{\ensuremath{+4.90}}
\defres{des1:adres-s2_crypto:homo:knob}{rf}
\defres{des1:adres-s2_crypto:homo:mem}{8}
\defres{des1:adres-s2_crypto:homo:units}{16/16/16/16}
\defres{des1:adres-s2_crypto:hwopt:A}{0.424}
\defres{des1:adres-s2_crypto:hwopt:Arel}{0.985}
\defres{des1:adres-s2_crypto:hwopt:J}{0.970}
\defres{des1:adres-s2_crypto:hwopt:P}{119.0}
\defres{des1:adres-s2_crypto:hwopt:Prel}{0.954}
\defres{des1:adres-s2_crypto:hwopt:WNS}{\ensuremath{+4.90}}
\defres{des1:adres-s2_crypto:hwopt:knob}{rf}
\defres{des1:adres-s2_crypto:hwopt:mem}{8}
\defres{des1:adres-s2_crypto:hwopt:units}{16/16/16/16}
\defres{des1:adres-s2_crypto:revamp:A}{0.424}
\defres{des1:adres-s2_crypto:revamp:Arel}{0.985}
\defres{des1:adres-s2_crypto:revamp:J}{0.970}
\defres{des1:adres-s2_crypto:revamp:P}{119.0}
\defres{des1:adres-s2_crypto:revamp:Prel}{0.954}
\defres{des1:adres-s2_crypto:revamp:WNS}{\ensuremath{+4.90}}
\defres{des1:adres-s2_crypto:revamp:knob}{rf}
\defres{des1:adres-s2_crypto:revamp:mem}{8}
\defres{des1:adres-s2_crypto:revamp:units}{16/16/16/16}
\defres{des1:adres-s2_crypto:seqp:A}{0.424}
\defres{des1:adres-s2_crypto:seqp:Arel}{0.985}
\defres{des1:adres-s2_crypto:seqp:J}{0.970}
\defres{des1:adres-s2_crypto:seqp:P}{119.0}
\defres{des1:adres-s2_crypto:seqp:Prel}{0.954}
\defres{des1:adres-s2_crypto:seqp:WNS}{\ensuremath{+4.90}}
\defres{des1:adres-s2_crypto:seqp:knob}{rf}
\defres{des1:adres-s2_crypto:seqp:mem}{8}
\defres{des1:adres-s2_crypto:seqp:units}{16/16/16/16}
\defres{des1:adres-s2_crypto:seqrevamp:A}{0.424}
\defres{des1:adres-s2_crypto:seqrevamp:Arel}{0.985}
\defres{des1:adres-s2_crypto:seqrevamp:J}{0.970}
\defres{des1:adres-s2_crypto:seqrevamp:P}{119.0}
\defres{des1:adres-s2_crypto:seqrevamp:Prel}{0.954}
\defres{des1:adres-s2_crypto:seqrevamp:WNS}{\ensuremath{+4.90}}
\defres{des1:adres-s2_crypto:seqrevamp:knob}{rf}
\defres{des1:adres-s2_crypto:seqrevamp:mem}{8}
\defres{des1:adres-s2_crypto:seqrevamp:units}{16/16/16/16}
\defres{des1:adres-s2_dsp_const:cd:A}{0.424}
\defres{des1:adres-s2_dsp_const:cd:Arel}{0.985}
\defres{des1:adres-s2_dsp_const:cd:J}{0.970}
\defres{des1:adres-s2_dsp_const:cd:P}{119.0}
\defres{des1:adres-s2_dsp_const:cd:Prel}{0.954}
\defres{des1:adres-s2_dsp_const:cd:WNS}{\ensuremath{+4.90}}
\defres{des1:adres-s2_dsp_const:cd:knob}{rf}
\defres{des1:adres-s2_dsp_const:cd:mem}{8}
\defres{des1:adres-s2_dsp_const:cd:units}{16/16/16/16}
\defres{des1:adres-s2_dsp_const:homo:A}{0.424}
\defres{des1:adres-s2_dsp_const:homo:Arel}{0.985}
\defres{des1:adres-s2_dsp_const:homo:J}{0.970}
\defres{des1:adres-s2_dsp_const:homo:P}{119.0}
\defres{des1:adres-s2_dsp_const:homo:Prel}{0.954}
\defres{des1:adres-s2_dsp_const:homo:WNS}{\ensuremath{+4.90}}
\defres{des1:adres-s2_dsp_const:homo:knob}{rf}
\defres{des1:adres-s2_dsp_const:homo:mem}{8}
\defres{des1:adres-s2_dsp_const:homo:units}{16/16/16/16}
\defres{des1:adres-s2_dsp_const:hwopt:A}{0.424}
\defres{des1:adres-s2_dsp_const:hwopt:Arel}{0.985}
\defres{des1:adres-s2_dsp_const:hwopt:J}{0.970}
\defres{des1:adres-s2_dsp_const:hwopt:P}{119.0}
\defres{des1:adres-s2_dsp_const:hwopt:Prel}{0.954}
\defres{des1:adres-s2_dsp_const:hwopt:WNS}{\ensuremath{+4.90}}
\defres{des1:adres-s2_dsp_const:hwopt:knob}{rf}
\defres{des1:adres-s2_dsp_const:hwopt:mem}{8}
\defres{des1:adres-s2_dsp_const:hwopt:units}{16/16/16/16}
\defres{des1:adres-s2_dsp_const:revamp:A}{0.424}
\defres{des1:adres-s2_dsp_const:revamp:Arel}{0.985}
\defres{des1:adres-s2_dsp_const:revamp:J}{0.970}
\defres{des1:adres-s2_dsp_const:revamp:P}{119.0}
\defres{des1:adres-s2_dsp_const:revamp:Prel}{0.954}
\defres{des1:adres-s2_dsp_const:revamp:WNS}{\ensuremath{+4.90}}
\defres{des1:adres-s2_dsp_const:revamp:knob}{rf}
\defres{des1:adres-s2_dsp_const:revamp:mem}{8}
\defres{des1:adres-s2_dsp_const:revamp:units}{16/16/16/16}
\defres{des1:adres-s2_dsp_const:seqp:A}{0.424}
\defres{des1:adres-s2_dsp_const:seqp:Arel}{0.985}
\defres{des1:adres-s2_dsp_const:seqp:J}{0.970}
\defres{des1:adres-s2_dsp_const:seqp:P}{119.0}
\defres{des1:adres-s2_dsp_const:seqp:Prel}{0.954}
\defres{des1:adres-s2_dsp_const:seqp:WNS}{\ensuremath{+4.90}}
\defres{des1:adres-s2_dsp_const:seqp:knob}{rf}
\defres{des1:adres-s2_dsp_const:seqp:mem}{8}
\defres{des1:adres-s2_dsp_const:seqp:units}{16/16/16/16}
\defres{des1:adres-s2_dsp_const:seqrevamp:A}{0.424}
\defres{des1:adres-s2_dsp_const:seqrevamp:Arel}{0.985}
\defres{des1:adres-s2_dsp_const:seqrevamp:J}{0.970}
\defres{des1:adres-s2_dsp_const:seqrevamp:P}{119.0}
\defres{des1:adres-s2_dsp_const:seqrevamp:Prel}{0.954}
\defres{des1:adres-s2_dsp_const:seqrevamp:WNS}{\ensuremath{+4.90}}
\defres{des1:adres-s2_dsp_const:seqrevamp:knob}{rf}
\defres{des1:adres-s2_dsp_const:seqrevamp:mem}{8}
\defres{des1:adres-s2_dsp_const:seqrevamp:units}{16/16/16/16}
\defres{des1:adres-s2_recur:cd:A}{0.424}
\defres{des1:adres-s2_recur:cd:Arel}{0.985}
\defres{des1:adres-s2_recur:cd:J}{0.970}
\defres{des1:adres-s2_recur:cd:P}{119.0}
\defres{des1:adres-s2_recur:cd:Prel}{0.954}
\defres{des1:adres-s2_recur:cd:WNS}{\ensuremath{+4.90}}
\defres{des1:adres-s2_recur:cd:knob}{rf}
\defres{des1:adres-s2_recur:cd:mem}{8}
\defres{des1:adres-s2_recur:cd:units}{16/16/16/16}
\defres{des1:adres-s2_recur:homo:A}{0.424}
\defres{des1:adres-s2_recur:homo:Arel}{0.985}
\defres{des1:adres-s2_recur:homo:J}{0.970}
\defres{des1:adres-s2_recur:homo:P}{119.0}
\defres{des1:adres-s2_recur:homo:Prel}{0.954}
\defres{des1:adres-s2_recur:homo:WNS}{\ensuremath{+4.90}}
\defres{des1:adres-s2_recur:homo:knob}{rf}
\defres{des1:adres-s2_recur:homo:mem}{8}
\defres{des1:adres-s2_recur:homo:units}{16/16/16/16}
\defres{des1:adres-s2_recur:hwopt:A}{0.424}
\defres{des1:adres-s2_recur:hwopt:Arel}{0.985}
\defres{des1:adres-s2_recur:hwopt:J}{0.970}
\defres{des1:adres-s2_recur:hwopt:P}{119.0}
\defres{des1:adres-s2_recur:hwopt:Prel}{0.954}
\defres{des1:adres-s2_recur:hwopt:WNS}{\ensuremath{+4.90}}
\defres{des1:adres-s2_recur:hwopt:knob}{rf}
\defres{des1:adres-s2_recur:hwopt:mem}{8}
\defres{des1:adres-s2_recur:hwopt:units}{16/16/16/16}
\defres{des1:adres-s2_recur:revamp:A}{0.424}
\defres{des1:adres-s2_recur:revamp:Arel}{0.985}
\defres{des1:adres-s2_recur:revamp:J}{0.970}
\defres{des1:adres-s2_recur:revamp:P}{119.0}
\defres{des1:adres-s2_recur:revamp:Prel}{0.954}
\defres{des1:adres-s2_recur:revamp:WNS}{\ensuremath{+4.90}}
\defres{des1:adres-s2_recur:revamp:knob}{rf}
\defres{des1:adres-s2_recur:revamp:mem}{8}
\defres{des1:adres-s2_recur:revamp:units}{16/16/16/16}
\defres{des1:adres-s2_recur:seqp:A}{0.424}
\defres{des1:adres-s2_recur:seqp:Arel}{0.985}
\defres{des1:adres-s2_recur:seqp:J}{0.970}
\defres{des1:adres-s2_recur:seqp:P}{119.0}
\defres{des1:adres-s2_recur:seqp:Prel}{0.954}
\defres{des1:adres-s2_recur:seqp:WNS}{\ensuremath{+4.90}}
\defres{des1:adres-s2_recur:seqp:knob}{rf}
\defres{des1:adres-s2_recur:seqp:mem}{8}
\defres{des1:adres-s2_recur:seqp:units}{16/16/16/16}
\defres{des1:adres-s2_recur:seqrevamp:A}{0.424}
\defres{des1:adres-s2_recur:seqrevamp:Arel}{0.985}
\defres{des1:adres-s2_recur:seqrevamp:J}{0.970}
\defres{des1:adres-s2_recur:seqrevamp:P}{119.0}
\defres{des1:adres-s2_recur:seqrevamp:Prel}{0.954}
\defres{des1:adres-s2_recur:seqrevamp:WNS}{\ensuremath{+4.90}}
\defres{des1:adres-s2_recur:seqrevamp:knob}{rf}
\defres{des1:adres-s2_recur:seqrevamp:mem}{8}
\defres{des1:adres-s2_recur:seqrevamp:units}{16/16/16/16}
\defres{des1:adres-s2_revamp_apps:cd:A}{0.424}
\defres{des1:adres-s2_revamp_apps:cd:Arel}{0.985}
\defres{des1:adres-s2_revamp_apps:cd:J}{0.970}
\defres{des1:adres-s2_revamp_apps:cd:P}{119.0}
\defres{des1:adres-s2_revamp_apps:cd:Prel}{0.954}
\defres{des1:adres-s2_revamp_apps:cd:WNS}{\ensuremath{+4.90}}
\defres{des1:adres-s2_revamp_apps:cd:knob}{rf}
\defres{des1:adres-s2_revamp_apps:cd:mem}{8}
\defres{des1:adres-s2_revamp_apps:cd:units}{16/16/16/16}
\defres{des1:adres-s2_revamp_apps:homo:A}{0.424}
\defres{des1:adres-s2_revamp_apps:homo:Arel}{0.985}
\defres{des1:adres-s2_revamp_apps:homo:J}{0.970}
\defres{des1:adres-s2_revamp_apps:homo:P}{119.0}
\defres{des1:adres-s2_revamp_apps:homo:Prel}{0.954}
\defres{des1:adres-s2_revamp_apps:homo:WNS}{\ensuremath{+4.90}}
\defres{des1:adres-s2_revamp_apps:homo:knob}{rf}
\defres{des1:adres-s2_revamp_apps:homo:mem}{8}
\defres{des1:adres-s2_revamp_apps:homo:units}{16/16/16/16}
\defres{des1:adres-s2_revamp_apps:hwopt:A}{0.424}
\defres{des1:adres-s2_revamp_apps:hwopt:Arel}{0.985}
\defres{des1:adres-s2_revamp_apps:hwopt:J}{0.970}
\defres{des1:adres-s2_revamp_apps:hwopt:P}{119.0}
\defres{des1:adres-s2_revamp_apps:hwopt:Prel}{0.954}
\defres{des1:adres-s2_revamp_apps:hwopt:WNS}{\ensuremath{+4.90}}
\defres{des1:adres-s2_revamp_apps:hwopt:knob}{rf}
\defres{des1:adres-s2_revamp_apps:hwopt:mem}{8}
\defres{des1:adres-s2_revamp_apps:hwopt:units}{16/16/16/16}
\defres{des1:adres-s2_revamp_apps:revamp:A}{0.424}
\defres{des1:adres-s2_revamp_apps:revamp:Arel}{0.985}
\defres{des1:adres-s2_revamp_apps:revamp:J}{0.970}
\defres{des1:adres-s2_revamp_apps:revamp:P}{119.0}
\defres{des1:adres-s2_revamp_apps:revamp:Prel}{0.954}
\defres{des1:adres-s2_revamp_apps:revamp:WNS}{\ensuremath{+4.90}}
\defres{des1:adres-s2_revamp_apps:revamp:knob}{rf}
\defres{des1:adres-s2_revamp_apps:revamp:mem}{8}
\defres{des1:adres-s2_revamp_apps:revamp:units}{16/16/16/16}
\defres{des1:adres-s2_revamp_apps:seqp:A}{0.424}
\defres{des1:adres-s2_revamp_apps:seqp:Arel}{0.985}
\defres{des1:adres-s2_revamp_apps:seqp:J}{0.970}
\defres{des1:adres-s2_revamp_apps:seqp:P}{119.0}
\defres{des1:adres-s2_revamp_apps:seqp:Prel}{0.954}
\defres{des1:adres-s2_revamp_apps:seqp:WNS}{\ensuremath{+4.90}}
\defres{des1:adres-s2_revamp_apps:seqp:knob}{rf}
\defres{des1:adres-s2_revamp_apps:seqp:mem}{8}
\defres{des1:adres-s2_revamp_apps:seqp:units}{16/16/16/16}
\defres{des1:adres-s2_revamp_apps:seqrevamp:A}{0.424}
\defres{des1:adres-s2_revamp_apps:seqrevamp:Arel}{0.985}
\defres{des1:adres-s2_revamp_apps:seqrevamp:J}{0.970}
\defres{des1:adres-s2_revamp_apps:seqrevamp:P}{119.0}
\defres{des1:adres-s2_revamp_apps:seqrevamp:Prel}{0.954}
\defres{des1:adres-s2_revamp_apps:seqrevamp:WNS}{\ensuremath{+4.90}}
\defres{des1:adres-s2_revamp_apps:seqrevamp:knob}{rf}
\defres{des1:adres-s2_revamp_apps:seqrevamp:mem}{8}
\defres{des1:adres-s2_revamp_apps:seqrevamp:units}{16/16/16/16}
\defres{des1:hycube-bzip2:cd:A}{0.181}
\defres{des1:hycube-bzip2:cd:Arel}{0.390}
\defres{des1:hycube-bzip2:cd:J}{0.372}
\defres{des1:hycube-bzip2:cd:P}{34.8}
\defres{des1:hycube-bzip2:cd:Prel}{0.353}
\defres{des1:hycube-bzip2:cd:WNS}{\ensuremath{-3.12}}
\defres{des1:hycube-bzip2:cd:knob}{config}
\defres{des1:hycube-bzip2:cd:mem}{4}
\defres{des1:hycube-bzip2:cd:units}{9/4/4/0}
\defres{des1:hycube-bzip2:homo:A}{0.256}
\defres{des1:hycube-bzip2:homo:Arel}{0.551}
\defres{des1:hycube-bzip2:homo:J}{0.514}
\defres{des1:hycube-bzip2:homo:P}{47.1}
\defres{des1:hycube-bzip2:homo:Prel}{0.478}
\defres{des1:hycube-bzip2:homo:WNS}{\ensuremath{-3.96}}
\defres{des1:hycube-bzip2:homo:knob}{config}
\defres{des1:hycube-bzip2:homo:mem}{4}
\defres{des1:hycube-bzip2:homo:units}{16/16/16/16}
\defres{des1:hycube-bzip2:hwopt:A}{0.183}
\defres{des1:hycube-bzip2:hwopt:Arel}{0.394}
\defres{des1:hycube-bzip2:hwopt:J}{0.375}
\defres{des1:hycube-bzip2:hwopt:P}{35.0}
\defres{des1:hycube-bzip2:hwopt:Prel}{0.356}
\defres{des1:hycube-bzip2:hwopt:WNS}{\ensuremath{-3.05}}
\defres{des1:hycube-bzip2:hwopt:knob}{config}
\defres{des1:hycube-bzip2:hwopt:mem}{4}
\defres{des1:hycube-bzip2:hwopt:units}{9/1/6/0}
\defres{des1:hycube-bzip2:revamp:A}{0.192}
\defres{des1:hycube-bzip2:revamp:Arel}{0.413}
\defres{des1:hycube-bzip2:revamp:J}{0.399}
\defres{des1:hycube-bzip2:revamp:P}{37.9}
\defres{des1:hycube-bzip2:revamp:Prel}{0.385}
\defres{des1:hycube-bzip2:revamp:WNS}{\ensuremath{-3.00}}
\defres{des1:hycube-bzip2:revamp:knob}{config}
\defres{des1:hycube-bzip2:revamp:mem}{4}
\defres{des1:hycube-bzip2:revamp:units}{16/2/9/0}
\defres{des1:hycube-bzip2:seqp:A}{0.181}
\defres{des1:hycube-bzip2:seqp:Arel}{0.390}
\defres{des1:hycube-bzip2:seqp:J}{0.372}
\defres{des1:hycube-bzip2:seqp:P}{34.8}
\defres{des1:hycube-bzip2:seqp:Prel}{0.353}
\defres{des1:hycube-bzip2:seqp:WNS}{\ensuremath{-3.12}}
\defres{des1:hycube-bzip2:seqp:knob}{config}
\defres{des1:hycube-bzip2:seqp:mem}{4}
\defres{des1:hycube-bzip2:seqp:units}{9/4/4/0}
\defres{des1:hycube-bzip2:seqrevamp:A}{0.192}
\defres{des1:hycube-bzip2:seqrevamp:Arel}{0.413}
\defres{des1:hycube-bzip2:seqrevamp:J}{0.399}
\defres{des1:hycube-bzip2:seqrevamp:P}{37.9}
\defres{des1:hycube-bzip2:seqrevamp:Prel}{0.385}
\defres{des1:hycube-bzip2:seqrevamp:WNS}{\ensuremath{-3.00}}
\defres{des1:hycube-bzip2:seqrevamp:knob}{config}
\defres{des1:hycube-bzip2:seqrevamp:mem}{4}
\defres{des1:hycube-bzip2:seqrevamp:units}{16/2/9/0}
\defres{des1:hycube-constructed_int_apps:cd:A}{0.185}
\defres{des1:hycube-constructed_int_apps:cd:Arel}{0.398}
\defres{des1:hycube-constructed_int_apps:cd:J}{0.368}
\defres{des1:hycube-constructed_int_apps:cd:P}{33.4}
\defres{des1:hycube-constructed_int_apps:cd:Prel}{0.339}
\defres{des1:hycube-constructed_int_apps:cd:WNS}{\ensuremath{-3.34}}
\defres{des1:hycube-constructed_int_apps:cd:knob}{config}
\defres{des1:hycube-constructed_int_apps:cd:mem}{4}
\defres{des1:hycube-constructed_int_apps:cd:units}{9/3/1/3}
\defres{des1:hycube-constructed_int_apps:homo:A}{0.256}
\defres{des1:hycube-constructed_int_apps:homo:Arel}{0.551}
\defres{des1:hycube-constructed_int_apps:homo:J}{0.514}
\defres{des1:hycube-constructed_int_apps:homo:P}{47.1}
\defres{des1:hycube-constructed_int_apps:homo:Prel}{0.478}
\defres{des1:hycube-constructed_int_apps:homo:WNS}{\ensuremath{-3.96}}
\defres{des1:hycube-constructed_int_apps:homo:knob}{config}
\defres{des1:hycube-constructed_int_apps:homo:mem}{4}
\defres{des1:hycube-constructed_int_apps:homo:units}{16/16/16/16}
\defres{des1:hycube-constructed_int_apps:hwopt:A}{0.187}
\defres{des1:hycube-constructed_int_apps:hwopt:Arel}{0.403}
\defres{des1:hycube-constructed_int_apps:hwopt:J}{0.376}
\defres{des1:hycube-constructed_int_apps:hwopt:P}{34.4}
\defres{des1:hycube-constructed_int_apps:hwopt:Prel}{0.350}
\defres{des1:hycube-constructed_int_apps:hwopt:WNS}{\ensuremath{-3.43}}
\defres{des1:hycube-constructed_int_apps:hwopt:knob}{config}
\defres{des1:hycube-constructed_int_apps:hwopt:mem}{4}
\defres{des1:hycube-constructed_int_apps:hwopt:units}{9/2/2/3}
\defres{des1:hycube-constructed_int_apps:revamp:A}{0.199}
\defres{des1:hycube-constructed_int_apps:revamp:Arel}{0.429}
\defres{des1:hycube-constructed_int_apps:revamp:J}{0.400}
\defres{des1:hycube-constructed_int_apps:revamp:P}{36.6}
\defres{des1:hycube-constructed_int_apps:revamp:Prel}{0.371}
\defres{des1:hycube-constructed_int_apps:revamp:WNS}{\ensuremath{-3.23}}
\defres{des1:hycube-constructed_int_apps:revamp:knob}{config}
\defres{des1:hycube-constructed_int_apps:revamp:mem}{4}
\defres{des1:hycube-constructed_int_apps:revamp:units}{16/2/4/5}
\defres{des1:hycube-constructed_int_apps:seqp:A}{0.185}
\defres{des1:hycube-constructed_int_apps:seqp:Arel}{0.398}
\defres{des1:hycube-constructed_int_apps:seqp:J}{0.368}
\defres{des1:hycube-constructed_int_apps:seqp:P}{33.4}
\defres{des1:hycube-constructed_int_apps:seqp:Prel}{0.339}
\defres{des1:hycube-constructed_int_apps:seqp:WNS}{\ensuremath{-3.34}}
\defres{des1:hycube-constructed_int_apps:seqp:knob}{config}
\defres{des1:hycube-constructed_int_apps:seqp:mem}{4}
\defres{des1:hycube-constructed_int_apps:seqp:units}{9/3/1/3}
\defres{des1:hycube-constructed_int_apps:seqrevamp:A}{0.192}
\defres{des1:hycube-constructed_int_apps:seqrevamp:Arel}{0.413}
\defres{des1:hycube-constructed_int_apps:seqrevamp:J}{0.389}
\defres{des1:hycube-constructed_int_apps:seqrevamp:P}{36.0}
\defres{des1:hycube-constructed_int_apps:seqrevamp:Prel}{0.365}
\defres{des1:hycube-constructed_int_apps:seqrevamp:WNS}{\ensuremath{-3.42}}
\defres{des1:hycube-constructed_int_apps:seqrevamp:knob}{config}
\defres{des1:hycube-constructed_int_apps:seqrevamp:mem}{4}
\defres{des1:hycube-constructed_int_apps:seqrevamp:units}{16/1/4/3}
\defres{des1:hycube-constructed_suiteb:cd:A}{0.183}
\defres{des1:hycube-constructed_suiteb:cd:Arel}{0.395}
\defres{des1:hycube-constructed_suiteb:cd:J}{0.373}
\defres{des1:hycube-constructed_suiteb:cd:P}{34.6}
\defres{des1:hycube-constructed_suiteb:cd:Prel}{0.351}
\defres{des1:hycube-constructed_suiteb:cd:WNS}{\ensuremath{-3.23}}
\defres{des1:hycube-constructed_suiteb:cd:knob}{config}
\defres{des1:hycube-constructed_suiteb:cd:mem}{4}
\defres{des1:hycube-constructed_suiteb:cd:units}{10/2/3/1}
\defres{des1:hycube-constructed_suiteb:homo:A}{0.256}
\defres{des1:hycube-constructed_suiteb:homo:Arel}{0.551}
\defres{des1:hycube-constructed_suiteb:homo:J}{0.514}
\defres{des1:hycube-constructed_suiteb:homo:P}{47.1}
\defres{des1:hycube-constructed_suiteb:homo:Prel}{0.478}
\defres{des1:hycube-constructed_suiteb:homo:WNS}{\ensuremath{-3.96}}
\defres{des1:hycube-constructed_suiteb:homo:knob}{config}
\defres{des1:hycube-constructed_suiteb:homo:mem}{4}
\defres{des1:hycube-constructed_suiteb:homo:units}{16/16/16/16}
\defres{des1:hycube-constructed_suiteb:hwopt:A}{0.184}
\defres{des1:hycube-constructed_suiteb:hwopt:Arel}{0.395}
\defres{des1:hycube-constructed_suiteb:hwopt:J}{0.369}
\defres{des1:hycube-constructed_suiteb:hwopt:P}{33.8}
\defres{des1:hycube-constructed_suiteb:hwopt:Prel}{0.343}
\defres{des1:hycube-constructed_suiteb:hwopt:WNS}{\ensuremath{-3.37}}
\defres{des1:hycube-constructed_suiteb:hwopt:knob}{config}
\defres{des1:hycube-constructed_suiteb:hwopt:mem}{4}
\defres{des1:hycube-constructed_suiteb:hwopt:units}{9/3/2/2}
\defres{des1:hycube-constructed_suiteb:revamp:A}{0.207}
\defres{des1:hycube-constructed_suiteb:revamp:Arel}{0.446}
\defres{des1:hycube-constructed_suiteb:revamp:J}{0.415}
\defres{des1:hycube-constructed_suiteb:revamp:P}{37.9}
\defres{des1:hycube-constructed_suiteb:revamp:Prel}{0.384}
\defres{des1:hycube-constructed_suiteb:revamp:WNS}{\ensuremath{-3.38}}
\defres{des1:hycube-constructed_suiteb:revamp:knob}{config}
\defres{des1:hycube-constructed_suiteb:revamp:mem}{4}
\defres{des1:hycube-constructed_suiteb:revamp:units}{16/3/4/7}
\defres{des1:hycube-constructed_suiteb:seqp:A}{0.184}
\defres{des1:hycube-constructed_suiteb:seqp:Arel}{0.395}
\defres{des1:hycube-constructed_suiteb:seqp:J}{0.369}
\defres{des1:hycube-constructed_suiteb:seqp:P}{33.8}
\defres{des1:hycube-constructed_suiteb:seqp:Prel}{0.343}
\defres{des1:hycube-constructed_suiteb:seqp:WNS}{\ensuremath{-3.37}}
\defres{des1:hycube-constructed_suiteb:seqp:knob}{config}
\defres{des1:hycube-constructed_suiteb:seqp:mem}{4}
\defres{des1:hycube-constructed_suiteb:seqp:units}{9/3/2/2}
\defres{des1:hycube-constructed_suiteb:seqrevamp:A}{0.195}
\defres{des1:hycube-constructed_suiteb:seqrevamp:Arel}{0.421}
\defres{des1:hycube-constructed_suiteb:seqrevamp:J}{0.393}
\defres{des1:hycube-constructed_suiteb:seqrevamp:P}{35.9}
\defres{des1:hycube-constructed_suiteb:seqrevamp:Prel}{0.365}
\defres{des1:hycube-constructed_suiteb:seqrevamp:WNS}{\ensuremath{-3.27}}
\defres{des1:hycube-constructed_suiteb:seqrevamp:knob}{config}
\defres{des1:hycube-constructed_suiteb:seqrevamp:mem}{4}
\defres{des1:hycube-constructed_suiteb:seqrevamp:units}{16/2/3/4}
\defres{des1:hycube-darknet_int:cd:A}{0.194}
\defres{des1:hycube-darknet_int:cd:Arel}{0.417}
\defres{des1:hycube-darknet_int:cd:J}{0.392}
\defres{des1:hycube-darknet_int:cd:P}{36.2}
\defres{des1:hycube-darknet_int:cd:Prel}{0.367}
\defres{des1:hycube-darknet_int:cd:WNS}{\ensuremath{-3.36}}
\defres{des1:hycube-darknet_int:cd:knob}{config}
\defres{des1:hycube-darknet_int:cd:mem}{4}
\defres{des1:hycube-darknet_int:cd:units}{8/5/6/3}
\defres{des1:hycube-darknet_int:homo:A}{0.256}
\defres{des1:hycube-darknet_int:homo:Arel}{0.551}
\defres{des1:hycube-darknet_int:homo:J}{0.514}
\defres{des1:hycube-darknet_int:homo:P}{47.1}
\defres{des1:hycube-darknet_int:homo:Prel}{0.478}
\defres{des1:hycube-darknet_int:homo:WNS}{\ensuremath{-3.96}}
\defres{des1:hycube-darknet_int:homo:knob}{config}
\defres{des1:hycube-darknet_int:homo:mem}{4}
\defres{des1:hycube-darknet_int:homo:units}{16/16/16/16}
\defres{des1:hycube-darknet_int:hwopt:A}{0.194}
\defres{des1:hycube-darknet_int:hwopt:Arel}{0.417}
\defres{des1:hycube-darknet_int:hwopt:J}{0.392}
\defres{des1:hycube-darknet_int:hwopt:P}{36.2}
\defres{des1:hycube-darknet_int:hwopt:Prel}{0.367}
\defres{des1:hycube-darknet_int:hwopt:WNS}{\ensuremath{-3.36}}
\defres{des1:hycube-darknet_int:hwopt:knob}{config}
\defres{des1:hycube-darknet_int:hwopt:mem}{4}
\defres{des1:hycube-darknet_int:hwopt:units}{8/5/6/3}
\defres{des1:hycube-darknet_int:revamp:A}{0.256}
\defres{des1:hycube-darknet_int:revamp:Arel}{0.551}
\defres{des1:hycube-darknet_int:revamp:J}{0.514}
\defres{des1:hycube-darknet_int:revamp:P}{47.1}
\defres{des1:hycube-darknet_int:revamp:Prel}{0.478}
\defres{des1:hycube-darknet_int:revamp:WNS}{\ensuremath{-3.96}}
\defres{des1:hycube-darknet_int:revamp:knob}{config}
\defres{des1:hycube-darknet_int:revamp:mem}{4}
\defres{des1:hycube-darknet_int:revamp:units}{16/16/16/16}
\defres{des1:hycube-darknet_int:seqp:A}{0.194}
\defres{des1:hycube-darknet_int:seqp:Arel}{0.417}
\defres{des1:hycube-darknet_int:seqp:J}{0.392}
\defres{des1:hycube-darknet_int:seqp:P}{36.2}
\defres{des1:hycube-darknet_int:seqp:Prel}{0.367}
\defres{des1:hycube-darknet_int:seqp:WNS}{\ensuremath{-3.36}}
\defres{des1:hycube-darknet_int:seqp:knob}{config}
\defres{des1:hycube-darknet_int:seqp:mem}{4}
\defres{des1:hycube-darknet_int:seqp:units}{8/5/6/3}
\defres{des1:hycube-darknet_int:seqrevamp:A}{0.256}
\defres{des1:hycube-darknet_int:seqrevamp:Arel}{0.551}
\defres{des1:hycube-darknet_int:seqrevamp:J}{0.514}
\defres{des1:hycube-darknet_int:seqrevamp:P}{47.1}
\defres{des1:hycube-darknet_int:seqrevamp:Prel}{0.478}
\defres{des1:hycube-darknet_int:seqrevamp:WNS}{\ensuremath{-3.96}}
\defres{des1:hycube-darknet_int:seqrevamp:knob}{config}
\defres{des1:hycube-darknet_int:seqrevamp:mem}{4}
\defres{des1:hycube-darknet_int:seqrevamp:units}{16/16/16/16}
\defres{des1:hycube-ffmpeg:cd:A}{0.464}
\defres{des1:hycube-ffmpeg:cd:Arel}{1.000}
\defres{des1:hycube-ffmpeg:cd:J}{1.000}
\defres{des1:hycube-ffmpeg:cd:P}{98.5}
\defres{des1:hycube-ffmpeg:cd:Prel}{1.000}
\defres{des1:hycube-ffmpeg:cd:WNS}{\ensuremath{-4.28}}
\defres{des1:hycube-ffmpeg:cd:knob}{none}
\defres{des1:hycube-ffmpeg:cd:mem}{4}
\defres{des1:hycube-ffmpeg:cd:units}{16/16/16/16}
\defres{des1:hycube-ffmpeg:homo:A}{0.464}
\defres{des1:hycube-ffmpeg:homo:Arel}{1.000}
\defres{des1:hycube-ffmpeg:homo:J}{1.000}
\defres{des1:hycube-ffmpeg:homo:P}{98.5}
\defres{des1:hycube-ffmpeg:homo:Prel}{1.000}
\defres{des1:hycube-ffmpeg:homo:WNS}{\ensuremath{-4.28}}
\defres{des1:hycube-ffmpeg:homo:knob}{none}
\defres{des1:hycube-ffmpeg:homo:mem}{4}
\defres{des1:hycube-ffmpeg:homo:units}{16/16/16/16}
\defres{des1:hycube-ffmpeg:hwopt:A}{0.419}
\defres{des1:hycube-ffmpeg:hwopt:Arel}{0.902}
\defres{des1:hycube-ffmpeg:hwopt:J}{0.907}
\defres{des1:hycube-ffmpeg:hwopt:P}{89.8}
\defres{des1:hycube-ffmpeg:hwopt:Prel}{0.912}
\defres{des1:hycube-ffmpeg:hwopt:WNS}{\ensuremath{-3.24}}
\defres{des1:hycube-ffmpeg:hwopt:knob}{none}
\defres{des1:hycube-ffmpeg:hwopt:mem}{4}
\defres{des1:hycube-ffmpeg:hwopt:units}{14/9/12/5}
\defres{des1:hycube-ffmpeg:revamp:A}{0.464}
\defres{des1:hycube-ffmpeg:revamp:Arel}{1.000}
\defres{des1:hycube-ffmpeg:revamp:J}{1.000}
\defres{des1:hycube-ffmpeg:revamp:P}{98.5}
\defres{des1:hycube-ffmpeg:revamp:Prel}{1.000}
\defres{des1:hycube-ffmpeg:revamp:WNS}{\ensuremath{-4.28}}
\defres{des1:hycube-ffmpeg:revamp:knob}{none}
\defres{des1:hycube-ffmpeg:revamp:mem}{4}
\defres{des1:hycube-ffmpeg:revamp:units}{16/16/16/16}
\defres{des1:hycube-ffmpeg:seqp:A}{0.464}
\defres{des1:hycube-ffmpeg:seqp:Arel}{1.000}
\defres{des1:hycube-ffmpeg:seqp:J}{1.000}
\defres{des1:hycube-ffmpeg:seqp:P}{98.5}
\defres{des1:hycube-ffmpeg:seqp:Prel}{1.000}
\defres{des1:hycube-ffmpeg:seqp:WNS}{\ensuremath{-4.28}}
\defres{des1:hycube-ffmpeg:seqp:knob}{none}
\defres{des1:hycube-ffmpeg:seqp:mem}{4}
\defres{des1:hycube-ffmpeg:seqp:units}{16/16/16/16}
\defres{des1:hycube-ffmpeg:seqrevamp:A}{0.464}
\defres{des1:hycube-ffmpeg:seqrevamp:Arel}{1.000}
\defres{des1:hycube-ffmpeg:seqrevamp:J}{1.000}
\defres{des1:hycube-ffmpeg:seqrevamp:P}{98.5}
\defres{des1:hycube-ffmpeg:seqrevamp:Prel}{1.000}
\defres{des1:hycube-ffmpeg:seqrevamp:WNS}{\ensuremath{-4.28}}
\defres{des1:hycube-ffmpeg:seqrevamp:knob}{none}
\defres{des1:hycube-ffmpeg:seqrevamp:mem}{4}
\defres{des1:hycube-ffmpeg:seqrevamp:units}{16/16/16/16}
\defres{des1:hycube-freeimage:cd:A}{0.404}
\defres{des1:hycube-freeimage:cd:Arel}{0.871}
\defres{des1:hycube-freeimage:cd:J}{0.873}
\defres{des1:hycube-freeimage:cd:P}{86.2}
\defres{des1:hycube-freeimage:cd:Prel}{0.875}
\defres{des1:hycube-freeimage:cd:WNS}{\ensuremath{-4.41}}
\defres{des1:hycube-freeimage:cd:knob}{none}
\defres{des1:hycube-freeimage:cd:mem}{4}
\defres{des1:hycube-freeimage:cd:units}{12/4/10/3}
\defres{des1:hycube-freeimage:homo:A}{0.464}
\defres{des1:hycube-freeimage:homo:Arel}{1.000}
\defres{des1:hycube-freeimage:homo:J}{1.000}
\defres{des1:hycube-freeimage:homo:P}{98.5}
\defres{des1:hycube-freeimage:homo:Prel}{1.000}
\defres{des1:hycube-freeimage:homo:WNS}{\ensuremath{-4.28}}
\defres{des1:hycube-freeimage:homo:knob}{none}
\defres{des1:hycube-freeimage:homo:mem}{4}
\defres{des1:hycube-freeimage:homo:units}{16/16/16/16}
\defres{des1:hycube-freeimage:hwopt:A}{0.405}
\defres{des1:hycube-freeimage:hwopt:Arel}{0.872}
\defres{des1:hycube-freeimage:hwopt:J}{0.875}
\defres{des1:hycube-freeimage:hwopt:P}{86.5}
\defres{des1:hycube-freeimage:hwopt:Prel}{0.878}
\defres{des1:hycube-freeimage:hwopt:WNS}{\ensuremath{-3.69}}
\defres{des1:hycube-freeimage:hwopt:knob}{none}
\defres{des1:hycube-freeimage:hwopt:mem}{4}
\defres{des1:hycube-freeimage:hwopt:units}{11/5/10/3}
\defres{des1:hycube-freeimage:revamp:A}{0.464}
\defres{des1:hycube-freeimage:revamp:Arel}{1.000}
\defres{des1:hycube-freeimage:revamp:J}{1.000}
\defres{des1:hycube-freeimage:revamp:P}{98.5}
\defres{des1:hycube-freeimage:revamp:Prel}{1.000}
\defres{des1:hycube-freeimage:revamp:WNS}{\ensuremath{-4.28}}
\defres{des1:hycube-freeimage:revamp:knob}{none}
\defres{des1:hycube-freeimage:revamp:mem}{4}
\defres{des1:hycube-freeimage:revamp:units}{16/16/16/16}
\defres{des1:hycube-freeimage:seqp:A}{0.399}
\defres{des1:hycube-freeimage:seqp:Arel}{0.859}
\defres{des1:hycube-freeimage:seqp:J}{0.861}
\defres{des1:hycube-freeimage:seqp:P}{85.0}
\defres{des1:hycube-freeimage:seqp:Prel}{0.862}
\defres{des1:hycube-freeimage:seqp:WNS}{\ensuremath{-3.92}}
\defres{des1:hycube-freeimage:seqp:knob}{none}
\defres{des1:hycube-freeimage:seqp:mem}{4}
\defres{des1:hycube-freeimage:seqp:units}{12/3/9/2}
\defres{des1:hycube-freeimage:seqrevamp:A}{0.464}
\defres{des1:hycube-freeimage:seqrevamp:Arel}{1.000}
\defres{des1:hycube-freeimage:seqrevamp:J}{1.000}
\defres{des1:hycube-freeimage:seqrevamp:P}{98.5}
\defres{des1:hycube-freeimage:seqrevamp:Prel}{1.000}
\defres{des1:hycube-freeimage:seqrevamp:WNS}{\ensuremath{-4.28}}
\defres{des1:hycube-freeimage:seqrevamp:knob}{none}
\defres{des1:hycube-freeimage:seqrevamp:mem}{4}
\defres{des1:hycube-freeimage:seqrevamp:units}{16/16/16/16}
\defres{des1:hycube-revamp5c:cd:A}{0.183}
\defres{des1:hycube-revamp5c:cd:Arel}{0.395}
\defres{des1:hycube-revamp5c:cd:J}{0.372}
\defres{des1:hycube-revamp5c:cd:P}{34.3}
\defres{des1:hycube-revamp5c:cd:Prel}{0.348}
\defres{des1:hycube-revamp5c:cd:WNS}{\ensuremath{-3.14}}
\defres{des1:hycube-revamp5c:cd:knob}{config}
\defres{des1:hycube-revamp5c:cd:mem}{4}
\defres{des1:hycube-revamp5c:cd:units}{10/1/4/1}
\defres{des1:hycube-revamp5c:homo:A}{0.256}
\defres{des1:hycube-revamp5c:homo:Arel}{0.551}
\defres{des1:hycube-revamp5c:homo:J}{0.514}
\defres{des1:hycube-revamp5c:homo:P}{47.1}
\defres{des1:hycube-revamp5c:homo:Prel}{0.478}
\defres{des1:hycube-revamp5c:homo:WNS}{\ensuremath{-3.96}}
\defres{des1:hycube-revamp5c:homo:knob}{config}
\defres{des1:hycube-revamp5c:homo:mem}{4}
\defres{des1:hycube-revamp5c:homo:units}{16/16/16/16}
\defres{des1:hycube-revamp5c:hwopt:A}{0.187}
\defres{des1:hycube-revamp5c:hwopt:Arel}{0.402}
\defres{des1:hycube-revamp5c:hwopt:J}{0.378}
\defres{des1:hycube-revamp5c:hwopt:P}{34.8}
\defres{des1:hycube-revamp5c:hwopt:Prel}{0.353}
\defres{des1:hycube-revamp5c:hwopt:WNS}{\ensuremath{-3.38}}
\defres{des1:hycube-revamp5c:hwopt:knob}{config}
\defres{des1:hycube-revamp5c:hwopt:mem}{4}
\defres{des1:hycube-revamp5c:hwopt:units}{10/1/4/2}
\defres{des1:hycube-revamp5c:revamp:A}{0.194}
\defres{des1:hycube-revamp5c:revamp:Arel}{0.418}
\defres{des1:hycube-revamp5c:revamp:J}{0.395}
\defres{des1:hycube-revamp5c:revamp:P}{36.6}
\defres{des1:hycube-revamp5c:revamp:Prel}{0.371}
\defres{des1:hycube-revamp5c:revamp:WNS}{\ensuremath{-3.48}}
\defres{des1:hycube-revamp5c:revamp:knob}{config}
\defres{des1:hycube-revamp5c:revamp:mem}{4}
\defres{des1:hycube-revamp5c:revamp:units}{16/1/5/3}
\defres{des1:hycube-revamp5c:seqp:A}{0.188}
\defres{des1:hycube-revamp5c:seqp:Arel}{0.406}
\defres{des1:hycube-revamp5c:seqp:J}{0.374}
\defres{des1:hycube-revamp5c:seqp:P}{33.7}
\defres{des1:hycube-revamp5c:seqp:Prel}{0.342}
\defres{des1:hycube-revamp5c:seqp:WNS}{\ensuremath{-3.12}}
\defres{des1:hycube-revamp5c:seqp:knob}{config}
\defres{des1:hycube-revamp5c:seqp:mem}{4}
\defres{des1:hycube-revamp5c:seqp:units}{10/1/1/4}
\defres{des1:hycube-revamp5c:seqrevamp:A}{0.189}
\defres{des1:hycube-revamp5c:seqrevamp:Arel}{0.407}
\defres{des1:hycube-revamp5c:seqrevamp:J}{0.385}
\defres{des1:hycube-revamp5c:seqrevamp:P}{35.7}
\defres{des1:hycube-revamp5c:seqrevamp:Prel}{0.363}
\defres{des1:hycube-revamp5c:seqrevamp:WNS}{\ensuremath{-3.44}}
\defres{des1:hycube-revamp5c:seqrevamp:knob}{config}
\defres{des1:hycube-revamp5c:seqrevamp:mem}{4}
\defres{des1:hycube-revamp5c:seqrevamp:units}{16/1/5/2}
\defres{des1:hycube-s2_crypto:cd:A}{0.256}
\defres{des1:hycube-s2_crypto:cd:Arel}{0.551}
\defres{des1:hycube-s2_crypto:cd:J}{0.514}
\defres{des1:hycube-s2_crypto:cd:P}{47.1}
\defres{des1:hycube-s2_crypto:cd:Prel}{0.478}
\defres{des1:hycube-s2_crypto:cd:WNS}{\ensuremath{-3.96}}
\defres{des1:hycube-s2_crypto:cd:knob}{config}
\defres{des1:hycube-s2_crypto:cd:mem}{4}
\defres{des1:hycube-s2_crypto:cd:units}{16/16/16/16}
\defres{des1:hycube-s2_crypto:homo:A}{0.256}
\defres{des1:hycube-s2_crypto:homo:Arel}{0.551}
\defres{des1:hycube-s2_crypto:homo:J}{0.514}
\defres{des1:hycube-s2_crypto:homo:P}{47.1}
\defres{des1:hycube-s2_crypto:homo:Prel}{0.478}
\defres{des1:hycube-s2_crypto:homo:WNS}{\ensuremath{-3.96}}
\defres{des1:hycube-s2_crypto:homo:knob}{config}
\defres{des1:hycube-s2_crypto:homo:mem}{4}
\defres{des1:hycube-s2_crypto:homo:units}{16/16/16/16}
\defres{des1:hycube-s2_crypto:hwopt:A}{0.256}
\defres{des1:hycube-s2_crypto:hwopt:Arel}{0.551}
\defres{des1:hycube-s2_crypto:hwopt:J}{0.514}
\defres{des1:hycube-s2_crypto:hwopt:P}{47.1}
\defres{des1:hycube-s2_crypto:hwopt:Prel}{0.478}
\defres{des1:hycube-s2_crypto:hwopt:WNS}{\ensuremath{-3.96}}
\defres{des1:hycube-s2_crypto:hwopt:knob}{config}
\defres{des1:hycube-s2_crypto:hwopt:mem}{4}
\defres{des1:hycube-s2_crypto:hwopt:units}{16/16/16/16}
\defres{des1:hycube-s2_crypto:revamp:A}{0.256}
\defres{des1:hycube-s2_crypto:revamp:Arel}{0.551}
\defres{des1:hycube-s2_crypto:revamp:J}{0.514}
\defres{des1:hycube-s2_crypto:revamp:P}{47.1}
\defres{des1:hycube-s2_crypto:revamp:Prel}{0.478}
\defres{des1:hycube-s2_crypto:revamp:WNS}{\ensuremath{-3.96}}
\defres{des1:hycube-s2_crypto:revamp:knob}{config}
\defres{des1:hycube-s2_crypto:revamp:mem}{4}
\defres{des1:hycube-s2_crypto:revamp:units}{16/16/16/16}
\defres{des1:hycube-s2_crypto:seqp:A}{0.256}
\defres{des1:hycube-s2_crypto:seqp:Arel}{0.551}
\defres{des1:hycube-s2_crypto:seqp:J}{0.514}
\defres{des1:hycube-s2_crypto:seqp:P}{47.1}
\defres{des1:hycube-s2_crypto:seqp:Prel}{0.478}
\defres{des1:hycube-s2_crypto:seqp:WNS}{\ensuremath{-3.96}}
\defres{des1:hycube-s2_crypto:seqp:knob}{config}
\defres{des1:hycube-s2_crypto:seqp:mem}{4}
\defres{des1:hycube-s2_crypto:seqp:units}{16/16/16/16}
\defres{des1:hycube-s2_crypto:seqrevamp:A}{0.256}
\defres{des1:hycube-s2_crypto:seqrevamp:Arel}{0.551}
\defres{des1:hycube-s2_crypto:seqrevamp:J}{0.514}
\defres{des1:hycube-s2_crypto:seqrevamp:P}{47.1}
\defres{des1:hycube-s2_crypto:seqrevamp:Prel}{0.478}
\defres{des1:hycube-s2_crypto:seqrevamp:WNS}{\ensuremath{-3.96}}
\defres{des1:hycube-s2_crypto:seqrevamp:knob}{config}
\defres{des1:hycube-s2_crypto:seqrevamp:mem}{4}
\defres{des1:hycube-s2_crypto:seqrevamp:units}{16/16/16/16}
\defres{des1:hycube-s2_dsp_const:cd:A}{0.188}
\defres{des1:hycube-s2_dsp_const:cd:Arel}{0.405}
\defres{des1:hycube-s2_dsp_const:cd:J}{0.385}
\defres{des1:hycube-s2_dsp_const:cd:P}{36.0}
\defres{des1:hycube-s2_dsp_const:cd:Prel}{0.366}
\defres{des1:hycube-s2_dsp_const:cd:WNS}{\ensuremath{-3.02}}
\defres{des1:hycube-s2_dsp_const:cd:knob}{config}
\defres{des1:hycube-s2_dsp_const:cd:mem}{4}
\defres{des1:hycube-s2_dsp_const:cd:units}{11/8/5/1}
\defres{des1:hycube-s2_dsp_const:homo:A}{0.256}
\defres{des1:hycube-s2_dsp_const:homo:Arel}{0.551}
\defres{des1:hycube-s2_dsp_const:homo:J}{0.514}
\defres{des1:hycube-s2_dsp_const:homo:P}{47.1}
\defres{des1:hycube-s2_dsp_const:homo:Prel}{0.478}
\defres{des1:hycube-s2_dsp_const:homo:WNS}{\ensuremath{-3.96}}
\defres{des1:hycube-s2_dsp_const:homo:knob}{config}
\defres{des1:hycube-s2_dsp_const:homo:mem}{4}
\defres{des1:hycube-s2_dsp_const:homo:units}{16/16/16/16}
\defres{des1:hycube-s2_dsp_const:hwopt:A}{0.190}
\defres{des1:hycube-s2_dsp_const:hwopt:Arel}{0.410}
\defres{des1:hycube-s2_dsp_const:hwopt:J}{0.387}
\defres{des1:hycube-s2_dsp_const:hwopt:P}{35.9}
\defres{des1:hycube-s2_dsp_const:hwopt:Prel}{0.365}
\defres{des1:hycube-s2_dsp_const:hwopt:WNS}{\ensuremath{-3.12}}
\defres{des1:hycube-s2_dsp_const:hwopt:knob}{config}
\defres{des1:hycube-s2_dsp_const:hwopt:mem}{4}
\defres{des1:hycube-s2_dsp_const:hwopt:units}{11/6/5/2}
\defres{des1:hycube-s2_dsp_const:revamp:A}{0.200}
\defres{des1:hycube-s2_dsp_const:revamp:Arel}{0.430}
\defres{des1:hycube-s2_dsp_const:revamp:J}{0.412}
\defres{des1:hycube-s2_dsp_const:revamp:P}{38.9}
\defres{des1:hycube-s2_dsp_const:revamp:Prel}{0.395}
\defres{des1:hycube-s2_dsp_const:revamp:WNS}{\ensuremath{-2.94}}
\defres{des1:hycube-s2_dsp_const:revamp:knob}{config}
\defres{des1:hycube-s2_dsp_const:revamp:mem}{4}
\defres{des1:hycube-s2_dsp_const:revamp:units}{16/4/10/2}
\defres{des1:hycube-s2_dsp_const:seqp:A}{0.190}
\defres{des1:hycube-s2_dsp_const:seqp:Arel}{0.410}
\defres{des1:hycube-s2_dsp_const:seqp:J}{0.387}
\defres{des1:hycube-s2_dsp_const:seqp:P}{35.9}
\defres{des1:hycube-s2_dsp_const:seqp:Prel}{0.365}
\defres{des1:hycube-s2_dsp_const:seqp:WNS}{\ensuremath{-3.12}}
\defres{des1:hycube-s2_dsp_const:seqp:knob}{config}
\defres{des1:hycube-s2_dsp_const:seqp:mem}{4}
\defres{des1:hycube-s2_dsp_const:seqp:units}{11/6/5/2}
\defres{des1:hycube-s2_dsp_const:seqrevamp:A}{0.200}
\defres{des1:hycube-s2_dsp_const:seqrevamp:Arel}{0.432}
\defres{des1:hycube-s2_dsp_const:seqrevamp:J}{0.403}
\defres{des1:hycube-s2_dsp_const:seqrevamp:P}{37.0}
\defres{des1:hycube-s2_dsp_const:seqrevamp:Prel}{0.375}
\defres{des1:hycube-s2_dsp_const:seqrevamp:WNS}{\ensuremath{-3.44}}
\defres{des1:hycube-s2_dsp_const:seqrevamp:knob}{config}
\defres{des1:hycube-s2_dsp_const:seqrevamp:mem}{4}
\defres{des1:hycube-s2_dsp_const:seqrevamp:units}{16/4/5/5}
\defres{des1:hycube-s2_recur:cd:A}{0.393}
\defres{des1:hycube-s2_recur:cd:Arel}{0.846}
\defres{des1:hycube-s2_recur:cd:J}{0.842}
\defres{des1:hycube-s2_recur:cd:P}{82.5}
\defres{des1:hycube-s2_recur:cd:Prel}{0.837}
\defres{des1:hycube-s2_recur:cd:WNS}{\ensuremath{-3.22}}
\defres{des1:hycube-s2_recur:cd:knob}{none}
\defres{des1:hycube-s2_recur:cd:mem}{4}
\defres{des1:hycube-s2_recur:cd:units}{11/4/5/2}
\defres{des1:hycube-s2_recur:homo:A}{0.464}
\defres{des1:hycube-s2_recur:homo:Arel}{1.000}
\defres{des1:hycube-s2_recur:homo:J}{1.000}
\defres{des1:hycube-s2_recur:homo:P}{98.5}
\defres{des1:hycube-s2_recur:homo:Prel}{1.000}
\defres{des1:hycube-s2_recur:homo:WNS}{\ensuremath{-4.28}}
\defres{des1:hycube-s2_recur:homo:knob}{none}
\defres{des1:hycube-s2_recur:homo:mem}{4}
\defres{des1:hycube-s2_recur:homo:units}{16/16/16/16}
\defres{des1:hycube-s2_recur:hwopt:A}{0.393}
\defres{des1:hycube-s2_recur:hwopt:Arel}{0.847}
\defres{des1:hycube-s2_recur:hwopt:J}{0.842}
\defres{des1:hycube-s2_recur:hwopt:P}{82.5}
\defres{des1:hycube-s2_recur:hwopt:Prel}{0.837}
\defres{des1:hycube-s2_recur:hwopt:WNS}{\ensuremath{-3.91}}
\defres{des1:hycube-s2_recur:hwopt:knob}{none}
\defres{des1:hycube-s2_recur:hwopt:mem}{4}
\defres{des1:hycube-s2_recur:hwopt:units}{11/5/5/2}
\defres{des1:hycube-s2_recur:revamp:A}{0.401}
\defres{des1:hycube-s2_recur:revamp:Arel}{0.863}
\defres{des1:hycube-s2_recur:revamp:J}{0.867}
\defres{des1:hycube-s2_recur:revamp:P}{85.7}
\defres{des1:hycube-s2_recur:revamp:Prel}{0.870}
\defres{des1:hycube-s2_recur:revamp:WNS}{\ensuremath{-3.90}}
\defres{des1:hycube-s2_recur:revamp:knob}{none}
\defres{des1:hycube-s2_recur:revamp:mem}{4}
\defres{des1:hycube-s2_recur:revamp:units}{16/3/7/3}
\defres{des1:hycube-s2_recur:seqp:A}{0.391}
\defres{des1:hycube-s2_recur:seqp:Arel}{0.843}
\defres{des1:hycube-s2_recur:seqp:J}{0.839}
\defres{des1:hycube-s2_recur:seqp:P}{82.3}
\defres{des1:hycube-s2_recur:seqp:Prel}{0.835}
\defres{des1:hycube-s2_recur:seqp:WNS}{\ensuremath{-3.68}}
\defres{des1:hycube-s2_recur:seqp:knob}{none}
\defres{des1:hycube-s2_recur:seqp:mem}{4}
\defres{des1:hycube-s2_recur:seqp:units}{11/3/4/2}
\defres{des1:hycube-s2_recur:seqrevamp:A}{0.400}
\defres{des1:hycube-s2_recur:seqrevamp:Arel}{0.862}
\defres{des1:hycube-s2_recur:seqrevamp:J}{0.866}
\defres{des1:hycube-s2_recur:seqrevamp:P}{85.7}
\defres{des1:hycube-s2_recur:seqrevamp:Prel}{0.870}
\defres{des1:hycube-s2_recur:seqrevamp:WNS}{\ensuremath{-3.89}}
\defres{des1:hycube-s2_recur:seqrevamp:knob}{none}
\defres{des1:hycube-s2_recur:seqrevamp:mem}{4}
\defres{des1:hycube-s2_recur:seqrevamp:units}{16/3/6/3}
\defres{des1:hycube-s2_revamp_apps:cd:A}{0.401}
\defres{des1:hycube-s2_revamp_apps:cd:Arel}{0.863}
\defres{des1:hycube-s2_revamp_apps:cd:J}{0.861}
\defres{des1:hycube-s2_revamp_apps:cd:P}{84.7}
\defres{des1:hycube-s2_revamp_apps:cd:Prel}{0.860}
\defres{des1:hycube-s2_revamp_apps:cd:WNS}{\ensuremath{-4.55}}
\defres{des1:hycube-s2_revamp_apps:cd:knob}{none}
\defres{des1:hycube-s2_revamp_apps:cd:mem}{4}
\defres{des1:hycube-s2_revamp_apps:cd:units}{9/5/8/3}
\defres{des1:hycube-s2_revamp_apps:homo:A}{0.464}
\defres{des1:hycube-s2_revamp_apps:homo:Arel}{1.000}
\defres{des1:hycube-s2_revamp_apps:homo:J}{1.000}
\defres{des1:hycube-s2_revamp_apps:homo:P}{98.5}
\defres{des1:hycube-s2_revamp_apps:homo:Prel}{1.000}
\defres{des1:hycube-s2_revamp_apps:homo:WNS}{\ensuremath{-4.28}}
\defres{des1:hycube-s2_revamp_apps:homo:knob}{none}
\defres{des1:hycube-s2_revamp_apps:homo:mem}{4}
\defres{des1:hycube-s2_revamp_apps:homo:units}{16/16/16/16}
\defres{des1:hycube-s2_revamp_apps:hwopt:A}{0.402}
\defres{des1:hycube-s2_revamp_apps:hwopt:Arel}{0.867}
\defres{des1:hycube-s2_revamp_apps:hwopt:J}{0.863}
\defres{des1:hycube-s2_revamp_apps:hwopt:P}{84.6}
\defres{des1:hycube-s2_revamp_apps:hwopt:Prel}{0.859}
\defres{des1:hycube-s2_revamp_apps:hwopt:WNS}{\ensuremath{-4.18}}
\defres{des1:hycube-s2_revamp_apps:hwopt:knob}{none}
\defres{des1:hycube-s2_revamp_apps:hwopt:mem}{4}
\defres{des1:hycube-s2_revamp_apps:hwopt:units}{11/9/7/3}
\defres{des1:hycube-s2_revamp_apps:revamp:A}{0.464}
\defres{des1:hycube-s2_revamp_apps:revamp:Arel}{1.000}
\defres{des1:hycube-s2_revamp_apps:revamp:J}{1.000}
\defres{des1:hycube-s2_revamp_apps:revamp:P}{98.5}
\defres{des1:hycube-s2_revamp_apps:revamp:Prel}{1.000}
\defres{des1:hycube-s2_revamp_apps:revamp:WNS}{\ensuremath{-4.28}}
\defres{des1:hycube-s2_revamp_apps:revamp:knob}{none}
\defres{des1:hycube-s2_revamp_apps:revamp:mem}{4}
\defres{des1:hycube-s2_revamp_apps:revamp:units}{16/16/16/16}
\defres{des1:hycube-s2_revamp_apps:seqp:A}{0.402}
\defres{des1:hycube-s2_revamp_apps:seqp:Arel}{0.867}
\defres{des1:hycube-s2_revamp_apps:seqp:J}{0.865}
\defres{des1:hycube-s2_revamp_apps:seqp:P}{85.0}
\defres{des1:hycube-s2_revamp_apps:seqp:Prel}{0.863}
\defres{des1:hycube-s2_revamp_apps:seqp:WNS}{\ensuremath{-4.24}}
\defres{des1:hycube-s2_revamp_apps:seqp:knob}{none}
\defres{des1:hycube-s2_revamp_apps:seqp:mem}{4}
\defres{des1:hycube-s2_revamp_apps:seqp:units}{12/7/7/3}
\defres{des1:hycube-s2_revamp_apps:seqrevamp:A}{0.464}
\defres{des1:hycube-s2_revamp_apps:seqrevamp:Arel}{1.000}
\defres{des1:hycube-s2_revamp_apps:seqrevamp:J}{1.000}
\defres{des1:hycube-s2_revamp_apps:seqrevamp:P}{98.5}
\defres{des1:hycube-s2_revamp_apps:seqrevamp:Prel}{1.000}
\defres{des1:hycube-s2_revamp_apps:seqrevamp:WNS}{\ensuremath{-4.28}}
\defres{des1:hycube-s2_revamp_apps:seqrevamp:knob}{none}
\defres{des1:hycube-s2_revamp_apps:seqrevamp:mem}{4}
\defres{des1:hycube-s2_revamp_apps:seqrevamp:units}{16/16/16/16}
\defres{des1:softbrain-constructed_dsp_literal:cd:A}{0.226}
\defres{des1:softbrain-constructed_dsp_literal:cd:Arel}{0.537}
\defres{des1:softbrain-constructed_dsp_literal:cd:J}{0.469}
\defres{des1:softbrain-constructed_dsp_literal:cd:P}{48.0}
\defres{des1:softbrain-constructed_dsp_literal:cd:Prel}{0.402}
\defres{des1:softbrain-constructed_dsp_literal:cd:WNS}{\ensuremath{+7.07}}
\defres{des1:softbrain-constructed_dsp_literal:cd:knob}{rf}
\defres{des1:softbrain-constructed_dsp_literal:cd:mem}{0}
\defres{des1:softbrain-constructed_dsp_literal:cd:units}{18/0/11/7}
\defres{des1:softbrain-constructed_dsp_literal:homo:A}{0.391}
\defres{des1:softbrain-constructed_dsp_literal:homo:Arel}{0.929}
\defres{des1:softbrain-constructed_dsp_literal:homo:J}{0.853}
\defres{des1:softbrain-constructed_dsp_literal:homo:P}{92.7}
\defres{des1:softbrain-constructed_dsp_literal:homo:Prel}{0.776}
\defres{des1:softbrain-constructed_dsp_literal:homo:WNS}{\ensuremath{+7.26}}
\defres{des1:softbrain-constructed_dsp_literal:homo:knob}{rf}
\defres{des1:softbrain-constructed_dsp_literal:homo:mem}{0}
\defres{des1:softbrain-constructed_dsp_literal:homo:units}{36/36/36/36}
\defres{des1:softbrain-constructed_dsp_literal:hwopt:A}{0.227}
\defres{des1:softbrain-constructed_dsp_literal:hwopt:Arel}{0.540}
\defres{des1:softbrain-constructed_dsp_literal:hwopt:J}{0.472}
\defres{des1:softbrain-constructed_dsp_literal:hwopt:P}{48.2}
\defres{des1:softbrain-constructed_dsp_literal:hwopt:Prel}{0.404}
\defres{des1:softbrain-constructed_dsp_literal:hwopt:WNS}{\ensuremath{+7.01}}
\defres{des1:softbrain-constructed_dsp_literal:hwopt:knob}{rf}
\defres{des1:softbrain-constructed_dsp_literal:hwopt:mem}{0}
\defres{des1:softbrain-constructed_dsp_literal:hwopt:units}{20/0/8/8}
\defres{des1:softbrain-constructed_dsp_literal:revamp:A}{0.274}
\defres{des1:softbrain-constructed_dsp_literal:revamp:Arel}{0.652}
\defres{des1:softbrain-constructed_dsp_literal:revamp:J}{0.581}
\defres{des1:softbrain-constructed_dsp_literal:revamp:P}{60.8}
\defres{des1:softbrain-constructed_dsp_literal:revamp:Prel}{0.509}
\defres{des1:softbrain-constructed_dsp_literal:revamp:WNS}{\ensuremath{+7.24}}
\defres{des1:softbrain-constructed_dsp_literal:revamp:knob}{rf}
\defres{des1:softbrain-constructed_dsp_literal:revamp:mem}{0}
\defres{des1:softbrain-constructed_dsp_literal:revamp:units}{27/0/15/19}
\defres{des1:softbrain-constructed_dsp_literal:seqp:A}{0.227}
\defres{des1:softbrain-constructed_dsp_literal:seqp:Arel}{0.540}
\defres{des1:softbrain-constructed_dsp_literal:seqp:J}{0.472}
\defres{des1:softbrain-constructed_dsp_literal:seqp:P}{48.2}
\defres{des1:softbrain-constructed_dsp_literal:seqp:Prel}{0.404}
\defres{des1:softbrain-constructed_dsp_literal:seqp:WNS}{\ensuremath{+7.01}}
\defres{des1:softbrain-constructed_dsp_literal:seqp:knob}{rf}
\defres{des1:softbrain-constructed_dsp_literal:seqp:mem}{0}
\defres{des1:softbrain-constructed_dsp_literal:seqp:units}{20/0/8/8}
\defres{des1:softbrain-constructed_dsp_literal:seqrevamp:A}{0.274}
\defres{des1:softbrain-constructed_dsp_literal:seqrevamp:Arel}{0.652}
\defres{des1:softbrain-constructed_dsp_literal:seqrevamp:J}{0.581}
\defres{des1:softbrain-constructed_dsp_literal:seqrevamp:P}{60.8}
\defres{des1:softbrain-constructed_dsp_literal:seqrevamp:Prel}{0.509}
\defres{des1:softbrain-constructed_dsp_literal:seqrevamp:WNS}{\ensuremath{+7.24}}
\defres{des1:softbrain-constructed_dsp_literal:seqrevamp:knob}{rf}
\defres{des1:softbrain-constructed_dsp_literal:seqrevamp:mem}{0}
\defres{des1:softbrain-constructed_dsp_literal:seqrevamp:units}{27/0/15/19}
\defres{des1:softbrain-constructed_int_apps:cd:A}{0.210}
\defres{des1:softbrain-constructed_int_apps:cd:Arel}{0.500}
\defres{des1:softbrain-constructed_int_apps:cd:J}{0.434}
\defres{des1:softbrain-constructed_int_apps:cd:P}{44.0}
\defres{des1:softbrain-constructed_int_apps:cd:Prel}{0.368}
\defres{des1:softbrain-constructed_int_apps:cd:WNS}{\ensuremath{+7.12}}
\defres{des1:softbrain-constructed_int_apps:cd:knob}{rf}
\defres{des1:softbrain-constructed_int_apps:cd:mem}{0}
\defres{des1:softbrain-constructed_int_apps:cd:units}{29/0/2/5}
\defres{des1:softbrain-constructed_int_apps:homo:A}{0.391}
\defres{des1:softbrain-constructed_int_apps:homo:Arel}{0.929}
\defres{des1:softbrain-constructed_int_apps:homo:J}{0.853}
\defres{des1:softbrain-constructed_int_apps:homo:P}{92.7}
\defres{des1:softbrain-constructed_int_apps:homo:Prel}{0.776}
\defres{des1:softbrain-constructed_int_apps:homo:WNS}{\ensuremath{+7.26}}
\defres{des1:softbrain-constructed_int_apps:homo:knob}{rf}
\defres{des1:softbrain-constructed_int_apps:homo:mem}{0}
\defres{des1:softbrain-constructed_int_apps:homo:units}{36/36/36/36}
\defres{des1:softbrain-constructed_int_apps:hwopt:A}{0.210}
\defres{des1:softbrain-constructed_int_apps:hwopt:Arel}{0.500}
\defres{des1:softbrain-constructed_int_apps:hwopt:J}{0.434}
\defres{des1:softbrain-constructed_int_apps:hwopt:P}{44.0}
\defres{des1:softbrain-constructed_int_apps:hwopt:Prel}{0.368}
\defres{des1:softbrain-constructed_int_apps:hwopt:WNS}{\ensuremath{+7.12}}
\defres{des1:softbrain-constructed_int_apps:hwopt:knob}{rf}
\defres{des1:softbrain-constructed_int_apps:hwopt:mem}{0}
\defres{des1:softbrain-constructed_int_apps:hwopt:units}{29/0/2/5}
\defres{des1:softbrain-constructed_int_apps:revamp:A}{0.271}
\defres{des1:softbrain-constructed_int_apps:revamp:Arel}{0.644}
\defres{des1:softbrain-constructed_int_apps:revamp:J}{0.578}
\defres{des1:softbrain-constructed_int_apps:revamp:P}{61.1}
\defres{des1:softbrain-constructed_int_apps:revamp:Prel}{0.512}
\defres{des1:softbrain-constructed_int_apps:revamp:WNS}{\ensuremath{+7.16}}
\defres{des1:softbrain-constructed_int_apps:revamp:knob}{rf}
\defres{des1:softbrain-constructed_int_apps:revamp:mem}{0}
\defres{des1:softbrain-constructed_int_apps:revamp:units}{34/0/7/20}
\defres{des1:softbrain-constructed_int_apps:seqp:A}{0.210}
\defres{des1:softbrain-constructed_int_apps:seqp:Arel}{0.500}
\defres{des1:softbrain-constructed_int_apps:seqp:J}{0.434}
\defres{des1:softbrain-constructed_int_apps:seqp:P}{44.0}
\defres{des1:softbrain-constructed_int_apps:seqp:Prel}{0.368}
\defres{des1:softbrain-constructed_int_apps:seqp:WNS}{\ensuremath{+7.12}}
\defres{des1:softbrain-constructed_int_apps:seqp:knob}{rf}
\defres{des1:softbrain-constructed_int_apps:seqp:mem}{0}
\defres{des1:softbrain-constructed_int_apps:seqp:units}{29/0/2/5}
\defres{des1:softbrain-constructed_int_apps:seqrevamp:A}{0.251}
\defres{des1:softbrain-constructed_int_apps:seqrevamp:Arel}{0.596}
\defres{des1:softbrain-constructed_int_apps:seqrevamp:J}{0.531}
\defres{des1:softbrain-constructed_int_apps:seqrevamp:P}{55.6}
\defres{des1:softbrain-constructed_int_apps:seqrevamp:Prel}{0.465}
\defres{des1:softbrain-constructed_int_apps:seqrevamp:WNS}{\ensuremath{+7.32}}
\defres{des1:softbrain-constructed_int_apps:seqrevamp:knob}{rf}
\defres{des1:softbrain-constructed_int_apps:seqrevamp:mem}{0}
\defres{des1:softbrain-constructed_int_apps:seqrevamp:units}{36/0/12/12}
\defres{des1:softbrain-constructed_suiteb:cd:A}{0.204}
\defres{des1:softbrain-constructed_suiteb:cd:Arel}{0.485}
\defres{des1:softbrain-constructed_suiteb:cd:J}{0.426}
\defres{des1:softbrain-constructed_suiteb:cd:P}{44.0}
\defres{des1:softbrain-constructed_suiteb:cd:Prel}{0.368}
\defres{des1:softbrain-constructed_suiteb:cd:WNS}{\ensuremath{+6.88}}
\defres{des1:softbrain-constructed_suiteb:cd:knob}{rf}
\defres{des1:softbrain-constructed_suiteb:cd:mem}{0}
\defres{des1:softbrain-constructed_suiteb:cd:units}{30/0/4/2}
\defres{des1:softbrain-constructed_suiteb:homo:A}{0.391}
\defres{des1:softbrain-constructed_suiteb:homo:Arel}{0.929}
\defres{des1:softbrain-constructed_suiteb:homo:J}{0.853}
\defres{des1:softbrain-constructed_suiteb:homo:P}{92.7}
\defres{des1:softbrain-constructed_suiteb:homo:Prel}{0.776}
\defres{des1:softbrain-constructed_suiteb:homo:WNS}{\ensuremath{+7.26}}
\defres{des1:softbrain-constructed_suiteb:homo:knob}{rf}
\defres{des1:softbrain-constructed_suiteb:homo:mem}{0}
\defres{des1:softbrain-constructed_suiteb:homo:units}{36/36/36/36}
\defres{des1:softbrain-constructed_suiteb:hwopt:A}{0.207}
\defres{des1:softbrain-constructed_suiteb:hwopt:Arel}{0.493}
\defres{des1:softbrain-constructed_suiteb:hwopt:J}{0.429}
\defres{des1:softbrain-constructed_suiteb:hwopt:P}{43.7}
\defres{des1:softbrain-constructed_suiteb:hwopt:Prel}{0.366}
\defres{des1:softbrain-constructed_suiteb:hwopt:WNS}{\ensuremath{+7.10}}
\defres{des1:softbrain-constructed_suiteb:hwopt:knob}{rf}
\defres{des1:softbrain-constructed_suiteb:hwopt:mem}{0}
\defres{des1:softbrain-constructed_suiteb:hwopt:units}{31/0/1/4}
\defres{des1:softbrain-constructed_suiteb:revamp:A}{0.285}
\defres{des1:softbrain-constructed_suiteb:revamp:Arel}{0.678}
\defres{des1:softbrain-constructed_suiteb:revamp:J}{0.616}
\defres{des1:softbrain-constructed_suiteb:revamp:P}{66.2}
\defres{des1:softbrain-constructed_suiteb:revamp:Prel}{0.554}
\defres{des1:softbrain-constructed_suiteb:revamp:WNS}{\ensuremath{+7.21}}
\defres{des1:softbrain-constructed_suiteb:revamp:knob}{rf}
\defres{des1:softbrain-constructed_suiteb:revamp:mem}{0}
\defres{des1:softbrain-constructed_suiteb:revamp:units}{28/0/2/27}
\defres{des1:softbrain-constructed_suiteb:seqp:A}{0.207}
\defres{des1:softbrain-constructed_suiteb:seqp:Arel}{0.493}
\defres{des1:softbrain-constructed_suiteb:seqp:J}{0.429}
\defres{des1:softbrain-constructed_suiteb:seqp:P}{43.7}
\defres{des1:softbrain-constructed_suiteb:seqp:Prel}{0.366}
\defres{des1:softbrain-constructed_suiteb:seqp:WNS}{\ensuremath{+7.10}}
\defres{des1:softbrain-constructed_suiteb:seqp:knob}{rf}
\defres{des1:softbrain-constructed_suiteb:seqp:mem}{0}
\defres{des1:softbrain-constructed_suiteb:seqp:units}{31/0/1/4}
\defres{des1:softbrain-constructed_suiteb:seqrevamp:A}{0.285}
\defres{des1:softbrain-constructed_suiteb:seqrevamp:Arel}{0.678}
\defres{des1:softbrain-constructed_suiteb:seqrevamp:J}{0.616}
\defres{des1:softbrain-constructed_suiteb:seqrevamp:P}{66.2}
\defres{des1:softbrain-constructed_suiteb:seqrevamp:Prel}{0.554}
\defres{des1:softbrain-constructed_suiteb:seqrevamp:WNS}{\ensuremath{+7.21}}
\defres{des1:softbrain-constructed_suiteb:seqrevamp:knob}{rf}
\defres{des1:softbrain-constructed_suiteb:seqrevamp:mem}{0}
\defres{des1:softbrain-constructed_suiteb:seqrevamp:units}{28/0/2/27}
\defres{des1:softbrain-s2_crypto:cd:A}{0.217}
\defres{des1:softbrain-s2_crypto:cd:Arel}{0.516}
\defres{des1:softbrain-s2_crypto:cd:J}{0.443}
\defres{des1:softbrain-s2_crypto:cd:P}{44.4}
\defres{des1:softbrain-s2_crypto:cd:Prel}{0.371}
\defres{des1:softbrain-s2_crypto:cd:WNS}{\ensuremath{+7.17}}
\defres{des1:softbrain-s2_crypto:cd:knob}{rf}
\defres{des1:softbrain-s2_crypto:cd:mem}{0}
\defres{des1:softbrain-s2_crypto:cd:units}{12/6/15/3}
\defres{des1:softbrain-s2_crypto:homo:A}{0.391}
\defres{des1:softbrain-s2_crypto:homo:Arel}{0.929}
\defres{des1:softbrain-s2_crypto:homo:J}{0.853}
\defres{des1:softbrain-s2_crypto:homo:P}{92.7}
\defres{des1:softbrain-s2_crypto:homo:Prel}{0.776}
\defres{des1:softbrain-s2_crypto:homo:WNS}{\ensuremath{+7.26}}
\defres{des1:softbrain-s2_crypto:homo:knob}{rf}
\defres{des1:softbrain-s2_crypto:homo:mem}{0}
\defres{des1:softbrain-s2_crypto:homo:units}{36/36/36/36}
\defres{des1:softbrain-s2_crypto:hwopt:A}{0.217}
\defres{des1:softbrain-s2_crypto:hwopt:Arel}{0.516}
\defres{des1:softbrain-s2_crypto:hwopt:J}{0.443}
\defres{des1:softbrain-s2_crypto:hwopt:P}{44.4}
\defres{des1:softbrain-s2_crypto:hwopt:Prel}{0.371}
\defres{des1:softbrain-s2_crypto:hwopt:WNS}{\ensuremath{+7.17}}
\defres{des1:softbrain-s2_crypto:hwopt:knob}{rf}
\defres{des1:softbrain-s2_crypto:hwopt:mem}{0}
\defres{des1:softbrain-s2_crypto:hwopt:units}{12/6/15/3}
\defres{des1:softbrain-s2_crypto:revamp:A}{0.269}
\defres{des1:softbrain-s2_crypto:revamp:Arel}{0.641}
\defres{des1:softbrain-s2_crypto:revamp:J}{0.566}
\defres{des1:softbrain-s2_crypto:revamp:P}{58.6}
\defres{des1:softbrain-s2_crypto:revamp:Prel}{0.490}
\defres{des1:softbrain-s2_crypto:revamp:WNS}{\ensuremath{+7.20}}
\defres{des1:softbrain-s2_crypto:revamp:knob}{rf}
\defres{des1:softbrain-s2_crypto:revamp:mem}{0}
\defres{des1:softbrain-s2_crypto:revamp:units}{17/18/36/7}
\defres{des1:softbrain-s2_crypto:seqp:A}{0.217}
\defres{des1:softbrain-s2_crypto:seqp:Arel}{0.516}
\defres{des1:softbrain-s2_crypto:seqp:J}{0.443}
\defres{des1:softbrain-s2_crypto:seqp:P}{44.4}
\defres{des1:softbrain-s2_crypto:seqp:Prel}{0.371}
\defres{des1:softbrain-s2_crypto:seqp:WNS}{\ensuremath{+7.17}}
\defres{des1:softbrain-s2_crypto:seqp:knob}{rf}
\defres{des1:softbrain-s2_crypto:seqp:mem}{0}
\defres{des1:softbrain-s2_crypto:seqp:units}{12/6/15/3}
\defres{des1:softbrain-s2_crypto:seqrevamp:A}{0.269}
\defres{des1:softbrain-s2_crypto:seqrevamp:Arel}{0.641}
\defres{des1:softbrain-s2_crypto:seqrevamp:J}{0.566}
\defres{des1:softbrain-s2_crypto:seqrevamp:P}{58.6}
\defres{des1:softbrain-s2_crypto:seqrevamp:Prel}{0.490}
\defres{des1:softbrain-s2_crypto:seqrevamp:WNS}{\ensuremath{+7.20}}
\defres{des1:softbrain-s2_crypto:seqrevamp:knob}{rf}
\defres{des1:softbrain-s2_crypto:seqrevamp:mem}{0}
\defres{des1:softbrain-s2_crypto:seqrevamp:units}{17/18/36/7}
\defres{des1:softbrain-s2_dsp_const:cd:A}{0.208}
\defres{des1:softbrain-s2_dsp_const:cd:Arel}{0.495}
\defres{des1:softbrain-s2_dsp_const:cd:J}{0.423}
\defres{des1:softbrain-s2_dsp_const:cd:P}{41.9}
\defres{des1:softbrain-s2_dsp_const:cd:Prel}{0.351}
\defres{des1:softbrain-s2_dsp_const:cd:WNS}{\ensuremath{+7.09}}
\defres{des1:softbrain-s2_dsp_const:cd:knob}{rf}
\defres{des1:softbrain-s2_dsp_const:cd:mem}{0}
\defres{des1:softbrain-s2_dsp_const:cd:units}{17/9/8/2}
\defres{des1:softbrain-s2_dsp_const:homo:A}{0.391}
\defres{des1:softbrain-s2_dsp_const:homo:Arel}{0.929}
\defres{des1:softbrain-s2_dsp_const:homo:J}{0.853}
\defres{des1:softbrain-s2_dsp_const:homo:P}{92.7}
\defres{des1:softbrain-s2_dsp_const:homo:Prel}{0.776}
\defres{des1:softbrain-s2_dsp_const:homo:WNS}{\ensuremath{+7.26}}
\defres{des1:softbrain-s2_dsp_const:homo:knob}{rf}
\defres{des1:softbrain-s2_dsp_const:homo:mem}{0}
\defres{des1:softbrain-s2_dsp_const:homo:units}{36/36/36/36}
\defres{des1:softbrain-s2_dsp_const:hwopt:A}{0.209}
\defres{des1:softbrain-s2_dsp_const:hwopt:Arel}{0.497}
\defres{des1:softbrain-s2_dsp_const:hwopt:J}{0.431}
\defres{des1:softbrain-s2_dsp_const:hwopt:P}{43.6}
\defres{des1:softbrain-s2_dsp_const:hwopt:Prel}{0.365}
\defres{des1:softbrain-s2_dsp_const:hwopt:WNS}{\ensuremath{+7.27}}
\defres{des1:softbrain-s2_dsp_const:hwopt:knob}{rf}
\defres{des1:softbrain-s2_dsp_const:hwopt:mem}{0}
\defres{des1:softbrain-s2_dsp_const:hwopt:units}{18/9/5/4}
\defres{des1:softbrain-s2_dsp_const:revamp:A}{0.248}
\defres{des1:softbrain-s2_dsp_const:revamp:Arel}{0.590}
\defres{des1:softbrain-s2_dsp_const:revamp:J}{0.518}
\defres{des1:softbrain-s2_dsp_const:revamp:P}{53.3}
\defres{des1:softbrain-s2_dsp_const:revamp:Prel}{0.447}
\defres{des1:softbrain-s2_dsp_const:revamp:WNS}{\ensuremath{+7.33}}
\defres{des1:softbrain-s2_dsp_const:revamp:knob}{rf}
\defres{des1:softbrain-s2_dsp_const:revamp:mem}{0}
\defres{des1:softbrain-s2_dsp_const:revamp:units}{36/18/21/4}
\defres{des1:softbrain-s2_dsp_const:seqp:A}{0.210}
\defres{des1:softbrain-s2_dsp_const:seqp:Arel}{0.498}
\defres{des1:softbrain-s2_dsp_const:seqp:J}{0.427}
\defres{des1:softbrain-s2_dsp_const:seqp:P}{42.4}
\defres{des1:softbrain-s2_dsp_const:seqp:Prel}{0.355}
\defres{des1:softbrain-s2_dsp_const:seqp:WNS}{\ensuremath{+7.04}}
\defres{des1:softbrain-s2_dsp_const:seqp:knob}{rf}
\defres{des1:softbrain-s2_dsp_const:seqp:mem}{0}
\defres{des1:softbrain-s2_dsp_const:seqp:units}{17/11/4/4}
\defres{des1:softbrain-s2_dsp_const:seqrevamp:A}{0.246}
\defres{des1:softbrain-s2_dsp_const:seqrevamp:Arel}{0.586}
\defres{des1:softbrain-s2_dsp_const:seqrevamp:J}{0.514}
\defres{des1:softbrain-s2_dsp_const:seqrevamp:P}{52.7}
\defres{des1:softbrain-s2_dsp_const:seqrevamp:Prel}{0.441}
\defres{des1:softbrain-s2_dsp_const:seqrevamp:WNS}{\ensuremath{+7.22}}
\defres{des1:softbrain-s2_dsp_const:seqrevamp:knob}{rf}
\defres{des1:softbrain-s2_dsp_const:seqrevamp:mem}{0}
\defres{des1:softbrain-s2_dsp_const:seqrevamp:units}{36/19/19/4}
\defres{des1:softbrain-s2_recur:cd:A}{0.391}
\defres{des1:softbrain-s2_recur:cd:Arel}{0.929}
\defres{des1:softbrain-s2_recur:cd:J}{0.853}
\defres{des1:softbrain-s2_recur:cd:P}{92.7}
\defres{des1:softbrain-s2_recur:cd:Prel}{0.776}
\defres{des1:softbrain-s2_recur:cd:WNS}{\ensuremath{+7.26}}
\defres{des1:softbrain-s2_recur:cd:knob}{rf}
\defres{des1:softbrain-s2_recur:cd:mem}{0}
\defres{des1:softbrain-s2_recur:cd:units}{36/36/36/36}
\defres{des1:softbrain-s2_recur:homo:A}{0.391}
\defres{des1:softbrain-s2_recur:homo:Arel}{0.929}
\defres{des1:softbrain-s2_recur:homo:J}{0.853}
\defres{des1:softbrain-s2_recur:homo:P}{92.7}
\defres{des1:softbrain-s2_recur:homo:Prel}{0.776}
\defres{des1:softbrain-s2_recur:homo:WNS}{\ensuremath{+7.26}}
\defres{des1:softbrain-s2_recur:homo:knob}{rf}
\defres{des1:softbrain-s2_recur:homo:mem}{0}
\defres{des1:softbrain-s2_recur:homo:units}{36/36/36/36}
\defres{des1:softbrain-s2_recur:hwopt:A}{0.391}
\defres{des1:softbrain-s2_recur:hwopt:Arel}{0.929}
\defres{des1:softbrain-s2_recur:hwopt:J}{0.853}
\defres{des1:softbrain-s2_recur:hwopt:P}{92.7}
\defres{des1:softbrain-s2_recur:hwopt:Prel}{0.776}
\defres{des1:softbrain-s2_recur:hwopt:WNS}{\ensuremath{+7.26}}
\defres{des1:softbrain-s2_recur:hwopt:knob}{rf}
\defres{des1:softbrain-s2_recur:hwopt:mem}{0}
\defres{des1:softbrain-s2_recur:hwopt:units}{36/36/36/36}
\defres{des1:softbrain-s2_recur:revamp:A}{0.391}
\defres{des1:softbrain-s2_recur:revamp:Arel}{0.929}
\defres{des1:softbrain-s2_recur:revamp:J}{0.853}
\defres{des1:softbrain-s2_recur:revamp:P}{92.7}
\defres{des1:softbrain-s2_recur:revamp:Prel}{0.776}
\defres{des1:softbrain-s2_recur:revamp:WNS}{\ensuremath{+7.26}}
\defres{des1:softbrain-s2_recur:revamp:knob}{rf}
\defres{des1:softbrain-s2_recur:revamp:mem}{0}
\defres{des1:softbrain-s2_recur:revamp:units}{36/36/36/36}
\defres{des1:softbrain-s2_recur:seqp:A}{0.391}
\defres{des1:softbrain-s2_recur:seqp:Arel}{0.929}
\defres{des1:softbrain-s2_recur:seqp:J}{0.853}
\defres{des1:softbrain-s2_recur:seqp:P}{92.7}
\defres{des1:softbrain-s2_recur:seqp:Prel}{0.776}
\defres{des1:softbrain-s2_recur:seqp:WNS}{\ensuremath{+7.26}}
\defres{des1:softbrain-s2_recur:seqp:knob}{rf}
\defres{des1:softbrain-s2_recur:seqp:mem}{0}
\defres{des1:softbrain-s2_recur:seqp:units}{36/36/36/36}
\defres{des1:softbrain-s2_recur:seqrevamp:A}{0.391}
\defres{des1:softbrain-s2_recur:seqrevamp:Arel}{0.929}
\defres{des1:softbrain-s2_recur:seqrevamp:J}{0.853}
\defres{des1:softbrain-s2_recur:seqrevamp:P}{92.7}
\defres{des1:softbrain-s2_recur:seqrevamp:Prel}{0.776}
\defres{des1:softbrain-s2_recur:seqrevamp:WNS}{\ensuremath{+7.26}}
\defres{des1:softbrain-s2_recur:seqrevamp:knob}{rf}
\defres{des1:softbrain-s2_recur:seqrevamp:mem}{0}
\defres{des1:softbrain-s2_recur:seqrevamp:units}{36/36/36/36}
\defres{des1:softbrain-s2_revamp_apps:cd:A}{0.214}
\defres{des1:softbrain-s2_revamp_apps:cd:Arel}{0.509}
\defres{des1:softbrain-s2_revamp_apps:cd:J}{0.437}
\defres{des1:softbrain-s2_revamp_apps:cd:P}{43.5}
\defres{des1:softbrain-s2_revamp_apps:cd:Prel}{0.364}
\defres{des1:softbrain-s2_revamp_apps:cd:WNS}{\ensuremath{+7.10}}
\defres{des1:softbrain-s2_revamp_apps:cd:knob}{rf}
\defres{des1:softbrain-s2_revamp_apps:cd:mem}{0}
\defres{des1:softbrain-s2_revamp_apps:cd:units}{16/4/14/2}
\defres{des1:softbrain-s2_revamp_apps:homo:A}{0.391}
\defres{des1:softbrain-s2_revamp_apps:homo:Arel}{0.929}
\defres{des1:softbrain-s2_revamp_apps:homo:J}{0.853}
\defres{des1:softbrain-s2_revamp_apps:homo:P}{92.7}
\defres{des1:softbrain-s2_revamp_apps:homo:Prel}{0.776}
\defres{des1:softbrain-s2_revamp_apps:homo:WNS}{\ensuremath{+7.26}}
\defres{des1:softbrain-s2_revamp_apps:homo:knob}{rf}
\defres{des1:softbrain-s2_revamp_apps:homo:mem}{0}
\defres{des1:softbrain-s2_revamp_apps:homo:units}{36/36/36/36}
\defres{des1:softbrain-s2_revamp_apps:hwopt:A}{0.221}
\defres{des1:softbrain-s2_revamp_apps:hwopt:Arel}{0.525}
\defres{des1:softbrain-s2_revamp_apps:hwopt:J}{0.454}
\defres{des1:softbrain-s2_revamp_apps:hwopt:P}{45.7}
\defres{des1:softbrain-s2_revamp_apps:hwopt:Prel}{0.383}
\defres{des1:softbrain-s2_revamp_apps:hwopt:WNS}{\ensuremath{+7.14}}
\defres{des1:softbrain-s2_revamp_apps:hwopt:knob}{rf}
\defres{des1:softbrain-s2_revamp_apps:hwopt:mem}{0}
\defres{des1:softbrain-s2_revamp_apps:hwopt:units}{12/5/15/4}
\defres{des1:softbrain-s2_revamp_apps:revamp:A}{0.247}
\defres{des1:softbrain-s2_revamp_apps:revamp:Arel}{0.589}
\defres{des1:softbrain-s2_revamp_apps:revamp:J}{0.514}
\defres{des1:softbrain-s2_revamp_apps:revamp:P}{52.5}
\defres{des1:softbrain-s2_revamp_apps:revamp:Prel}{0.439}
\defres{des1:softbrain-s2_revamp_apps:revamp:WNS}{\ensuremath{+7.03}}
\defres{des1:softbrain-s2_revamp_apps:revamp:knob}{rf}
\defres{des1:softbrain-s2_revamp_apps:revamp:mem}{0}
\defres{des1:softbrain-s2_revamp_apps:revamp:units}{11/11/30/5}
\defres{des1:softbrain-s2_revamp_apps:seqp:A}{0.214}
\defres{des1:softbrain-s2_revamp_apps:seqp:Arel}{0.508}
\defres{des1:softbrain-s2_revamp_apps:seqp:J}{0.436}
\defres{des1:softbrain-s2_revamp_apps:seqp:P}{43.4}
\defres{des1:softbrain-s2_revamp_apps:seqp:Prel}{0.364}
\defres{des1:softbrain-s2_revamp_apps:seqp:WNS}{\ensuremath{+7.18}}
\defres{des1:softbrain-s2_revamp_apps:seqp:knob}{rf}
\defres{des1:softbrain-s2_revamp_apps:seqp:mem}{0}
\defres{des1:softbrain-s2_revamp_apps:seqp:units}{19/5/15/1}
\defres{des1:softbrain-s2_revamp_apps:seqrevamp:A}{0.248}
\defres{des1:softbrain-s2_revamp_apps:seqrevamp:Arel}{0.590}
\defres{des1:softbrain-s2_revamp_apps:seqrevamp:J}{0.515}
\defres{des1:softbrain-s2_revamp_apps:seqrevamp:P}{52.6}
\defres{des1:softbrain-s2_revamp_apps:seqrevamp:Prel}{0.440}
\defres{des1:softbrain-s2_revamp_apps:seqrevamp:WNS}{\ensuremath{+7.27}}
\defres{des1:softbrain-s2_revamp_apps:seqrevamp:knob}{rf}
\defres{des1:softbrain-s2_revamp_apps:seqrevamp:mem}{0}
\defres{des1:softbrain-s2_revamp_apps:seqrevamp:units}{13/11/29/5}
\defres{des:adres-constructed_dsp_literal:cd:A}{0.424}
\defres{des:adres-constructed_dsp_literal:cd:Arel}{0.985}
\defres{des:adres-constructed_dsp_literal:cd:J}{0.970}
\defres{des:adres-constructed_dsp_literal:cd:P}{119.0}
\defres{des:adres-constructed_dsp_literal:cd:Prel}{0.954}
\defres{des:adres-constructed_dsp_literal:cd:WNS}{\ensuremath{+4.90}}
\defres{des:adres-constructed_dsp_literal:cd:knob}{rf}
\defres{des:adres-constructed_dsp_literal:cd:mem}{8}
\defres{des:adres-constructed_dsp_literal:cd:units}{16/16/16/16}
\defres{des:adres-constructed_dsp_literal:homo:A}{0.424}
\defres{des:adres-constructed_dsp_literal:homo:Arel}{0.985}
\defres{des:adres-constructed_dsp_literal:homo:J}{0.970}
\defres{des:adres-constructed_dsp_literal:homo:P}{119.0}
\defres{des:adres-constructed_dsp_literal:homo:Prel}{0.954}
\defres{des:adres-constructed_dsp_literal:homo:WNS}{\ensuremath{+4.90}}
\defres{des:adres-constructed_dsp_literal:homo:knob}{rf}
\defres{des:adres-constructed_dsp_literal:homo:mem}{8}
\defres{des:adres-constructed_dsp_literal:homo:units}{16/16/16/16}
\defres{des:adres-constructed_dsp_literal:hwopt:A}{0.424}
\defres{des:adres-constructed_dsp_literal:hwopt:Arel}{0.985}
\defres{des:adres-constructed_dsp_literal:hwopt:J}{0.970}
\defres{des:adres-constructed_dsp_literal:hwopt:P}{119.0}
\defres{des:adres-constructed_dsp_literal:hwopt:Prel}{0.954}
\defres{des:adres-constructed_dsp_literal:hwopt:WNS}{\ensuremath{+4.90}}
\defres{des:adres-constructed_dsp_literal:hwopt:knob}{rf}
\defres{des:adres-constructed_dsp_literal:hwopt:mem}{8}
\defres{des:adres-constructed_dsp_literal:hwopt:units}{16/16/16/16}
\defres{des:adres-constructed_dsp_literal:revamp:A}{0.424}
\defres{des:adres-constructed_dsp_literal:revamp:Arel}{0.985}
\defres{des:adres-constructed_dsp_literal:revamp:J}{0.970}
\defres{des:adres-constructed_dsp_literal:revamp:P}{119.0}
\defres{des:adres-constructed_dsp_literal:revamp:Prel}{0.954}
\defres{des:adres-constructed_dsp_literal:revamp:WNS}{\ensuremath{+4.90}}
\defres{des:adres-constructed_dsp_literal:revamp:knob}{rf}
\defres{des:adres-constructed_dsp_literal:revamp:mem}{8}
\defres{des:adres-constructed_dsp_literal:revamp:units}{16/16/16/16}
\defres{des:adres-constructed_dsp_literal:seqp:A}{0.424}
\defres{des:adres-constructed_dsp_literal:seqp:Arel}{0.985}
\defres{des:adres-constructed_dsp_literal:seqp:J}{0.970}
\defres{des:adres-constructed_dsp_literal:seqp:P}{119.0}
\defres{des:adres-constructed_dsp_literal:seqp:Prel}{0.954}
\defres{des:adres-constructed_dsp_literal:seqp:WNS}{\ensuremath{+4.90}}
\defres{des:adres-constructed_dsp_literal:seqp:knob}{rf}
\defres{des:adres-constructed_dsp_literal:seqp:mem}{8}
\defres{des:adres-constructed_dsp_literal:seqp:units}{16/16/16/16}
\defres{des:adres-constructed_dsp_literal:seqrevamp:A}{0.424}
\defres{des:adres-constructed_dsp_literal:seqrevamp:Arel}{0.985}
\defres{des:adres-constructed_dsp_literal:seqrevamp:J}{0.970}
\defres{des:adres-constructed_dsp_literal:seqrevamp:P}{119.0}
\defres{des:adres-constructed_dsp_literal:seqrevamp:Prel}{0.954}
\defres{des:adres-constructed_dsp_literal:seqrevamp:WNS}{\ensuremath{+4.90}}
\defres{des:adres-constructed_dsp_literal:seqrevamp:knob}{rf}
\defres{des:adres-constructed_dsp_literal:seqrevamp:mem}{8}
\defres{des:adres-constructed_dsp_literal:seqrevamp:units}{16/16/16/16}
\defres{des:adres-constructed_int_apps:cd:A}{0.225}
\defres{des:adres-constructed_int_apps:cd:Arel}{0.523}
\defres{des:adres-constructed_int_apps:cd:J}{0.469}
\defres{des:adres-constructed_int_apps:cd:P}{51.9}
\defres{des:adres-constructed_int_apps:cd:Prel}{0.416}
\defres{des:adres-constructed_int_apps:cd:WNS}{\ensuremath{+4.69}}
\defres{des:adres-constructed_int_apps:cd:knob}{config_rf}
\defres{des:adres-constructed_int_apps:cd:mem}{8}
\defres{des:adres-constructed_int_apps:cd:units}{16/16/16/16}
\defres{des:adres-constructed_int_apps:homo:A}{0.225}
\defres{des:adres-constructed_int_apps:homo:Arel}{0.523}
\defres{des:adres-constructed_int_apps:homo:J}{0.469}
\defres{des:adres-constructed_int_apps:homo:P}{51.9}
\defres{des:adres-constructed_int_apps:homo:Prel}{0.416}
\defres{des:adres-constructed_int_apps:homo:WNS}{\ensuremath{+4.69}}
\defres{des:adres-constructed_int_apps:homo:knob}{config_rf}
\defres{des:adres-constructed_int_apps:homo:mem}{8}
\defres{des:adres-constructed_int_apps:homo:units}{16/16/16/16}
\defres{des:adres-constructed_int_apps:hwopt:A}{0.225}
\defres{des:adres-constructed_int_apps:hwopt:Arel}{0.523}
\defres{des:adres-constructed_int_apps:hwopt:J}{0.469}
\defres{des:adres-constructed_int_apps:hwopt:P}{51.9}
\defres{des:adres-constructed_int_apps:hwopt:Prel}{0.416}
\defres{des:adres-constructed_int_apps:hwopt:WNS}{\ensuremath{+4.69}}
\defres{des:adres-constructed_int_apps:hwopt:knob}{config_rf}
\defres{des:adres-constructed_int_apps:hwopt:mem}{8}
\defres{des:adres-constructed_int_apps:hwopt:units}{16/16/16/16}
\defres{des:adres-constructed_int_apps:revamp:A}{0.225}
\defres{des:adres-constructed_int_apps:revamp:Arel}{0.523}
\defres{des:adres-constructed_int_apps:revamp:J}{0.469}
\defres{des:adres-constructed_int_apps:revamp:P}{51.9}
\defres{des:adres-constructed_int_apps:revamp:Prel}{0.416}
\defres{des:adres-constructed_int_apps:revamp:WNS}{\ensuremath{+4.69}}
\defres{des:adres-constructed_int_apps:revamp:knob}{config_rf}
\defres{des:adres-constructed_int_apps:revamp:mem}{8}
\defres{des:adres-constructed_int_apps:revamp:units}{16/16/16/16}
\defres{des:adres-constructed_int_apps:seqp:A}{0.225}
\defres{des:adres-constructed_int_apps:seqp:Arel}{0.523}
\defres{des:adres-constructed_int_apps:seqp:J}{0.469}
\defres{des:adres-constructed_int_apps:seqp:P}{51.9}
\defres{des:adres-constructed_int_apps:seqp:Prel}{0.416}
\defres{des:adres-constructed_int_apps:seqp:WNS}{\ensuremath{+4.69}}
\defres{des:adres-constructed_int_apps:seqp:knob}{config_rf}
\defres{des:adres-constructed_int_apps:seqp:mem}{8}
\defres{des:adres-constructed_int_apps:seqp:units}{16/16/16/16}
\defres{des:adres-constructed_int_apps:seqrevamp:A}{0.155}
\defres{des:adres-constructed_int_apps:seqrevamp:Arel}{0.361}
\defres{des:adres-constructed_int_apps:seqrevamp:J}{0.308}
\defres{des:adres-constructed_int_apps:seqrevamp:P}{31.7}
\defres{des:adres-constructed_int_apps:seqrevamp:Prel}{0.254}
\defres{des:adres-constructed_int_apps:seqrevamp:WNS}{\ensuremath{+5.20}}
\defres{des:adres-constructed_int_apps:seqrevamp:knob}{config_rf}
\defres{des:adres-constructed_int_apps:seqrevamp:mem}{8}
\defres{des:adres-constructed_int_apps:seqrevamp:units}{16/2/1/5}
\defres{des:adres-constructed_suiteb:cd:A}{0.143}
\defres{des:adres-constructed_suiteb:cd:Arel}{0.331}
\defres{des:adres-constructed_suiteb:cd:J}{0.282}
\defres{des:adres-constructed_suiteb:cd:P}{29.1}
\defres{des:adres-constructed_suiteb:cd:Prel}{0.233}
\defres{des:adres-constructed_suiteb:cd:WNS}{\ensuremath{+5.13}}
\defres{des:adres-constructed_suiteb:cd:knob}{config_rf}
\defres{des:adres-constructed_suiteb:cd:mem}{8}
\defres{des:adres-constructed_suiteb:cd:units}{11/2/1/2}
\defres{des:adres-constructed_suiteb:homo:A}{0.225}
\defres{des:adres-constructed_suiteb:homo:Arel}{0.523}
\defres{des:adres-constructed_suiteb:homo:J}{0.469}
\defres{des:adres-constructed_suiteb:homo:P}{51.9}
\defres{des:adres-constructed_suiteb:homo:Prel}{0.416}
\defres{des:adres-constructed_suiteb:homo:WNS}{\ensuremath{+4.69}}
\defres{des:adres-constructed_suiteb:homo:knob}{config_rf}
\defres{des:adres-constructed_suiteb:homo:mem}{8}
\defres{des:adres-constructed_suiteb:homo:units}{16/16/16/16}
\defres{des:adres-constructed_suiteb:hwopt:A}{0.144}
\defres{des:adres-constructed_suiteb:hwopt:Arel}{0.335}
\defres{des:adres-constructed_suiteb:hwopt:J}{0.285}
\defres{des:adres-constructed_suiteb:hwopt:P}{29.4}
\defres{des:adres-constructed_suiteb:hwopt:Prel}{0.236}
\defres{des:adres-constructed_suiteb:hwopt:WNS}{\ensuremath{+5.00}}
\defres{des:adres-constructed_suiteb:hwopt:knob}{config_rf}
\defres{des:adres-constructed_suiteb:hwopt:mem}{8}
\defres{des:adres-constructed_suiteb:hwopt:units}{11/2/2/2}
\defres{des:adres-constructed_suiteb:revamp:A}{0.158}
\defres{des:adres-constructed_suiteb:revamp:Arel}{0.368}
\defres{des:adres-constructed_suiteb:revamp:J}{0.315}
\defres{des:adres-constructed_suiteb:revamp:P}{32.8}
\defres{des:adres-constructed_suiteb:revamp:Prel}{0.263}
\defres{des:adres-constructed_suiteb:revamp:WNS}{\ensuremath{+4.88}}
\defres{des:adres-constructed_suiteb:revamp:knob}{config_rf}
\defres{des:adres-constructed_suiteb:revamp:mem}{8}
\defres{des:adres-constructed_suiteb:revamp:units}{16/2/3/5}
\defres{des:adres-constructed_suiteb:seqp:A}{0.144}
\defres{des:adres-constructed_suiteb:seqp:Arel}{0.335}
\defres{des:adres-constructed_suiteb:seqp:J}{0.285}
\defres{des:adres-constructed_suiteb:seqp:P}{29.4}
\defres{des:adres-constructed_suiteb:seqp:Prel}{0.236}
\defres{des:adres-constructed_suiteb:seqp:WNS}{\ensuremath{+5.00}}
\defres{des:adres-constructed_suiteb:seqp:knob}{config_rf}
\defres{des:adres-constructed_suiteb:seqp:mem}{8}
\defres{des:adres-constructed_suiteb:seqp:units}{11/2/2/2}
\defres{des:adres-constructed_suiteb:seqrevamp:A}{0.158}
\defres{des:adres-constructed_suiteb:seqrevamp:Arel}{0.368}
\defres{des:adres-constructed_suiteb:seqrevamp:J}{0.315}
\defres{des:adres-constructed_suiteb:seqrevamp:P}{32.8}
\defres{des:adres-constructed_suiteb:seqrevamp:Prel}{0.263}
\defres{des:adres-constructed_suiteb:seqrevamp:WNS}{\ensuremath{+4.88}}
\defres{des:adres-constructed_suiteb:seqrevamp:knob}{config_rf}
\defres{des:adres-constructed_suiteb:seqrevamp:mem}{8}
\defres{des:adres-constructed_suiteb:seqrevamp:units}{16/2/3/5}
\defres{des:adres-s2_crypto:cd:A}{0.424}
\defres{des:adres-s2_crypto:cd:Arel}{0.985}
\defres{des:adres-s2_crypto:cd:J}{0.970}
\defres{des:adres-s2_crypto:cd:P}{119.0}
\defres{des:adres-s2_crypto:cd:Prel}{0.954}
\defres{des:adres-s2_crypto:cd:WNS}{\ensuremath{+4.90}}
\defres{des:adres-s2_crypto:cd:knob}{rf}
\defres{des:adres-s2_crypto:cd:mem}{8}
\defres{des:adres-s2_crypto:cd:units}{16/16/16/16}
\defres{des:adres-s2_crypto:homo:A}{0.424}
\defres{des:adres-s2_crypto:homo:Arel}{0.985}
\defres{des:adres-s2_crypto:homo:J}{0.970}
\defres{des:adres-s2_crypto:homo:P}{119.0}
\defres{des:adres-s2_crypto:homo:Prel}{0.954}
\defres{des:adres-s2_crypto:homo:WNS}{\ensuremath{+4.90}}
\defres{des:adres-s2_crypto:homo:knob}{rf}
\defres{des:adres-s2_crypto:homo:mem}{8}
\defres{des:adres-s2_crypto:homo:units}{16/16/16/16}
\defres{des:adres-s2_crypto:hwopt:A}{0.424}
\defres{des:adres-s2_crypto:hwopt:Arel}{0.985}
\defres{des:adres-s2_crypto:hwopt:J}{0.970}
\defres{des:adres-s2_crypto:hwopt:P}{119.0}
\defres{des:adres-s2_crypto:hwopt:Prel}{0.954}
\defres{des:adres-s2_crypto:hwopt:WNS}{\ensuremath{+4.90}}
\defres{des:adres-s2_crypto:hwopt:knob}{rf}
\defres{des:adres-s2_crypto:hwopt:mem}{8}
\defres{des:adres-s2_crypto:hwopt:units}{16/16/16/16}
\defres{des:adres-s2_crypto:revamp:A}{0.424}
\defres{des:adres-s2_crypto:revamp:Arel}{0.985}
\defres{des:adres-s2_crypto:revamp:J}{0.970}
\defres{des:adres-s2_crypto:revamp:P}{119.0}
\defres{des:adres-s2_crypto:revamp:Prel}{0.954}
\defres{des:adres-s2_crypto:revamp:WNS}{\ensuremath{+4.90}}
\defres{des:adres-s2_crypto:revamp:knob}{rf}
\defres{des:adres-s2_crypto:revamp:mem}{8}
\defres{des:adres-s2_crypto:revamp:units}{16/16/16/16}
\defres{des:adres-s2_crypto:seqp:A}{0.424}
\defres{des:adres-s2_crypto:seqp:Arel}{0.985}
\defres{des:adres-s2_crypto:seqp:J}{0.970}
\defres{des:adres-s2_crypto:seqp:P}{119.0}
\defres{des:adres-s2_crypto:seqp:Prel}{0.954}
\defres{des:adres-s2_crypto:seqp:WNS}{\ensuremath{+4.90}}
\defres{des:adres-s2_crypto:seqp:knob}{rf}
\defres{des:adres-s2_crypto:seqp:mem}{8}
\defres{des:adres-s2_crypto:seqp:units}{16/16/16/16}
\defres{des:adres-s2_crypto:seqrevamp:A}{0.424}
\defres{des:adres-s2_crypto:seqrevamp:Arel}{0.985}
\defres{des:adres-s2_crypto:seqrevamp:J}{0.970}
\defres{des:adres-s2_crypto:seqrevamp:P}{119.0}
\defres{des:adres-s2_crypto:seqrevamp:Prel}{0.954}
\defres{des:adres-s2_crypto:seqrevamp:WNS}{\ensuremath{+4.90}}
\defres{des:adres-s2_crypto:seqrevamp:knob}{rf}
\defres{des:adres-s2_crypto:seqrevamp:mem}{8}
\defres{des:adres-s2_crypto:seqrevamp:units}{16/16/16/16}
\defres{des:adres-s2_dsp_const:cd:A}{0.424}
\defres{des:adres-s2_dsp_const:cd:Arel}{0.985}
\defres{des:adres-s2_dsp_const:cd:J}{0.970}
\defres{des:adres-s2_dsp_const:cd:P}{119.0}
\defres{des:adres-s2_dsp_const:cd:Prel}{0.954}
\defres{des:adres-s2_dsp_const:cd:WNS}{\ensuremath{+4.90}}
\defres{des:adres-s2_dsp_const:cd:knob}{rf}
\defres{des:adres-s2_dsp_const:cd:mem}{8}
\defres{des:adres-s2_dsp_const:cd:units}{16/16/16/16}
\defres{des:adres-s2_dsp_const:homo:A}{0.424}
\defres{des:adres-s2_dsp_const:homo:Arel}{0.985}
\defres{des:adres-s2_dsp_const:homo:J}{0.970}
\defres{des:adres-s2_dsp_const:homo:P}{119.0}
\defres{des:adres-s2_dsp_const:homo:Prel}{0.954}
\defres{des:adres-s2_dsp_const:homo:WNS}{\ensuremath{+4.90}}
\defres{des:adres-s2_dsp_const:homo:knob}{rf}
\defres{des:adres-s2_dsp_const:homo:mem}{8}
\defres{des:adres-s2_dsp_const:homo:units}{16/16/16/16}
\defres{des:adres-s2_dsp_const:hwopt:A}{0.424}
\defres{des:adres-s2_dsp_const:hwopt:Arel}{0.985}
\defres{des:adres-s2_dsp_const:hwopt:J}{0.970}
\defres{des:adres-s2_dsp_const:hwopt:P}{119.0}
\defres{des:adres-s2_dsp_const:hwopt:Prel}{0.954}
\defres{des:adres-s2_dsp_const:hwopt:WNS}{\ensuremath{+4.90}}
\defres{des:adres-s2_dsp_const:hwopt:knob}{rf}
\defres{des:adres-s2_dsp_const:hwopt:mem}{8}
\defres{des:adres-s2_dsp_const:hwopt:units}{16/16/16/16}
\defres{des:adres-s2_dsp_const:revamp:A}{0.424}
\defres{des:adres-s2_dsp_const:revamp:Arel}{0.985}
\defres{des:adres-s2_dsp_const:revamp:J}{0.970}
\defres{des:adres-s2_dsp_const:revamp:P}{119.0}
\defres{des:adres-s2_dsp_const:revamp:Prel}{0.954}
\defres{des:adres-s2_dsp_const:revamp:WNS}{\ensuremath{+4.90}}
\defres{des:adres-s2_dsp_const:revamp:knob}{rf}
\defres{des:adres-s2_dsp_const:revamp:mem}{8}
\defres{des:adres-s2_dsp_const:revamp:units}{16/16/16/16}
\defres{des:adres-s2_dsp_const:seqp:A}{0.424}
\defres{des:adres-s2_dsp_const:seqp:Arel}{0.985}
\defres{des:adres-s2_dsp_const:seqp:J}{0.970}
\defres{des:adres-s2_dsp_const:seqp:P}{119.0}
\defres{des:adres-s2_dsp_const:seqp:Prel}{0.954}
\defres{des:adres-s2_dsp_const:seqp:WNS}{\ensuremath{+4.90}}
\defres{des:adres-s2_dsp_const:seqp:knob}{rf}
\defres{des:adres-s2_dsp_const:seqp:mem}{8}
\defres{des:adres-s2_dsp_const:seqp:units}{16/16/16/16}
\defres{des:adres-s2_dsp_const:seqrevamp:A}{0.424}
\defres{des:adres-s2_dsp_const:seqrevamp:Arel}{0.985}
\defres{des:adres-s2_dsp_const:seqrevamp:J}{0.970}
\defres{des:adres-s2_dsp_const:seqrevamp:P}{119.0}
\defres{des:adres-s2_dsp_const:seqrevamp:Prel}{0.954}
\defres{des:adres-s2_dsp_const:seqrevamp:WNS}{\ensuremath{+4.90}}
\defres{des:adres-s2_dsp_const:seqrevamp:knob}{rf}
\defres{des:adres-s2_dsp_const:seqrevamp:mem}{8}
\defres{des:adres-s2_dsp_const:seqrevamp:units}{16/16/16/16}
\defres{des:adres-s2_recur:cd:A}{0.424}
\defres{des:adres-s2_recur:cd:Arel}{0.985}
\defres{des:adres-s2_recur:cd:J}{0.970}
\defres{des:adres-s2_recur:cd:P}{119.0}
\defres{des:adres-s2_recur:cd:Prel}{0.954}
\defres{des:adres-s2_recur:cd:WNS}{\ensuremath{+4.90}}
\defres{des:adres-s2_recur:cd:knob}{rf}
\defres{des:adres-s2_recur:cd:mem}{8}
\defres{des:adres-s2_recur:cd:units}{16/16/16/16}
\defres{des:adres-s2_recur:homo:A}{0.424}
\defres{des:adres-s2_recur:homo:Arel}{0.985}
\defres{des:adres-s2_recur:homo:J}{0.970}
\defres{des:adres-s2_recur:homo:P}{119.0}
\defres{des:adres-s2_recur:homo:Prel}{0.954}
\defres{des:adres-s2_recur:homo:WNS}{\ensuremath{+4.90}}
\defres{des:adres-s2_recur:homo:knob}{rf}
\defres{des:adres-s2_recur:homo:mem}{8}
\defres{des:adres-s2_recur:homo:units}{16/16/16/16}
\defres{des:adres-s2_recur:hwopt:A}{0.424}
\defres{des:adres-s2_recur:hwopt:Arel}{0.985}
\defres{des:adres-s2_recur:hwopt:J}{0.970}
\defres{des:adres-s2_recur:hwopt:P}{119.0}
\defres{des:adres-s2_recur:hwopt:Prel}{0.954}
\defres{des:adres-s2_recur:hwopt:WNS}{\ensuremath{+4.90}}
\defres{des:adres-s2_recur:hwopt:knob}{rf}
\defres{des:adres-s2_recur:hwopt:mem}{8}
\defres{des:adres-s2_recur:hwopt:units}{16/16/16/16}
\defres{des:adres-s2_recur:revamp:A}{0.424}
\defres{des:adres-s2_recur:revamp:Arel}{0.985}
\defres{des:adres-s2_recur:revamp:J}{0.970}
\defres{des:adres-s2_recur:revamp:P}{119.0}
\defres{des:adres-s2_recur:revamp:Prel}{0.954}
\defres{des:adres-s2_recur:revamp:WNS}{\ensuremath{+4.90}}
\defres{des:adres-s2_recur:revamp:knob}{rf}
\defres{des:adres-s2_recur:revamp:mem}{8}
\defres{des:adres-s2_recur:revamp:units}{16/16/16/16}
\defres{des:adres-s2_recur:seqp:A}{0.424}
\defres{des:adres-s2_recur:seqp:Arel}{0.985}
\defres{des:adres-s2_recur:seqp:J}{0.970}
\defres{des:adres-s2_recur:seqp:P}{119.0}
\defres{des:adres-s2_recur:seqp:Prel}{0.954}
\defres{des:adres-s2_recur:seqp:WNS}{\ensuremath{+4.90}}
\defres{des:adres-s2_recur:seqp:knob}{rf}
\defres{des:adres-s2_recur:seqp:mem}{8}
\defres{des:adres-s2_recur:seqp:units}{16/16/16/16}
\defres{des:adres-s2_recur:seqrevamp:A}{0.424}
\defres{des:adres-s2_recur:seqrevamp:Arel}{0.985}
\defres{des:adres-s2_recur:seqrevamp:J}{0.970}
\defres{des:adres-s2_recur:seqrevamp:P}{119.0}
\defres{des:adres-s2_recur:seqrevamp:Prel}{0.954}
\defres{des:adres-s2_recur:seqrevamp:WNS}{\ensuremath{+4.90}}
\defres{des:adres-s2_recur:seqrevamp:knob}{rf}
\defres{des:adres-s2_recur:seqrevamp:mem}{8}
\defres{des:adres-s2_recur:seqrevamp:units}{16/16/16/16}
\defres{des:adres-s2_revamp_apps:cd:A}{0.424}
\defres{des:adres-s2_revamp_apps:cd:Arel}{0.985}
\defres{des:adres-s2_revamp_apps:cd:J}{0.970}
\defres{des:adres-s2_revamp_apps:cd:P}{119.0}
\defres{des:adres-s2_revamp_apps:cd:Prel}{0.954}
\defres{des:adres-s2_revamp_apps:cd:WNS}{\ensuremath{+4.90}}
\defres{des:adres-s2_revamp_apps:cd:knob}{rf}
\defres{des:adres-s2_revamp_apps:cd:mem}{8}
\defres{des:adres-s2_revamp_apps:cd:units}{16/16/16/16}
\defres{des:adres-s2_revamp_apps:homo:A}{0.424}
\defres{des:adres-s2_revamp_apps:homo:Arel}{0.985}
\defres{des:adres-s2_revamp_apps:homo:J}{0.970}
\defres{des:adres-s2_revamp_apps:homo:P}{119.0}
\defres{des:adres-s2_revamp_apps:homo:Prel}{0.954}
\defres{des:adres-s2_revamp_apps:homo:WNS}{\ensuremath{+4.90}}
\defres{des:adres-s2_revamp_apps:homo:knob}{rf}
\defres{des:adres-s2_revamp_apps:homo:mem}{8}
\defres{des:adres-s2_revamp_apps:homo:units}{16/16/16/16}
\defres{des:adres-s2_revamp_apps:hwopt:A}{0.424}
\defres{des:adres-s2_revamp_apps:hwopt:Arel}{0.985}
\defres{des:adres-s2_revamp_apps:hwopt:J}{0.970}
\defres{des:adres-s2_revamp_apps:hwopt:P}{119.0}
\defres{des:adres-s2_revamp_apps:hwopt:Prel}{0.954}
\defres{des:adres-s2_revamp_apps:hwopt:WNS}{\ensuremath{+4.90}}
\defres{des:adres-s2_revamp_apps:hwopt:knob}{rf}
\defres{des:adres-s2_revamp_apps:hwopt:mem}{8}
\defres{des:adres-s2_revamp_apps:hwopt:units}{16/16/16/16}
\defres{des:adres-s2_revamp_apps:revamp:A}{0.424}
\defres{des:adres-s2_revamp_apps:revamp:Arel}{0.985}
\defres{des:adres-s2_revamp_apps:revamp:J}{0.970}
\defres{des:adres-s2_revamp_apps:revamp:P}{119.0}
\defres{des:adres-s2_revamp_apps:revamp:Prel}{0.954}
\defres{des:adres-s2_revamp_apps:revamp:WNS}{\ensuremath{+4.90}}
\defres{des:adres-s2_revamp_apps:revamp:knob}{rf}
\defres{des:adres-s2_revamp_apps:revamp:mem}{8}
\defres{des:adres-s2_revamp_apps:revamp:units}{16/16/16/16}
\defres{des:adres-s2_revamp_apps:seqp:A}{0.424}
\defres{des:adres-s2_revamp_apps:seqp:Arel}{0.985}
\defres{des:adres-s2_revamp_apps:seqp:J}{0.970}
\defres{des:adres-s2_revamp_apps:seqp:P}{119.0}
\defres{des:adres-s2_revamp_apps:seqp:Prel}{0.954}
\defres{des:adres-s2_revamp_apps:seqp:WNS}{\ensuremath{+4.90}}
\defres{des:adres-s2_revamp_apps:seqp:knob}{rf}
\defres{des:adres-s2_revamp_apps:seqp:mem}{8}
\defres{des:adres-s2_revamp_apps:seqp:units}{16/16/16/16}
\defres{des:adres-s2_revamp_apps:seqrevamp:A}{0.424}
\defres{des:adres-s2_revamp_apps:seqrevamp:Arel}{0.985}
\defres{des:adres-s2_revamp_apps:seqrevamp:J}{0.970}
\defres{des:adres-s2_revamp_apps:seqrevamp:P}{119.0}
\defres{des:adres-s2_revamp_apps:seqrevamp:Prel}{0.954}
\defres{des:adres-s2_revamp_apps:seqrevamp:WNS}{\ensuremath{+4.90}}
\defres{des:adres-s2_revamp_apps:seqrevamp:knob}{rf}
\defres{des:adres-s2_revamp_apps:seqrevamp:mem}{8}
\defres{des:adres-s2_revamp_apps:seqrevamp:units}{16/16/16/16}
\defres{des:adres:hwopt:fullpct}{100}
\defres{des:adres:hwopt:fullruns}{40}
\defres{des:adres:hwopt:nfull}{4}
\defres{des:adres:hwopt:nfulle1}{4}
\defres{des:adres:hwopt:nfullr0}{4}
\defres{des:adres:hwopt:nruns}{40}
\defres{des:adres:revamp:fullpct}{100}
\defres{des:adres:revamp:fullruns}{40}
\defres{des:adres:revamp:nfull}{4}
\defres{des:adres:revamp:nfulle1}{4}
\defres{des:adres:revamp:nfullr0}{4}
\defres{des:adres:revamp:nruns}{40}
\defres{des:hycube-bzip2:cd:A}{0.181}
\defres{des:hycube-bzip2:cd:Arel}{0.391}
\defres{des:hycube-bzip2:cd:J}{0.371}
\defres{des:hycube-bzip2:cd:P}{34.6}
\defres{des:hycube-bzip2:cd:Prel}{0.351}
\defres{des:hycube-bzip2:cd:WNS}{\ensuremath{-3.16}}
\defres{des:hycube-bzip2:cd:knob}{config}
\defres{des:hycube-bzip2:cd:mem}{4}
\defres{des:hycube-bzip2:cd:units}{9/2/5/0}
\defres{des:hycube-bzip2:homo:A}{0.256}
\defres{des:hycube-bzip2:homo:Arel}{0.551}
\defres{des:hycube-bzip2:homo:J}{0.514}
\defres{des:hycube-bzip2:homo:P}{47.1}
\defres{des:hycube-bzip2:homo:Prel}{0.478}
\defres{des:hycube-bzip2:homo:WNS}{\ensuremath{-3.96}}
\defres{des:hycube-bzip2:homo:knob}{config}
\defres{des:hycube-bzip2:homo:mem}{4}
\defres{des:hycube-bzip2:homo:units}{16/16/16/16}
\defres{des:hycube-bzip2:hwopt:A}{0.183}
\defres{des:hycube-bzip2:hwopt:Arel}{0.394}
\defres{des:hycube-bzip2:hwopt:J}{0.375}
\defres{des:hycube-bzip2:hwopt:P}{35.0}
\defres{des:hycube-bzip2:hwopt:Prel}{0.356}
\defres{des:hycube-bzip2:hwopt:WNS}{\ensuremath{-3.05}}
\defres{des:hycube-bzip2:hwopt:knob}{config}
\defres{des:hycube-bzip2:hwopt:mem}{4}
\defres{des:hycube-bzip2:hwopt:units}{9/1/6/0}
\defres{des:hycube-bzip2:revamp:A}{0.192}
\defres{des:hycube-bzip2:revamp:Arel}{0.413}
\defres{des:hycube-bzip2:revamp:J}{0.399}
\defres{des:hycube-bzip2:revamp:P}{37.9}
\defres{des:hycube-bzip2:revamp:Prel}{0.385}
\defres{des:hycube-bzip2:revamp:WNS}{\ensuremath{-3.00}}
\defres{des:hycube-bzip2:revamp:knob}{config}
\defres{des:hycube-bzip2:revamp:mem}{4}
\defres{des:hycube-bzip2:revamp:units}{16/2/9/0}
\defres{des:hycube-bzip2:seqp:A}{0.181}
\defres{des:hycube-bzip2:seqp:Arel}{0.391}
\defres{des:hycube-bzip2:seqp:J}{0.370}
\defres{des:hycube-bzip2:seqp:P}{34.4}
\defres{des:hycube-bzip2:seqp:Prel}{0.349}
\defres{des:hycube-bzip2:seqp:WNS}{\ensuremath{-3.42}}
\defres{des:hycube-bzip2:seqp:knob}{config}
\defres{des:hycube-bzip2:seqp:mem}{4}
\defres{des:hycube-bzip2:seqp:units}{9/5/4/0}
\defres{des:hycube-bzip2:seqrevamp:A}{0.192}
\defres{des:hycube-bzip2:seqrevamp:Arel}{0.413}
\defres{des:hycube-bzip2:seqrevamp:J}{0.399}
\defres{des:hycube-bzip2:seqrevamp:P}{37.9}
\defres{des:hycube-bzip2:seqrevamp:Prel}{0.385}
\defres{des:hycube-bzip2:seqrevamp:WNS}{\ensuremath{-3.00}}
\defres{des:hycube-bzip2:seqrevamp:knob}{config}
\defres{des:hycube-bzip2:seqrevamp:mem}{4}
\defres{des:hycube-bzip2:seqrevamp:units}{16/2/9/0}
\defres{des:hycube-constructed_int_apps:cd:A}{0.185}
\defres{des:hycube-constructed_int_apps:cd:Arel}{0.398}
\defres{des:hycube-constructed_int_apps:cd:J}{0.368}
\defres{des:hycube-constructed_int_apps:cd:P}{33.4}
\defres{des:hycube-constructed_int_apps:cd:Prel}{0.339}
\defres{des:hycube-constructed_int_apps:cd:WNS}{\ensuremath{-3.34}}
\defres{des:hycube-constructed_int_apps:cd:knob}{config}
\defres{des:hycube-constructed_int_apps:cd:mem}{4}
\defres{des:hycube-constructed_int_apps:cd:units}{9/3/1/3}
\defres{des:hycube-constructed_int_apps:homo:A}{0.256}
\defres{des:hycube-constructed_int_apps:homo:Arel}{0.551}
\defres{des:hycube-constructed_int_apps:homo:J}{0.514}
\defres{des:hycube-constructed_int_apps:homo:P}{47.1}
\defres{des:hycube-constructed_int_apps:homo:Prel}{0.478}
\defres{des:hycube-constructed_int_apps:homo:WNS}{\ensuremath{-3.96}}
\defres{des:hycube-constructed_int_apps:homo:knob}{config}
\defres{des:hycube-constructed_int_apps:homo:mem}{4}
\defres{des:hycube-constructed_int_apps:homo:units}{16/16/16/16}
\defres{des:hycube-constructed_int_apps:hwopt:A}{0.187}
\defres{des:hycube-constructed_int_apps:hwopt:Arel}{0.403}
\defres{des:hycube-constructed_int_apps:hwopt:J}{0.376}
\defres{des:hycube-constructed_int_apps:hwopt:P}{34.4}
\defres{des:hycube-constructed_int_apps:hwopt:Prel}{0.350}
\defres{des:hycube-constructed_int_apps:hwopt:WNS}{\ensuremath{-3.43}}
\defres{des:hycube-constructed_int_apps:hwopt:knob}{config}
\defres{des:hycube-constructed_int_apps:hwopt:mem}{4}
\defres{des:hycube-constructed_int_apps:hwopt:units}{9/2/2/3}
\defres{des:hycube-constructed_int_apps:revamp:A}{0.199}
\defres{des:hycube-constructed_int_apps:revamp:Arel}{0.429}
\defres{des:hycube-constructed_int_apps:revamp:J}{0.400}
\defres{des:hycube-constructed_int_apps:revamp:P}{36.6}
\defres{des:hycube-constructed_int_apps:revamp:Prel}{0.371}
\defres{des:hycube-constructed_int_apps:revamp:WNS}{\ensuremath{-3.23}}
\defres{des:hycube-constructed_int_apps:revamp:knob}{config}
\defres{des:hycube-constructed_int_apps:revamp:mem}{4}
\defres{des:hycube-constructed_int_apps:revamp:units}{16/2/4/5}
\defres{des:hycube-constructed_int_apps:seqp:A}{0.185}
\defres{des:hycube-constructed_int_apps:seqp:Arel}{0.398}
\defres{des:hycube-constructed_int_apps:seqp:J}{0.368}
\defres{des:hycube-constructed_int_apps:seqp:P}{33.4}
\defres{des:hycube-constructed_int_apps:seqp:Prel}{0.339}
\defres{des:hycube-constructed_int_apps:seqp:WNS}{\ensuremath{-3.34}}
\defres{des:hycube-constructed_int_apps:seqp:knob}{config}
\defres{des:hycube-constructed_int_apps:seqp:mem}{4}
\defres{des:hycube-constructed_int_apps:seqp:units}{9/3/1/3}
\defres{des:hycube-constructed_int_apps:seqrevamp:A}{0.192}
\defres{des:hycube-constructed_int_apps:seqrevamp:Arel}{0.413}
\defres{des:hycube-constructed_int_apps:seqrevamp:J}{0.389}
\defres{des:hycube-constructed_int_apps:seqrevamp:P}{36.0}
\defres{des:hycube-constructed_int_apps:seqrevamp:Prel}{0.365}
\defres{des:hycube-constructed_int_apps:seqrevamp:WNS}{\ensuremath{-3.42}}
\defres{des:hycube-constructed_int_apps:seqrevamp:knob}{config}
\defres{des:hycube-constructed_int_apps:seqrevamp:mem}{4}
\defres{des:hycube-constructed_int_apps:seqrevamp:units}{16/1/4/3}
\defres{des:hycube-constructed_suiteb:cd:A}{0.183}
\defres{des:hycube-constructed_suiteb:cd:Arel}{0.395}
\defres{des:hycube-constructed_suiteb:cd:J}{0.373}
\defres{des:hycube-constructed_suiteb:cd:P}{34.6}
\defres{des:hycube-constructed_suiteb:cd:Prel}{0.351}
\defres{des:hycube-constructed_suiteb:cd:WNS}{\ensuremath{-3.23}}
\defres{des:hycube-constructed_suiteb:cd:knob}{config}
\defres{des:hycube-constructed_suiteb:cd:mem}{4}
\defres{des:hycube-constructed_suiteb:cd:units}{10/2/3/1}
\defres{des:hycube-constructed_suiteb:homo:A}{0.256}
\defres{des:hycube-constructed_suiteb:homo:Arel}{0.551}
\defres{des:hycube-constructed_suiteb:homo:J}{0.514}
\defres{des:hycube-constructed_suiteb:homo:P}{47.1}
\defres{des:hycube-constructed_suiteb:homo:Prel}{0.478}
\defres{des:hycube-constructed_suiteb:homo:WNS}{\ensuremath{-3.96}}
\defres{des:hycube-constructed_suiteb:homo:knob}{config}
\defres{des:hycube-constructed_suiteb:homo:mem}{4}
\defres{des:hycube-constructed_suiteb:homo:units}{16/16/16/16}
\defres{des:hycube-constructed_suiteb:hwopt:A}{0.184}
\defres{des:hycube-constructed_suiteb:hwopt:Arel}{0.395}
\defres{des:hycube-constructed_suiteb:hwopt:J}{0.369}
\defres{des:hycube-constructed_suiteb:hwopt:P}{33.8}
\defres{des:hycube-constructed_suiteb:hwopt:Prel}{0.343}
\defres{des:hycube-constructed_suiteb:hwopt:WNS}{\ensuremath{-3.37}}
\defres{des:hycube-constructed_suiteb:hwopt:knob}{config}
\defres{des:hycube-constructed_suiteb:hwopt:mem}{4}
\defres{des:hycube-constructed_suiteb:hwopt:units}{9/3/2/2}
\defres{des:hycube-constructed_suiteb:revamp:A}{0.207}
\defres{des:hycube-constructed_suiteb:revamp:Arel}{0.446}
\defres{des:hycube-constructed_suiteb:revamp:J}{0.415}
\defres{des:hycube-constructed_suiteb:revamp:P}{37.9}
\defres{des:hycube-constructed_suiteb:revamp:Prel}{0.384}
\defres{des:hycube-constructed_suiteb:revamp:WNS}{\ensuremath{-3.38}}
\defres{des:hycube-constructed_suiteb:revamp:knob}{config}
\defres{des:hycube-constructed_suiteb:revamp:mem}{4}
\defres{des:hycube-constructed_suiteb:revamp:units}{16/3/4/7}
\defres{des:hycube-constructed_suiteb:seqp:A}{0.184}
\defres{des:hycube-constructed_suiteb:seqp:Arel}{0.395}
\defres{des:hycube-constructed_suiteb:seqp:J}{0.369}
\defres{des:hycube-constructed_suiteb:seqp:P}{33.8}
\defres{des:hycube-constructed_suiteb:seqp:Prel}{0.343}
\defres{des:hycube-constructed_suiteb:seqp:WNS}{\ensuremath{-3.37}}
\defres{des:hycube-constructed_suiteb:seqp:knob}{config}
\defres{des:hycube-constructed_suiteb:seqp:mem}{4}
\defres{des:hycube-constructed_suiteb:seqp:units}{9/3/2/2}
\defres{des:hycube-constructed_suiteb:seqrevamp:A}{0.199}
\defres{des:hycube-constructed_suiteb:seqrevamp:Arel}{0.430}
\defres{des:hycube-constructed_suiteb:seqrevamp:J}{0.394}
\defres{des:hycube-constructed_suiteb:seqrevamp:P}{35.3}
\defres{des:hycube-constructed_suiteb:seqrevamp:Prel}{0.358}
\defres{des:hycube-constructed_suiteb:seqrevamp:WNS}{\ensuremath{-2.84}}
\defres{des:hycube-constructed_suiteb:seqrevamp:knob}{config}
\defres{des:hycube-constructed_suiteb:seqrevamp:mem}{4}
\defres{des:hycube-constructed_suiteb:seqrevamp:units}{16/2/1/6}
\defres{des:hycube-darknet_int:cd:A}{0.199}
\defres{des:hycube-darknet_int:cd:Arel}{0.428}
\defres{des:hycube-darknet_int:cd:J}{0.399}
\defres{des:hycube-darknet_int:cd:P}{36.4}
\defres{des:hycube-darknet_int:cd:Prel}{0.370}
\defres{des:hycube-darknet_int:cd:WNS}{\ensuremath{-3.62}}
\defres{des:hycube-darknet_int:cd:knob}{config}
\defres{des:hycube-darknet_int:cd:mem}{4}
\defres{des:hycube-darknet_int:cd:units}{8/2/6/5}
\defres{des:hycube-darknet_int:homo:A}{0.256}
\defres{des:hycube-darknet_int:homo:Arel}{0.551}
\defres{des:hycube-darknet_int:homo:J}{0.514}
\defres{des:hycube-darknet_int:homo:P}{47.1}
\defres{des:hycube-darknet_int:homo:Prel}{0.478}
\defres{des:hycube-darknet_int:homo:WNS}{\ensuremath{-3.96}}
\defres{des:hycube-darknet_int:homo:knob}{config}
\defres{des:hycube-darknet_int:homo:mem}{4}
\defres{des:hycube-darknet_int:homo:units}{16/16/16/16}
\defres{des:hycube-darknet_int:hwopt:A}{0.199}
\defres{des:hycube-darknet_int:hwopt:Arel}{0.428}
\defres{des:hycube-darknet_int:hwopt:J}{0.399}
\defres{des:hycube-darknet_int:hwopt:P}{36.4}
\defres{des:hycube-darknet_int:hwopt:Prel}{0.370}
\defres{des:hycube-darknet_int:hwopt:WNS}{\ensuremath{-3.62}}
\defres{des:hycube-darknet_int:hwopt:knob}{config}
\defres{des:hycube-darknet_int:hwopt:mem}{4}
\defres{des:hycube-darknet_int:hwopt:units}{8/2/6/5}
\defres{des:hycube-darknet_int:revamp:A}{0.256}
\defres{des:hycube-darknet_int:revamp:Arel}{0.551}
\defres{des:hycube-darknet_int:revamp:J}{0.514}
\defres{des:hycube-darknet_int:revamp:P}{47.1}
\defres{des:hycube-darknet_int:revamp:Prel}{0.478}
\defres{des:hycube-darknet_int:revamp:WNS}{\ensuremath{-3.96}}
\defres{des:hycube-darknet_int:revamp:knob}{config}
\defres{des:hycube-darknet_int:revamp:mem}{4}
\defres{des:hycube-darknet_int:revamp:units}{16/16/16/16}
\defres{des:hycube-darknet_int:seqp:A}{0.199}
\defres{des:hycube-darknet_int:seqp:Arel}{0.428}
\defres{des:hycube-darknet_int:seqp:J}{0.399}
\defres{des:hycube-darknet_int:seqp:P}{36.4}
\defres{des:hycube-darknet_int:seqp:Prel}{0.370}
\defres{des:hycube-darknet_int:seqp:WNS}{\ensuremath{-3.62}}
\defres{des:hycube-darknet_int:seqp:knob}{config}
\defres{des:hycube-darknet_int:seqp:mem}{4}
\defres{des:hycube-darknet_int:seqp:units}{8/2/6/5}
\defres{des:hycube-darknet_int:seqrevamp:A}{0.256}
\defres{des:hycube-darknet_int:seqrevamp:Arel}{0.551}
\defres{des:hycube-darknet_int:seqrevamp:J}{0.514}
\defres{des:hycube-darknet_int:seqrevamp:P}{47.1}
\defres{des:hycube-darknet_int:seqrevamp:Prel}{0.478}
\defres{des:hycube-darknet_int:seqrevamp:WNS}{\ensuremath{-3.96}}
\defres{des:hycube-darknet_int:seqrevamp:knob}{config}
\defres{des:hycube-darknet_int:seqrevamp:mem}{4}
\defres{des:hycube-darknet_int:seqrevamp:units}{16/16/16/16}
\defres{des:hycube-ffmpeg:cd:A}{0.464}
\defres{des:hycube-ffmpeg:cd:Arel}{1.000}
\defres{des:hycube-ffmpeg:cd:J}{1.000}
\defres{des:hycube-ffmpeg:cd:P}{98.5}
\defres{des:hycube-ffmpeg:cd:Prel}{1.000}
\defres{des:hycube-ffmpeg:cd:WNS}{\ensuremath{-4.28}}
\defres{des:hycube-ffmpeg:cd:knob}{none}
\defres{des:hycube-ffmpeg:cd:mem}{4}
\defres{des:hycube-ffmpeg:cd:units}{16/16/16/16}
\defres{des:hycube-ffmpeg:homo:A}{0.464}
\defres{des:hycube-ffmpeg:homo:Arel}{1.000}
\defres{des:hycube-ffmpeg:homo:J}{1.000}
\defres{des:hycube-ffmpeg:homo:P}{98.5}
\defres{des:hycube-ffmpeg:homo:Prel}{1.000}
\defres{des:hycube-ffmpeg:homo:WNS}{\ensuremath{-4.28}}
\defres{des:hycube-ffmpeg:homo:knob}{none}
\defres{des:hycube-ffmpeg:homo:mem}{4}
\defres{des:hycube-ffmpeg:homo:units}{16/16/16/16}
\defres{des:hycube-ffmpeg:hwopt:A}{0.422}
\defres{des:hycube-ffmpeg:hwopt:Arel}{0.909}
\defres{des:hycube-ffmpeg:hwopt:J}{0.909}
\defres{des:hycube-ffmpeg:hwopt:P}{89.5}
\defres{des:hycube-ffmpeg:hwopt:Prel}{0.909}
\defres{des:hycube-ffmpeg:hwopt:WNS}{\ensuremath{-4.43}}
\defres{des:hycube-ffmpeg:hwopt:knob}{none}
\defres{des:hycube-ffmpeg:hwopt:mem}{4}
\defres{des:hycube-ffmpeg:hwopt:units}{15/8/11/7}
\defres{des:hycube-ffmpeg:revamp:A}{0.464}
\defres{des:hycube-ffmpeg:revamp:Arel}{1.000}
\defres{des:hycube-ffmpeg:revamp:J}{1.000}
\defres{des:hycube-ffmpeg:revamp:P}{98.5}
\defres{des:hycube-ffmpeg:revamp:Prel}{1.000}
\defres{des:hycube-ffmpeg:revamp:WNS}{\ensuremath{-4.28}}
\defres{des:hycube-ffmpeg:revamp:knob}{none}
\defres{des:hycube-ffmpeg:revamp:mem}{4}
\defres{des:hycube-ffmpeg:revamp:units}{16/16/16/16}
\defres{des:hycube-ffmpeg:seqp:A}{0.464}
\defres{des:hycube-ffmpeg:seqp:Arel}{1.000}
\defres{des:hycube-ffmpeg:seqp:J}{1.000}
\defres{des:hycube-ffmpeg:seqp:P}{98.5}
\defres{des:hycube-ffmpeg:seqp:Prel}{1.000}
\defres{des:hycube-ffmpeg:seqp:WNS}{\ensuremath{-4.28}}
\defres{des:hycube-ffmpeg:seqp:knob}{none}
\defres{des:hycube-ffmpeg:seqp:mem}{4}
\defres{des:hycube-ffmpeg:seqp:units}{16/16/16/16}
\defres{des:hycube-ffmpeg:seqrevamp:A}{0.464}
\defres{des:hycube-ffmpeg:seqrevamp:Arel}{1.000}
\defres{des:hycube-ffmpeg:seqrevamp:J}{1.000}
\defres{des:hycube-ffmpeg:seqrevamp:P}{98.5}
\defres{des:hycube-ffmpeg:seqrevamp:Prel}{1.000}
\defres{des:hycube-ffmpeg:seqrevamp:WNS}{\ensuremath{-4.28}}
\defres{des:hycube-ffmpeg:seqrevamp:knob}{none}
\defres{des:hycube-ffmpeg:seqrevamp:mem}{4}
\defres{des:hycube-ffmpeg:seqrevamp:units}{16/16/16/16}
\defres{des:hycube-freeimage:cd:A}{0.411}
\defres{des:hycube-freeimage:cd:Arel}{0.886}
\defres{des:hycube-freeimage:cd:J}{0.884}
\defres{des:hycube-freeimage:cd:P}{86.9}
\defres{des:hycube-freeimage:cd:Prel}{0.883}
\defres{des:hycube-freeimage:cd:WNS}{\ensuremath{-4.42}}
\defres{des:hycube-freeimage:cd:knob}{none}
\defres{des:hycube-freeimage:cd:mem}{4}
\defres{des:hycube-freeimage:cd:units}{10/2/10/6}
\defres{des:hycube-freeimage:homo:A}{0.464}
\defres{des:hycube-freeimage:homo:Arel}{1.000}
\defres{des:hycube-freeimage:homo:J}{1.000}
\defres{des:hycube-freeimage:homo:P}{98.5}
\defres{des:hycube-freeimage:homo:Prel}{1.000}
\defres{des:hycube-freeimage:homo:WNS}{\ensuremath{-4.28}}
\defres{des:hycube-freeimage:homo:knob}{none}
\defres{des:hycube-freeimage:homo:mem}{4}
\defres{des:hycube-freeimage:homo:units}{16/16/16/16}
\defres{des:hycube-freeimage:hwopt:A}{0.405}
\defres{des:hycube-freeimage:hwopt:Arel}{0.872}
\defres{des:hycube-freeimage:hwopt:J}{0.875}
\defres{des:hycube-freeimage:hwopt:P}{86.5}
\defres{des:hycube-freeimage:hwopt:Prel}{0.878}
\defres{des:hycube-freeimage:hwopt:WNS}{\ensuremath{-3.69}}
\defres{des:hycube-freeimage:hwopt:knob}{none}
\defres{des:hycube-freeimage:hwopt:mem}{4}
\defres{des:hycube-freeimage:hwopt:units}{11/5/10/3}
\defres{des:hycube-freeimage:revamp:A}{0.464}
\defres{des:hycube-freeimage:revamp:Arel}{1.000}
\defres{des:hycube-freeimage:revamp:J}{1.000}
\defres{des:hycube-freeimage:revamp:P}{98.5}
\defres{des:hycube-freeimage:revamp:Prel}{1.000}
\defres{des:hycube-freeimage:revamp:WNS}{\ensuremath{-4.28}}
\defres{des:hycube-freeimage:revamp:knob}{none}
\defres{des:hycube-freeimage:revamp:mem}{4}
\defres{des:hycube-freeimage:revamp:units}{16/16/16/16}
\defres{des:hycube-freeimage:seqp:A}{0.405}
\defres{des:hycube-freeimage:seqp:Arel}{0.872}
\defres{des:hycube-freeimage:seqp:J}{0.875}
\defres{des:hycube-freeimage:seqp:P}{86.5}
\defres{des:hycube-freeimage:seqp:Prel}{0.878}
\defres{des:hycube-freeimage:seqp:WNS}{\ensuremath{-3.69}}
\defres{des:hycube-freeimage:seqp:knob}{none}
\defres{des:hycube-freeimage:seqp:mem}{4}
\defres{des:hycube-freeimage:seqp:units}{11/5/10/3}
\defres{des:hycube-freeimage:seqrevamp:A}{0.464}
\defres{des:hycube-freeimage:seqrevamp:Arel}{1.000}
\defres{des:hycube-freeimage:seqrevamp:J}{1.000}
\defres{des:hycube-freeimage:seqrevamp:P}{98.5}
\defres{des:hycube-freeimage:seqrevamp:Prel}{1.000}
\defres{des:hycube-freeimage:seqrevamp:WNS}{\ensuremath{-4.28}}
\defres{des:hycube-freeimage:seqrevamp:knob}{none}
\defres{des:hycube-freeimage:seqrevamp:mem}{4}
\defres{des:hycube-freeimage:seqrevamp:units}{16/16/16/16}
\defres{des:hycube-revamp5c:cd:A}{0.183}
\defres{des:hycube-revamp5c:cd:Arel}{0.395}
\defres{des:hycube-revamp5c:cd:J}{0.372}
\defres{des:hycube-revamp5c:cd:P}{34.3}
\defres{des:hycube-revamp5c:cd:Prel}{0.348}
\defres{des:hycube-revamp5c:cd:WNS}{\ensuremath{-3.14}}
\defres{des:hycube-revamp5c:cd:knob}{config}
\defres{des:hycube-revamp5c:cd:mem}{4}
\defres{des:hycube-revamp5c:cd:units}{10/1/4/1}
\defres{des:hycube-revamp5c:homo:A}{0.256}
\defres{des:hycube-revamp5c:homo:Arel}{0.551}
\defres{des:hycube-revamp5c:homo:J}{0.514}
\defres{des:hycube-revamp5c:homo:P}{47.1}
\defres{des:hycube-revamp5c:homo:Prel}{0.478}
\defres{des:hycube-revamp5c:homo:WNS}{\ensuremath{-3.96}}
\defres{des:hycube-revamp5c:homo:knob}{config}
\defres{des:hycube-revamp5c:homo:mem}{4}
\defres{des:hycube-revamp5c:homo:units}{16/16/16/16}
\defres{des:hycube-revamp5c:hwopt:A}{0.187}
\defres{des:hycube-revamp5c:hwopt:Arel}{0.402}
\defres{des:hycube-revamp5c:hwopt:J}{0.378}
\defres{des:hycube-revamp5c:hwopt:P}{34.8}
\defres{des:hycube-revamp5c:hwopt:Prel}{0.353}
\defres{des:hycube-revamp5c:hwopt:WNS}{\ensuremath{-3.38}}
\defres{des:hycube-revamp5c:hwopt:knob}{config}
\defres{des:hycube-revamp5c:hwopt:mem}{4}
\defres{des:hycube-revamp5c:hwopt:units}{10/1/4/2}
\defres{des:hycube-revamp5c:revamp:A}{0.256}
\defres{des:hycube-revamp5c:revamp:Arel}{0.551}
\defres{des:hycube-revamp5c:revamp:J}{0.514}
\defres{des:hycube-revamp5c:revamp:P}{47.1}
\defres{des:hycube-revamp5c:revamp:Prel}{0.478}
\defres{des:hycube-revamp5c:revamp:WNS}{\ensuremath{-3.96}}
\defres{des:hycube-revamp5c:revamp:knob}{config}
\defres{des:hycube-revamp5c:revamp:mem}{4}
\defres{des:hycube-revamp5c:revamp:units}{16/16/16/16}
\defres{des:hycube-revamp5c:seqp:A}{0.187}
\defres{des:hycube-revamp5c:seqp:Arel}{0.402}
\defres{des:hycube-revamp5c:seqp:J}{0.378}
\defres{des:hycube-revamp5c:seqp:P}{34.8}
\defres{des:hycube-revamp5c:seqp:Prel}{0.353}
\defres{des:hycube-revamp5c:seqp:WNS}{\ensuremath{-3.38}}
\defres{des:hycube-revamp5c:seqp:knob}{config}
\defres{des:hycube-revamp5c:seqp:mem}{4}
\defres{des:hycube-revamp5c:seqp:units}{10/1/4/2}
\defres{des:hycube-revamp5c:seqrevamp:A}{0.189}
\defres{des:hycube-revamp5c:seqrevamp:Arel}{0.407}
\defres{des:hycube-revamp5c:seqrevamp:J}{0.385}
\defres{des:hycube-revamp5c:seqrevamp:P}{35.7}
\defres{des:hycube-revamp5c:seqrevamp:Prel}{0.363}
\defres{des:hycube-revamp5c:seqrevamp:WNS}{\ensuremath{-3.44}}
\defres{des:hycube-revamp5c:seqrevamp:knob}{config}
\defres{des:hycube-revamp5c:seqrevamp:mem}{4}
\defres{des:hycube-revamp5c:seqrevamp:units}{16/1/5/2}
\defres{des:hycube-s2_crypto:cd:A}{0.256}
\defres{des:hycube-s2_crypto:cd:Arel}{0.551}
\defres{des:hycube-s2_crypto:cd:J}{0.514}
\defres{des:hycube-s2_crypto:cd:P}{47.1}
\defres{des:hycube-s2_crypto:cd:Prel}{0.478}
\defres{des:hycube-s2_crypto:cd:WNS}{\ensuremath{-3.96}}
\defres{des:hycube-s2_crypto:cd:knob}{config}
\defres{des:hycube-s2_crypto:cd:mem}{4}
\defres{des:hycube-s2_crypto:cd:units}{16/16/16/16}
\defres{des:hycube-s2_crypto:homo:A}{0.256}
\defres{des:hycube-s2_crypto:homo:Arel}{0.551}
\defres{des:hycube-s2_crypto:homo:J}{0.514}
\defres{des:hycube-s2_crypto:homo:P}{47.1}
\defres{des:hycube-s2_crypto:homo:Prel}{0.478}
\defres{des:hycube-s2_crypto:homo:WNS}{\ensuremath{-3.96}}
\defres{des:hycube-s2_crypto:homo:knob}{config}
\defres{des:hycube-s2_crypto:homo:mem}{4}
\defres{des:hycube-s2_crypto:homo:units}{16/16/16/16}
\defres{des:hycube-s2_crypto:hwopt:A}{0.256}
\defres{des:hycube-s2_crypto:hwopt:Arel}{0.551}
\defres{des:hycube-s2_crypto:hwopt:J}{0.514}
\defres{des:hycube-s2_crypto:hwopt:P}{47.1}
\defres{des:hycube-s2_crypto:hwopt:Prel}{0.478}
\defres{des:hycube-s2_crypto:hwopt:WNS}{\ensuremath{-3.96}}
\defres{des:hycube-s2_crypto:hwopt:knob}{config}
\defres{des:hycube-s2_crypto:hwopt:mem}{4}
\defres{des:hycube-s2_crypto:hwopt:units}{16/16/16/16}
\defres{des:hycube-s2_crypto:revamp:A}{0.256}
\defres{des:hycube-s2_crypto:revamp:Arel}{0.551}
\defres{des:hycube-s2_crypto:revamp:J}{0.514}
\defres{des:hycube-s2_crypto:revamp:P}{47.1}
\defres{des:hycube-s2_crypto:revamp:Prel}{0.478}
\defres{des:hycube-s2_crypto:revamp:WNS}{\ensuremath{-3.96}}
\defres{des:hycube-s2_crypto:revamp:knob}{config}
\defres{des:hycube-s2_crypto:revamp:mem}{4}
\defres{des:hycube-s2_crypto:revamp:units}{16/16/16/16}
\defres{des:hycube-s2_crypto:seqp:A}{0.256}
\defres{des:hycube-s2_crypto:seqp:Arel}{0.551}
\defres{des:hycube-s2_crypto:seqp:J}{0.514}
\defres{des:hycube-s2_crypto:seqp:P}{47.1}
\defres{des:hycube-s2_crypto:seqp:Prel}{0.478}
\defres{des:hycube-s2_crypto:seqp:WNS}{\ensuremath{-3.96}}
\defres{des:hycube-s2_crypto:seqp:knob}{config}
\defres{des:hycube-s2_crypto:seqp:mem}{4}
\defres{des:hycube-s2_crypto:seqp:units}{16/16/16/16}
\defres{des:hycube-s2_crypto:seqrevamp:A}{0.256}
\defres{des:hycube-s2_crypto:seqrevamp:Arel}{0.551}
\defres{des:hycube-s2_crypto:seqrevamp:J}{0.514}
\defres{des:hycube-s2_crypto:seqrevamp:P}{47.1}
\defres{des:hycube-s2_crypto:seqrevamp:Prel}{0.478}
\defres{des:hycube-s2_crypto:seqrevamp:WNS}{\ensuremath{-3.96}}
\defres{des:hycube-s2_crypto:seqrevamp:knob}{config}
\defres{des:hycube-s2_crypto:seqrevamp:mem}{4}
\defres{des:hycube-s2_crypto:seqrevamp:units}{16/16/16/16}
\defres{des:hycube-s2_dsp_const:cd:A}{0.190}
\defres{des:hycube-s2_dsp_const:cd:Arel}{0.409}
\defres{des:hycube-s2_dsp_const:cd:J}{0.387}
\defres{des:hycube-s2_dsp_const:cd:P}{36.0}
\defres{des:hycube-s2_dsp_const:cd:Prel}{0.365}
\defres{des:hycube-s2_dsp_const:cd:WNS}{\ensuremath{-3.03}}
\defres{des:hycube-s2_dsp_const:cd:knob}{config}
\defres{des:hycube-s2_dsp_const:cd:mem}{4}
\defres{des:hycube-s2_dsp_const:cd:units}{11/5/5/2}
\defres{des:hycube-s2_dsp_const:homo:A}{0.256}
\defres{des:hycube-s2_dsp_const:homo:Arel}{0.551}
\defres{des:hycube-s2_dsp_const:homo:J}{0.514}
\defres{des:hycube-s2_dsp_const:homo:P}{47.1}
\defres{des:hycube-s2_dsp_const:homo:Prel}{0.478}
\defres{des:hycube-s2_dsp_const:homo:WNS}{\ensuremath{-3.96}}
\defres{des:hycube-s2_dsp_const:homo:knob}{config}
\defres{des:hycube-s2_dsp_const:homo:mem}{4}
\defres{des:hycube-s2_dsp_const:homo:units}{16/16/16/16}
\defres{des:hycube-s2_dsp_const:hwopt:A}{0.190}
\defres{des:hycube-s2_dsp_const:hwopt:Arel}{0.409}
\defres{des:hycube-s2_dsp_const:hwopt:J}{0.387}
\defres{des:hycube-s2_dsp_const:hwopt:P}{35.8}
\defres{des:hycube-s2_dsp_const:hwopt:Prel}{0.364}
\defres{des:hycube-s2_dsp_const:hwopt:WNS}{\ensuremath{-2.72}}
\defres{des:hycube-s2_dsp_const:hwopt:knob}{config}
\defres{des:hycube-s2_dsp_const:hwopt:mem}{4}
\defres{des:hycube-s2_dsp_const:hwopt:units}{12/5/5/2}
\defres{des:hycube-s2_dsp_const:revamp:A}{0.256}
\defres{des:hycube-s2_dsp_const:revamp:Arel}{0.551}
\defres{des:hycube-s2_dsp_const:revamp:J}{0.514}
\defres{des:hycube-s2_dsp_const:revamp:P}{47.1}
\defres{des:hycube-s2_dsp_const:revamp:Prel}{0.478}
\defres{des:hycube-s2_dsp_const:revamp:WNS}{\ensuremath{-3.96}}
\defres{des:hycube-s2_dsp_const:revamp:knob}{config}
\defres{des:hycube-s2_dsp_const:revamp:mem}{4}
\defres{des:hycube-s2_dsp_const:revamp:units}{16/16/16/16}
\defres{des:hycube-s2_dsp_const:seqp:A}{0.190}
\defres{des:hycube-s2_dsp_const:seqp:Arel}{0.409}
\defres{des:hycube-s2_dsp_const:seqp:J}{0.387}
\defres{des:hycube-s2_dsp_const:seqp:P}{35.8}
\defres{des:hycube-s2_dsp_const:seqp:Prel}{0.364}
\defres{des:hycube-s2_dsp_const:seqp:WNS}{\ensuremath{-2.72}}
\defres{des:hycube-s2_dsp_const:seqp:knob}{config}
\defres{des:hycube-s2_dsp_const:seqp:mem}{4}
\defres{des:hycube-s2_dsp_const:seqp:units}{12/5/5/2}
\defres{des:hycube-s2_dsp_const:seqrevamp:A}{0.200}
\defres{des:hycube-s2_dsp_const:seqrevamp:Arel}{0.432}
\defres{des:hycube-s2_dsp_const:seqrevamp:J}{0.403}
\defres{des:hycube-s2_dsp_const:seqrevamp:P}{37.0}
\defres{des:hycube-s2_dsp_const:seqrevamp:Prel}{0.375}
\defres{des:hycube-s2_dsp_const:seqrevamp:WNS}{\ensuremath{-3.44}}
\defres{des:hycube-s2_dsp_const:seqrevamp:knob}{config}
\defres{des:hycube-s2_dsp_const:seqrevamp:mem}{4}
\defres{des:hycube-s2_dsp_const:seqrevamp:units}{16/4/5/5}
\defres{des:hycube-s2_recur:cd:A}{0.392}
\defres{des:hycube-s2_recur:cd:Arel}{0.845}
\defres{des:hycube-s2_recur:cd:J}{0.843}
\defres{des:hycube-s2_recur:cd:P}{82.8}
\defres{des:hycube-s2_recur:cd:Prel}{0.840}
\defres{des:hycube-s2_recur:cd:WNS}{\ensuremath{-3.64}}
\defres{des:hycube-s2_recur:cd:knob}{none}
\defres{des:hycube-s2_recur:cd:mem}{4}
\defres{des:hycube-s2_recur:cd:units}{12/4/5/2}
\defres{des:hycube-s2_recur:homo:A}{0.464}
\defres{des:hycube-s2_recur:homo:Arel}{1.000}
\defres{des:hycube-s2_recur:homo:J}{1.000}
\defres{des:hycube-s2_recur:homo:P}{98.5}
\defres{des:hycube-s2_recur:homo:Prel}{1.000}
\defres{des:hycube-s2_recur:homo:WNS}{\ensuremath{-4.28}}
\defres{des:hycube-s2_recur:homo:knob}{none}
\defres{des:hycube-s2_recur:homo:mem}{4}
\defres{des:hycube-s2_recur:homo:units}{16/16/16/16}
\defres{des:hycube-s2_recur:hwopt:A}{0.394}
\defres{des:hycube-s2_recur:hwopt:Arel}{0.850}
\defres{des:hycube-s2_recur:hwopt:J}{0.848}
\defres{des:hycube-s2_recur:hwopt:P}{83.3}
\defres{des:hycube-s2_recur:hwopt:Prel}{0.846}
\defres{des:hycube-s2_recur:hwopt:WNS}{\ensuremath{-4.36}}
\defres{des:hycube-s2_recur:hwopt:knob}{none}
\defres{des:hycube-s2_recur:hwopt:mem}{4}
\defres{des:hycube-s2_recur:hwopt:units}{12/5/5/2}
\defres{des:hycube-s2_recur:revamp:A}{0.464}
\defres{des:hycube-s2_recur:revamp:Arel}{1.000}
\defres{des:hycube-s2_recur:revamp:J}{1.000}
\defres{des:hycube-s2_recur:revamp:P}{98.5}
\defres{des:hycube-s2_recur:revamp:Prel}{1.000}
\defres{des:hycube-s2_recur:revamp:WNS}{\ensuremath{-4.28}}
\defres{des:hycube-s2_recur:revamp:knob}{none}
\defres{des:hycube-s2_recur:revamp:mem}{4}
\defres{des:hycube-s2_recur:revamp:units}{16/16/16/16}
\defres{des:hycube-s2_recur:seqp:A}{0.393}
\defres{des:hycube-s2_recur:seqp:Arel}{0.847}
\defres{des:hycube-s2_recur:seqp:J}{0.844}
\defres{des:hycube-s2_recur:seqp:P}{82.8}
\defres{des:hycube-s2_recur:seqp:Prel}{0.840}
\defres{des:hycube-s2_recur:seqp:WNS}{\ensuremath{-3.73}}
\defres{des:hycube-s2_recur:seqp:knob}{none}
\defres{des:hycube-s2_recur:seqp:mem}{4}
\defres{des:hycube-s2_recur:seqp:units}{11/4/4/2}
\defres{des:hycube-s2_recur:seqrevamp:A}{0.464}
\defres{des:hycube-s2_recur:seqrevamp:Arel}{1.000}
\defres{des:hycube-s2_recur:seqrevamp:J}{1.000}
\defres{des:hycube-s2_recur:seqrevamp:P}{98.5}
\defres{des:hycube-s2_recur:seqrevamp:Prel}{1.000}
\defres{des:hycube-s2_recur:seqrevamp:WNS}{\ensuremath{-4.28}}
\defres{des:hycube-s2_recur:seqrevamp:knob}{none}
\defres{des:hycube-s2_recur:seqrevamp:mem}{4}
\defres{des:hycube-s2_recur:seqrevamp:units}{16/16/16/16}
\defres{des:hycube-s2_revamp_apps:cd:A}{0.400}
\defres{des:hycube-s2_revamp_apps:cd:Arel}{0.862}
\defres{des:hycube-s2_revamp_apps:cd:J}{0.862}
\defres{des:hycube-s2_revamp_apps:cd:P}{84.9}
\defres{des:hycube-s2_revamp_apps:cd:Prel}{0.862}
\defres{des:hycube-s2_revamp_apps:cd:WNS}{\ensuremath{-4.56}}
\defres{des:hycube-s2_revamp_apps:cd:knob}{none}
\defres{des:hycube-s2_revamp_apps:cd:mem}{4}
\defres{des:hycube-s2_revamp_apps:cd:units}{10/8/7/3}
\defres{des:hycube-s2_revamp_apps:homo:A}{0.464}
\defres{des:hycube-s2_revamp_apps:homo:Arel}{1.000}
\defres{des:hycube-s2_revamp_apps:homo:J}{1.000}
\defres{des:hycube-s2_revamp_apps:homo:P}{98.5}
\defres{des:hycube-s2_revamp_apps:homo:Prel}{1.000}
\defres{des:hycube-s2_revamp_apps:homo:WNS}{\ensuremath{-4.28}}
\defres{des:hycube-s2_revamp_apps:homo:knob}{none}
\defres{des:hycube-s2_revamp_apps:homo:mem}{4}
\defres{des:hycube-s2_revamp_apps:homo:units}{16/16/16/16}
\defres{des:hycube-s2_revamp_apps:hwopt:A}{0.402}
\defres{des:hycube-s2_revamp_apps:hwopt:Arel}{0.867}
\defres{des:hycube-s2_revamp_apps:hwopt:J}{0.863}
\defres{des:hycube-s2_revamp_apps:hwopt:P}{84.6}
\defres{des:hycube-s2_revamp_apps:hwopt:Prel}{0.859}
\defres{des:hycube-s2_revamp_apps:hwopt:WNS}{\ensuremath{-4.18}}
\defres{des:hycube-s2_revamp_apps:hwopt:knob}{none}
\defres{des:hycube-s2_revamp_apps:hwopt:mem}{4}
\defres{des:hycube-s2_revamp_apps:hwopt:units}{11/9/7/3}
\defres{des:hycube-s2_revamp_apps:revamp:A}{0.464}
\defres{des:hycube-s2_revamp_apps:revamp:Arel}{1.000}
\defres{des:hycube-s2_revamp_apps:revamp:J}{1.000}
\defres{des:hycube-s2_revamp_apps:revamp:P}{98.5}
\defres{des:hycube-s2_revamp_apps:revamp:Prel}{1.000}
\defres{des:hycube-s2_revamp_apps:revamp:WNS}{\ensuremath{-4.28}}
\defres{des:hycube-s2_revamp_apps:revamp:knob}{none}
\defres{des:hycube-s2_revamp_apps:revamp:mem}{4}
\defres{des:hycube-s2_revamp_apps:revamp:units}{16/16/16/16}
\defres{des:hycube-s2_revamp_apps:seqp:A}{0.402}
\defres{des:hycube-s2_revamp_apps:seqp:Arel}{0.867}
\defres{des:hycube-s2_revamp_apps:seqp:J}{0.865}
\defres{des:hycube-s2_revamp_apps:seqp:P}{85.0}
\defres{des:hycube-s2_revamp_apps:seqp:Prel}{0.863}
\defres{des:hycube-s2_revamp_apps:seqp:WNS}{\ensuremath{-4.24}}
\defres{des:hycube-s2_revamp_apps:seqp:knob}{none}
\defres{des:hycube-s2_revamp_apps:seqp:mem}{4}
\defres{des:hycube-s2_revamp_apps:seqp:units}{12/7/7/3}
\defres{des:hycube-s2_revamp_apps:seqrevamp:A}{0.464}
\defres{des:hycube-s2_revamp_apps:seqrevamp:Arel}{1.000}
\defres{des:hycube-s2_revamp_apps:seqrevamp:J}{1.000}
\defres{des:hycube-s2_revamp_apps:seqrevamp:P}{98.5}
\defres{des:hycube-s2_revamp_apps:seqrevamp:Prel}{1.000}
\defres{des:hycube-s2_revamp_apps:seqrevamp:WNS}{\ensuremath{-4.28}}
\defres{des:hycube-s2_revamp_apps:seqrevamp:knob}{none}
\defres{des:hycube-s2_revamp_apps:seqrevamp:mem}{4}
\defres{des:hycube-s2_revamp_apps:seqrevamp:units}{16/16/16/16}
\defres{des:hycube:hwopt:fullpct}{7}
\defres{des:hycube:hwopt:fullruns}{6}
\defres{des:hycube:hwopt:nfull}{1}
\defres{des:hycube:hwopt:nfulle1}{1}
\defres{des:hycube:hwopt:nfullr0}{1}
\defres{des:hycube:hwopt:nruns}{90}
\defres{des:hycube:ncells}{9}
\defres{des:hycube:revamp:fullpct}{64}
\defres{des:hycube:revamp:fullruns}{58}
\defres{des:hycube:revamp:nfull}{6}
\defres{des:hycube:revamp:nfulle1}{5}
\defres{des:hycube:revamp:nfullr0}{8}
\defres{des:hycube:revamp:nruns}{90}
\defres{des:softbrain-constructed_dsp_literal:cd:A}{0.226}
\defres{des:softbrain-constructed_dsp_literal:cd:Arel}{0.537}
\defres{des:softbrain-constructed_dsp_literal:cd:J}{0.469}
\defres{des:softbrain-constructed_dsp_literal:cd:P}{48.0}
\defres{des:softbrain-constructed_dsp_literal:cd:Prel}{0.402}
\defres{des:softbrain-constructed_dsp_literal:cd:WNS}{\ensuremath{+7.07}}
\defres{des:softbrain-constructed_dsp_literal:cd:knob}{rf}
\defres{des:softbrain-constructed_dsp_literal:cd:mem}{0}
\defres{des:softbrain-constructed_dsp_literal:cd:units}{18/0/11/7}
\defres{des:softbrain-constructed_dsp_literal:homo:A}{0.391}
\defres{des:softbrain-constructed_dsp_literal:homo:Arel}{0.929}
\defres{des:softbrain-constructed_dsp_literal:homo:J}{0.853}
\defres{des:softbrain-constructed_dsp_literal:homo:P}{92.7}
\defres{des:softbrain-constructed_dsp_literal:homo:Prel}{0.776}
\defres{des:softbrain-constructed_dsp_literal:homo:WNS}{\ensuremath{+7.26}}
\defres{des:softbrain-constructed_dsp_literal:homo:knob}{rf}
\defres{des:softbrain-constructed_dsp_literal:homo:mem}{0}
\defres{des:softbrain-constructed_dsp_literal:homo:units}{36/36/36/36}
\defres{des:softbrain-constructed_dsp_literal:hwopt:A}{0.227}
\defres{des:softbrain-constructed_dsp_literal:hwopt:Arel}{0.540}
\defres{des:softbrain-constructed_dsp_literal:hwopt:J}{0.472}
\defres{des:softbrain-constructed_dsp_literal:hwopt:P}{48.2}
\defres{des:softbrain-constructed_dsp_literal:hwopt:Prel}{0.404}
\defres{des:softbrain-constructed_dsp_literal:hwopt:WNS}{\ensuremath{+7.01}}
\defres{des:softbrain-constructed_dsp_literal:hwopt:knob}{rf}
\defres{des:softbrain-constructed_dsp_literal:hwopt:mem}{0}
\defres{des:softbrain-constructed_dsp_literal:hwopt:units}{20/0/8/8}
\defres{des:softbrain-constructed_dsp_literal:revamp:A}{0.274}
\defres{des:softbrain-constructed_dsp_literal:revamp:Arel}{0.652}
\defres{des:softbrain-constructed_dsp_literal:revamp:J}{0.581}
\defres{des:softbrain-constructed_dsp_literal:revamp:P}{60.8}
\defres{des:softbrain-constructed_dsp_literal:revamp:Prel}{0.509}
\defres{des:softbrain-constructed_dsp_literal:revamp:WNS}{\ensuremath{+7.24}}
\defres{des:softbrain-constructed_dsp_literal:revamp:knob}{rf}
\defres{des:softbrain-constructed_dsp_literal:revamp:mem}{0}
\defres{des:softbrain-constructed_dsp_literal:revamp:units}{27/0/15/19}
\defres{des:softbrain-constructed_dsp_literal:seqp:A}{0.227}
\defres{des:softbrain-constructed_dsp_literal:seqp:Arel}{0.540}
\defres{des:softbrain-constructed_dsp_literal:seqp:J}{0.472}
\defres{des:softbrain-constructed_dsp_literal:seqp:P}{48.2}
\defres{des:softbrain-constructed_dsp_literal:seqp:Prel}{0.404}
\defres{des:softbrain-constructed_dsp_literal:seqp:WNS}{\ensuremath{+7.01}}
\defres{des:softbrain-constructed_dsp_literal:seqp:knob}{rf}
\defres{des:softbrain-constructed_dsp_literal:seqp:mem}{0}
\defres{des:softbrain-constructed_dsp_literal:seqp:units}{20/0/8/8}
\defres{des:softbrain-constructed_dsp_literal:seqrevamp:A}{0.274}
\defres{des:softbrain-constructed_dsp_literal:seqrevamp:Arel}{0.652}
\defres{des:softbrain-constructed_dsp_literal:seqrevamp:J}{0.581}
\defres{des:softbrain-constructed_dsp_literal:seqrevamp:P}{60.8}
\defres{des:softbrain-constructed_dsp_literal:seqrevamp:Prel}{0.509}
\defres{des:softbrain-constructed_dsp_literal:seqrevamp:WNS}{\ensuremath{+7.24}}
\defres{des:softbrain-constructed_dsp_literal:seqrevamp:knob}{rf}
\defres{des:softbrain-constructed_dsp_literal:seqrevamp:mem}{0}
\defres{des:softbrain-constructed_dsp_literal:seqrevamp:units}{27/0/15/19}
\defres{des:softbrain-constructed_int_apps:cd:A}{0.210}
\defres{des:softbrain-constructed_int_apps:cd:Arel}{0.500}
\defres{des:softbrain-constructed_int_apps:cd:J}{0.434}
\defres{des:softbrain-constructed_int_apps:cd:P}{44.0}
\defres{des:softbrain-constructed_int_apps:cd:Prel}{0.368}
\defres{des:softbrain-constructed_int_apps:cd:WNS}{\ensuremath{+7.12}}
\defres{des:softbrain-constructed_int_apps:cd:knob}{rf}
\defres{des:softbrain-constructed_int_apps:cd:mem}{0}
\defres{des:softbrain-constructed_int_apps:cd:units}{29/0/2/5}
\defres{des:softbrain-constructed_int_apps:homo:A}{0.391}
\defres{des:softbrain-constructed_int_apps:homo:Arel}{0.929}
\defres{des:softbrain-constructed_int_apps:homo:J}{0.853}
\defres{des:softbrain-constructed_int_apps:homo:P}{92.7}
\defres{des:softbrain-constructed_int_apps:homo:Prel}{0.776}
\defres{des:softbrain-constructed_int_apps:homo:WNS}{\ensuremath{+7.26}}
\defres{des:softbrain-constructed_int_apps:homo:knob}{rf}
\defres{des:softbrain-constructed_int_apps:homo:mem}{0}
\defres{des:softbrain-constructed_int_apps:homo:units}{36/36/36/36}
\defres{des:softbrain-constructed_int_apps:hwopt:A}{0.210}
\defres{des:softbrain-constructed_int_apps:hwopt:Arel}{0.500}
\defres{des:softbrain-constructed_int_apps:hwopt:J}{0.434}
\defres{des:softbrain-constructed_int_apps:hwopt:P}{44.0}
\defres{des:softbrain-constructed_int_apps:hwopt:Prel}{0.368}
\defres{des:softbrain-constructed_int_apps:hwopt:WNS}{\ensuremath{+7.12}}
\defres{des:softbrain-constructed_int_apps:hwopt:knob}{rf}
\defres{des:softbrain-constructed_int_apps:hwopt:mem}{0}
\defres{des:softbrain-constructed_int_apps:hwopt:units}{29/0/2/5}
\defres{des:softbrain-constructed_int_apps:revamp:A}{0.271}
\defres{des:softbrain-constructed_int_apps:revamp:Arel}{0.644}
\defres{des:softbrain-constructed_int_apps:revamp:J}{0.578}
\defres{des:softbrain-constructed_int_apps:revamp:P}{61.1}
\defres{des:softbrain-constructed_int_apps:revamp:Prel}{0.512}
\defres{des:softbrain-constructed_int_apps:revamp:WNS}{\ensuremath{+7.16}}
\defres{des:softbrain-constructed_int_apps:revamp:knob}{rf}
\defres{des:softbrain-constructed_int_apps:revamp:mem}{0}
\defres{des:softbrain-constructed_int_apps:revamp:units}{34/0/7/20}
\defres{des:softbrain-constructed_int_apps:seqp:A}{0.210}
\defres{des:softbrain-constructed_int_apps:seqp:Arel}{0.500}
\defres{des:softbrain-constructed_int_apps:seqp:J}{0.434}
\defres{des:softbrain-constructed_int_apps:seqp:P}{44.0}
\defres{des:softbrain-constructed_int_apps:seqp:Prel}{0.368}
\defres{des:softbrain-constructed_int_apps:seqp:WNS}{\ensuremath{+7.12}}
\defres{des:softbrain-constructed_int_apps:seqp:knob}{rf}
\defres{des:softbrain-constructed_int_apps:seqp:mem}{0}
\defres{des:softbrain-constructed_int_apps:seqp:units}{29/0/2/5}
\defres{des:softbrain-constructed_int_apps:seqrevamp:A}{0.251}
\defres{des:softbrain-constructed_int_apps:seqrevamp:Arel}{0.596}
\defres{des:softbrain-constructed_int_apps:seqrevamp:J}{0.531}
\defres{des:softbrain-constructed_int_apps:seqrevamp:P}{55.6}
\defres{des:softbrain-constructed_int_apps:seqrevamp:Prel}{0.465}
\defres{des:softbrain-constructed_int_apps:seqrevamp:WNS}{\ensuremath{+7.32}}
\defres{des:softbrain-constructed_int_apps:seqrevamp:knob}{rf}
\defres{des:softbrain-constructed_int_apps:seqrevamp:mem}{0}
\defres{des:softbrain-constructed_int_apps:seqrevamp:units}{36/0/12/12}
\defres{des:softbrain-constructed_suiteb:cd:A}{0.204}
\defres{des:softbrain-constructed_suiteb:cd:Arel}{0.485}
\defres{des:softbrain-constructed_suiteb:cd:J}{0.426}
\defres{des:softbrain-constructed_suiteb:cd:P}{44.0}
\defres{des:softbrain-constructed_suiteb:cd:Prel}{0.368}
\defres{des:softbrain-constructed_suiteb:cd:WNS}{\ensuremath{+6.88}}
\defres{des:softbrain-constructed_suiteb:cd:knob}{rf}
\defres{des:softbrain-constructed_suiteb:cd:mem}{0}
\defres{des:softbrain-constructed_suiteb:cd:units}{30/0/4/2}
\defres{des:softbrain-constructed_suiteb:homo:A}{0.391}
\defres{des:softbrain-constructed_suiteb:homo:Arel}{0.929}
\defres{des:softbrain-constructed_suiteb:homo:J}{0.853}
\defres{des:softbrain-constructed_suiteb:homo:P}{92.7}
\defres{des:softbrain-constructed_suiteb:homo:Prel}{0.776}
\defres{des:softbrain-constructed_suiteb:homo:WNS}{\ensuremath{+7.26}}
\defres{des:softbrain-constructed_suiteb:homo:knob}{rf}
\defres{des:softbrain-constructed_suiteb:homo:mem}{0}
\defres{des:softbrain-constructed_suiteb:homo:units}{36/36/36/36}
\defres{des:softbrain-constructed_suiteb:hwopt:A}{0.207}
\defres{des:softbrain-constructed_suiteb:hwopt:Arel}{0.493}
\defres{des:softbrain-constructed_suiteb:hwopt:J}{0.429}
\defres{des:softbrain-constructed_suiteb:hwopt:P}{43.7}
\defres{des:softbrain-constructed_suiteb:hwopt:Prel}{0.366}
\defres{des:softbrain-constructed_suiteb:hwopt:WNS}{\ensuremath{+7.10}}
\defres{des:softbrain-constructed_suiteb:hwopt:knob}{rf}
\defres{des:softbrain-constructed_suiteb:hwopt:mem}{0}
\defres{des:softbrain-constructed_suiteb:hwopt:units}{31/0/1/4}
\defres{des:softbrain-constructed_suiteb:revamp:A}{0.285}
\defres{des:softbrain-constructed_suiteb:revamp:Arel}{0.678}
\defres{des:softbrain-constructed_suiteb:revamp:J}{0.616}
\defres{des:softbrain-constructed_suiteb:revamp:P}{66.2}
\defres{des:softbrain-constructed_suiteb:revamp:Prel}{0.554}
\defres{des:softbrain-constructed_suiteb:revamp:WNS}{\ensuremath{+7.21}}
\defres{des:softbrain-constructed_suiteb:revamp:knob}{rf}
\defres{des:softbrain-constructed_suiteb:revamp:mem}{0}
\defres{des:softbrain-constructed_suiteb:revamp:units}{28/0/2/27}
\defres{des:softbrain-constructed_suiteb:seqp:A}{0.207}
\defres{des:softbrain-constructed_suiteb:seqp:Arel}{0.493}
\defres{des:softbrain-constructed_suiteb:seqp:J}{0.429}
\defres{des:softbrain-constructed_suiteb:seqp:P}{43.7}
\defres{des:softbrain-constructed_suiteb:seqp:Prel}{0.366}
\defres{des:softbrain-constructed_suiteb:seqp:WNS}{\ensuremath{+7.10}}
\defres{des:softbrain-constructed_suiteb:seqp:knob}{rf}
\defres{des:softbrain-constructed_suiteb:seqp:mem}{0}
\defres{des:softbrain-constructed_suiteb:seqp:units}{31/0/1/4}
\defres{des:softbrain-constructed_suiteb:seqrevamp:A}{0.285}
\defres{des:softbrain-constructed_suiteb:seqrevamp:Arel}{0.678}
\defres{des:softbrain-constructed_suiteb:seqrevamp:J}{0.616}
\defres{des:softbrain-constructed_suiteb:seqrevamp:P}{66.2}
\defres{des:softbrain-constructed_suiteb:seqrevamp:Prel}{0.554}
\defres{des:softbrain-constructed_suiteb:seqrevamp:WNS}{\ensuremath{+7.21}}
\defres{des:softbrain-constructed_suiteb:seqrevamp:knob}{rf}
\defres{des:softbrain-constructed_suiteb:seqrevamp:mem}{0}
\defres{des:softbrain-constructed_suiteb:seqrevamp:units}{28/0/2/27}
\defres{des:softbrain-s2_crypto:cd:A}{0.217}
\defres{des:softbrain-s2_crypto:cd:Arel}{0.516}
\defres{des:softbrain-s2_crypto:cd:J}{0.443}
\defres{des:softbrain-s2_crypto:cd:P}{44.4}
\defres{des:softbrain-s2_crypto:cd:Prel}{0.371}
\defres{des:softbrain-s2_crypto:cd:WNS}{\ensuremath{+7.17}}
\defres{des:softbrain-s2_crypto:cd:knob}{rf}
\defres{des:softbrain-s2_crypto:cd:mem}{0}
\defres{des:softbrain-s2_crypto:cd:units}{12/6/15/3}
\defres{des:softbrain-s2_crypto:homo:A}{0.391}
\defres{des:softbrain-s2_crypto:homo:Arel}{0.929}
\defres{des:softbrain-s2_crypto:homo:J}{0.853}
\defres{des:softbrain-s2_crypto:homo:P}{92.7}
\defres{des:softbrain-s2_crypto:homo:Prel}{0.776}
\defres{des:softbrain-s2_crypto:homo:WNS}{\ensuremath{+7.26}}
\defres{des:softbrain-s2_crypto:homo:knob}{rf}
\defres{des:softbrain-s2_crypto:homo:mem}{0}
\defres{des:softbrain-s2_crypto:homo:units}{36/36/36/36}
\defres{des:softbrain-s2_crypto:hwopt:A}{0.217}
\defres{des:softbrain-s2_crypto:hwopt:Arel}{0.516}
\defres{des:softbrain-s2_crypto:hwopt:J}{0.443}
\defres{des:softbrain-s2_crypto:hwopt:P}{44.4}
\defres{des:softbrain-s2_crypto:hwopt:Prel}{0.371}
\defres{des:softbrain-s2_crypto:hwopt:WNS}{\ensuremath{+7.17}}
\defres{des:softbrain-s2_crypto:hwopt:knob}{rf}
\defres{des:softbrain-s2_crypto:hwopt:mem}{0}
\defres{des:softbrain-s2_crypto:hwopt:units}{12/6/15/3}
\defres{des:softbrain-s2_crypto:revamp:A}{0.269}
\defres{des:softbrain-s2_crypto:revamp:Arel}{0.641}
\defres{des:softbrain-s2_crypto:revamp:J}{0.566}
\defres{des:softbrain-s2_crypto:revamp:P}{58.6}
\defres{des:softbrain-s2_crypto:revamp:Prel}{0.490}
\defres{des:softbrain-s2_crypto:revamp:WNS}{\ensuremath{+7.20}}
\defres{des:softbrain-s2_crypto:revamp:knob}{rf}
\defres{des:softbrain-s2_crypto:revamp:mem}{0}
\defres{des:softbrain-s2_crypto:revamp:units}{17/18/36/7}
\defres{des:softbrain-s2_crypto:seqp:A}{0.217}
\defres{des:softbrain-s2_crypto:seqp:Arel}{0.516}
\defres{des:softbrain-s2_crypto:seqp:J}{0.443}
\defres{des:softbrain-s2_crypto:seqp:P}{44.4}
\defres{des:softbrain-s2_crypto:seqp:Prel}{0.371}
\defres{des:softbrain-s2_crypto:seqp:WNS}{\ensuremath{+7.17}}
\defres{des:softbrain-s2_crypto:seqp:knob}{rf}
\defres{des:softbrain-s2_crypto:seqp:mem}{0}
\defres{des:softbrain-s2_crypto:seqp:units}{12/6/15/3}
\defres{des:softbrain-s2_crypto:seqrevamp:A}{0.269}
\defres{des:softbrain-s2_crypto:seqrevamp:Arel}{0.641}
\defres{des:softbrain-s2_crypto:seqrevamp:J}{0.566}
\defres{des:softbrain-s2_crypto:seqrevamp:P}{58.6}
\defres{des:softbrain-s2_crypto:seqrevamp:Prel}{0.490}
\defres{des:softbrain-s2_crypto:seqrevamp:WNS}{\ensuremath{+7.20}}
\defres{des:softbrain-s2_crypto:seqrevamp:knob}{rf}
\defres{des:softbrain-s2_crypto:seqrevamp:mem}{0}
\defres{des:softbrain-s2_crypto:seqrevamp:units}{17/18/36/7}
\defres{des:softbrain-s2_dsp_const:cd:A}{0.209}
\defres{des:softbrain-s2_dsp_const:cd:Arel}{0.498}
\defres{des:softbrain-s2_dsp_const:cd:J}{0.434}
\defres{des:softbrain-s2_dsp_const:cd:P}{44.1}
\defres{des:softbrain-s2_dsp_const:cd:Prel}{0.369}
\defres{des:softbrain-s2_dsp_const:cd:WNS}{\ensuremath{+7.06}}
\defres{des:softbrain-s2_dsp_const:cd:knob}{rf}
\defres{des:softbrain-s2_dsp_const:cd:mem}{0}
\defres{des:softbrain-s2_dsp_const:cd:units}{19/9/4/4}
\defres{des:softbrain-s2_dsp_const:homo:A}{0.391}
\defres{des:softbrain-s2_dsp_const:homo:Arel}{0.929}
\defres{des:softbrain-s2_dsp_const:homo:J}{0.853}
\defres{des:softbrain-s2_dsp_const:homo:P}{92.7}
\defres{des:softbrain-s2_dsp_const:homo:Prel}{0.776}
\defres{des:softbrain-s2_dsp_const:homo:WNS}{\ensuremath{+7.26}}
\defres{des:softbrain-s2_dsp_const:homo:knob}{rf}
\defres{des:softbrain-s2_dsp_const:homo:mem}{0}
\defres{des:softbrain-s2_dsp_const:homo:units}{36/36/36/36}
\defres{des:softbrain-s2_dsp_const:hwopt:A}{0.210}
\defres{des:softbrain-s2_dsp_const:hwopt:Arel}{0.499}
\defres{des:softbrain-s2_dsp_const:hwopt:J}{0.430}
\defres{des:softbrain-s2_dsp_const:hwopt:P}{43.2}
\defres{des:softbrain-s2_dsp_const:hwopt:Prel}{0.362}
\defres{des:softbrain-s2_dsp_const:hwopt:WNS}{\ensuremath{+6.97}}
\defres{des:softbrain-s2_dsp_const:hwopt:knob}{rf}
\defres{des:softbrain-s2_dsp_const:hwopt:mem}{0}
\defres{des:softbrain-s2_dsp_const:hwopt:units}{17/10/5/4}
\defres{des:softbrain-s2_dsp_const:revamp:A}{0.248}
\defres{des:softbrain-s2_dsp_const:revamp:Arel}{0.590}
\defres{des:softbrain-s2_dsp_const:revamp:J}{0.518}
\defres{des:softbrain-s2_dsp_const:revamp:P}{53.3}
\defres{des:softbrain-s2_dsp_const:revamp:Prel}{0.447}
\defres{des:softbrain-s2_dsp_const:revamp:WNS}{\ensuremath{+7.33}}
\defres{des:softbrain-s2_dsp_const:revamp:knob}{rf}
\defres{des:softbrain-s2_dsp_const:revamp:mem}{0}
\defres{des:softbrain-s2_dsp_const:revamp:units}{36/18/21/4}
\defres{des:softbrain-s2_dsp_const:seqp:A}{0.210}
\defres{des:softbrain-s2_dsp_const:seqp:Arel}{0.498}
\defres{des:softbrain-s2_dsp_const:seqp:J}{0.429}
\defres{des:softbrain-s2_dsp_const:seqp:P}{42.8}
\defres{des:softbrain-s2_dsp_const:seqp:Prel}{0.359}
\defres{des:softbrain-s2_dsp_const:seqp:WNS}{\ensuremath{+7.13}}
\defres{des:softbrain-s2_dsp_const:seqp:knob}{rf}
\defres{des:softbrain-s2_dsp_const:seqp:mem}{0}
\defres{des:softbrain-s2_dsp_const:seqp:units}{14/14/4/4}
\defres{des:softbrain-s2_dsp_const:seqrevamp:A}{0.246}
\defres{des:softbrain-s2_dsp_const:seqrevamp:Arel}{0.586}
\defres{des:softbrain-s2_dsp_const:seqrevamp:J}{0.514}
\defres{des:softbrain-s2_dsp_const:seqrevamp:P}{52.7}
\defres{des:softbrain-s2_dsp_const:seqrevamp:Prel}{0.441}
\defres{des:softbrain-s2_dsp_const:seqrevamp:WNS}{\ensuremath{+7.22}}
\defres{des:softbrain-s2_dsp_const:seqrevamp:knob}{rf}
\defres{des:softbrain-s2_dsp_const:seqrevamp:mem}{0}
\defres{des:softbrain-s2_dsp_const:seqrevamp:units}{36/19/19/4}
\defres{des:softbrain-s2_recur:cd:A}{0.391}
\defres{des:softbrain-s2_recur:cd:Arel}{0.929}
\defres{des:softbrain-s2_recur:cd:J}{0.853}
\defres{des:softbrain-s2_recur:cd:P}{92.7}
\defres{des:softbrain-s2_recur:cd:Prel}{0.776}
\defres{des:softbrain-s2_recur:cd:WNS}{\ensuremath{+7.26}}
\defres{des:softbrain-s2_recur:cd:knob}{rf}
\defres{des:softbrain-s2_recur:cd:mem}{0}
\defres{des:softbrain-s2_recur:cd:units}{36/36/36/36}
\defres{des:softbrain-s2_recur:homo:A}{0.391}
\defres{des:softbrain-s2_recur:homo:Arel}{0.929}
\defres{des:softbrain-s2_recur:homo:J}{0.853}
\defres{des:softbrain-s2_recur:homo:P}{92.7}
\defres{des:softbrain-s2_recur:homo:Prel}{0.776}
\defres{des:softbrain-s2_recur:homo:WNS}{\ensuremath{+7.26}}
\defres{des:softbrain-s2_recur:homo:knob}{rf}
\defres{des:softbrain-s2_recur:homo:mem}{0}
\defres{des:softbrain-s2_recur:homo:units}{36/36/36/36}
\defres{des:softbrain-s2_recur:hwopt:A}{0.391}
\defres{des:softbrain-s2_recur:hwopt:Arel}{0.929}
\defres{des:softbrain-s2_recur:hwopt:J}{0.853}
\defres{des:softbrain-s2_recur:hwopt:P}{92.7}
\defres{des:softbrain-s2_recur:hwopt:Prel}{0.776}
\defres{des:softbrain-s2_recur:hwopt:WNS}{\ensuremath{+7.26}}
\defres{des:softbrain-s2_recur:hwopt:knob}{rf}
\defres{des:softbrain-s2_recur:hwopt:mem}{0}
\defres{des:softbrain-s2_recur:hwopt:units}{36/36/36/36}
\defres{des:softbrain-s2_recur:revamp:A}{0.391}
\defres{des:softbrain-s2_recur:revamp:Arel}{0.929}
\defres{des:softbrain-s2_recur:revamp:J}{0.853}
\defres{des:softbrain-s2_recur:revamp:P}{92.7}
\defres{des:softbrain-s2_recur:revamp:Prel}{0.776}
\defres{des:softbrain-s2_recur:revamp:WNS}{\ensuremath{+7.26}}
\defres{des:softbrain-s2_recur:revamp:knob}{rf}
\defres{des:softbrain-s2_recur:revamp:mem}{0}
\defres{des:softbrain-s2_recur:revamp:units}{36/36/36/36}
\defres{des:softbrain-s2_recur:seqp:A}{0.391}
\defres{des:softbrain-s2_recur:seqp:Arel}{0.929}
\defres{des:softbrain-s2_recur:seqp:J}{0.853}
\defres{des:softbrain-s2_recur:seqp:P}{92.7}
\defres{des:softbrain-s2_recur:seqp:Prel}{0.776}
\defres{des:softbrain-s2_recur:seqp:WNS}{\ensuremath{+7.26}}
\defres{des:softbrain-s2_recur:seqp:knob}{rf}
\defres{des:softbrain-s2_recur:seqp:mem}{0}
\defres{des:softbrain-s2_recur:seqp:units}{36/36/36/36}
\defres{des:softbrain-s2_recur:seqrevamp:A}{0.391}
\defres{des:softbrain-s2_recur:seqrevamp:Arel}{0.929}
\defres{des:softbrain-s2_recur:seqrevamp:J}{0.853}
\defres{des:softbrain-s2_recur:seqrevamp:P}{92.7}
\defres{des:softbrain-s2_recur:seqrevamp:Prel}{0.776}
\defres{des:softbrain-s2_recur:seqrevamp:WNS}{\ensuremath{+7.26}}
\defres{des:softbrain-s2_recur:seqrevamp:knob}{rf}
\defres{des:softbrain-s2_recur:seqrevamp:mem}{0}
\defres{des:softbrain-s2_recur:seqrevamp:units}{36/36/36/36}
\defres{des:softbrain-s2_revamp_apps:cd:A}{0.214}
\defres{des:softbrain-s2_revamp_apps:cd:Arel}{0.509}
\defres{des:softbrain-s2_revamp_apps:cd:J}{0.437}
\defres{des:softbrain-s2_revamp_apps:cd:P}{43.5}
\defres{des:softbrain-s2_revamp_apps:cd:Prel}{0.364}
\defres{des:softbrain-s2_revamp_apps:cd:WNS}{\ensuremath{+7.10}}
\defres{des:softbrain-s2_revamp_apps:cd:knob}{rf}
\defres{des:softbrain-s2_revamp_apps:cd:mem}{0}
\defres{des:softbrain-s2_revamp_apps:cd:units}{16/4/14/2}
\defres{des:softbrain-s2_revamp_apps:homo:A}{0.391}
\defres{des:softbrain-s2_revamp_apps:homo:Arel}{0.929}
\defres{des:softbrain-s2_revamp_apps:homo:J}{0.853}
\defres{des:softbrain-s2_revamp_apps:homo:P}{92.7}
\defres{des:softbrain-s2_revamp_apps:homo:Prel}{0.776}
\defres{des:softbrain-s2_revamp_apps:homo:WNS}{\ensuremath{+7.26}}
\defres{des:softbrain-s2_revamp_apps:homo:knob}{rf}
\defres{des:softbrain-s2_revamp_apps:homo:mem}{0}
\defres{des:softbrain-s2_revamp_apps:homo:units}{36/36/36/36}
\defres{des:softbrain-s2_revamp_apps:hwopt:A}{0.222}
\defres{des:softbrain-s2_revamp_apps:hwopt:Arel}{0.528}
\defres{des:softbrain-s2_revamp_apps:hwopt:J}{0.458}
\defres{des:softbrain-s2_revamp_apps:hwopt:P}{46.4}
\defres{des:softbrain-s2_revamp_apps:hwopt:Prel}{0.388}
\defres{des:softbrain-s2_revamp_apps:hwopt:WNS}{\ensuremath{+7.20}}
\defres{des:softbrain-s2_revamp_apps:hwopt:knob}{rf}
\defres{des:softbrain-s2_revamp_apps:hwopt:mem}{0}
\defres{des:softbrain-s2_revamp_apps:hwopt:units}{9/6/17/4}
\defres{des:softbrain-s2_revamp_apps:revamp:A}{0.247}
\defres{des:softbrain-s2_revamp_apps:revamp:Arel}{0.589}
\defres{des:softbrain-s2_revamp_apps:revamp:J}{0.514}
\defres{des:softbrain-s2_revamp_apps:revamp:P}{52.5}
\defres{des:softbrain-s2_revamp_apps:revamp:Prel}{0.439}
\defres{des:softbrain-s2_revamp_apps:revamp:WNS}{\ensuremath{+7.03}}
\defres{des:softbrain-s2_revamp_apps:revamp:knob}{rf}
\defres{des:softbrain-s2_revamp_apps:revamp:mem}{0}
\defres{des:softbrain-s2_revamp_apps:revamp:units}{11/11/30/5}
\defres{des:softbrain-s2_revamp_apps:seqp:A}{0.222}
\defres{des:softbrain-s2_revamp_apps:seqp:Arel}{0.528}
\defres{des:softbrain-s2_revamp_apps:seqp:J}{0.458}
\defres{des:softbrain-s2_revamp_apps:seqp:P}{46.4}
\defres{des:softbrain-s2_revamp_apps:seqp:Prel}{0.388}
\defres{des:softbrain-s2_revamp_apps:seqp:WNS}{\ensuremath{+7.20}}
\defres{des:softbrain-s2_revamp_apps:seqp:knob}{rf}
\defres{des:softbrain-s2_revamp_apps:seqp:mem}{0}
\defres{des:softbrain-s2_revamp_apps:seqp:units}{9/6/17/4}
\defres{des:softbrain-s2_revamp_apps:seqrevamp:A}{0.248}
\defres{des:softbrain-s2_revamp_apps:seqrevamp:Arel}{0.590}
\defres{des:softbrain-s2_revamp_apps:seqrevamp:J}{0.515}
\defres{des:softbrain-s2_revamp_apps:seqrevamp:P}{52.6}
\defres{des:softbrain-s2_revamp_apps:seqrevamp:Prel}{0.440}
\defres{des:softbrain-s2_revamp_apps:seqrevamp:WNS}{\ensuremath{+7.27}}
\defres{des:softbrain-s2_revamp_apps:seqrevamp:knob}{rf}
\defres{des:softbrain-s2_revamp_apps:seqrevamp:mem}{0}
\defres{des:softbrain-s2_revamp_apps:seqrevamp:units}{13/11/29/5}
\defres{des:softbrain:hwopt:fullpct}{25}
\defres{des:softbrain:hwopt:fullruns}{10}
\defres{des:softbrain:hwopt:nfull}{1}
\defres{des:softbrain:hwopt:nfulle1}{1}
\defres{des:softbrain:hwopt:nfullr0}{1}
\defres{des:softbrain:hwopt:nruns}{40}
\defres{des:softbrain:revamp:fullpct}{25}
\defres{des:softbrain:revamp:fullruns}{10}
\defres{des:softbrain:revamp:nfull}{1}
\defres{des:softbrain:revamp:nfulle1}{1}
\defres{des:softbrain:revamp:nfullr0}{1}
\defres{des:softbrain:revamp:nruns}{40}

\defres{hist:s1:cd-hwopt}{\ensuremath{+2.6}}
\defres{hist:s1:cd-hwopt:hi}{\ensuremath{+3.7}}
\defres{hist:s1:cd-hwopt:lo}{\ensuremath{+1.4}}
\defres{hist:s1:cd-hwopt:n}{5}
\defres{hist:s1:cd-seqp}{\ensuremath{+1.2}}
\defres{hist:s1:cd-seqp:hi}{\ensuremath{+2.2}}
\defres{hist:s1:cd-seqp:lo}{\ensuremath{+0.1}}
\defres{hist:s1:cd-seqp:n}{5}
\defres{hist:s1:hwopt-revamp}{\ensuremath{-10.2}}
\defres{hist:s1:hwopt-revamp:hi}{\ensuremath{-6.6}}
\defres{hist:s1:hwopt-revamp:lo}{\ensuremath{-13.8}}
\defres{hist:s1:hwopt-revamp:n}{5}
\defres{hist:s1:seqp-hwopt}{\ensuremath{+1.4}}
\defres{hist:s1:seqp-hwopt:hi}{\ensuremath{+1.6}}
\defres{hist:s1:seqp-hwopt:lo}{\ensuremath{+1.2}}
\defres{hist:s1:seqp-hwopt:n}{5}

\defres{hist:s2:R}{8}
\defres{hist:s2:c}{100}
\defres{hist:s2:classfree:mapped}{0}
\defres{hist:s2:classfree:proposed}{718}
\defres{hist:s2:e3seeds}{20}
\defres{hist:s2:h1:n}{5}
\defres{hist:s2:h1:supported}{0}
\defres{hist:s2:h2:equiv}{1}
\defres{hist:s2:h2:n}{6}
\defres{hist:s2:h3:n}{8}
\defres{hist:s2:h3:supported}{0}
\defres{hist:s2:h3c:supported}{3}
\defres{hist:s2:infeas:2b:cd}{10}
\defres{hist:s2:infeas:2b:homo}{13}
\defres{hist:s2:infeas:2b:hwopt}{2}
\defres{hist:s2:infeas:2b:nruns}{320}
\defres{hist:s2:infeas:2b:revamp}{7}
\defres{hist:s2:infeas:2b:runs}{64}
\defres{hist:s2:infeas:2b:seqp}{1}
\defres{hist:s2:infeas:2b:total}{33}
\defres{hist:s2:infeas:main:cd}{36}
\defres{hist:s2:infeas:main:homo}{45}
\defres{hist:s2:infeas:main:hwopt}{18}
\defres{hist:s2:infeas:main:nruns}{480}
\defres{hist:s2:infeas:main:revamp}{35}
\defres{hist:s2:infeas:main:runs}{96}
\defres{hist:s2:infeas:main:seqp}{12}
\defres{hist:s2:infeas:main:total}{146}
\defres{hist:s2:prescreen:R}{0}
\defres{hist:s2:prescreen:ncells}{12}

\defres{run:wallh}{2.6}
\defres{run:wallh:pred}{6.6}
\defres{syn:thr:repair:max}{3.6}
\defres{syn:thr:repair:min}{2.5}
\defres{syn:thr:speedup:max}{1.7}
\defres{syn:thr:speedup:min}{1.4}
\defres{syn:thr:threads}{16/32/64}
}
\defres{arc:A-adres:cheaper}{0}
\defres{arc:A-adres:costlier}{0}
\defres{arc:A-adres:hi}{+0.0}
\defres{arc:A-adres:lo}{+0.0}
\defres{arc:A-adres:mean}{+0.0}
\defres{arc:A-adres:n}{4}
\defres{arc:A-adres:nfirstcheaper}{0}
\defres{arc:A-adres:undecided}{0}
\defres{arc:A-adres:within}{4}
\defres{arc:A-hycube:cheaper}{9}
\defres{arc:A-hycube:costlier}{0}
\defres{arc:A-hycube:hi}{-6.9}
\defres{arc:A-hycube:lo}{-8.2}
\defres{arc:A-hycube:mean}{-7.5}
\defres{arc:A-hycube:n}{9}
\defres{arc:A-hycube:nfirstcheaper}{9}
\defres{arc:A-hycube:undecided}{0}
\defres{arc:A-hycube:within}{0}
\defres{arc:A-softbrain:cheaper}{3}
\defres{arc:A-softbrain:costlier}{0}
\defres{arc:A-softbrain:hi}{-6.4}
\defres{arc:A-softbrain:lo}{-6.6}
\defres{arc:A-softbrain:mean}{-6.5}
\defres{arc:A-softbrain:n}{4}
\defres{arc:A-softbrain:nfirstcheaper}{3}
\defres{arc:A-softbrain:undecided}{0}
\defres{arc:A-softbrain:within}{1}
\defres{arc:Ac-adres:best}{-15.4}
\defres{arc:Ac-adres:bestabs}{15.4}
\defres{arc:B1-adres:cheaper}{0}
\defres{arc:B1-adres:costlier}{0}
\defres{arc:B1-adres:hi}{+0.0}
\defres{arc:B1-adres:lo}{+0.0}
\defres{arc:B1-adres:mean}{+0.0}
\defres{arc:B1-adres:n}{4}
\defres{arc:B1-adres:nfirstcheaper}{0}
\defres{arc:B1-adres:undecided}{0}
\defres{arc:B1-adres:within}{4}
\defres{arc:B1-hycube:cheaper}{7}
\defres{arc:B1-hycube:costlier}{0}
\defres{arc:B1-hycube:hi}{-5.2}
\defres{arc:B1-hycube:lo}{-6.1}
\defres{arc:B1-hycube:mean}{-5.6}
\defres{arc:B1-hycube:n}{9}
\defres{arc:B1-hycube:nfirstcheaper}{8}
\defres{arc:B1-hycube:undecided}{0}
\defres{arc:B1-hycube:within}{2}
\defres{arc:B1-softbrain:cheaper}{3}
\defres{arc:B1-softbrain:costlier}{0}
\defres{arc:B1-softbrain:hi}{-6.4}
\defres{arc:B1-softbrain:lo}{-6.8}
\defres{arc:B1-softbrain:mean}{-6.6}
\defres{arc:B1-softbrain:n}{4}
\defres{arc:B1-softbrain:nfirstcheaper}{3}
\defres{arc:B1-softbrain:undecided}{0}
\defres{arc:B1-softbrain:within}{1}
\defres{arc:B2-adres:cheaper}{0}
\defres{arc:B2-adres:costlier}{0}
\defres{arc:B2-adres:hi}{+0.0}
\defres{arc:B2-adres:lo}{+0.0}
\defres{arc:B2-adres:mean}{+0.0}
\defres{arc:B2-adres:n}{4}
\defres{arc:B2-adres:nfirstcheaper}{0}
\defres{arc:B2-adres:undecided}{0}
\defres{arc:B2-adres:within}{4}
\defres{arc:B2-hycube:cheaper}{8}
\defres{arc:B2-hycube:costlier}{0}
\defres{arc:B2-hycube:hi}{-5.2}
\defres{arc:B2-hycube:lo}{-6.0}
\defres{arc:B2-hycube:mean}{-5.6}
\defres{arc:B2-hycube:n}{9}
\defres{arc:B2-hycube:nfirstcheaper}{8}
\defres{arc:B2-hycube:undecided}{0}
\defres{arc:B2-hycube:within}{1}
\defres{arc:B2-softbrain:cheaper}{3}
\defres{arc:B2-softbrain:costlier}{0}
\defres{arc:B2-softbrain:hi}{-5.9}
\defres{arc:B2-softbrain:lo}{-7.1}
\defres{arc:B2-softbrain:mean}{-6.7}
\defres{arc:B2-softbrain:n}{4}
\defres{arc:B2-softbrain:nfirstcheaper}{3}
\defres{arc:B2-softbrain:undecided}{1}
\defres{arc:B2-softbrain:within}{0}
\defres{arc:C-adres:cheaper}{0}
\defres{arc:C-adres:costlier}{0}
\defres{arc:C-adres:hi}{+0.0}
\defres{arc:C-adres:lo}{+0.0}
\defres{arc:C-adres:mean}{+0.0}
\defres{arc:C-adres:n}{4}
\defres{arc:C-adres:nfirstcheaper}{0}
\defres{arc:C-adres:undecided}{0}
\defres{arc:C-adres:within}{4}
\defres{arc:C-hycube:cheaper}{0}
\defres{arc:C-hycube:costlier}{1}
\defres{arc:C-hycube:hi}{+0.1}
\defres{arc:C-hycube:lo}{+0.0}
\defres{arc:C-hycube:mean}{+0.1}
\defres{arc:C-hycube:n}{9}
\defres{arc:C-hycube:nfirstcheaper}{2}
\defres{arc:C-hycube:undecided}{0}
\defres{arc:C-hycube:within}{8}
\defres{arc:C-softbrain:cheaper}{1}
\defres{arc:C-softbrain:costlier}{0}
\defres{arc:C-softbrain:hi}{+0.8}
\defres{arc:C-softbrain:lo}{-0.6}
\defres{arc:C-softbrain:mean}{-0.1}
\defres{arc:C-softbrain:n}{4}
\defres{arc:C-softbrain:nfirstcheaper}{1}
\defres{arc:C-softbrain:undecided}{1}
\defres{arc:C-softbrain:within}{2}
\defres{arc:C:n}{17}
\defres{arc:C:n:noadres}{13}
\defres{arc:C:within}{14}
\defres{arc:C:within:noadres}{10}
\defres{arc:Cc:cheaper}{0}
\defres{arc:adres:J:cd}{0.970}
\defres{arc:adres:J:homo}{0.970}
\defres{arc:adres:J:hwopt}{0.970}
\defres{arc:adres:J:revamp}{0.970}
\defres{arc:adres:J:seqp}{0.970}
\defres{arc:adres:J:seqrevamp}{0.970}
\defres{arc:adres:grp:noopt:homo:range}{0.97--0.97}
\defres{arc:adres:grp:noopt:hwopt:range}{0.97--0.97}
\defres{arc:adres:grp:noopt:n}{4}
\defres{arc:adres:grp:noopt:revamp:nfull}{0}
\defres{arc:adres:grp:noopt:revamp:range}{0.97--0.97}
\defres{arc:adres:grp:opt:n}{0}
\defres{arc:adres:optsave}{3.0}
\defres{arc:adres:unitsave:cd}{0.0}
\defres{arc:adres:unitsave:homo}{0.0}
\defres{arc:adres:unitsave:hwopt}{0.0}
\defres{arc:adres:unitsave:revamp}{0.0}
\defres{arc:adres:unitsave:seqp}{0.0}
\defres{arc:adres:unitsave:seqrevamp}{0.0}
\defres{arc:hycube:J:cd}{0.644}
\defres{arc:hycube:J:homo}{0.763}
\defres{arc:hycube:J:hwopt}{0.643}
\defres{arc:hycube:J:revamp}{0.718}
\defres{arc:hycube:J:seqp}{0.644}
\defres{arc:hycube:J:seqrevamp}{0.700}
\defres{arc:hycube:grp:noopt:homo:range}{1.00--1.00}
\defres{arc:hycube:grp:noopt:hwopt:range}{0.84--0.93}
\defres{arc:hycube:grp:noopt:n}{4}
\defres{arc:hycube:grp:noopt:revamp:nfull}{3}
\defres{arc:hycube:grp:noopt:revamp:range}{0.91--1.00}
\defres{arc:hycube:grp:opt:homo:range}{0.51--0.76}
\defres{arc:hycube:grp:opt:hwopt:range}{0.38--0.68}
\defres{arc:hycube:grp:opt:n}{5}
\defres{arc:hycube:grp:opt:revamp:nfull}{0}
\defres{arc:hycube:grp:opt:revamp:range}{0.40--0.69}
\defres{arc:hycube:optsave}{23.7}
\defres{arc:hycube:unitratio}{2.7}
\defres{arc:hycube:unitsave:cd}{11.9}
\defres{arc:hycube:unitsave:homo}{0.0}
\defres{arc:hycube:unitsave:hwopt}{12.0}
\defres{arc:hycube:unitsave:revamp}{4.5}
\defres{arc:hycube:unitsave:seqp}{11.9}
\defres{arc:hycube:unitsave:seqrevamp}{6.3}
\defres{arc:model:A:mape}{0.5}
\defres{arc:model:J:mape}{3.7}
\defres{arc:model:P:mape}{8.0}
\defres{arc:model:adres:J:mape}{4.2}
\defres{arc:model:hycube:J:mape}{1.2}
\defres{arc:model:n}{183}
\defres{arc:model:sign}{976}
\defres{arc:model:signn}{1000}
\defres{arc:model:softbrain:J:mape}{9.0}
\defres{arc:model:tau}{0.87}
\defres{arc:rel:adres:cd:kernel}{96}
\defres{arc:rel:adres:cd:suite}{62}
\defres{arc:rel:adres:homo:kernel}{96}
\defres{arc:rel:adres:homo:suite}{62}
\defres{arc:rel:adres:hwopt:kernel}{96}
\defres{arc:rel:adres:hwopt:suite}{62}
\defres{arc:rel:adres:ncases}{4}
\defres{arc:rel:adres:revamp:kernel}{96}
\defres{arc:rel:adres:revamp:suite}{62}
\defres{arc:rel:adres:seqp:kernel}{96}
\defres{arc:rel:adres:seqp:suite}{62}
\defres{arc:rel:adres:seqrevamp:kernel}{96}
\defres{arc:rel:adres:seqrevamp:suite}{62}
\defres{arc:rel:hycube:cd:kernel}{86}
\defres{arc:rel:hycube:cd:suite}{12}
\defres{arc:rel:hycube:homo:kernel}{96}
\defres{arc:rel:hycube:homo:suite}{70}
\defres{arc:rel:hycube:hwopt:kernel}{85}
\defres{arc:rel:hycube:hwopt:suite}{17}
\defres{arc:rel:hycube:ncases}{9}
\defres{arc:rel:hycube:revamp:kernel}{94}
\defres{arc:rel:hycube:revamp:suite}{58}
\defres{arc:rel:hycube:seqp:kernel}{85}
\defres{arc:rel:hycube:seqp:suite}{24}
\defres{arc:rel:hycube:seqrevamp:kernel}{94}
\defres{arc:rel:hycube:seqrevamp:suite}{59}
\defres{arc:rel:softbrain:cd:kernel}{91}
\defres{arc:rel:softbrain:cd:suite}{35}
\defres{arc:rel:softbrain:homo:kernel}{97}
\defres{arc:rel:softbrain:homo:suite}{82}
\defres{arc:rel:softbrain:hwopt:kernel}{88}
\defres{arc:rel:softbrain:hwopt:suite}{38}
\defres{arc:rel:softbrain:ncases}{4}
\defres{arc:rel:softbrain:revamp:kernel}{96}
\defres{arc:rel:softbrain:revamp:suite}{72}
\defres{arc:rel:softbrain:seqp:kernel}{88}
\defres{arc:rel:softbrain:seqp:suite}{35}
\defres{arc:rel:softbrain:seqrevamp:kernel}{97}
\defres{arc:rel:softbrain:seqrevamp:suite}{75}
\defres{arc:retry:adres:cd:kn}{44}
\defres{arc:retry:adres:cd:kok}{44}
\defres{arc:retry:adres:cd:nok}{4}
\defres{arc:retry:adres:cd:s3}{97}
\defres{arc:retry:adres:homo:kn}{44}
\defres{arc:retry:adres:homo:kok}{44}
\defres{arc:retry:adres:homo:nok}{4}
\defres{arc:retry:adres:homo:s3}{97}
\defres{arc:retry:adres:hwopt:kn}{44}
\defres{arc:retry:adres:hwopt:kok}{44}
\defres{arc:retry:adres:hwopt:nok}{4}
\defres{arc:retry:adres:hwopt:s3}{97}
\defres{arc:retry:adres:ncases}{4}
\defres{arc:retry:adres:revamp:kn}{44}
\defres{arc:retry:adres:revamp:kok}{44}
\defres{arc:retry:adres:revamp:nok}{4}
\defres{arc:retry:adres:revamp:s3}{97}
\defres{arc:retry:adres:seqp:kn}{44}
\defres{arc:retry:adres:seqp:kok}{44}
\defres{arc:retry:adres:seqp:nok}{4}
\defres{arc:retry:adres:seqp:s3}{97}
\defres{arc:retry:adres:seqrevamp:kn}{44}
\defres{arc:retry:adres:seqrevamp:kok}{44}
\defres{arc:retry:adres:seqrevamp:nok}{4}
\defres{arc:retry:adres:seqrevamp:s3}{97}
\defres{arc:retry:hycube:cd:kn}{92}
\defres{arc:retry:hycube:cd:kok}{87}
\defres{arc:retry:hycube:cd:nok}{4}
\defres{arc:retry:hycube:cd:s3}{26}
\defres{arc:retry:hycube:homo:kn}{92}
\defres{arc:retry:hycube:homo:kok}{92}
\defres{arc:retry:hycube:homo:nok}{9}
\defres{arc:retry:hycube:homo:s3}{94}
\defres{arc:retry:hycube:hwopt:kn}{92}
\defres{arc:retry:hycube:hwopt:kok}{90}
\defres{arc:retry:hycube:hwopt:nok}{7}
\defres{arc:retry:hycube:hwopt:s3}{50}
\defres{arc:retry:hycube:ncases}{9}
\defres{arc:retry:hycube:revamp:kn}{92}
\defres{arc:retry:hycube:revamp:kok}{91}
\defres{arc:retry:hycube:revamp:nok}{8}
\defres{arc:retry:hycube:revamp:s3}{80}
\defres{arc:retry:hycube:seqp:kn}{92}
\defres{arc:retry:hycube:seqp:kok}{89}
\defres{arc:retry:hycube:seqp:nok}{6}
\defres{arc:retry:hycube:seqp:s3}{45}
\defres{arc:retry:hycube:seqrevamp:kn}{92}
\defres{arc:retry:hycube:seqrevamp:kok}{92}
\defres{arc:retry:hycube:seqrevamp:nok}{9}
\defres{arc:retry:hycube:seqrevamp:s3}{83}
\defres{arc:retry:softbrain:cd:kn}{40}
\defres{arc:retry:softbrain:cd:kok}{39}
\defres{arc:retry:softbrain:cd:nok}{3}
\defres{arc:retry:softbrain:cd:s3}{61}
\defres{arc:retry:softbrain:homo:kn}{40}
\defres{arc:retry:softbrain:homo:kok}{40}
\defres{arc:retry:softbrain:homo:nok}{4}
\defres{arc:retry:softbrain:homo:s3}{100}
\defres{arc:retry:softbrain:hwopt:kn}{40}
\defres{arc:retry:softbrain:hwopt:kok}{39}
\defres{arc:retry:softbrain:hwopt:nok}{3}
\defres{arc:retry:softbrain:hwopt:s3}{65}
\defres{arc:retry:softbrain:ncases}{4}
\defres{arc:retry:softbrain:revamp:kn}{40}
\defres{arc:retry:softbrain:revamp:kok}{40}
\defres{arc:retry:softbrain:revamp:nok}{4}
\defres{arc:retry:softbrain:revamp:s3}{99}
\defres{arc:retry:softbrain:seqp:kn}{40}
\defres{arc:retry:softbrain:seqp:kok}{38}
\defres{arc:retry:softbrain:seqp:nok}{2}
\defres{arc:retry:softbrain:seqp:s3}{50}
\defres{arc:retry:softbrain:seqrevamp:kn}{40}
\defres{arc:retry:softbrain:seqrevamp:kok}{40}
\defres{arc:retry:softbrain:seqrevamp:nok}{4}
\defres{arc:retry:softbrain:seqrevamp:s3}{100}
\defres{arc:softbrain:J:cd}{0.545}
\defres{arc:softbrain:J:homo}{0.857}
\defres{arc:softbrain:J:hwopt}{0.552}
\defres{arc:softbrain:J:revamp}{0.616}
\defres{arc:softbrain:J:seqp}{0.546}
\defres{arc:softbrain:J:seqrevamp}{0.612}
\defres{arc:softbrain:grp:noopt:n}{0}
\defres{arc:softbrain:grp:opt:homo:range}{0.85--0.87}
\defres{arc:softbrain:grp:opt:hwopt:range}{0.43--0.87}
\defres{arc:softbrain:grp:opt:n}{4}
\defres{arc:softbrain:grp:opt:revamp:nfull}{0}
\defres{arc:softbrain:grp:opt:revamp:range}{0.51--0.87}
\defres{arc:softbrain:optsave}{14.3}
\defres{arc:softbrain:unitratio}{1.3}
\defres{arc:softbrain:unitsave:cd}{31.2}
\defres{arc:softbrain:unitsave:homo}{0.0}
\defres{arc:softbrain:unitsave:hwopt}{30.5}
\defres{arc:softbrain:unitsave:revamp}{24.1}
\defres{arc:softbrain:unitsave:seqp}{31.1}
\defres{arc:softbrain:unitsave:seqrevamp}{24.5}
}

\begin{document}

\title{AdaptRA: Adaptive ILP-Based Heterogeneous CGRA Sizing}
\titlerunning{AdaptRA}
\author{Mohamed~Bouaziz \and Aly~K.~Mohamed \and Abdurauf~Abdurakhmanov \and
Krishnan~B.~Iyer \and Ammar~M.~Seliaman \and Suhaib~A.~Fahmy}
\authorrunning{M. Bouaziz et al.}
\institute{King Abdullah University of Science and Technology (KAUST), Saudi Arabia}

\maketitle

\begin{abstract}
Heterogeneous coarse-grained reconfigurable arrays (CGRAs) reduce power and area by keeping in each processing element only the functional units that the target kernels need. The challenge is deciding how many units of each class to keep, and REVAMP, an established method, answers it by giving each class a share of the array proportional to its share of the kernels' operations. However, this makes it orthogonal to the throughput. As a result, the rule can keep too many or too few units. Instead, we size units from what each
kernel requires at its target throughput. Each kernel becomes a short list of unit counts, and a small integer linear program (ILP) selects the cheapest array that serves all of them.
Kernel rewrites adapt the ILP by alternative unit counts, and a unit-cost model fitted to synthesized designs ranks the candidates with \res{arc:model:J:mape}\,\% average error. We measure every final design
after place and route on three CGRA architectures and nine benchmark suites. We demonstrate that our adaptive ILP sizing method removes \res{arc:hycube:unitratio}$\times$ as much cost as the REVAMP method (\res{arc:hycube:unitsave:hwopt} against \res{arc:hycube:unitsave:revamp} points) and is cheaper in all \res{arc:A-hycube:n} suites.
\end{abstract}

\section{Introduction}\label{sec:intro}
For more than a decade, new chip technologies have brought general-purpose processors little gain in energy efficiency. Therefore, computing systems increasingly rely on specialized hardware. Fixed-function accelerators reach the highest efficiency, but each serves only the kernels it was designed for, and a new workload requires new silicon. Reconfigurable dataflow architectures close this gap. They lay out a computation as a graph of operations on an array of hardware units, and they change this graph by loading a new configuration. FPGAs reconfigure at the level of individual bits, which makes them flexible but area-, power-, and clock-frequency-expensive. In contrast, coarse-grained reconfigurable arrays (CGRAs) reconfigure word-level units and their connections. Thus, they keep much of an accelerator's efficiency while running many different kernels~\cite{podobas2020survey}. 
However, their efficiency depends on how closely the hardware they keep matches the kernels they run.

A coarse-grained reconfigurable array (CGRA) is a grid of processing elements (PEs) joined by a configurable interconnect~\cite{liu2019survey,podobas2020survey}. In every cycle, each PE executes one word-level operation on one of its functional units (\emph{units}). Each unit belongs to one \emph{class}, namely an adder, a comparator, a logic unit or a multiplier. A compiler maps one loop, or \emph{kernel}, at a time onto the array, and the \emph{suite} is the set of kernels that one array must run. In a homogeneous CGRA, each PE keeps one unit of each class. However, most units remain idle in most cycles, yet they still consume power and occupy area. Therefore, a heterogeneous CGRA removes some of them, and \emph{unit sizing} determines how many PEs are kept for each class.

The number of units a kernel needs depends on its throughput. The compiler overlaps loop iterations and starts a new one every \emph{initiation interval} (II) cycles. Each kernel must keep its \emph{target II}, the II it reaches on the homogeneous array, which we call the \emph{base}. For example, a loop body with six additions needs three adders to start an iteration every two cycles, but six adders to start one every cycle. The established sizing rule, the $\alpha$-rule of REVAMP~\cite{bandara2022revamp}, does not use this information. Instead, it gives each class its share of the suite's operations, scaled by a safety factor $\alpha$. This share ignores the target and the higher cost of a multiplier. As a result, the rule keeps too many units of some classes and too few of others. When every candidate array misses some target, it keeps the \emph{full array}, in which every PE keeps every class. On HyCUBE~\cite{karunaratne2017hycube}, this happens in at least half of our runs for \res{des:hycube:revamp:nfull} of \res{des:hycube:ncells} benchmark suites, which then keep every unit.

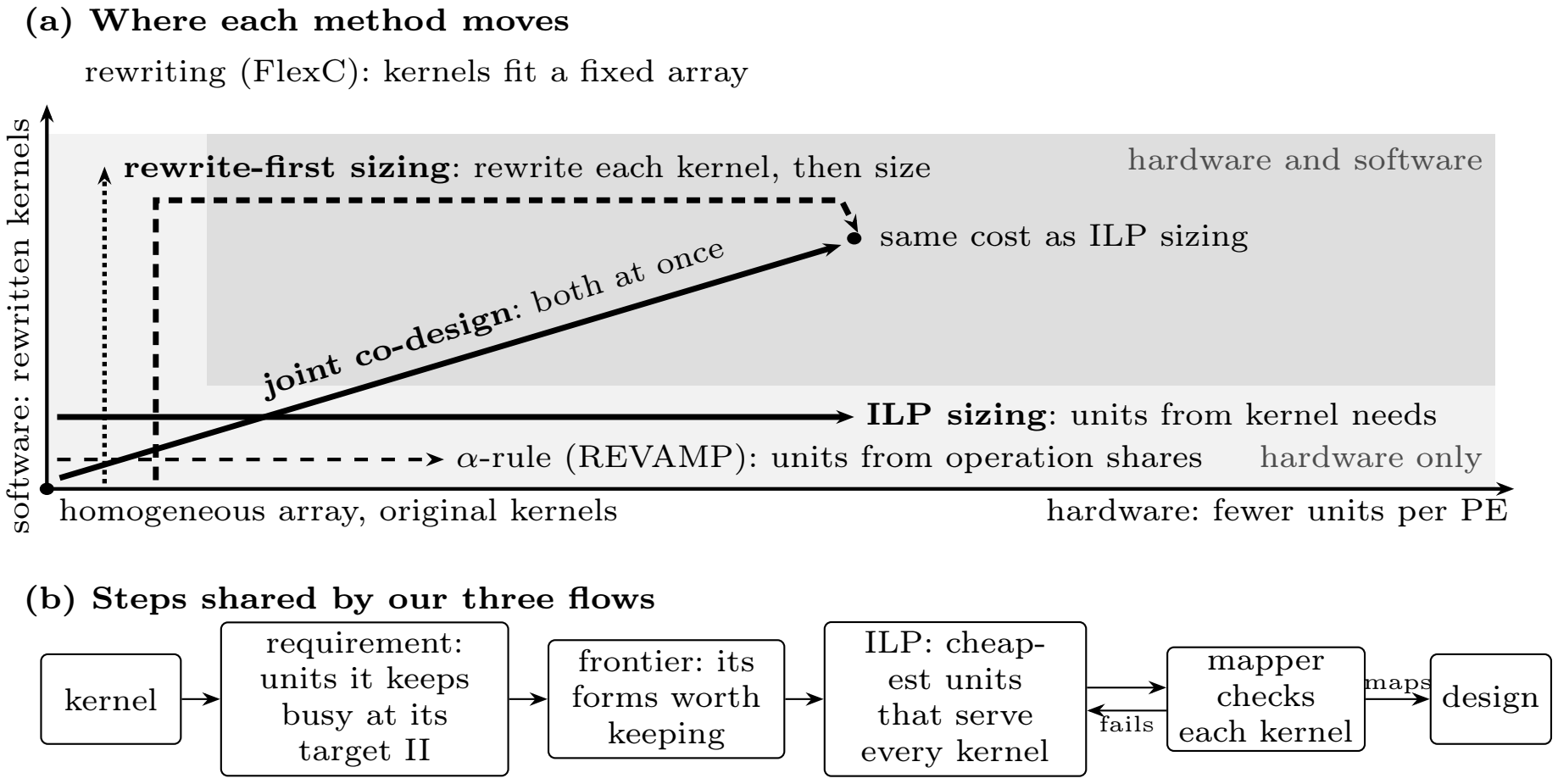
\begin{figure}[t]
\centering
\begin{tikzpicture}[yscale=0.85, font=\scriptsize, >={Stealth[length=4pt]},
  lab/.style={align=left, inner sep=1pt},
  stp/.style={draw, rounded corners=1.5pt, align=center, inner sep=2pt, fill=white, minimum height=0.7cm}]
\fill[black!5] (0,0.33) rectangle (11.3,1.28);
\fill[black!5] (0,1.28) rectangle (1.25,3.59);
\fill[black!13] (1.25,1.28) rectangle (11.3,3.59);
\draw[->, thick] (0,0.33) -- (11.45,0.33);
\node[lab, anchor=north east] at (11.45,0.29) {hardware: fewer units per PE};
\draw[->, thick] (0,0.33) -- (0,3.86);
\node[lab, anchor=south, rotate=90] at (-0.1,1.83) {software: rewritten kernels};
\fill (0,0.33) circle (1.6pt);
\node[lab, anchor=north west] at (0.05,0.29) {homogeneous array, original kernels};
\node[lab, anchor=east, text=black!70] at (11.25,0.6) {hardware only};
\node[lab, anchor=north east, text=black!70] at (11.25,3.51) {hardware and software};
\draw[->, dashed, thick] (0.08,0.6) -- (3.1,0.6);
\node[lab, anchor=west] at (3.15,0.6) {$\alpha$-rule (REVAMP): units from operation shares};
\draw[->, line width=1.3pt] (0.08,0.99) -- (6.3,0.99);
\node[lab, anchor=west] at (6.35,0.99) {\textbf{ILP sizing}: units from kernel needs};
\draw[->, densely dotted, line width=1pt] (0.45,0.38) -- (0.45,3.29);
\node[lab, anchor=south west] at (0.25,3.95) {rewriting (FlexC): kernels fit a fixed array};
\draw[->, line width=1.3pt] (0.1,0.43) -- (6.2,2.57);
\node[lab, anchor=south, rotate=17] at (3.53,1.73) {\textbf{joint co-design}: both at once};
\draw[->, line width=1.3pt, densely dashed] (0.85,0.41) -- (0.85,2.98) -- (6.2,2.98) -- (6.33,2.68);
\node[lab, anchor=south] at (3.75,3.09) {\textbf{rewrite-first sizing}: rewrite each kernel, then size};
\fill (6.3,2.63) circle (1.6pt);
\node[lab, anchor=west] at (6.46,2.63) {same cost as ILP sizing};
\node[font=\scriptsize\bfseries, anchor=south west] at (-0.3,4.33) {(a) Where each method moves};
\begin{scope}[yshift=-1.6cm, node distance=0.3cm]
\node[stp, text width=0.95cm] (k) at (0.5,0) {kernel};
\node[stp, text width=2.1cm, right=of k] (r) {requirement: units it keeps busy at its target II};
\node[stp, text width=1.7cm, right=of r] (f) {frontier: its forms worth keeping};
\node[stp, text width=1.9cm, right=of f] (i) {ILP: cheapest units that serve every kernel};
\node[stp, text width=1.4cm, right=0.62cm of i] (m) {mapper checks each kernel};
\node[stp, text width=0.8cm, right=0.5cm of m] (d) {design};
\draw[->] (k) -- (r); \draw[->] (r) -- (f); \draw[->] (f) -- (i);
\draw[->] ([yshift=3pt]i.east) -- ([yshift=3pt]m.west);
\draw[->] ([yshift=-3pt]m.west) -- node[below, inner sep=1pt, font=\tiny] {fails} ([yshift=-3pt]i.east);
\draw[->] (m) -- node[above, inner sep=1pt, font=\tiny] {maps} (d);
\node[font=\scriptsize\bfseries, anchor=south west] at (-0.3,0.62) {(b) Steps shared by our three flows};
\end{scope}
\end{tikzpicture}
\caption{The design space of unit sizing (a) and the steps shared by our flows (b).}
\label{fig:teaser}
\end{figure}

Rewriting the kernels could save more. Most kernels have equivalent forms with other operations, for example $(x\ll1)+x$ instead of $3x$. FlexC~\cite{woodruff2023rewriting} rewrites kernels to fit a given array. However, it keeps the array fixed and does not ask whether a rewrite lets the array drop a unit. Hardware-only sizing and software-only rewriting leave the space between them unexplored (\cref{fig:teaser}a). Moreover, REVAMP's published power and area cannot be regenerated from its released code, and FlexC reports only compile success and speedup. This leads to our research question.

\textbf{Given a kernel suite and a homogeneous CGRA, how many units of each class should the PEs keep, and does using kernel rewrites jointly with these unit counts lower the measured power and area further?}

Answering it raises three issues. The first is to size units from what each kernel needs. We compute each kernel's \emph{requirement}, the number of units of each class it keeps busy at its target II, and a small integer linear program (ILP) selects the cheapest unit counts that cover every kernel's requirement. The ILP does not specify how values are transferred between PEs. Therefore, the compiler's \emph{mapper}, which places a kernel on the array, checks every candidate, and each failure teaches the ILP which designs to avoid. We call this flow \emph{ILP sizing}. The second issue is to add rewriting without trying every combination of rewritten kernels. Each kernel keeps only its \emph{frontier}, the few rewritten forms that need fewer units of at least one class than any other form, and the same ILP chooses among them. In \emph{rewrite-first sizing}, each kernel is rewritten on its own before the ILP sizes the array. In \emph{joint co-design}, the ILP chooses the forms and the unit counts together (\cref{fig:teaser}b). The third issue is to rank many candidate designs without synthesizing each one, for which we fit the cost of each unit class to synthesized designs.

Our contributions are the following.
\begin{itemize}
\item \emph{ILP sizing from kernel requirements}, with the mapper in the loop (\cref{sec:framework}).
\item \emph{Rewriting inside the same ILP}, which shows that rewriting each kernel first reaches the same cost
  (\cref{sec:eval-joint}).
\item \emph{A unit-cost model fitted to synthesis} that predicts the measured cost with \res{arc:model:J:mape}\,\% average error (\cref{sec:eval-model}).
\item \emph{A measured comparison} of six flows on REVAMP's three architectures (HyCUBE, ADRES and the spatial
  CGRA Softbrain) and nine suites, with all \res{syn:ndesigns} distinct designs placed and routed (\cref{sec:eval}).
\end{itemize}

We express every cost relative to the base, whose cost is 100 points. On HyCUBE, unit sizing removes \res{arc:hycube:unitsave:hwopt} points with the ILP, against \res{arc:hycube:unitsave:revamp} points with the REVAMP's $\alpha$-rule, which is \res{arc:hycube:unitratio}$\times$ as much. ILP sizing is cheaper in all \res{arc:A-hycube:n} HyCUBE suites and in \res{arc:A-softbrain:cheaper} of \res{arc:A-softbrain:n} on Softbrain. Joint co-design and rewrite-first sizing differ by less than \res{run:delta} point in \res{arc:C:within} of \res{arc:C:n} combinations of suite and architecture. Finally, the leaner designs keep less spare capacity.

\section{Background}
\label{sec:background}

Our method rests on three ideas. The units a kernel needs follow from how a CGRA runs loops, REVAMP sizes units without using this need, and rewriting changes the need while coupling the kernels of a suite.

\subsection{CGRA Architecture}
\label{sec:background-arch}

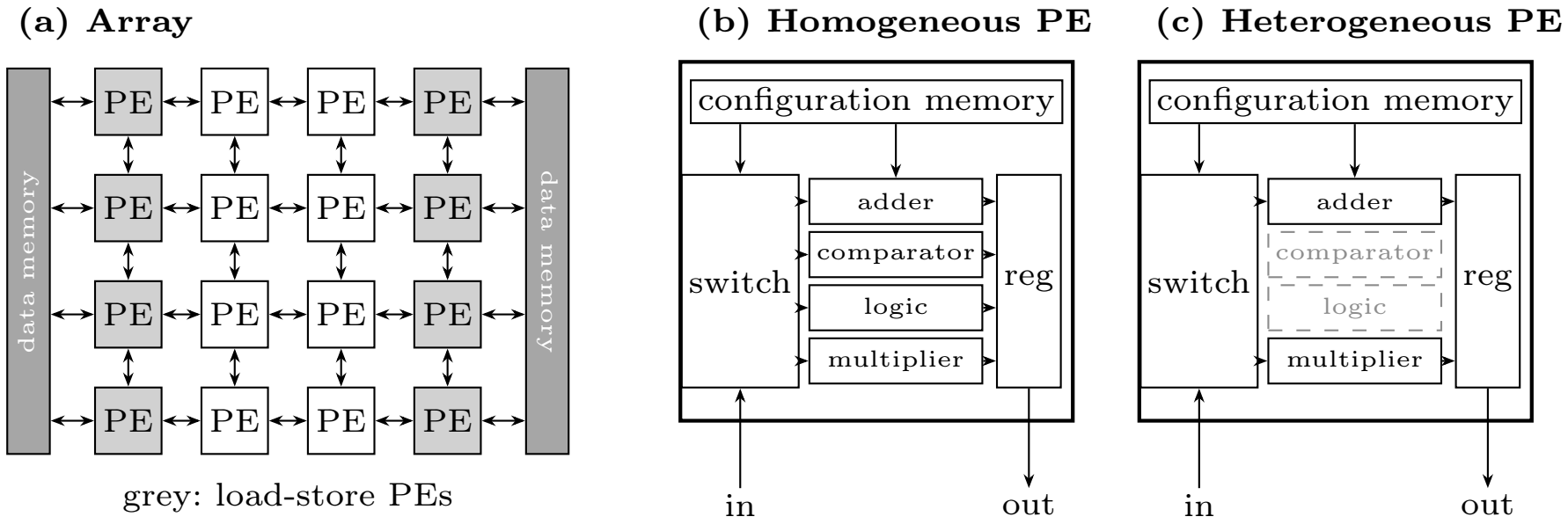
\begin{figure}[t]
\centering
\begin{tikzpicture}[font=\scriptsize, >={Stealth[length=3pt]},
  pe/.style={draw, minimum size=0.5cm, inner sep=0pt, fill=white},
  ls/.style={draw, minimum size=0.5cm, inner sep=0pt, fill=black!18},
  mem/.style={draw, minimum width=0.32cm, minimum height=2.9cm, inner sep=0pt, fill=black!35},
  fu/.style={draw, font=\tiny, minimum width=1.3cm, minimum height=0.34cm, inner sep=0pt, fill=white},
  gone/.style={draw, dashed, font=\tiny, draw=black!45, text=black!45, minimum width=1.3cm, minimum height=0.34cm, inner sep=0pt},
  blk/.style={draw, align=center, inner sep=1.5pt, fill=white}]
\foreach \r in {0,...,3} {
  \node[ls] (p\r0) at (0,-0.8*\r) {PE};
  \node[pe] (p\r1) at (0.8,-0.8*\r) {PE};
  \node[pe] (p\r2) at (1.6,-0.8*\r) {PE};
  \node[ls] (p\r3) at (2.4,-0.8*\r) {PE}; }
\foreach \r in {0,...,3} { \draw[<->] (p\r0) -- (p\r1); \draw[<->] (p\r1) -- (p\r2); \draw[<->] (p\r2) -- (p\r3); }
\foreach \c in {0,...,3} { \draw[<->] (p0\c) -- (p1\c); \draw[<->] (p1\c) -- (p2\c); \draw[<->] (p2\c) -- (p3\c); }
\node[mem] (ml) at (-0.75,-1.2) {};
\node[mem] (mr) at (3.15,-1.2) {};
\node[rotate=90, font=\tiny, text=white] at (ml) {data memory};
\node[rotate=-90, font=\tiny, text=white] at (mr) {data memory};
\foreach \r in {0,...,3} { \draw[<->] (ml.east |- p\r0) -- (p\r0); \draw[<->] (p\r3) -- (mr.west |- p\r3); }
\node[font=\scriptsize\bfseries, anchor=south west] at (-0.95,0.35) {(a) Array};
\node[anchor=north] at (1.2,-2.75) {grey: load-store PEs};
\begin{scope}[xshift=4.15cm]
\draw[thick] (0,0.3) rectangle (2.95,-2.4);
\node[blk, minimum width=2.75cm] (cm) at (1.475,0.0) {configuration memory};
\node[blk, minimum width=0.62cm, minimum height=1.6cm] (sw) at (0.45,-1.35) {switch};
\node[fu] (a) at (1.62,-0.75) {adder};
\node[fu] (c) at (1.62,-1.15) {comparator};
\node[fu] (l) at (1.62,-1.55) {logic};
\node[fu] (m) at (1.62,-1.95) {multiplier};
\node[blk, minimum height=1.6cm] (r) at (2.62,-1.35) {reg};
\foreach \u in {a,c,l,m} { \draw[->] (sw.east |- \u) -- (\u); \draw[->] (\u) -- (r.west |- \u); }
\draw[->] (cm.south -| sw) -- (sw.north);
\draw[->] (cm.south -| a) -- (a.north);
\draw[<-] (sw.south) -- ++(0,-0.75) node[below, inner sep=1pt] {in};
\draw[->] (r.south) -- ++(0,-0.75) node[below, inner sep=1pt] {out};
\node[font=\scriptsize\bfseries, anchor=south west] at (0,0.35) {(b) Homogeneous PE};
\end{scope}
\begin{scope}[xshift=7.6cm]
\draw[thick] (0,0.3) rectangle (2.95,-2.4);
\node[blk, minimum width=2.75cm] (cm2) at (1.475,0.0) {configuration memory};
\node[blk, minimum width=0.62cm, minimum height=1.6cm] (sw2) at (0.45,-1.35) {switch};
\node[fu] (a2) at (1.62,-0.75) {adder};
\node[gone] (c2) at (1.62,-1.15) {comparator};
\node[gone] (l2) at (1.62,-1.55) {logic};
\node[fu] (m2) at (1.62,-1.95) {multiplier};
\node[blk, minimum height=1.6cm] (r2) at (2.62,-1.35) {reg};
\foreach \u in {a2,m2} { \draw[->] (sw2.east |- \u) -- (\u); \draw[->] (\u) -- (r2.west |- \u); }
\draw[->] (cm2.south -| sw2) -- (sw2.north);
\draw[->] (cm2.south -| a2) -- (a2.north);
\draw[<-] (sw2.south) -- ++(0,-0.75) node[below, inner sep=1pt] {in};
\draw[->] (r2.south) -- ++(0,-0.75) node[below, inner sep=1pt] {out};
\node[font=\scriptsize\bfseries, anchor=south west] at (0,0.35) {(c) Heterogeneous PE};
\end{scope}
\end{tikzpicture}
\caption{A $4\times4$ CGRA (a), a homogeneous PE (b) and a heterogeneous PE (c).}
\label{fig:cgra}
\end{figure}

\Cref{fig:cgra} shows the parts of a CGRA that unit sizing changes. The array (a) is a grid of PEs joined by an
interconnect. In the figure, each PE connects to its four neighbors. Real interconnects add to this mesh.
ADRES~\cite{mei2003adres} adds buses along rows and columns, and HyCUBE~\cite{karunaratne2017hycube} lets a value
cross several PEs in one cycle. The PEs at the edge of the array, the \emph{load-store PEs}, also read and write the
banks of data memory. Every value that a kernel loads or stores therefore passes through them.

Each PE (b) executes one operation per cycle. Its switch selects the operands from the neighbors, one functional
unit computes the result, and a register holds it until the neighbors read it. The \emph{configuration memory}
holds, for every cycle of the schedule, which unit operates and how the switch connects its inputs. Loading new
contents into the configuration memories reconfigures the array for the next kernel. In a homogeneous CGRA, every
PE looks like (b) and keeps one unit of each class. A heterogeneous CGRA removes the units that the kernels do not
need, as in (c), where the PE keeps only an adder and a multiplier. The removed units no longer cost area or power.
However, the remaining units must still run every kernel of the suite at its target throughput. The switch, the
register and the configuration memory stay in every PE, and REVAMP shrinks them by separate optimizations
(\cref{sec:background-revamp}). Finally, a spatial CGRA such as Softbrain differs in two ways. It keeps a single
configuration per PE, and it accesses memory outside the array (\cref{sec:background-cgra}).

\subsection{How a CGRA Runs a Loop}
\label{sec:background-cgra}

The mapper sees the loop body as a \emph{dataflow graph} (DFG), whose nodes are operations and whose edges carry values. It assigns every operation a PE and a cycle and routes every value through the interconnect. Each PE's \emph{configuration memory} stores, for every cycle, the operation it executes and where its result goes. Some PEs, the \emph{load-store PEs}, also access the data memory. In a \emph{spatio-temporal} CGRA, such as HyCUBE and ADRES~\cite{mei2003adres}, a PE executes a different operation in each cycle of a repeating schedule. In a \emph{spatial} CGRA, such as Softbrain~\cite{nowatzki2017stream}, every PE repeats one operation. Therefore, each operation needs a PE of its own.

A spatio-temporal mapper overlaps iterations by \emph{modulo scheduling}, in which the schedule repeats every II cycles. As a result, each unit offers II time slots per iteration, and each operation occupies one slot of a unit of its class. Consider $(a+b)\cdot(c+d)$. At $\mathrm{II}=1$, an iteration starts every cycle, and the three operations need two adders and a multiplier. At $\mathrm{II}=2$, one adder executes both additions, one in each of its two slots. Thus, a slower target frees units. However, enough units do not guarantee a mapping, because every value must also reach its consumer in time. Practical mappers are randomized heuristics. Ours breaks ties between equally good placements at random, and the random \emph{seed} sets the starting point of the search. Because a kernel may map with one seed and fail with
another, a compiler tries several seeds.

\subsection{REVAMP and the \texorpdfstring{$\alpha$}{alpha}-Rule}
\label{sec:background-revamp}

REVAMP~\cite{bandara2022revamp} derives heterogeneous CGRAs from a homogeneous base. Besides removing units, it offers three \emph{non-compute optimizations}. They halve the width of interconnect links, shrink the register files, or split the configuration memory into separate memories that store an entry only when it changes.

To size units, REVAMP pools the operations of the whole suite. Let $v_c(D)$ be the number of class-$c$ operations of a DFG $D$, $h_c=\sum_kv_c(D_k)$ their total over the kernels $k$, and $h=\sum_ch_c$. An array with $n$ PEs, of which $N_M$ are load-store PEs, has $n'=n-N_M$ other PEs, and class $c$ receives \begin{equation}
N'_c=\min\big(n',\ \lceil n'\alpha_c\,h_c/h\rceil\big)
\label{eq:alpha}
\end{equation}
units on these PEs if $h_c>0$. In words, a class gets its share $h_c/h$ of the PEs, scaled by a safety factor $\alpha_c$ and rounded up, but at most all of them. Every load-store PE also keeps an adder for address generation. As REVAMP's released tool does~\cite{revamp_artifact}, we try three settings of $\alpha_c$, each with every non-compute optimization, and keep the cheapest array on which every kernel reaches its target, or the full array otherwise.

\begin{figure}[t]
\centering
\begin{tikzpicture}[font=\scriptsize,
  pe/.style={draw, minimum size=0.42cm, inner sep=0pt},
  mul/.style={pe, fill=black!35, font=\tiny\bfseries},
  ttl/.style={align=center, anchor=south, inner sep=1pt}]
\newcommand{\alphagrid}[2]{%
  \foreach \i in {0,...,11} {
    \pgfmathtruncatemacro{\row}{\i/4}
    \pgfmathtruncatemacro{\col}{mod(\i,4)}
    \ifnum\i<#2 \node[mul] at (#1+0.48*\col,-0.48*\row) {M};
    \else \node[pe] at (#1+0.48*\col,-0.48*\row) {}; \fi }}
\alphagrid{0}{8}
\alphagrid{2.85}{5}
\alphagrid{6.5}{4}
\alphagrid{9.35}{1}
\node[ttl] at (0.72,0.3) {(a) $\alpha=2.5$\\$\lceil12\cdot2.5\cdot4/16\rceil=8$};
\node[ttl] at (3.57,0.3) {(b) $\alpha=1.5$\\$\lceil12\cdot1.5\cdot4/16\rceil=5$};
\node[ttl] at (7.22,0.3) {(c) $\mathrm{II}=1$\\$\lceil4/1\rceil=4$};
\node[ttl] at (10.07,0.3) {(d) $\mathrm{II}=4$\\$\lceil4/4\rceil=1$};
\draw[decorate, decoration={brace, mirror, amplitude=4pt}] (-0.25,-1.25) -- (4.3,-1.25)
  node[midway, below=5pt, align=center] {$\alpha$-rule: the same counts for every target};
\draw[decorate, decoration={brace, mirror, amplitude=4pt}] (6.25,-1.25) -- (10.8,-1.25)
  node[midway, below=5pt, align=center] {requirement: what the kernel keeps busy};
\draw[densely dashed, black!50] (5.3,0.95) -- (5.3,-1.9);
\end{tikzpicture}
\caption{Multipliers kept by the $\alpha$-rule (a, b) and needed by the kernel (c, d).}
\label{fig:alpha}
\end{figure}
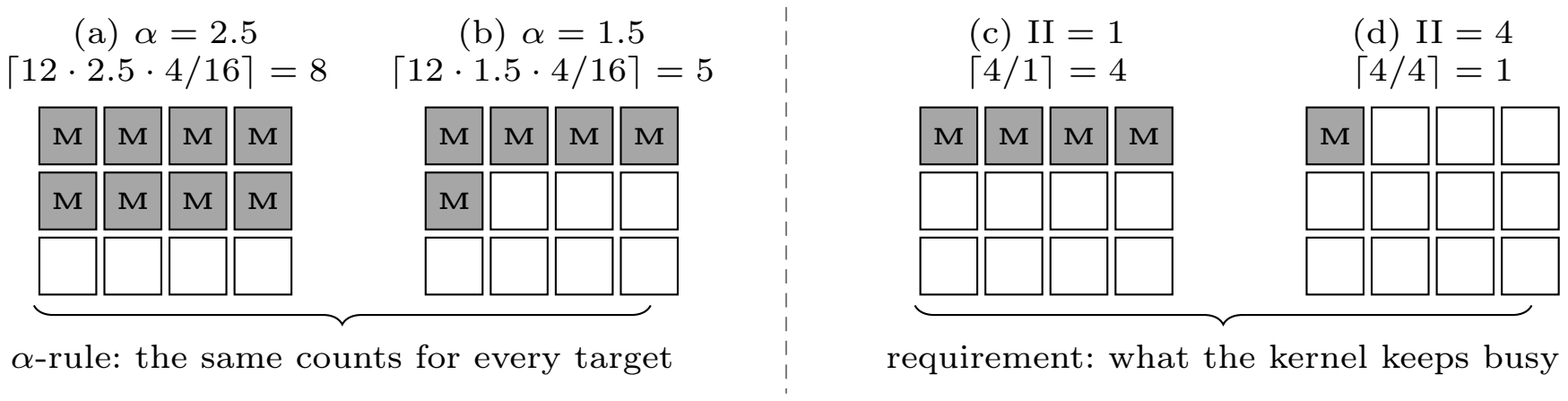

\Cref{eq:alpha} cannot see the targets (\cref{fig:alpha}). Consider a kernel with 4 multiplications among 16 operations on $n'=12$ PEs. The rule gives $\lceil12\cdot2.5\cdot4/16\rceil=8$ or $\lceil12\cdot1.5\cdot4/16\rceil=5$ multipliers. At $\mathrm{II}=1$, the kernel needs 4, and both counts suffice. At $\mathrm{II}=4$, one suffices, yet the rule still keeps 5 or 8. Because the count depends only on pooled operations, it can be too large for a slow target, as here, or too small for a fast one in another suite.

\subsection{Rewriting and Suite Coupling}
\label{sec:background-rewriting}

\emph{Equality saturation}~\cite{tate2009equality,willsey2021egg} finds the equivalent forms of a kernel. It applies rewrite rules, such as $3x\to(x\ll1)+x$, until they stop producing new forms, and stores all forms in one shared data structure, from which a solver extracts one~\cite{yang2021tensat}. We use 185 rules that preserve the exact integer result. They fall into five classes, which are algebraic identities such as commutativity, conversions between arithmetic and logic such as $-x=\neg x+1$, comparisons and selections lowered to arithmetic or logic, constant multiplication, division and remainder turned into shifts, additions and multiplications such as $7x=(x\ll3)-x$, and sign and zero extensions turned into shifts and masks. FlexC~\cite{woodruff2023rewriting} extracts a form that the given array can execute, by charging a large penalty for each operation the array cannot execute. Thus, FlexC decides whether a kernel fits an array. In contrast, it does not decide how many units the array keeps.

All kernels in a suite share a single array. As a result, the best form of one kernel depends on the others. Take $3x+5y$ at $\mathrm{II}=1$, represented as (adders, logic units, multipliers). Keeping both multiplications needs $(1,0,2)$, rewriting one into a shift and an addition needs $(2,1,1)$, and rewriting both needs $(3,2,0)$. Suppose that a multiplier costs more than an adder and a logic unit together, as \cref{sec:framework-cost} confirms. If a second kernel needs one multiplier anyway, $(2,1,1)$ is cheapest. If it does not need a multiplier, $(3,2,0)$ removes the multipliers from the array. If it needs two, $(1,0,2)$ adds the fewest units. Therefore, rewriting each kernel on its own can miss the cheapest array, and \cref{sec:eval-joint} measures how much this matters in practice.

\section{Unit Sizing from Kernel Requirements}
\label{sec:framework}

This section turns the observation of \cref{sec:background-cgra} into a sizing method, from the problem and the
cost of a unit to the ILP and the six flows we compare.

\subsection{The Sizing Problem}
\label{sec:framework-problem}

A suite $\Kset$ runs on an architecture $a$ whose homogeneous base $B_a$ has $n$ PEs and the unit classes $\Cset$. A design has \emph{unit counts} $N=(N_c)_{c\in\Cset}$, meaning that $N_c$ PEs keep a class-$c$ unit, and a non-compute optimization $\kappa$. Given $N$, REVAMP's assignment step decides which PEs keep which units, and $H(N,\kappa)$ denotes the resulting design, in which every load-store PE keeps an adder.

Each kernel $k$ must keep its target II, $\Tk$. Because the mapper is randomized, the base reaches a given II with some seeds and misses it with others. Therefore, we set $\Tk$ to the smallest II that the base reaches with at least \res{run:k} of \res{run:n} seeds to ensure reliability. We score a design by its cost
\begin{equation}
J(H)=\tfrac12\,P(H)/P(B_a)+\tfrac12\,A(H)/A(B_a),
\label{eq:J}
\end{equation}
the mean of its power $P$ and area $A$ relative to the base. The base costs $J=1$, or 100 points, and $J=0.6$ means 40\,\% savings on average. We report $J$ only from power and area measured after place and route, and the search uses the model estimate $\hat J$ of \cref{sec:framework-cost}. The sizing problem is to find the cheapest unit counts, non-compute optimization and kernel forms with which every kernel still maps at its target.

\subsection{The Cost of a Unit}
\label{sec:framework-cost}

The search visits far more designs than we can synthesize. Therefore, it uses the linear estimate
\begin{equation}
\hat J(H(N,\kappa)) = J_0(\kappa) + \textstyle\sum_c a_c N_c ,
\label{eq:model}
\end{equation}
in which $J_0(\kappa)$ covers everything outside the units (interconnect, configuration memory, registers) and $a_c$ is the cost of one class-$c$ unit. We fit the power and area terms per architecture by non-negative least squares on \res{cal:n} designs that we synthesized for this purpose. On designs left out of the fit, the model's cost errs by \res{cal:holdout:J:max}\,\% on average. In area, a multiplier costs \res{cal:ratio:area:MUL:range} adders and a logic unit \res{cal:ratio:area:LOG:range} adders. Because the model assumes that a unit's cost does not depend on where it sits, \cref{eq:model} makes the cost of a design a weighted count of its units, which is what lets an ILP minimize it exactly. \Cref{sec:eval-model} checks the model on the final designs.

\subsection{Requirements and Frontiers}
\label{sec:framework-sizing}

\paragraph{Requirement.}
At target $\Tk$, a unit offers $\Tk$ slots per iteration. Therefore, a DFG $D$ with $v_c(D)$ class-$c$ operations needs at least $v_c(D)/\Tk$ class-$c$ units. Memory operations run only on the load-store PEs, which all keep an adder, and a PE executes one operation per slot. As a result, memory operations take slots that additions could otherwise use. Rounded up to whole units, this gives the \emph{requirement} \begin{equation}
r_{k,c}(D)=\big\lceil\big(v_c(D)+[c=\mathrm{adder}]\,v_\mathrm{mem}(D)\big)/\Tk\big\rceil ,
\label{eq:req}
\end{equation}
the number of class-$c$ units that kernel $k$ keeps busy at its target, where $[c=\mathrm{adder}]$ is 1 for adders and 0 otherwise. For example, a kernel with 6 additions and 2 multiplications needs 3 adders and 1 multiplier at $\Tk=2$. Unlike REVAMP's share, the requirement falls as the target II grows. A design can map kernel $k$ only if it keeps at least $r_{k,c}$ units of every class. On a spatial CGRA, each unit holds one operation. There, $r_{k,c}=v_c$.

\paragraph{Frontier.}
Every rewritten form of a kernel has its own requirement, a vector with one count per class. Most of these vectors can be dropped. If form $f$ needs at least as many units as form $g$ in every class, every design that can run $f$ can also run $g$, and $f$ never leads to a cheaper array. The forms that remain after dropping all such $f$ form the kernel's \emph{frontier}. Compared with any other form, each of them needs fewer units of at least one class. The three forms of $3x+5y$ in \cref{sec:background-rewriting}, $(1,0,2)$, $(2,1,1)$ and $(3,2,0)$, all lie on its frontier. For example, $(2,1,1)$ needs fewer multipliers than $(1,0,2)$ and fewer adders than $(3,2,0)$. Without rewriting, the frontier is the original form alone. Keeping only the frontier does not exclude any cheaper design, because whenever some form of a kernel fits a design's unit counts, a frontier form fits as well.

\subsection{The ILP and the Mapper Loop}
\label{sec:framework-ilp}

For a fixed non-compute optimization, ILP sizing solves
\begin{equation}
\begin{aligned}
\min\ &\textstyle\sum_ca_cN_c\quad \text{subject to}\quad \textstyle\sum_{f\in\Fr_k}z_{k,f}=1,\quad
N_c\ge\sum_{f\in\Fr_k}f_c\,z_{k,f}\quad \forall k,c,
\end{aligned}
\label{eq:master}
\end{equation}
together with the rule that every load-store PE keeps an adder and the rules that failed mappings add (below). The binary variable $z_{k,f}$ is 1 when kernel $k$ uses frontier form $f$, whose requirement vector $f$ follows \cref{eq:req}. The first constraint picks one form per kernel, and the second keeps enough units of each class for every picked form. Intuitively, each kernel offers a short menu of unit counts, and the ILP picks one entry per kernel so that the array, which must serve the most demanding kernel in every class, is as cheap as possible. For example, let kernel~1 offer (adders, multipliers) $=(1,1)$ or $(3,0)$, and kernel~2 offer $(2,0)$. Picking $(1,1)$ gives $N=(2,1)$, and picking $(3,0)$ gives $N=(3,0)$, an array without a multiplier, which is cheaper because a multiplier costs more than an adder. Since only frontier forms enter, the adaptive ILP stays small.

The ILP does not see routing, register pressure or latencies. Therefore, the mapper tries every kernel on each design the ILP proposes, for every non-compute optimization (\cref{fig:teaser}b). When a kernel fails, the ILP receives a new rule. It may not pair that kernel's current form with this design or with any design that has at most as many units in the classes the kernel uses. The kernel may still pick another form, or keep its form on a larger design. Removing units from an array on which a kernel already fails should not help it. Therefore, the rule is safe whenever the mapper fails monotonically. The loop ends when every kernel maps, and a local search then tries to remove or swap single units. If the \emph{mapping budget}, a fixed number of mapper calls, runs out first, the loop keeps the full array with that optimization. An independent verifier re-checks every accepted mapping.

\subsection{Rewriting and the Six Flows}
\label{sec:framework-rewriting}

To obtain rewritten forms, we apply word-level integer rewrite rules in the style of FlexC and extract several forms per kernel, each chosen for a different \emph{rewriting goal}. The first three goals keep the original form, use the fewest operations (FlexC's goal), and use the cheapest units under the costs of \cref{sec:framework-cost}. The last two trade the costly classes against each other. One avoids multiplications, and the other prefers them over logic operations. Each goal sees one kernel at a time.

We compare six \emph{flows}, each returning one design per suite. The \emph{full array} keeps every unit with the best non-compute optimization. The \emph{$\alpha$-rule} sizes the original kernels with \cref{eq:alpha}. The \emph{$\alpha$-rule with rewriting} sizes the kernels rewritten for each goal and keeps the cheapest result. The three ILP flows use the loop of \cref{sec:framework-ilp}. \emph{ILP sizing} uses the original kernels. \emph{Rewrite-first sizing} uses the kernels rewritten for each goal and keeps the cheapest result. \emph{Joint co-design} gives the ILP the frontier of every kernel. Thus, the ILP chooses each kernel's form together with the unit counts.

\section{Evaluation}
\label{sec:eval}

We first describe the experiments and check the cost model that guides every flow. We then compare the flows on measured cost and finally measure how reliably the compiler maps the leaner designs.

\subsection{Experimental Setup}
\label{sec:method}

\paragraph{Architectures and suites.}
We use REVAMP's three architectures~\cite{bandara2022revamp}. HyCUBE and ADRES are $4\times4$, the size of REVAMP's released HyCUBE hardware~\cite{revamp_artifact}. Softbrain is $6\times6$, as in REVAMP, because a spatial CGRA needs one PE per operation. \Cref{tab:suites} lists the nine benchmark suites. The first five, collected for an earlier study of HyCUBE alone, run on HyCUBE. The other four group kernels from public benchmarks by application domain, one of them collecting loops whose speed is limited by values carried from one iteration to the next (recurrences). They run on all three architectures, which gives 17 combinations of suite and architecture. We also built \emph{constructed suites} in which rewriting can remove a whole class, the case most favorable to joint co-design, and report them separately.

\begin{table}[t]
\caption{Benchmark suites and number of kernels per architecture.}
\label{tab:suites}
\centering\scriptsize\setlength{\tabcolsep}{4pt}
\resizebox{\textwidth}{!}{\begin{tabular}{@{}lllrrr@{}}
\toprule
Suite & Origin & Domain & HyC. & SB & ADR.\\
\midrule
REVAMP & kernels of REVAMP's evaluation~\cite{bandara2022revamp} & mixed & 5 & -- & --\\
Darknet & FlexC loop collection~\cite{flexc_repo} & neural networks & 12 & -- & --\\
bzip2 & FlexC loop collection & compression & 11 & -- & --\\
FreeImage & FlexC loop collection & image processing & 11 & -- & --\\
FFmpeg & FlexC loop collection & video & 8 & -- & --\\
Applications & MiBench, CortexSuite~\cite{guthaus2001mibench,thomas2014cortexsuite} & GSM, AES, motion & 12 & 10 & 11\\
Crypto & MiBench, CHStone, Embench, MachSuite~\cite{hara2008chstone,embench,reagen2014machsuite} & ciphers, hashing & 11 & 8 & 11\\
Constant DSP & DSPstone, MiBench, CHStone~\cite{zivojnovic1994dspstone} & constant filters & 10 & 10 & 10\\
Recurrences & all of the above & recurrences & 12 & 12 & 12\\
\bottomrule
\end{tabular}
}
\end{table}

\paragraph{Runs and measurement.}
Each flow runs \res{run:R} times per suite with different mapper seeds. Within a run, all flows share the seeds and the targets, and the ILP flows share a mapping budget of \res{run:c} mapper calls per kernel. Every returned design is synthesized with Yosys~\cite{wolf2013yosys} and placed and routed with OpenROAD~\cite{ajayi2019openroad} in the open Nangate 45\,nm library~\cite{nangate45} at 100\,MHz clock. We also compare costs only within one architecture.

\paragraph{Comparison method.}
For two flows on one suite, we take their cost difference in each run, in points of the base's cost. A $t$-test asks whether the mean difference is real, and an equivalence test asks whether it is smaller than \res{run:delta} point, a gap we consider practically zero. Both require a $p$-value below \res{run:alpha}, adjusted for testing multiple suites simultaneously. The first flow is then \emph{cheaper} or \emph{costlier} when only the $t$-test finds a difference, \emph{within $\pm1$} point when the equivalence test succeeds, and \emph{undecided} otherwise.

\subsection{Accuracy of the Cost Model}
\label{sec:eval-model}

\begin{figure}[t]
\centering
\includegraphics{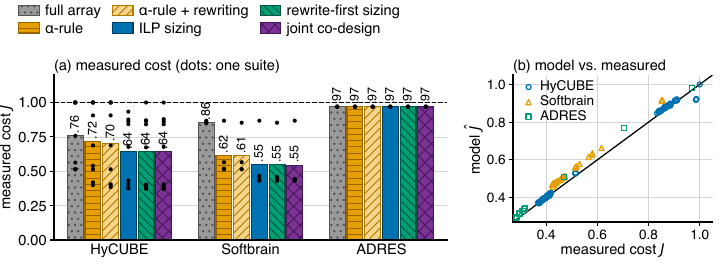}
\caption{Measured cost per flow (a) and model estimate against measurement (b).}
\label{fig:cost}
\end{figure}

The flows choose designs by the model's estimate. Therefore, the model must rank designs as measurement does (\cref{fig:cost}b). Over the \res{arc:model:n} final designs of all suites, the estimate differs from the measured cost by \res{arc:model:J:mape}\,\% on average (HyCUBE \res{arc:model:hycube:J:mape}\,\%, ADRES \res{arc:model:adres:J:mape}\,\%, Softbrain \res{arc:model:softbrain:J:mape}\,\%). Area is almost exact (\res{arc:model:A:mape}\,\%), power carries most of the error (\res{arc:model:P:mape}\,\%), and on Softbrain the error is mostly a systematic error (i.e. an offset). Most importantly, the model predicts which of two flows is cheaper in \res{arc:model:sign} of \res{arc:model:signn} paired runs.

\subsection{ILP Sizing Compared with the \texorpdfstring{$\alpha$}{alpha}-Rule}
\label{sec:eval-sizing}

\begin{table}[t]
\caption{Outcome per suite and mean difference in points of the base's cost.}
\label{tab:results}
\centering\scriptsize\setlength{\tabcolsep}{3pt}
\begin{tabular}{@{}llrrrrl@{}}
\toprule
Comparison & Arch. & cheaper & $\pm1$ & costlier & undec. & mean [95\,\% CI]\\
\midrule
ILP sizing vs.\ $\alpha$-rule & HyCUBE & 9 & 0 & 0 & 0 & $-7.5$ [$-8.2$, $-6.9$]\\
 & Softbrain & 3 & 1 & 0 & 0 & $-6.5$ [$-6.6$, $-6.4$]\\
\addlinespace[2pt]
rewrite-first vs.\ $\alpha$-rule + rewr. & HyCUBE & 7 & 2 & 0 & 0 & $-5.6$ [$-6.1$, $-5.2$]\\
 & Softbrain & 3 & 1 & 0 & 0 & $-6.6$ [$-6.8$, $-6.4$]\\
\addlinespace[2pt]
joint vs.\ $\alpha$-rule + rewr. & HyCUBE & 8 & 1 & 0 & 0 & $-5.6$ [$-6.0$, $-5.2$]\\
 & Softbrain & 3 & 0 & 0 & 1 & $-6.7$ [$-7.1$, $-5.9$]\\
\addlinespace[2pt]
joint vs.\ rewrite-first & HyCUBE & 0 & 8 & 1 & 0 & $+0.1$ [$+0.0$, $+0.1$]\\
 & Softbrain & 1 & 2 & 0 & 1 & $-0.1$ [$-0.6$, $+0.8$]\\
\midrule
\multicolumn{7}{@{}l}{ADRES: both flows return the same design in all 4 suites of every comparison.}\\
\bottomrule
\end{tabular}

\end{table}

Sizing from requirements removes more cost than sizing from operation shares, most of all on HyCUBE
(\cref{fig:cost}a, \cref{tab:results}). On HyCUBE, the full array with REVAMP's best non-compute optimization costs
\res{arc:hycube:J:homo}. The $\alpha$-rule lowers this to \res{arc:hycube:J:revamp}, a gain of
\res{arc:hycube:unitsave:revamp} points, and ILP sizing to \res{arc:hycube:J:hwopt}, a gain of
\res{arc:hycube:unitsave:hwopt} points, \res{arc:hycube:unitratio}$\times$ as much. ILP sizing is cheaper in all
\res{arc:A-hycube:n} suites, by \res{arc:A-hycube:mean} points on average, and power and area fall together. On Softbrain, ILP sizing lowers
the cost from \res{arc:softbrain:J:revamp} to \res{arc:softbrain:J:hwopt} and is cheaper in
\res{arc:A-softbrain:cheaper} of \res{arc:A-softbrain:n} suites. Both flows chose the same non-compute optimization in every paired run, which isolates the sizing rule.

The HyCUBE suites form two groups (dots in \cref{fig:cost}a). In \res{arc:hycube:grp:opt:n} suites, a non-compute optimization keeps every target and brings the full array to
\res{arc:hycube:grp:opt:homo:range}, and ILP sizing reaches \res{arc:hycube:grp:opt:hwopt:range}. In the other
\res{arc:hycube:grp:noopt:n}, unit sizing is the only source of savings, and ILP sizing reaches \res{arc:hycube:grp:noopt:hwopt:range}, whereas the $\alpha$-rule keeps the full array in
\res{arc:hycube:grp:noopt:revamp:nfull} of them.

The $\alpha$-rule falls behind for two reasons. First, it does not offer a step between its few candidate arrays and
the full array. On HyCUBE, all its candidates failed in at least half of the runs for \res{des:hycube:revamp:nfull} of
\res{des:hycube:ncells} suites, in two of them for lack of a unit and in four for
reasons that unit counts do not capture. On the other hand, ILP sizing adds units mainly where the mapper fails and
kept the full array in only \res{des:hycube:hwopt:nfull} suite. Second, where the $\alpha$-rule succeeds, it keeps
more units than the kernels need. On ADRES, the mapper rejected every smaller design that either rule proposed.
Therefore, both rules keep the full array in every benchmark suite, whereas in one constructed suite the ILP design is \res{arc:Ac-adres:bestabs} points cheaper.

\subsection{Sizing with Rewriting}
\label{sec:eval-rewriting}

ILP sizing keeps its advantage on rewritten kernels (middle rows of \cref{tab:results}). On HyCUBE, rewrite-first
sizing is cheaper than the $\alpha$-rule with rewriting in \res{arc:B1-hycube:cheaper} suites and within $\pm1$
point in the other \res{arc:B1-hycube:within}, and on Softbrain in \res{arc:B1-softbrain:cheaper} of
\res{arc:B1-softbrain:n}. Joint co-design gives the same picture. The advantage is smaller than without rewriting,
because rewriting helps the $\alpha$-rule more. It lets the $\alpha$-rule find a working array in more suites, and
its mean cost on HyCUBE drops from \res{arc:hycube:J:revamp} to \res{arc:hycube:J:seqrevamp}. ILP sizing, in
contrast, already finds a lean design, and its mean cost barely moves (\res{arc:hycube:J:hwopt} against
\res{arc:hycube:J:seqp}).

\phantomsection\label{sec:eval-joint}%
Choosing rewrites together with the unit counts rarely pays off. Joint co-design and rewrite-first sizing differ by
less than \res{run:delta} point in \res{arc:C:within} of \res{arc:C:n} combinations of suite and architecture, and
in \res{arc:C:within:noadres} of the \res{arc:C:n:noadres} outside ADRES, where all flows return the same design
(last rows of \cref{tab:results}). Joint co-design is cheaper beyond this margin in one Softbrain suite and slightly
costlier in one HyCUBE suite, and even in the constructed suites, which favor it, it is never cheaper by more than
\res{run:delta} point. A likely reason is that suite coupling (\cref{sec:background-rewriting}) rarely matters in real suites. Joint co-design gains only when one kernel's choice of form lowers the largest requirement of a class that
the rewriting do not already lower. The largest gain would come from removing a whole class. However, a
product of two variables cannot become shifts and additions, and a screen of the \res{hist:s2:prescreen:ncells} combinations of the domain suites and the three architectures
found a removable class in \res{hist:s2:prescreen:R} of them. Thus, rewriting adds little to ILP sizing, and
choosing rewrites jointly rarely lowers the cost beyond rewriting each kernel first.

\label{sec:related}

Our work joins three lines of research: deriving CGRA hardware from applications, mapping kernels onto CGRAs, and
rewriting programs for a hardware target.

The first line explores the design space of CGRAs.
Work on specialized units~\cite{vanessen2011specialization} motivates
removing units from a homogeneous base, and REVAMP~\cite{bandara2022revamp} automates this removal with the
$\alpha$-rule. In this work, we keep REVAMP's architectures and
non-compute optimizations, replace only its sizing rule, and measure every final design after place and route.

The second line maps kernels onto a CGRA. Like DRESC~\cite{mei2002dresc}, our mapper uses iterative modulo
scheduling~\cite{rau1994iterative} and routes values with negotiated congestion~\cite{mcmurchie1995pathfinder}.
Frameworks such as Morpher~\cite{wijerathne2022morpher} map kernels onto a given array. We instead use the mapper
to accept or reject candidate arrays during sizing.

The third line rewrites programs for a hardware target. Equality
saturation~\cite{tate2009equality} has optimized code for fixed targets such as DSP
vectorization~\cite{vanhattum2021diospyros}, and FlexC~\cite{woodruff2023rewriting} uses it to fit kernels onto a
fixed CGRA. Similarly, instruction-set extension~\cite{atasu2003automatic} selects custom instructions for fixed
programs. The closest co-design work, aeSIP~\cite{jin2026aesip}, chooses rewrites together with a yes-or-no
decision per instruction that a RISC-V core may drop. Our hardware decision is instead a unit count under
modulo-schedule capacity, where a second unit of a class can matter. For this decision, we show that rewriting each
kernel first reaches the same cost as choosing rewrites jointly.

\section{Conclusion}\label{sec:conclusion}

We asked how many units of each class a heterogeneous CGRA should keep, and whether choosing kernel rewrites
together with these unit counts lowers the measured power and area further. Units of a heterogeneous CGRA should be
sized from what each kernel needs at its target II. Our method reduces each kernel to the units it keeps busy at its
target, keeps only the rewritten forms worth considering, and lets a small ILP select the cheapest unit counts, while
the mapper rejects designs that do not map. On HyCUBE, ILP sizing removes \res{arc:hycube:unitsave:hwopt} points of
the base's cost, against \res{arc:hycube:unitsave:revamp} for REVAMP's $\alpha$-rule, and it is cheaper in every
HyCUBE suite. On Softbrain, it lowers the mean cost from \res{arc:softbrain:J:revamp} to \res{arc:softbrain:J:hwopt}
and is cheaper in \res{arc:A-softbrain:cheaper} of \res{arc:A-softbrain:n} suites. These results rest on
\res{syn:ndesigns} designs placed and routed, not on estimates. A unit-cost model fitted to synthesized designs ranks
designs with \res{arc:model:J:mape}\,\% average error, and rewriting each kernel before sizing reaches the cost of the
joint search. The model also predicts which of two designs is cheaper in \res{arc:model:sign} of
\res{arc:model:signn} cases. A designer can therefore search with the model and synthesize only the final design.
Rewriting matters most for rules that size from operation shares. For ILP sizing, choosing rewrites jointly with the
unit counts brings the cost within \res{run:delta} point of rewriting each kernel first in \res{arc:C:within} of
\res{arc:C:n} combinations of suite and architecture. The simpler flow thus suffices.
Future work will evaluate larger arrays on more advanced technology and keep spare units where the mapper
needs them most.

\begin{credits}
\subsubsection{Disclosure of AI use.}
Claude helped generate parts of the code, figures, tables and improve writing clarity. All of its output was audited and edited by the authors.
\end{credits}
\label{arc:endmain}

\bibliographystyle{splncs04}
\bibliography{generated/refs_arc}

\begin{thebibliography}{10}
\providecommand{\url}[1]{\texttt{#1}}
\providecommand{\urlprefix}{URL }
\providecommand{\doi}[1]{https://doi.org/#1}

\bibitem{ajayi2019openroad}
Ajayi, T., et~al.: Toward an open-source digital flow: First learnings from the
  {OpenROAD} project. In: Proc. 56th ACM/IEEE Design Automation Conference
  (DAC). ACM, New York, NY, USA (2019)

\bibitem{atasu2003automatic}
Atasu, K., Pozzi, L., Ienne, P.: Automatic application-specific instruction-set
  extensions under microarchitectural constraints. In: Proc. 40th Design
  Automation Conf. (DAC). pp. 256--261 (2003)

\bibitem{revamp_artifact}
Bandara, T.K., Wijerathne, D., Mitra, T., Peh, L.S.: {REVAMP}: A systematic
  framework for heterogeneous {CGRA} realization (artifact). Zenodo,
  doi:10.5281/zenodo.5848404 (2021)

\bibitem{bandara2022revamp}
Bandara, T.K., Wijerathne, D., Mitra, T., Peh, L.S.: {REVAMP}: A systematic
  framework for heterogeneous {CGRA} realization. In: Proc. 27th ACM Int. Conf.
  Architectural Support for Programming Languages and Operating Systems
  (ASPLOS). pp. 918--932 (2022)

\bibitem{embench}
{Embench Task Group}: {Embench}: A modern embedded benchmark suite.
  \url{https://www.embench.org/} (2020)

\bibitem{guthaus2001mibench}
Guthaus, M.R., Ringenberg, J.S., Ernst, D., Austin, T.M., Mudge, T., Brown,
  R.B.: {MiBench}: A free, commercially representative embedded benchmark
  suite. In: Proc. 4th IEEE Int. Workshop on Workload Characterization (WWC-4).
  pp. 3--14 (2001)

\bibitem{hara2008chstone}
Hara, Y., Tomiyama, H., Honda, S., Takada, H., Ishii, K.: {CHStone}: A
  benchmark program suite for practical {C}-based high-level synthesis. In:
  Proc. IEEE Int. Symp. Circuits and Systems (ISCAS). pp. 1192--1195 (2008)

\bibitem{jin2026aesip}
Jin, H.A., Yang, J., Lyu, B., Gao, R.J., Bleier, N.: {\ae}{SIP}:
  {$\mu$Arch}-aware {ASIP-ISA} co-design via program synthesis, equality
  saturation, and external don't cares. In: Proc. ACM/IEEE 53rd Annu. Int.
  Symp. Comput. Archit. (ISCA). pp. 1512--1528 (Jun 2026)

\bibitem{karunaratne2017hycube}
Karunaratne, M., Mohite, A.K., Mitra, T., Peh, L.S.: {HyCUBE}: A {CGRA} with
  reconfigurable single-cycle multi-hop interconnect. In: Proc. 54th Design
  Automation Conf. (DAC) (2017)

\bibitem{liu2019survey}
Liu, L., Zhu, J., Li, Z., Lu, Y., Deng, Y., Han, J., Yin, S., Wei, S.: A survey
  of coarse-grained reconfigurable architecture and design: Taxonomy,
  challenges, and applications. ACM Computing Surveys  \textbf{52}(6) (2019)

\bibitem{mcmurchie1995pathfinder}
McMurchie, L., Ebeling, C.: {PathFinder}: A negotiation-based
  performance-driven router for {FPGAs}. In: Proc. ACM Int. Symp.
  Field-Programmable Gate Arrays (FPGA) (1995)

\bibitem{mei2002dresc}
Mei, B., Vernalde, S., Verkest, D., {De Man}, H., Lauwereins, R.: {DRESC}: A
  retargetable compiler for coarse-grained reconfigurable architectures. In:
  Proc. IEEE Int. Conf. Field-Programmable Technology (FPT). pp. 166--173
  (2002)

\bibitem{mei2003adres}
Mei, B., Vernalde, S., Verkest, D., {De Man}, H., Lauwereins, R.: {ADRES}: An
  architecture with tightly coupled {VLIW} processor and coarse-grained
  reconfigurable matrix. In: Proc. Int. Conf. Field-Programmable Logic and
  Applications (FPL). LNCS, vol.~2778, pp. 61--70 (2003)

\bibitem{nangate45}
{Nangate Inc.}: {Nangate} 45nm open cell library. OpenROAD-flow-scripts
  platform nangate45

\bibitem{nowatzki2017stream}
Nowatzki, T., Gangadhar, V., Ardalani, N., Sankaralingam, K.: Stream-dataflow
  acceleration. In: Proc. 44th Int. Symp. Computer Architecture (ISCA) (2017)

\bibitem{podobas2020survey}
Podobas, A., Sano, K., Matsuoka, S.: A survey on coarse-grained reconfigurable
  architectures from a performance perspective. IEEE Access  \textbf{8} (2020)

\bibitem{rau1994iterative}
Rau, B.R.: Iterative modulo scheduling: An algorithm for software pipelining
  loops. In: Proc. 27th Annual Int. Symp. Microarchitecture (MICRO). pp. 63--74
  (1994)

\bibitem{reagen2014machsuite}
Reagen, B., Adolf, R., Shao, Y.S., Wei, G.Y., Brooks, D.: {MachSuite}:
  Benchmarks for accelerator design and customized architectures. In: Proc.
  IEEE Int. Symp. Workload Characterization (IISWC) (2014)

\bibitem{tate2009equality}
Tate, R., Stepp, M., Tatlock, Z., Lerner, S.: Equality saturation: A new
  approach to optimization. In: Proc. 36th ACM SIGPLAN-SIGACT Symp. Principles
  of Programming Languages (POPL). pp. 264--276 (2009)

\bibitem{thomas2014cortexsuite}
Thomas, S., Gohkale, C., Tanuwidjaja, E., Chong, T., Lau, D., Garcia, S.,
  Taylor, M.B.: {CortexSuite}: A synthetic brain benchmark suite. In: Proc.
  IEEE Int. Symp. Workload Characterization (IISWC). pp. 76--79 (2014)

\bibitem{vanessen2011specialization}
{Van Essen}, B., Panda, R., Wood, A., Ebeling, C., Hauck, S.: Energy-efficient
  specialization of functional units in a coarse-grained reconfigurable array.
  In: Proc. ACM/SIGDA Int. Symp. Field Programmable Gate Arrays (FPGA) (2011)

\bibitem{vanhattum2021diospyros}
VanHattum, A., Nigam, R., Lee, V.T., Bornholt, J., Sampson, A.: Vectorization
  for digital signal processors via equality saturation. In: Proc. 26th ACM
  Int. Conf. Architectural Support for Programming Languages and Operating
  Systems (ASPLOS). pp. 874--886 (2021)

\bibitem{wijerathne2022morpher}
Wijerathne, D., Li, Z., Karunaratne, M., Peh, L.S., Mitra, T.: Morpher: An
  open-source integrated compilation and simulation framework for {CGRA}. In:
  Workshop on Open-Source EDA Technology (WOSET) (2022)

\bibitem{willsey2021egg}
Willsey, M., Nandi, C., Wang, Y.R., Flatt, O., Tatlock, Z., Panchekha, P.: egg:
  Fast and extensible equality saturation. Proc. ACM on Programming Languages
  \textbf{5}(POPL) (2021)

\bibitem{wolf2013yosys}
Wolf, C., Glaser, J., Kepler, J.: {Yosys} -- a free {Verilog} synthesis suite.
  In: Proc. 21st Austrian Workshop on Microelectronics (Austrochip) (2013)

\bibitem{flexc_repo}
Woodruff, J.: {CGRA-Mapper} with {FlexC} e-graph rewriting (derived from
  tancheng/{CGRA-Mapper}). \url{https://github.com/j-c-w/CGRA-Mapper}, commit
  c291ca0 (2024)

\bibitem{woodruff2023rewriting}
Woodruff, J., K{\oe}hler, T., Brauckmann, A., Cummins, C., Ainsworth, S.,
  O'Boyle, M.F.P.: Rewriting history: Repurposing domain-specific {CGRAs}.
  arXiv preprint arXiv:2309.09112 (2023)

\bibitem{yang2021tensat}
Yang, Y., Phothilimthana, P.M., Wang, Y.R., Willsey, M., Roy, S., Pienaar, J.:
  Equality saturation for tensor graph superoptimization. In: Proc. Machine
  Learning and Systems (MLSys). vol.~3, pp. 255--268 (2021)

\bibitem{zivojnovic1994dspstone}
{\v{Z}}ivojnovi{\'c}, V., Velarde, J.M., Schl{\"a}ger, C., Meyr, H.:
  {DSPstone}: A {DSP}-oriented benchmarking methodology. In: Proc. Int. Conf.
  Signal Processing Applications and Technology (ICSPAT) (1994)

\end{thebibliography}

\end{document}